\documentclass[11pt]{article}

\usepackage[letterpaper,margin=1in,top=.85in,bottom=.9in]{geometry}
\usepackage[T1]{fontenc}
\usepackage{lmodern}
\usepackage{amsmath,amssymb,amsthm,mathtools}
\usepackage{microtype}
\usepackage{enumitem,xcolor,booktabs,tabularx}
\usepackage[colorlinks=true,
            linkcolor=blue!40!black,
            citecolor=blue!40!black,
            urlcolor=blue!48!black]{hyperref}
\usepackage[nameinlink,capitalise,noabbrev]{cleveref}
\usepackage{tikz}
\makeatletter
\newcommand{\futurecref}[2]{%
    \@ifundefined{r@#1}{\textcolor{red}{[#2]}}{\cref{#1}}}
\makeatother
\usetikzlibrary{decorations.pathreplacing}
\theoremstyle{plain}
\newtheorem{theorem}{Theorem}[section]
\newtheorem{lemma}[theorem]{Lemma}
\newtheorem{proposition}[theorem]{Proposition}
\newtheorem{corollary}[theorem]{Corollary}

\newtheorem{fact}[theorem]{Fact}

\theoremstyle{definition}
\newtheorem{definition}[theorem]{Definition}

\theoremstyle{remark}
\newtheorem{remark}[theorem]{Remark}

\crefname{definition}{Definition}{Definitions}
\Crefname{definition}{Definition}{Definitions}
\crefname{fact}{Fact}{Facts}
\Crefname{fact}{Fact}{Facts}
\crefname{remark}{Remark}{Remarks}
\Crefname{remark}{Remark}{Remarks}

\newcommand{\F}{\mathbb{F}}

\newcommand{\MIP}{\mathrm{MIP}}
\newcommand{\RE}{\mathrm{RE}}
\DeclarePairedDelimiter{\norm}{\lVert}{\rVert}
\DeclarePairedDelimiter{\set}{\lbrace}{\rbrace}
\DeclarePairedDelimiterX{\inner}[2]{\langle}{\rangle}{#1,#2}
\newcommand{\ket}[1]{\lvert #1\rangle}
\newcommand{\bra}[1]{\langle #1\rvert}

\DeclareMathOperator{\id}{id}
\DeclareMathOperator{\Sym}{Sym}
\DeclareMathOperator{\SL}{SL}
\DeclareMathOperator{\GL}{GL}

\setlist{topsep=4pt,itemsep=3pt}
\hypersetup{pdftitle={$\MIP^*=\RE$ and $\MIP^*_0=\Pi^0_2$ without recursive compression}}

\title{$\MIP^*=\RE$ and $\MIP^*_0=\Pi^0_2$ without recursive compression}
\author{%
  Honghao Fu\thanks{Department of Cybersecurity and Intelligent Systems Engineering,
    Concordia University. Email: \texttt{honghao.fu@concordia.ca}}
  \and
  Minglong Qin\thanks{Centre for Quantum Technologies (CQT),
    National University of Singapore. Email: \texttt{mlqin@nus.edu.sg}}
  \and
  Haochen Xu\thanks{Department of Computer Science and Engineering,
    Penn State University. Email: \texttt{hpx5065@psu.edu}}
  \and
  Penghui Yao\thanks{State Key Laboratory of Novel Software Technology,
    Nanjing University, Nanjing 210023, China; and
    Hefei National Laboratory, Hefei 230088, China.
    Email: \texttt{phyao1985@gmail.com}}
}
\date{}
\begin{document}

\maketitle
\begin{abstract}
We give a unified proof of $\mathrm{MIP}^*=\mathrm{RE}$ and
$\mathrm{MIP}^*_0=\Pi^0_2$ without recursive compression. Our approach
encodes integer arithmetic directly into the measurements of entangled
provers. By the Davis--Putnam--Robinson--Matiyasevich theorem, a Turing
machine halts if and only if an associated polynomial equation has a
nonnegative integer solution. The honest provers represent each integer in
the solution, however large, by a table whose entries have constant size,
and entanglement lets them read several tables at a common random position.
The verifier can therefore check the equation using only a constant number
of bits from each prover. For soundness, we use Kazhdan's property (T) to
recover such tables from any strategy that wins with probability close to
one, with errors that do not depend on the length of the tables. This
yields a two-player one-round game for the halting problem with perfect
completeness and a constant gap. One
additional test yields a game whose value is one if and only if the machine
halts on every input, and hence $\mathrm{MIP}^*_0=\Pi^0_2$.
\end{abstract}

\tableofcontents
\section{Introduction}

In 1988, Ben-Or, Goldwasser, Kilian, and Wigderson~\cite{bgkw88}
introduced multiprover interactive proofs, in which a classical
probabilistic polynomial-time verifier interacts with multiple
computationally unbounded provers. The provers may agree on a
strategy in advance but cannot communicate during the protocol.
This restriction allows the verifier to check one prover's
answers against another's. In 1991, Babai, Fortnow, and
Lund~\cite{bfl} established that
$\mathrm{MIP}=\mathrm{NEXP}$, characterizing the computational
power of this model.

What happens if the provers share quantum entanglement?
As Bell~\cite{bell64} showed, entanglement allows noncommunicating
parties to produce correlations that are impossible to reproduce
using shared classical randomness alone. Such correlations can
invalidate the soundness of classical multiprover interactive
proofs, as illustrated by the magic square
game~\cite{mermin,peres,chtw}. In 2004, Cleve, H{\o}yer, Toner,
and Watrous~\cite{chtw} introduced $\mathrm{MIP}^*$ to study
the power of multiprover interactive proofs with entangled
provers. Surprisingly, entanglement can also work to the
verifier's advantage. Ito and Vidick~\cite{iv12} proved that
$\mathrm{NEXP}\subseteq\mathrm{MIP}^*$, and Natarajan and
Wright~\cite{nw19} subsequently established that
$\mathrm{NEEXP}\subseteq\mathrm{MIP}^*$, demonstrating that
entanglement strictly increases the power of multiprover
interactive proofs.

A breakthrough came in 2020, when Ji, Natarajan, Vidick,
Wright, and Yuen~\cite{jnvwy} proved that
$\mathrm{MIP}^*=\mathrm{RE}$. In particular, a classical
polynomial-time verifier can verify whether a Turing machine
halts on a given input by interacting with two entangled
provers, with perfect completeness and constant soundness gap.
When the requirement of a constant gap is removed, the power
of the proof system increases even further. Building on the
nonclosure phenomenon established by Slofstra~\cite{Slofstra2019},
Mousavi, Nezhadi, and Yuen~\cite{mny,mny22} proved that
$\mathrm{MIP}_0^*=\Pi_2^0$, capturing the complexity of
deciding whether a Turing machine halts on every input.
Both characterizations rely on recursive
compression~\cite{ji17,fjvy19,jnvwy,mny,mny22}, a technique
that allows a polynomial-time verifier to verify computations
of unbounded length. The recent alternative proof of
$\mathrm{MIP}^*=\mathrm{RE}$ by Lin~\cite{lin26} also relies on
recursive compression.

These results raise a natural question:
\begin{center}
    \emph{Can we establish both characterizations without
    recursive compression?}
\end{center}

% Can the provers use the unbounded dimension of their shared
% state to encode a proof of halting that the verifier can check
% directly? In this paper, we give a single construction that
% proves both characterizations without recursive compression.
% By the Davis--Putnam--Robinson--Matiyasevich
% theorem~\cite{dpr,matiyasevich1970,dprm}, we can express
% halting as the existence of a nonnegative integer solution
% to a fixed polynomial equation. The number of variables
% is fixed, but a solution may require arbitrarily many bits
% to write down.

% The honest provers scale each number in the polynomial
% evaluation and form a table of its rounded multiples modulo one.
% They choose a shared state of sufficiently large dimension and
% encode the tables in the diagonal entries of their measurement
% operators. Entanglement lets them read several tables at the same
% uniformly random position without the verifier specifying that
% position. In both games, each prover receives one question of
% length linear in the machine description and returns a constant
% number of bits.
\paragraph{Our results.}
We answer this question affirmatively. In this paper, we give
a unified proof of
\[
    \mathrm{MIP}^*=\mathrm{RE}
    \qquad\text{and}\qquad
    \mathrm{MIP}_0^*=\Pi_2^0
\]
without using recursive compression. Our approach is based on
a direct encoding of integer arithmetic into the measurement
operators of entangled provers.

More precisely, given the description of a Turing machine $e$,
we construct two nonlocal games $H_e$ and $T_e$ in polynomial
time.
\begin{itemize}
    \item \textbf{The halting game $H_e$.}
    If $e$ halts on input $0$, the honest provers can win
    with certainty. Otherwise, every entangled strategy wins
    with probability at most $1-\delta$, where $\delta>0$
    is a universal constant independent of $e$.

    \item \textbf{The totality game $T_e$.}
    The provers can win with probability arbitrarily close
    to one if and only if $e$ halts on every input.
\end{itemize}
Both games involve two entangled provers and a classical
polynomial-time verifier. The verifier sends one question of
length $O(|e|+1)$ to each prover and receives a constant
number of bits from each.

The starting point of our construction is the
Davis--Putnam--Robinson--Matiyasevich (DPRM)
theorem~\cite{dpr,matiyasevich1970,dprm}, which allows us to
express the halting problem as the existence of an integer
solution to a fixed polynomial equation. This reduces
the verification of an arbitrarily long computation to the
verification of a constant number of arithmetic operations.
However, the integers involved in these operations can be
arbitrarily large, and even a single integer may require more
bits to describe than the verifier can communicate.

Our main idea is to exploit the unbounded dimension of the
provers' shared entangled state to overcome this difficulty.
We develop an encoding scheme that represents arbitrarily
large integers using tables whose entries have constant
bit length. The honest provers encode these tables into the
diagonal entries of their measurement operators.
Entanglement allows the provers to access entries at a common
random position without the verifier specifying that position.
This enables the verifier to check arithmetic relations among
the encoded integers using only a constant number of bits
from each prover.

Interestingly, the original proof of
$\mathrm{MIP}^*=\mathrm{RE}$ resolved Connes' embedding
problem~\cite{jnvwy}, and recent developments on this
problem provide important tools for our soundness proof.
We use a result of Wang and Zhi~\cite{wang2026explicit}
to recover classical bits from the provers' measurement
operators. We then use results of Alekseev and
Thom~\cite{alekseev-thom} to organize these bits into tables
with a common period. Both steps rely on Kazhdan's property (T),
which keeps the errors bounded independently of the length of
the tables. This allows us to reduce the analysis
of arbitrary entangled strategies to the analysis of
classical tables. These tools do not depend on
$\mathrm{MIP}^*=\mathrm{RE}$, as we explain below.

A key distinction between our approach and the recursive
compression approach lies in the role of quantum entanglement.
In the recursive compression proof of
$\mathrm{MIP}^*=\mathrm{RE}$~\cite{jnvwy},
the provers compute a classical witness that the Turing machine halts
after a certain number of steps, and use entanglement to prove to the verifier
that they sample questions and answer these questions using the witness honestly.
In our approach, there is no recursion, and the provers do not
sample questions. The honest provers encode the arithmetic
witness itself into the diagonal entries of their measurement
operators. By asking the provers to perform appropriate
measurements on their shared entangled state, the verifier
can directly query the encoded witness and check arithmetic
relations among its entries.
\paragraph{External results.}
Since $\mathrm{MIP}^*=\mathrm{RE}$ is a known theorem, we explain why our
argument is not circular. All external results that we use predate its
original proof~\cite{jnvwy}, except for the following three. We list what
their proofs rely on; none of them uses $\mathrm{MIP}^*=\mathrm{RE}$.
\begin{itemize}[nosep]
    \item \emph{Rounding of almost synchronous
    strategies}~\cite[Corollary~3.3]{vidick2022almost}. The proof relies on
    an orthonormalization lemma for measurements and on an elementary
    inequality for spectral projections of positive matrices.
    \item \emph{Approximate centralizers}~\cite[Theorem~2.5 and
    Proposition~4.5]{alekseev-thom}. These are statements about permutations
    of finite sets. The proofs rely on Kun's expander decomposition for groups
    with property (T)~\cite{kun2016} and on a local correction argument of Kun
    and Thom~\cite[Proposition~3.3]{kunthom2019}.
    \item \emph{Approximate
    commutants}~\cite[Theorem~3.7]{wang2026explicit}. This is a statement
    about finitely many unitary matrices with a spectral gap. The proof
    follows the matrix decomposition and reconstruction of Alekseev, Liu, and
    Thom~\cite[Theorems~4.3 and~5.2]{alt}. Apart from two known matrix
    inequalities, the quantum Cheeger
    inequality~\cite[Theorem~1.9(2)]{lqwwz} and the Araki--Yamagami
    inequality~\cite{arakiyamagami}, the proofs of these two theorems are
    self-contained. The main result of Wang and Zhi, an explicit
    counterexample to Connes' embedding
    conjecture~\cite[Theorem~1.1]{wang2026explicit}, is used neither in our
    proof nor in their proof of Theorem~3.7.
\end{itemize}
\paragraph{Open problems.}
\begin{itemize}

\item Lin~\cite{lin26} proved that
$\mathrm{MIP}^{\mathrm{co}}=\mathrm{coRE}$ using a compression
theorem for nonlocal games in the commuting-operator model.
In this model, the provers' measurement operators act on a
common, potentially infinite-dimensional Hilbert space, and
the measurement operators of different provers commute.
Can we give a direct proof of
$\mathrm{MIP}^{\mathrm{co}}=\mathrm{coRE}$ without recursive
compression?

A fundamental obstacle lies in our encoding scheme.
The honest strategies in our construction use
finite-dimensional entanglement, regardless of how large
the arithmetic witness is. Suppose that we could construct
a game for the non-halting problem with a constant
completeness--soundness gap such that every non-halting
machine admits a finite-dimensional strategy whose winning
probability exceeds the soundness threshold. We could then
recognize the non-halting problem by searching over
finite-dimensional strategies, contradicting the fact
that the non-halting problem is not recursively enumerable.

This raises the following question: can we develop an
infinite-dimensional analogue of our arithmetic encoding
that allows a classical verifier to certify an infinite
computation with a constant completeness--soundness gap?
In particular, how can we exploit correlations in the
commuting-operator model that cannot be approximated by
finite-dimensional strategies?

\item Our work provides a direct way to verify the evaluation of an
arithmetic circuit in $\mathrm{MIP}^*$.
A natural question is whether this approach can be extended
to quantum circuits.
Ji~\cite{ji19} constructed an $\mathrm{MIP}^*$ protocol
for $\mathrm{QMA}$ using Kitaev's circuit-to-Hamiltonian
construction \cite{ksv02}. In this approach, the intermediate states
of a quantum computation are encoded into a single
history state, which is subsequently encoded using a
stabilizer code and distributed among the provers.

Can we construct an $\mathrm{MIP}^*$ protocol for
$\mathrm{QMA}$ that bypasses the circuit-to-Hamiltonian
construction and achieves a constant completeness--soundness gap
while retaining logarithmic-length questions and constant-length
answers? If, in addition, the honest provers can implement
their strategy in quantum polynomial time given polynomially
many copies of a valid quantum witness, such a construction
would resolve the game version of the quantum PCP
conjecture~\cite{nn24}.
\end{itemize}

\subsection*{Acknowledgments.}
We thank Pei Wu for helpful suggestions. We also acknowledge the concurrent work titled
\emph{$\text{LIN-MIP}^*=\text{RE}$} \cite{FYZZ26},
which gives an independent proof of $\mathrm{MIP}^*=\mathrm{RE}$
without recursive compression, and is being posted to arXiv simultaneously.

H.F. is supported by NSERC Discovery Grant 2026-05459.
P.Yao was supported by the National Natural Science Foundation of China (Grant Nos. 62332009 and 12347104), the NSFC/RGC Joint Research Scheme (Grant No. 12461160276), the Natural Science Foundation of Jiangsu Province (No. BK20243060), the Fundamental and Interdisciplinary Disciplines Breakthrough Plan of the Ministry of Education of China (No. JYB2025XDXM118), the "111 Center"(No. B26023), and the Fundamental Research Funds for the Central Universities (Grant no. 2026300376).

\subsection*{AI disclosure}

We used GPT-6.2 Astra to obtain the initial proof and
to simplify it in subsequent stages of this work.
We also made extensive use of GPT and Claude Opus 5.6
in drafting and revising the manuscript. The author intends to further refine the exposition in subsequent versions.
The authors take full responsibility for the contents
of this paper.

\section{Technical overview}\label{sec:overview}

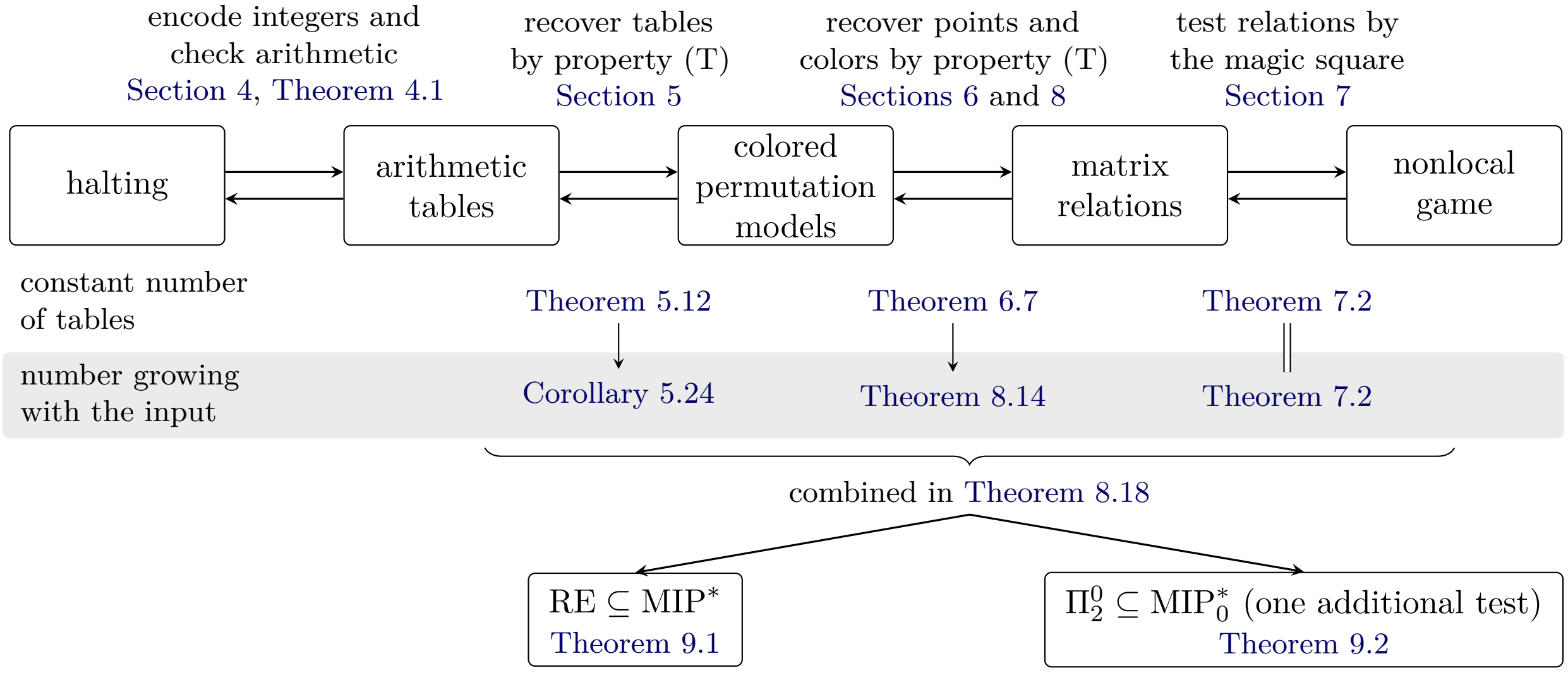
\begin{figure}[htbp]
    \centering
    \begin{tikzpicture}[font=\small,>=stealth,
        obj/.style={draw,rounded corners=2pt,align=center,
            minimum width=2.25cm,minimum height=1.25cm,inner sep=2pt},
        res/.style={draw,rounded corners=2pt,align=center,
            inner xsep=6pt,inner ysep=4pt},
        what/.style={align=center,font=\footnotesize,text width=3.3cm,
            anchor=south},
        ref/.style={font=\footnotesize},
        row/.style={font=\footnotesize,align=left,anchor=west}]
        \def\d{3.5}
        \node[obj] (h) at (0,0)     {halting};
        \node[obj] (a) at (\d,0)    {arithmetic\\tables};
        \node[obj] (c) at (2*\d,0)  {colored\\permutation\\models};
        \node[obj] (m) at (3*\d,0)  {matrix\\relations};
        \node[obj] (g) at (4*\d,0)  {nonlocal\\game};

        % Upper arrows: honest strategy. Lower arrows: recovery.
        \foreach \x/\y in {h/a,a/c,c/m,m/g} {
            \draw[->,semithick] ([yshift=4pt]\x.east) -- ([yshift=4pt]\y.west);
            \draw[<-,semithick] ([yshift=-4pt]\x.east) -- ([yshift=-4pt]\y.west);
        }

        % What each step does, and in which section.
        \node[what] at (0.5*\d,0.7) {encode integers and\\check arithmetic\\
            \futurecref{mipadd:sec:numbers}{Section},
            \futurecref{mipadd:thm:reduction}{Theorem}};
        \node[what] at (1.5*\d,0.7) {recover tables\\by property (T)\\
            \cref{sec:unitary-to-arithmetic}};
        \node[what] at (2.5*\d,0.7) {recover points and\\colors by property (T)\\
            \cref{sec:matrix-realization,sec:indexed-arithmetic-tables}};
        \node[what] at (3.5*\d,0.7) {test relations by\\the magic square\\
            \cref{sec:nonlocal-game-compiler}};

        % First row: constant number of tables.
        \node[row] at (-1.15,-1.2) {constant number\\of tables};
        \node[ref] (p2) at (1.5*\d,-1.2) {\cref{thm:table-realization-recovery}};
        \node[ref] (p3) at (2.5*\d,-1.2)
            {\cref{thm:permutation-realization-recovery}};
        \node[ref] (p4) at (3.5*\d,-1.2) {\cref{thm:game-compiler}};

        % Second row: the version used in the proof.
        \fill[black!8,rounded corners=2pt] (-1.2,-2.65) rectangle (15.15,-1.75);
        \node[row] at (-1.15,-2.2) {number growing\\with the input};
        \node[ref] (q2) at (1.5*\d,-2.2) {\cref{cor:indexed-table-recovery}};
        \node[ref] (q3) at (2.5*\d,-2.2)
            {\cref{thm:indexed-permutation-realization-recovery}};
        \node[ref] (q4) at (3.5*\d,-2.2) {\cref{thm:game-compiler}};
        \draw[->] (p2) -- (q2);
        \draw[->] (p3) -- (q3);
        \draw[double,double distance=1.5pt] (p4) -- (q4);

        % The combined statement and the two results.
        \draw[decorate,decoration={brace,mirror,amplitude=5pt}]
            (1.1*\d,-2.75) -- (4*\d,-2.75)
            node[midway,below=6pt,font=\footnotesize] (all)
            {combined in \cref{thm:indexed-arithmetic-table-testing}};
        \node[res] (re) at (1.55*\d,-4.55)
            {$\mathrm{RE}\subseteq\mathrm{MIP}^*$\\
             \footnotesize\futurecref{thm:halting}{Theorem: halting}};
        \node[res] (pi) at (3.55*\d,-4.55)
            {$\Pi^0_2\subseteq\mathrm{MIP}^*_0$ (one additional test)\\
             \footnotesize\futurecref{thm:zero-gap}{Theorem: zero gap}};
        \draw[->,semithick] (all.south) -- (re.north);
        \draw[->,semithick] (all.south) -- (pi.north);
    \end{tikzpicture}
    \caption{Structure of the proof. Arrows to the right construct the
    strategy of the honest provers, and arrows to the left recover each
    object from the next one. The proof uses the shaded row, which extends
    the first row to a number of tables that grows with the input.}
    \label{fig:roadmap}
\end{figure}

To prove $\mathrm{RE}\subseteq\mathrm{MIP}^*$, we construct a two-player
one-round game for the halting problem. If the given machine halts, the
provers can win with certainty. If it does not halt, every entangled
strategy loses with at least a constant probability. \cref{fig:roadmap}
shows the objects that connect the two. From left to right, a halting
machine gives a perfect strategy for the honest provers. From right to left,
any strategy that wins with probability close to $1$ gives tables, and hence
shows that the machine halts. The proof has three main steps.
\begin{itemize}[nosep]
    \item \emph{Halting to tables} (\cref{subsec:dprm}). Halting is
    expressed by a constant number of arithmetic operations on integers of
    unbounded size. We encode each integer in a finite table with
    constant-size entries, so that its size moves into the length of the
    table. Each operation is checked by reading a constant number of entries
    at random positions.
    \item \emph{Tables to a game} (\cref{subsec:tables-to-game}). The
    verifier cannot even specify a position in a table of unbounded length.
    Instead, the provers obtain a common random position from shared
    entanglement, and the verifier only asks for shifts of it. To force the
    answers to come from tables, we express the structure of tables by
    finitely many relations, first between permutations of a finite set and
    then between matrices, which can be tested in a game.
    \item \emph{Robustness} (\cref{subsec:near-perfect}). Provers who win
    with probability close to $1$ satisfy these relations only
    approximately, and small errors may accumulate along long shifts. We
    prevent this by using groups with Kazhdan's property (T).
\end{itemize}
Finally, one additional test on the same tables gives a game whose value is
$1$ if and only if the machine halts on every input, which proves
$\Pi^0_2\subseteq\mathrm{MIP}^*_0$ (\cref{subsec:zero-gap}).

\subsection{From halting to finite arithmetic tables}\label{subsec:dprm}

By the DPRM theorem~\cite{dpr,matiyasevich1970}, there exists
a \emph{fixed} polynomial $P$ with integer coefficients such
that a Turing machine with numerical code $E$ halts on the
empty input if and only if
\[
    P(E,z_1,\ldots,z_k)=0
\]
for some integers $z_1,\ldots,z_k$. Both $P$ and the number of witness variables $k$ are fixed.

By introducing auxiliary variables for intermediate values,
we can rewrite the polynomial equation as a fixed system of
elementary arithmetic constraints of the forms
\[
    y_i=0,\quad y_i=1,\quad y_i=y_j,\quad
    y_h=y_i+y_j,\quad y_h=y_i y_j.
\]
However, there is no computable upper bound on the size of the integers $y_i$ required
for a solution. The challenge is therefore to verify
these constraints without asking the
provers to communicate these potentially enormous integers.

% The honest provers evaluate $P$ on an integer witness using
% a fixed arithmetic circuit. Let $y_i$ denote its wire values.
% Each gate must be checked, although even a single $y_i$ may be
% too long for the verifier to receive.
\paragraph{Scaling the witness.}
% We introduce $d,a\in\mathbb Q$ subject to the additional
% constraint $d+a^2=1/32$. It forces $d\neq0$, since $1/32$ is not
% the square of a rational number. Given any integer solution
% $(y_i)_i$, we can choose $d>0$ sufficiently small that
% the scaled wire values $x_i=dy_i$, as well as $d$ and $a$,
% all lie in $(-1/4,1/4)$. A sum $y_h=y_i+y_j$ becomes
% $x_h=x_i+x_j$, and a product $y_h=y_iy_j$ becomes
% $d\,x_h=x_ix_j$.
Given any integer solution $(y_i)_i$, we choose a sufficiently
small positive rational $d$ so that the scaled variables
$x_i=dy_i$ all lie in $(-1/4,1/4)$. Under this scaling,
a sum $y_h=y_i+y_j$ becomes $x_h=x_i+x_j$, and a product
$y_h=y_iy_j$ becomes $d\,x_h=x_ix_j$.
\paragraph{Encoding a rational number.}
% Let $r_1,\ldots,r_m$ denote the scaled wire values $x_i$ together
% with $d$, $a$, and the intermediate products such as $d\,x_h$. These numbers are small, but their common
% denominator $M$ has no computable bound in terms of the input
% length. Instead of writing down $r_j$, the honest provers encode it
% in a table $W_j$ of length $M$.
Let $r_1,\ldots,r_m$ denote all rational variables in the
scaled system, including the $x_i$, the scaling factor $d$,
and any auxiliary variables. Although these numbers are
bounded, there is no computable upper bound
on their common denominator $M$.
The honest provers encode each $r_j$ in a table $W_j$
of length $M$ instead of transmitting it explicitly.

Imagine a point moving around a circle of circumference $1$,
advancing by $r_j$ at each step. Since $Mr_j$ is an integer, the
point returns to its starting position after $M$ steps. The table
records its position after each step, rounded to a constant number
of bits:
\[
    W_j(t)=\operatorname{Round}(tr_j\bmod 1),
    \qquad t\in\mathbb Z_M,
\]
where $\mathbb Z_M$ denotes the integers modulo $M$
(\cref{fig:rational-encoding}). Each entry is only approximate,
but the whole table determines $r_j$ exactly. The precision needed
to specify $r_j$ has thus moved from the size of a number to the
length of a table.

\begin{figure}[htbp]
    \centering
    \begin{tikzpicture}[font=\small,>=stealth]
        % Left: clockwise from the top, advancing by r_j = 2/13.
        \begin{scope}
            \draw[gray,semithick] (0,0) circle[radius=1.5];
            \foreach \p/\a in {0/90,0.25/0,0.5/270,0.75/180} {
                \draw[gray] (\a:1.5) -- (\a:1.62);
                \node[gray,font=\scriptsize,anchor=\a+180,inner sep=2pt]
                    at (\a:1.64) {$\p$};
            }
            \foreach \t in {0,...,12} {
                \fill (90-720*\t/13:1.5) circle[radius=1.6pt];
                \node[font=\scriptsize] at (90-720*\t/13:1.24) {$\t$};
            }
            \fill[orange!85!black] (90-720*3/13:1.5) circle[radius=2.6pt];
            \foreach \t in {0,1,2}
                \draw[->,orange!85!black,semithick]
                    (86-720*\t/13:0.95) arc[start angle=86-720*\t/13,
                    end angle=39-720*\t/13,radius=0.95];
            \node[orange!85!black] at (90-720*1.5/13:0.55) {$+r_j$};
        \end{scope}

        % Right: the table stores only the rounded positions.
        \begin{scope}[shift={(3.75,-0.31)}]
            \fill[orange!30] (0.72*3,0) rectangle ++(0.72,0.62);
            \foreach \v [count=\t from 0] in
                {0.00,0.15,0.31,0.46,0.62,0.77,0.92,
                 0.08,0.23,0.38,0.54,0.69,0.85} {
                \draw (0.72*\t,0) rectangle ++(0.72,0.62);
                \node[font=\footnotesize] at (0.72*\t+0.36,0.31) {$\v$};
                \node[font=\scriptsize] at (0.72*\t+0.36,0.85) {$\t$};
            }
            \node[left] at (-0.05,0.85) {$t$};
            \node[left] at (-0.05,0.31) {$W_j(t)$};
            \draw[decorate,decoration={brace,mirror,amplitude=5pt}]
                (0,-0.12) -- (9.36,-0.12)
                node[midway,below=6pt] {$M$ entries, each of constant size};
        \end{scope}
    \end{tikzpicture}
    \caption{The encoding of $r_j=2/13$, with $M=13$.
    Left: the position of the point after $t$ steps, labeled by $t$.
    Right: the table stores these positions, rounded here to two
    decimal digits; the actual tests use a finer fixed precision.
    For example, after three steps the point is at $6/13$, which is
    stored as $0.46$.}
    \label{fig:rational-encoding}
\end{figure}
\paragraph{Checking sums.}
Consider a relation $r_h=r_i+r_j$ encoded in the tables $W_h$, $W_i$, and $W_j$.
For uniform $t,u\in\mathbb Z_M$, we test
\[
    W_j(t+u)\simeq W_j(t)+W_j(u),
    \qquad
    W_h(t)\simeq W_i(t)+W_j(t)
    \pmod 1,
\]
where $\simeq$ allows a fixed tolerance for rounding. The first is similar to the BLR linearity test~\cite{BLR1993},
applied to every table to check that it indeed encodes a number; the
second checks the relation.

Although each comparison has fixed precision, the relation is
enforced exactly. Since $r_h$, $r_i$, and $r_j$ are multiples of
$1/M$, a nonzero error $\delta=r_h-r_i-r_j$ has absolute value at
least $1/M$. This error accumulates to $t\delta$ at position $t$
and spreads evenly around the circle over a full period, so it is
detected at a constant fraction of the positions.

%\paragraph{Checking products.}
% To check $r_h=r_ir_j$, we reduce the product to sums. Let $\{zr_i\}$ denote the fractional part of $zr_i$,
% which represents the position of the point corresponding
% to $r_i$ after $z$ steps. Each step increases this position by $r_i$, up
% to an integer correction when the point passes $0$, i.e.,
% $c_i(z)=\{zr_i\}+r_i-\{(z+1)r_i\}\in\{-1,0,1\}$. Since $|r_i|<1/4$, the verifier can recover this correction by rounding $W_i(z)-W_i(z+1)$ to the nearest integer.

% In addition to $W_h$, $W_i$, and $W_j$, the provers supply one new
% table $Q$ with two coordinates $z,t\in\mathbb Z_M$, whose row at $z$
% encodes the number $F(z)=\{zr_i\}\,r_j$, i.e.,
% $Q(z,t)=\operatorname{Round}(tF(z)\bmod 1)$. This encoding is checked
% by additional linearity tests in both coordinates. The relation
% $r_h=r_ir_j$ is then equivalent to $F(z+1)=F(z)+r_h-c_i(z)\,r_j$, so
% for uniform $z,t\in\mathbb Z_M$ we test (\cref{fig:product-test})
% \[
%     Q(z+1,t)\simeq Q(z,t)+W_h(t)-c_i(z)\,W_j(t)
%     \pmod 1.
% \]

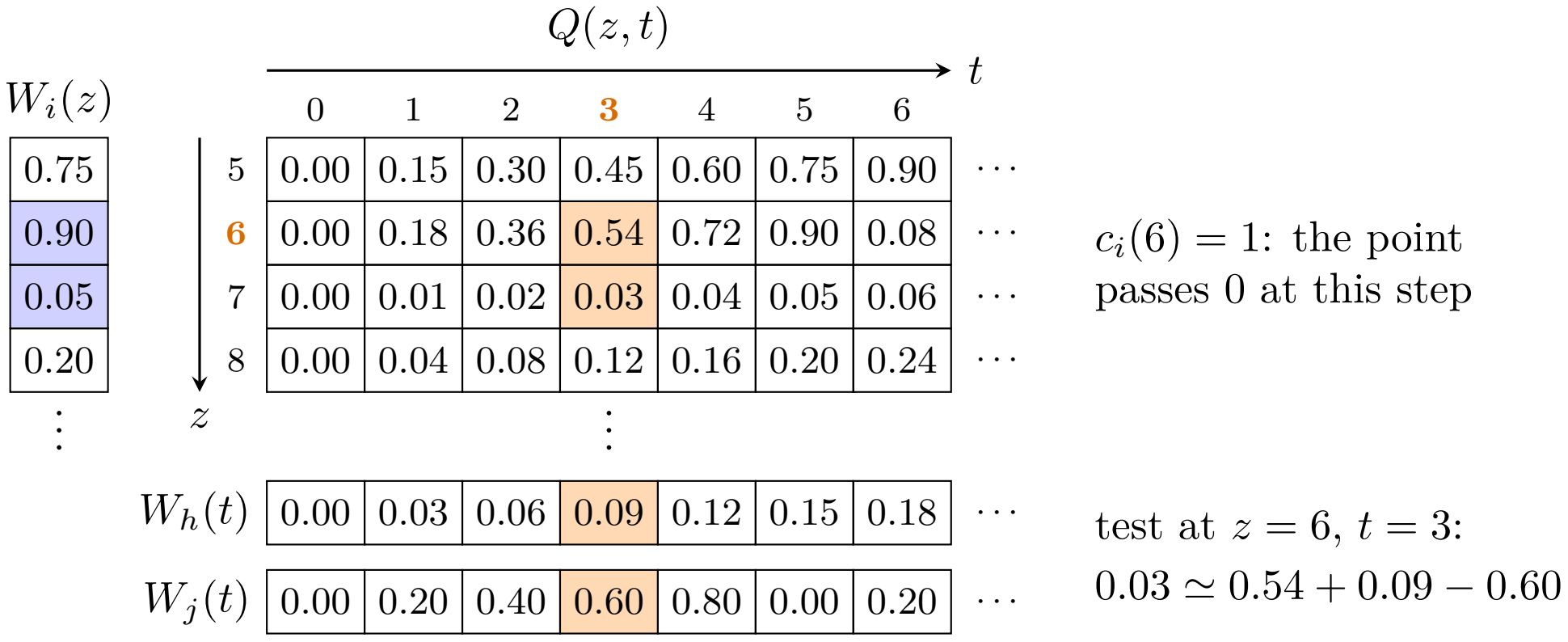
\begin{figure}[htbp]
    \centering
    \begin{tikzpicture}[font=\small,>=stealth]
        \def\w{0.8}\def\h{0.52}
        % Highlighted entries: z=6,7 (rows) and t=3 (column).
        \fill[blue!18] (-2.1,-3*\h) rectangle ++(\w,2*\h);
        \fill[orange!30] (3*\w,-3*\h) rectangle ++(\w,2*\h);
        \fill[orange!30] (3*\w,-6.4*\h) rectangle ++(\w,\h);
        \fill[orange!30] (3*\w,-7.8*\h) rectangle ++(\w,\h);

        % The two axes of Q: t to the right, z downwards.
        \draw[->,semithick] (0,0.55) -- (7*\w,0.55) node[right] {$t$};
        \draw[->,semithick] (-0.55,0) -- (-0.55,-4*\h) node[below] {$z$};
        \foreach \t in {0,1,2,4,5,6}
            \node[font=\scriptsize] at (\w*\t+0.5*\w,0.23) {$\t$};
        \node[font=\scriptsize,orange!85!black] at (3.5*\w,0.23)
            {$\mathbf{3}$};
        \foreach \z/\k in {5/0,7/2,8/3}
            \node[font=\scriptsize] at (-0.25,-\k*\h-0.5*\h) {$\z$};
        \node[font=\scriptsize,orange!85!black] at (-0.25,-1.5*\h)
            {$\mathbf{6}$};

        % The table W_i along z, and the rows of Q.
        \foreach \s [count=\k from 0] in
            {0.75,0.90,0.05,0.20} {
            \draw (-2.1,-\k*\h-\h) rectangle ++(\w,\h);
            \node[font=\footnotesize] at (-2.1+0.5*\w,-\k*\h-0.5*\h) {$\s$};
        }
        \foreach \row [count=\k from 0] in {
            {0.00,0.15,0.30,0.45,0.60,0.75,0.90},
            {0.00,0.18,0.36,0.54,0.72,0.90,0.08},
            {0.00,0.01,0.02,0.03,0.04,0.05,0.06},
            {0.00,0.04,0.08,0.12,0.16,0.20,0.24}} {
            \foreach \v [count=\t from 0] in \row {
                \draw (\t*\w,-\k*\h-\h) rectangle ++(\w,\h);
                \node[font=\footnotesize]
                    at (\t*\w+0.5*\w,-\k*\h-0.5*\h) {$\v$};
            }
            \node[font=\scriptsize] at (7.5*\w,-\k*\h-0.5*\h) {$\cdots$};
        }
        \node at (-1.7,0.3) {$W_i(z)$};
        \node at (-1.7,-4.4*\h) {$\vdots$};
        \node at (3.5*\w,-4.4*\h) {$\vdots$};
        \node at (3.5*\w,0.9) {$Q(z,t)$};

        % The tables W_h and W_j along t.
        \foreach \name/\y/\row in {
            h/-6.4/{0.00,0.03,0.06,0.09,0.12,0.15,0.18},
            j/-7.8/{0.00,0.20,0.40,0.60,0.80,0.00,0.20}} {
            \foreach \v [count=\t from 0] in \row {
                \draw (\t*\w,\y*\h) rectangle ++(\w,\h);
                \node[font=\footnotesize]
                    at (\t*\w+0.5*\w,\y*\h+0.5*\h) {$\v$};
            }
            \node[font=\scriptsize] at (7.5*\w,\y*\h+0.5*\h) {$\cdots$};
            \node[left] at (0,\y*\h+0.5*\h) {$W_{\name}(t)$};
        }

        % The comparison made by the test.
        \node[anchor=west,align=left] at (8.3*\w,-2*\h)
            {$c_i(6)=1$: the point\\ passes $0$ at this step};
        \node[anchor=west,align=left] at (8.3*\w,-6.6*\h)
            {test at $z=6$, $t=3$:\\[2pt]
             $0.03\simeq0.54+0.09-0.60$};
    \end{tikzpicture}
    \caption{The product test for $r_i=0.15$, $r_j=0.2$, and
    $r_h=0.03$, with $M=100$. The verifier samples a pair $(z,t)$,
    here $(6,3)$, and reads only the shaded entries. Each table depends
    only on the coordinates along which it is drawn: $W_i$ on $z$,
    $W_h$ and $W_j$ on $t$, and $Q$ on both.}
    \label{fig:product-test}
\end{figure}

\paragraph{Checking products.}
Having seen how to check sums, we now ask how to check
a product $r_h=r_ir_j$ using only additions and subtractions.
A natural approach is to clear the denominator of $r_i$.
For example, if $r_i=0.15$, as in \cref{fig:product-test},
the desired equality becomes
    $100r_h=15r_j.$
In other words, we need to check that adding $r_h$
100 times gives the same result as adding $r_j$
15 times. The difficulty is that the verifier does not know $r_i$.
Fortunately, the table $W_i$ already tells us when to
subtract $r_j$. Indeed, a point moving with step size
$0.15$ completes exactly 15 revolutions in 100 steps.
Thus, it suffices to subtract $r_j$ whenever the point
crosses $0$.

More generally, let $\{zr_i\}$ denote the fractional part
of $zr_i$, and define
\[
    c_i(z)=\{zr_i\}+r_i-\{(z+1)r_i\}.
\]
Here $c_i(z)\in\{-1,0,1\}$ records whether the point
crosses $0$ and in which direction. Since $|r_i|<1/4$,
the verifier can recover $c_i(z)$ by rounding
$W_i(z)-W_i(z+1)$ to the nearest integer.
Over a full period, the point completes $Mr_i$ revolutions. Hence
\[
    \sum_{z\in\mathbb Z_M}c_i(z)=Mr_i,
\]
and the desired product relation is equivalent to
\[
    \sum_{z\in\mathbb Z_M}
    \bigl(r_h-c_i(z)r_j\bigr)=0.
\]

Since the verifier cannot afford to compute this sum
explicitly, the honest provers supply its prefix sums
\[
    F(z)=\sum_{t=0}^{z-1}\bigl(r_h-c_i(t)r_j\bigr).
\]
A useful feature of this construction is that the prefix
sums remain bounded, regardless of the length of the period.
Indeed, since $r_h=r_ir_j$,
\[
    F(z)=zr_h-\lfloor zr_i\rfloor r_j
        =\{zr_i\}r_j.
\]
Thus $|F(z)|<1/4$, and the honest provers can encode
these values in an additional two-dimensional table
\[
    Q(z,t)=\operatorname{Round}(tF(z)\bmod 1).
\]

It remains to check the recurrence
\[
    F(z+1)=F(z)+r_h-c_i(z)r_j.
\]
If this recurrence holds at every position, summing over
a full period cancels all the $F(z)$ terms and yields
the desired equality. Accordingly, for uniformly random
$z,t\in\mathbb Z_M$, the verifier checks
(\cref{fig:product-test})
\[
    Q(z+1,t)\simeq Q(z,t)+W_h(t)-c_i(z)W_j(t)
    \pmod 1.
\]
The above argument assumes that the recurrence holds
at every position. A single violation, however, could
invalidate the argument while being detected with
probability only $1/M$. To obtain a constant soundness
gap, we additionally check an analogous relation for
two independent uniformly random positions $n,\ell$
and their sum $n+\ell$.
%\paragraph{Checking integrality.}
% It remains to check that each $y_i=r_i/d$ is an integer.
% To this end, the honest provers encode
% \[
%     V=2^{y_i},\qquad
%     G(z)=2^{\{zr_i\}-y_i\{zd\}},
%     \qquad z\in\mathbb Z_M.
% \]
% Since $r_i=y_id$, the exponent in $G(z)$ is an integer,
% so both $V$ and $G(z)$ are nonzero rationals.
% By construction,
% \[
%     G(z+1)=G(z)\,2^{-c_i(z)}\,V^{c_d(z)}.
% \]
% The verifier checks this relation using the product test
% (\cref{fig:product-test}). Taking the $2$-adic valuation
% of both sides and summing over a full period yields
% \[
%     0=-Mr_i+Md\,\operatorname{ord}_2(V).
% \]
% Hence $y_i=r_i/d=\operatorname{ord}_2(V)$ is an integer.

\paragraph{Checking integrality.}
It remains to check that $y_i=r_i/d$ is an integer.
The key observation is that $y$ is an integer
 if and only if $2^y$ is rational.
Since both $Mr_i$ and $Md$ are integers, it therefore
suffices to verify the existence of a nonzero rational
number $V_i$ satisfying
$V_i^{Md}=2^{Mr_i}$.

The exponents may be arbitrarily large. However, recall that
\[
    \sum_{z\in\mathbb Z_M}c_i(z)=Mr_i,\qquad
    \sum_{z\in\mathbb Z_M}c_d(z)=Md.
\]
We can thus rewrite the desired equality as
\[
    \prod_{z\in\mathbb Z_M}
    2^{-c_i(z)}V_i^{c_d(z)}=1.
\]
Since both corrections belong to $\{-1,0,1\}$, negative
exponents can be eliminated by moving the corresponding
factors to the other side of the equation. The resulting
relation involves only a constant number of additions
and multiplications.

To check this product locally, the honest provers introduce
a table of prefix products
\[
    G_i(z)=\prod_{t=0}^{z-1}
    2^{-c_i(t)}V_i^{c_d(t)}.
\]
The verifier checks the recurrence
\[
    G_i(z+1)=G_i(z)\,2^{-c_i(z)}V_i^{c_d(z)}
\]
at a uniformly random $z\in\mathbb Z_M$.
If this recurrence holds everywhere,
multiplying over a full period cancels all the $G_i(z)$
terms and yields the desired equality. As in the product test, we additionally check an analogous relation for random sums of positions to ensure a constant
soundness gap.

Since $V_i$ and $G_i(z)$ may be arbitrarily large, we apply
the same scaling and encoding procedure a second time.
Using a new common scaling factor $d'$, the provers encode
$d'V_i$, $d'G_i(z)$, and $d'$ in additional tables
$W_{V_i}(t)$, $W_{G_i}(z,t)$, and $W_{d'}(t)$,
respectively. The verifier computes the corrections from
$W_i$ and $W_d$ as before and checks the recurrence using
a constant number of arithmetic tests.
% An additional random-sum test makes this argument robust
% to errors.
% \paragraph{Indexed tables.}
% Finally, the input wire must carry the code $E$ of the given machine,
% i.e., $r_E=E\,d$. Testing $W_E(t)\simeq E\,W_d(t)$ directly multiplies
% the rounding error by $E$, while computing $E\,d$ by repeated doubling
% takes about $\log_2E$ additions, so that checking a random one detects an
% error only with probability about $1/\log_2E$. Instead, the provers supply
% a family of tables $T_a$ encoding $a\,d$ for $0\leq a\leq 2E$. For
% uniform $0\leq a\leq E$ and $t\in\mathbb Z_M$, we test
% \[
%     T_{a+1}(t)\simeq T_a(t)+W_d(t),
%     \qquad
%     T_{a+E}(t)\simeq T_a(t)+W_E(t)
%     \pmod 1,
% \]
% together with an additional linearity test in $a$. Consecutive tables
% thus differ by $d$, and tables at distance $E$ differ by $r_E$, which
% gives $r_E=E\,d$.

\paragraph{Checking the machine code.}
Finally, we must ensure that the integer solution
corresponds to the given machine. Let $r_E$ denote
the scaled variable representing the machine code,
and let $W_E$ be its encoding. We need to verify that
    $r_E=Ed,$
where $E$ is known to the verifier, while $r_E$ and $d$
are encoded in the tables supplied by the provers.

A direct comparison of $W_E(t)$ with $E\,W_d(t)$
amplifies the rounding error by a factor of $E$.
Alternatively, we could compute $Ed$ by repeated
doubling and addition. However, this requires
$O(\log E)$ arithmetic constraints, and a single
incorrect addition could go undetected with high
probability if we check only one randomly chosen
constraint.

Our idea is to encode an arithmetic progression
\[
    0,\ d,\ 2d,\ \ldots,\ 2Ed.
\]

The honest provers supply a family of
tables $T_a$ encoding $ad$ for $0\leq a\leq 2E$,
choosing $d$ sufficiently small that all these values
remain bounded. For uniformly random $0\leq a\leq E$
and $t\in\mathbb Z_M$, the verifier checks
\[
    T_{a+1}(t)\simeq T_a(t)+W_d(t),
    \qquad
    T_{a+E}(t)\simeq T_a(t)+W_E(t)
    \pmod 1.
\]
The first test checks that a single step increases
the encoded value by $d$, while the second checks
that $E$ steps increase it by $r_E$.

As in the preceding tests, a single incorrect step
could invalidate the argument. We therefore additionally
check
\[
    T_{a+b}(t)\simeq T_a(t)+T_b(t)\pmod 1
\]
for independently and uniformly random $0\leq a,b\leq E$.
This ensures a constant soundness gap independent of $E$.

Although the number of tables grows with $E$, each
test reads only a constant number of entries, and
each table index can be specified using $O(\log E)$ bits.
\subsection{From arithmetic tables to a nonlocal game}
\label{subsec:tables-to-game}

The tests above separate the two cases by a constant gap. If the
machine halts, the honest tables pass every test with certainty. If it
does not halt, then for tables of any length, a random test fails with
at least a constant probability.

It remains to run these tests on two entangled provers. Each test
reads entries determined by a constant number of uniform positions in
$\mathbb Z_M$, such as the pair $(z,t)$ in the product test.
The difficulty is that the verifier can neither sample nor send these
positions. Each of them takes about $\log_2 M$ bits, but $M$ depends
on the witness, and $\log_2 M$ may exceed the verifier's running time. Throughout this subsection, we use the product test in
\cref{fig:product-test} as a running example. The other tests are
handled in the same way.

\subsubsection{Sharing a random position}

We first specify the strategy of the honest provers. Before the game
starts, both provers compute all tables from the witness, so each of
them holds a full copy of all tables. They
also share the maximally entangled state
\[
    \frac1M\sum_{z,t\in\mathbb Z_M}\ket{z,t}\otimes\ket{z,t}.
\]
Each prover measures his own register in the computational basis. Both
obtain the same pair $(z,t)$, which is uniform over $\mathbb Z_M^2$.
The verifier does not choose this pair and never learns it. Instead,
it describes each entry relative to the pair, i.e., by a table and a
shift. All entries of a test are determined by the same pair, so a
single measurement suffices.

To run a test, the verifier asks one prover for all of its entries and
the other prover for one of them. In the product test, the first prover
is asked for the entries of $Q$, $W_i$, $W_h$, and $W_j$ at the shared
pair, and of $Q$ and $W_i$ after one step in $z$. If the shared pair is
$(6,3)$, these are the six shaded entries in \cref{fig:product-test}.
The second prover is asked for one of them, say that of $Q$ after one
step in $z$. Neither question mentions a position, so its length does
not depend on $M$. This holds even for the indexed tables $T_a$: the question then
also names $a$, which has only $O(\log E)$ bits, and the verifier can afford them.

The verifier checks that the first prover's answers pass the test, and
that the two provers agree on the common entry. This consistency check
prevents the first prover from choosing his answers to fit the test.

\subsubsection{Colored permutation models}
\label{subsubsec:cpm}
For dishonest provers, the shifts named in the questions are only
labels. The provers may not hold any tables, or even a pair $(z,t)$,
and the verifier cannot check this directly, since it never sees the
pair. We therefore add tests that make these labels behave like actual
shifts of a table.
\begin{quote}
    \emph{In addition to the arithmetic tests, the verifier tests that
    the shifts satisfy the group relations of translations, and that
    the answer for a table does not change under shifts that read the
    same entry. Together, these conditions force the answers to come
    from tables.}
\end{quote}

There are unboundedly many shifts, but every shift is a sequence of
single steps in $z$ and in $t$. It therefore suffices to test these
conditions for the two single steps, which generate the group of all
shifts.

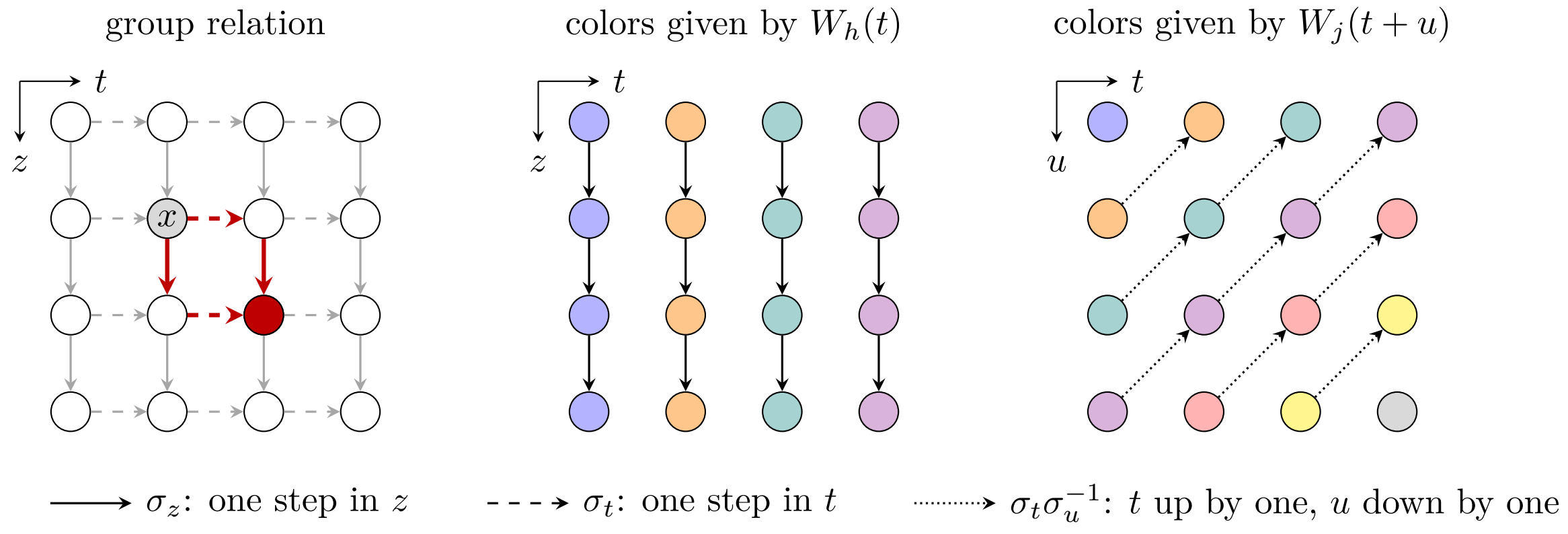
\begin{figure}[htbp]
    \centering
    \begin{tikzpicture}[font=\small,>=stealth,
        pt/.style={circle,draw,minimum size=11pt,inner sep=0pt},
        zstep/.style={->,semithick},
        tstep/.style={->,semithick,dashed},
        dstep/.style={->,semithick,densely dotted}]
        \def\s{0.95}
        \colorlet{colA}{blue!30}
        \colorlet{colB}{orange!45}
        \colorlet{colC}{teal!35}
        \colorlet{colD}{violet!30}
        \colorlet{colE}{red!30}
        \colorlet{colF}{yellow!55}
        \colorlet{colG}{black!15}

        % Left: the two orders of a step in z and a step in t.
        \begin{scope}
            \foreach \a in {0,...,3} \foreach \b in {0,...,3}
                \node[pt] (p\a\b) at (\s*\b,-\s*\a) {};
            \foreach \a/\an in {0/1,1/2,2/3} \foreach \b in {0,...,3}
                \draw[zstep,gray!70] (p\a\b) -- (p\an\b);
            \foreach \a in {0,...,3} \foreach \b/\bn in {0/1,1/2,2/3}
                \draw[tstep,gray!70] (p\a\b) -- (p\a\bn);
            \draw[zstep,red!75!black,very thick] (p11) -- (p21);
            \draw[tstep,red!75!black,very thick] (p21) -- (p22);
            \draw[tstep,red!75!black,very thick] (p11) -- (p12);
            \draw[zstep,red!75!black,very thick] (p12) -- (p22);
            \node[pt,fill=black!15] at (p11) {$x$};
            \node[pt,fill=red!75!black] at (p22) {};
            \draw[->,thin] (-0.5,0.4) -- ++(0.6,0) node[right] {$t$};
            \draw[->,thin] (-0.5,0.4) -- ++(0,-0.6) node[below] {$z$};
            \node at (1.5*\s,0.95) {group relation};
        \end{scope}

        % Middle: colors of W_h, constant along steps in z.
        \begin{scope}[shift={(5.1,0)}]
            \foreach \b/\c in {0/colA,1/colB,2/colC,3/colD} {
                \foreach \a in {0,...,3}
                    \node[pt,fill=\c] (q\a\b) at (\s*\b,-\s*\a) {};
                \foreach \a/\an in {0/1,1/2,2/3}
                    \draw[zstep] (q\a\b) -- (q\an\b);
            }
            \draw[->,thin] (-0.5,0.4) -- ++(0.6,0) node[right] {$t$};
            \draw[->,thin] (-0.5,0.4) -- ++(0,-0.6) node[below] {$z$};
            \node at (1.5*\s,0.95) {colors given by $W_h(t)$};
        \end{scope}

        % Right: colors of W_j(t+u), constant along diagonals.
        \begin{scope}[shift={(10.2,0)}]
            \foreach \a/\b/\c in {0/0/colA,
                0/1/colB,1/0/colB,
                0/2/colC,1/1/colC,2/0/colC,
                0/3/colD,1/2/colD,2/1/colD,3/0/colD,
                1/3/colE,2/2/colE,3/1/colE,
                2/3/colF,3/2/colF,
                3/3/colG}
                \node[pt,fill=\c] (r\a\b) at (\s*\b,-\s*\a) {};
            \foreach \a/\an in {1/0,2/1,3/2} \foreach \b/\bn in {0/1,1/2,2/3}
                \draw[dstep] (r\a\b) -- (r\an\bn);
            \draw[->,thin] (-0.5,0.4) -- ++(0.6,0) node[right] {$t$};
            \draw[->,thin] (-0.5,0.4) -- ++(0,-0.6) node[below] {$u$};
            \node at (1.5*\s,0.95) {colors given by $W_j(t+u)$};
        \end{scope}

        % Legend.
        \draw[zstep] (-0.2,-3.75) -- ++(0.8,0)
            node[right] {$\sigma_z$: one step in $z$};
        \draw[tstep] (4.1,-3.75) -- ++(0.8,0)
            node[right] {$\sigma_t$: one step in $t$};
        \draw[dstep] (8.3,-3.75) -- ++(0.8,0)
            node[right] {$\sigma_t\sigma_u^{-1}$: $t$ up by one, $u$ down by one};
    \end{tikzpicture}
    \caption{Part of a colored permutation model. Left: the two orders of
    steps from $x$ lead to the same point. Middle: the colors of $W_h$ are
    constant along steps in $z$. Right: in the linearity test, the colors
    of $W_j(t+u)$ are constant along diagonals.}
    \label{fig:cpm}
\end{figure}

To state these conditions without coordinates, we replace the pairs
$(z,t)$ by abstract points. A \emph{colored permutation model} (\cref{def:colored-permutation-model}) consists
of
\begin{itemize}[nosep]
    \item a finite set $X$ of points;
    \item two permutations $\sigma_z,\sigma_t$ of $X$, which describe
    one step in $z$ and one step in $t$;
    \item for each table, a function assigning to every point a color,
    namely the entry of the table at this point. We write
    $\gamma_Q(x)$ for the color of $x\in X$ given by $Q$, and similarly
    for the other tables.
\end{itemize}
The provers do not send this model to the verifier. This model only describes what
their answers should come from. The honest strategy corresponds to $X=\mathbb Z_M^2$ with
\begin{gather*}
    \sigma_z(z,t)=(z+1,t),\qquad
    \sigma_t(z,t)=(z,t+1),\\
    \gamma_Q(z,t)=Q(z,t),\qquad
    \gamma_{W_i}(z,t)=W_i(z),\qquad
    \gamma_{W_h}(z,t)=W_h(t),\qquad
    \gamma_{W_j}(z,t)=W_j(t).
\end{gather*}
In general, however, the points of $X$ carry no coordinates. We require
the following conditions at every point $x\in X$.
\begin{enumerate}[label=\textup{(\roman*)}]
    \item \emph{Group relation.} The order of the steps does not matter
    (\cref{fig:cpm}, left), i.e.,
    \[
        \sigma_z\sigma_t=\sigma_t\sigma_z.
    \]
 \item \emph{Coordinate invariance.} The color given by a table does
    not change under a shift that reads the same entry of the table
    (\cref{fig:cpm}, middle). For example, a step in $z$ does not change
    $t$, so $W_h(t)$ and $W_j(t)$ are read at the same entry, and a step
    in $t$ does not change $z$, so $W_i(z)$ is read at the same entry,
    i.e.,
    \[
        \gamma_{W_h}(\sigma_z(x))=\gamma_{W_h}(x),\qquad
        \gamma_{W_j}(\sigma_z(x))=\gamma_{W_j}(x),\qquad
        \gamma_{W_i}(\sigma_t(x))=\gamma_{W_i}(x).
    \]
    A shift that reads the same entry may also combine two steps
    (\cref{fig:cpm}, right). In the linearity test on pairs $(t,u)$, the color $\gamma'_{W_j}$
    given by $W_j(t+u)$ does not change when $t$ increases by one and $u$
    decreases by one, i.e.,
    \[
        \gamma'_{W_j}(\sigma_t\sigma_u^{-1}(x))=\gamma'_{W_j}(x),
    \]
    where $\sigma_u$ is one step in $u$.
    \item \emph{Arithmetic tests.} The colors pass the tests of
    \cref{subsec:dprm}. For example, the product test becomes
    \[
        \gamma_Q(\sigma_z(x))\simeq
        \gamma_Q(x)+\gamma_{W_h}(x)-c\,\gamma_{W_j}(x)
        \pmod 1,
    \]
    where $c$ is the correction $c_i$ from the product test.
\end{enumerate}

Conversely, these conditions suffice to recover tables. Fix any point
$x\in X$ as the origin, and record the colors seen when walking from
it, i.e.,
\[
    Q(a,b):=\gamma_Q(\sigma_z^a\sigma_t^b(x)),\qquad
    W_h(b):=\gamma_{W_h}(\sigma_t^b(x)),\qquad
    W_i(a):=\gamma_{W_i}(\sigma_z^a(x)),
\]
and similarly for $W_j$. Since $X$ is finite, there is an integer $M$
such that $\sigma_z^M$ and $\sigma_t^M$ are the identity, so $a$ and $b$
can be taken in $\mathbb Z_M$. By the group relation, the point reached
after $a$ steps in $z$ and $b$ steps in $t$ does not depend on the order
of the steps, so $(a,b)$ serves as its coordinates. By coordinate
invariance, the color of this point given by $W_h$ is $W_h(b)$, whatever
$a$ is, and similarly for $W_i$ and $W_j$. The arithmetic tests at this
point are therefore exactly the original tests on the recovered tables
at position $(a,b)$. In particular, if the machine does not halt, no
colored permutation model satisfies all three conditions. Note that the verifier never needs to know $M$, which appears only when
the tables are recovered.

It remains to check these conditions in a game. Coordinate invariance
and the arithmetic tests only compare colors, so the verifier can check
them on the provers' answers. The group relation, however, states that two orders of steps
lead to the same point. The provers never report points, and different
points may have the same color, so equal answers do not guarantee it.
We therefore represent the model by matrices in the following, so that the steps
themselves can be tested.

\subsubsection{Testing the model through matrix relations}
\label{subsubsec:matrix-relations}

We test a colored permutation model through its matrix form, given in
\cref{tab:cpm-matrices}. Each color is written as a constant number of
bits, and $Z$ denotes the matrix of one such bit $\beta:X\to\{0,1\}$. A prover who measures $Z$ on his half of the shared state obtains this bit
at the shared random point.

\begin{table}[htbp]
    \centering
    \renewcommand{\arraystretch}{1.3}
    \begin{tabular}{l|l}
        Colored permutation model & Matrices \\ \hline
        point $x\in X$ & basis vector $\ket{x}$ \\
        bit $\beta(x)$ of a color
            & diagonal matrix $Z\ket{x}=(-1)^{\beta(x)}\ket{x}$ \\
        steps $\sigma_z,\sigma_t$
            & permutation matrices $U_z,U_t$ \\
        bit $\beta(\sigma_z(x))$ after one step
            & $U_zZU_z^*\ket{x}=(-1)^{\beta(\sigma_z(x))}\ket{x}$ \\ \hline
        group relation $\sigma_z\sigma_t=\sigma_t\sigma_z$
            & $U_zU_t=U_tU_z$ \\
        coordinate invariance $\beta(\sigma_z(x))=\beta(x)$
            & $U_zZU_z^*=Z$ \\
        arithmetic tests
            & joint measurement of shifted bits
    \end{tabular}
    \caption{A colored permutation model and its matrix form. Coordinate
    invariance is shown for a bit of $W_h$ and a step in $z$. A shifted
    bit is a bit read after any number of steps.}
    \label{tab:cpm-matrices}
\end{table}

Dishonest provers may hold arbitrary unitary matrices instead of those
in \cref{tab:cpm-matrices}. We therefore test relations that force them
to be of this form. The group relation and coordinate invariance are
tested as stated in the table, together with $Z^2=I$ for every bit matrix $Z$.
To recover the points $x$, we also need all \emph{shifted bits} to commute
with each other, i.e., all matrices $UZU^*$ where $Z$ is a bit and $U$ is a
product of any number of steps.

Since there are unboundedly many shifted bits, we do not test this
directly. Instead, the provers hold a constant number of additional
unitary matrices, which generate an \emph{auxiliary group} $\Gamma$
(\cref{def:auxiliary-group}) containing every bit matrix $Z$. Let $C$ be the
center of $\Gamma$, i.e., the set of elements of $\Gamma$ that commute
with all of $\Gamma$. We force all shifted bits to lie in $C$ by two
tests, for every bit $Z$, every generator $g$ of $\Gamma$, and every
step $U\in\{U_z,U_t\}$ or its inverse:
\begin{center}
    \renewcommand{\arraystretch}{1.3}
    \begin{tabular}{l|l|l}
        & Test & What it ensures \\ \hline
        (i) & $Zg=gZ$ & every bit lies in the center, i.e., $Z\in C$ \\
        (ii) & $UgU^*=\text{a fixed product of generators}$
            & every step preserves the center, i.e., $UCU^*=C$
    \end{tabular}
\end{center}
Starting from a bit and applying one step at a time, we obtain
\begin{equation}
    \label{eq:shifted-bits-center}
    Z\in C
    \;\xRightarrow{\text{(ii)}}\;
    U_zZU_z^*\in C
    \;\xRightarrow{\text{(ii)}}\;
    U_tU_zZU_z^*U_t^*\in C
    \;\xRightarrow{\text{(ii)}}\;
    \cdots
\end{equation}
Thus all shifted bits lie in $C$, and elements of $C$ commute with each
other. The common eigenspaces of the shifted bits now serve as the
points. Each bit takes a single value on such a space, which gives the
colors, and each step permutes these spaces.

It remains to test these relations in a game. Each of them states that
two short products of unitary matrices are equal. A unitary matrix $U$
need not be an observable, so the provers instead measure
\[
    H(U)=\begin{pmatrix}0&U^*\\U&0\end{pmatrix},
\]
which has outcomes $\pm1$. The magic square game allows the verifier to
test relations of the form $UV=W$ on such encoded matrices, and hence
the equality of any two short products (\cref{thm:game-compiler}). The
arithmetic tests are carried out by asking one prover for all shifted
bits in the test.

The honest provers can satisfy all these relations with
finite-dimensional matrices (\cref{lem:finite-bit-realization}).
Conversely, matrices that satisfy them exactly give a colored permutation
model, and hence tables. Provers who win only with high probability satisfy them approximately; we
treat this case in \cref{subsec:near-perfect}.

\subsection{Recovering tables from near-perfect strategies}
\label{subsec:near-perfect}

In \cref{subsubsec:matrix-relations}, we recovered tables from provers
whose matrices satisfy all tested relations exactly. If the machine does
not halt, this shows that no strategy of the provers wins the game with
certainty. However, the value of the game is a supremum over strategies of
all finite dimensions, so it may equal $1$ even if no strategy attains it.
We therefore consider a sequence of machines that do not halt, together
with strategies of any dimension that win with probability $1-o(1)$, and
recover from them
\[
\renewcommand{\arraystretch}{1.3}
\begin{array}{@{}r@{\;\;}l@{\quad}l@{}}
    & \text{matrices that satisfy the relations up to error } o(1)
    & \text{(\cref{thm:game-compiler})} \\
    \Longrightarrow
    & \text{colored permutation models that satisfy the conditions up to
      error } o(1)
    & \text{(\cref{thm:permutation-realization-recovery})} \\
    \Longrightarrow
    & \text{tables that fail a random test with probability } o(1)
    & \text{(\cref{thm:table-realization-recovery})}.
\end{array}
\]
This contradicts the constant gap of the arithmetic tests, so the value
is at most $1-\delta$ for a constant $\delta>0$ whenever the machine does
not halt.

The step from strategies to matrices only involves short products of
matrices, whose errors are controlled directly by the magic square game in
\cref{subsubsec:matrix-relations}. The main difficulty lies in the two
implications, where small errors may accumulate along shifts of unbounded
length. The key tool for both is Kazhdan's property (T): for a group with
this property, controlling the errors on finitely many generators controls
them on the whole group. We begin with the second implication, which recovers tables from
colored permutation models.
\subsubsection{From approximate colored permutation models to tables}
\label{subsubsec:approximate-models}

In \cref{subsubsec:cpm}, we recovered tables by walking any number of steps
from an origin. If the conditions of a colored permutation model hold only
approximately, small errors may accumulate along the walk. For example, the color given by
$W_h$ should depend only on $t$. Suppose that the provers instead color the
points with $z<M/2$ by $0$ and all other points by $1/2$. One step in $z$
changes the color at only about a $2/M$ fraction of the points, so the test
of coordinate invariance almost always passes. After $M/2$ steps, however,
the color has changed everywhere, and no table $W_h(t)$ can be recovered.
Similarly, two long walks that differ only in the order of their steps may
end at different points.

Such an accumulation cannot occur for a group with Kazhdan's
\emph{property (T)} (\cref{def:property-T}). For such a group, whatever is
almost unchanged by every generator is almost unchanged by every element,
i.e.,
\begin{equation}
    \label{eq:property-T}
    \norm{\pi(s)\xi-\xi}\leq\varepsilon
    \ \text{ for every generator } s
    \quad\Longrightarrow\quad
    \norm{\pi(g)\xi-\xi}\leq O(\varepsilon)
    \ \text{ for every element } g,
\end{equation}
where the group acts on vectors $\xi$ by unitary matrices $\pi(g)$. The
constant hidden in $O(\varepsilon)$ depends only on the group and its
generators, and not on the number of steps, on $M$, or on the dimension.

The group of shifts does not have property (T), as the example shows. We
therefore embed it into a larger group $K$ that does, called the
\emph{sampling group}
(\cref{def:sampling-group,lem:sampling-property-T}). The single
steps in $z$ and in $t$ are among its generators. The verifier now tests the
group relations and coordinate invariance on a constant number of elements
of $K$, and the honest provers still pass with certainty. By property (T), both conditions then hold approximately for
shifts of any length, with a common period $M$. This rules out the example
above. The tables are read off from one origin as in \cref{subsubsec:cpm},
and they fail a random test with probability $o(1)$
(\cref{thm:table-realization-recovery}).
\subsubsection{From approximate matrix relations to colored permutation models}
\label{subsubsec:approximate-matrices}

In \cref{subsubsec:matrix-relations}, all shifted bits lie in the center $C$
of the auxiliary group $\Gamma$ by \cref{eq:shifted-bits-center}. They
therefore commute, and their common eigenspaces serve as the points. If the
relations hold only approximately, each implication in
\cref{eq:shifted-bits-center} adds a small error, so shifted bits may fail
to commute after many steps. There are then no common eigenspaces to start
from.

We therefore choose $\Gamma$ to have property (T) as well
(\cref{def:auxiliary-group,lem:auxiliary-group-cover}). We apply
\cref{eq:property-T} with a matrix $A$ in place of $\xi$ and conjugation
$\pi(g)A=gAg^*$ as the action. It shows that a matrix that almost commutes
with every generator of $\Gamma$ almost commutes with every element. This
allows us to replace the center $C$ of $\Gamma$ by a nearby family
$\widetilde C$ of matrices that commute exactly, whose common eigenspaces
serve as the points. Moreover,
\begin{enumerate}[label=\textup{(\roman*)},nosep]
    \item every bit $Z$ is close to a matrix in $\widetilde C$, which gives
    the colors of the points;
    \item every step $U$ approximately preserves $\widetilde C$, i.e.,
    $U\widetilde CU^*\approx\widetilde C$, so it permutes the points up to a
    small error.
\end{enumerate}
We thus obtain a colored permutation model whose conditions hold
approximately (\cref{thm:permutation-realization-recovery}). Together with
\cref{subsubsec:approximate-models}, this completes the soundness argument
when the number of tables is constant.

However, the number of indexed tables $T_a$ from \cref{subsec:dprm} grows
with the input. If $\Gamma$ contained all of their bits, the number of its
generators would grow as well, and the error in \cref{eq:property-T} would
no longer be bounded uniformly over all inputs. We therefore keep $\Gamma$
fixed and assign an address to each table. The provers hold an additional
unitary matrix for each address, and every bit of $T_a$ is a short product
of the matrix for its address and fixed elements of $\Gamma$. The argument
above then applies with constants that do not depend on the input
(\cref{cor:indexed-table-recovery,thm:indexed-permutation-realization-recovery}).
This gives the constant gap $\delta$ and proves
$\mathrm{RE}\subseteq\mathrm{MIP}^*$.

\subsection{The zero-gap case}
\label{subsec:zero-gap}

A small modification of the construction proves
$\Pi^0_2\subseteq\mathrm{MIP}^*_0$, where the verifier only needs to
distinguish value exactly $1$ from value strictly less than $1$. A complete
problem for $\Pi^0_2$ is to decide whether a given machine halts on every
input. We construct a game whose value is $1$ if and only if this is the
case.

No finite tables can record the computations on all inputs. Instead, the
provers choose an integer $n\geq0$ and show that the machine halts on each
of the inputs $0,1,\ldots,n$. For a given $n$ this is again a halting
statement, so the tests of \cref{subsec:dprm} apply, with $n$ as an
additional wire value. It remains to force the provers to choose $n$
arbitrarily large, although the verifier never learns $n$.

To this end, the provers supply one more table $W_\rho$, which encodes
\[
    \rho=\frac{1}{8(n+1)}\in(0,1/4)
\]
and is checked against $n$ by sums and products. As $n$ grows, the point for
$\rho$ moves more slowly, so its rounded position changes less often. For
uniform $t\in\mathbb Z_M$, we additionally test
\[
    W_\rho(t+1)=W_\rho(t).
\]
The honest provers fail this test only at an $O(1/n)$ fraction of the
positions, and pass all other tests. If the machine halts on every input,
they can choose $n$ arbitrarily large, so the value is $1$, although no
strategy attains it.

Conversely, suppose that the value is $1$. By \cref{subsec:near-perfect},
strategies whose winning probability tends to $1$ give tables that fail each
test with probability $o(1)$. In particular, $W_\rho$ changes at only an
$o(1)$ fraction of the positions. But the point for $\rho>0$ still moves
around the circle, so this fraction is at least $\rho$. Hence $\rho$ tends
to $0$ and $n$ tends to infinity, so the machine halts on every input.
\section{Preliminaries}
\label{sec:preliminaries}

\Cref{subsec:prelim-games} introduces nonlocal games and the complexity
classes in our main results. The remaining subsections collect the
background on groups, permutations, and matrix algebras.

\subsection{Notation}
\label{subsec:prelim-notation}

For a positive integer $n$, let $[n]:=\{1,\ldots,n\}$, and let $\mathbb Z_n$
denote the integers modulo $n$.

\paragraph{Matrices.}
We write $I_d$ for the $d\times d$ identity matrix, $e_j$ for the $j$-th
standard basis column vector, and $E_{jk}$ for the matrix unit with a $1$ in
position $(j,k)$ and zeros elsewhere, where the dimensions are determined by
the context. For a ring $R$ with identity, let $\GL_d(R)$ denote the group
of invertible $d\times d$ matrices over $R$. When $R$ is commutative, let
$\SL_d(R):=\{A\in\GL_d(R):\det(A)=1\}$. We write $\mathrm U(N)$ for the
group of $N\times N$ unitary matrices. For $A\in\mathbb C^{N\times N}$, the
normalized trace and the normalized Hilbert--Schmidt norm are
\begin{equation}
    \label{eq:normalized-trace-norm}
    \tau(A):=\frac{1}{N}\operatorname{Tr}(A),
    \qquad
    \|A\|_2:=\sqrt{\tau(A^*A)}.
\end{equation}

\paragraph{Groups and permutations.}
We write $1_\Gamma$ or $\id_\Gamma$ for the identity element of a group
$\Gamma$, and $[g,h]:=ghg^{-1}h^{-1}$ for the commutator of $g,h\in\Gamma$.
For a finite set $X$, let $\Sym(X)$ denote the group of bijections of $X$
under composition, with identity $\id_X$. We write $x\sim X$ for a uniformly
random element of $X$.

\paragraph{Asymptotics.}
In asymptotic estimates, $o(1)$ is uniform over the stated ranges of all
parameters other than those held fixed.

\subsection{Nonlocal games and complexity classes}
\label{subsec:prelim-games}

\begin{definition}[Nonlocal game]
\label[definition]{def:nonlocal-game}
A two-player one-round nonlocal game is specified by
\[
    \mathcal G
    =(\mathcal X,\mathcal Y,\mathcal A,\mathcal B,\mu,V),
\]
where $\mathcal X,\mathcal Y$ are finite question sets,
$\mathcal A,\mathcal B$ are finite answer sets, $\mu$ is a distribution on
$\mathcal X\times\mathcal Y$, and
\[
    V:\mathcal X\times\mathcal Y\times\mathcal A\times\mathcal B\to[0,1]
\]
is the acceptance function\footnote{The acceptance function is often taken
to be $\{0,1\}$-valued. We allow values in $[0,1]$ to accommodate private
randomness of the referee.}. The referee samples $(x,y)\sim\mu$ and sends
$x$ to Alice and $y$ to Bob. The players return answers $a\in\mathcal A$ and
$b\in\mathcal B$ without communication, and the referee accepts with
probability $V(x,y,a,b)$.
\end{definition}

We also call the referee the \emph{verifier} and the players the
\emph{provers}.

\begin{definition}[Entangled strategy]
\label[definition]{def:entangled-strategy}
A finite-dimensional entangled strategy consists of a unit vector
$\ket{\psi}\in\mathcal H_A\otimes\mathcal H_B$, where $\mathcal H_A$ and
$\mathcal H_B$ are finite-dimensional, and measurements
$(A_a^x)_{a\in\mathcal A}$ on $\mathcal H_A$ and $(B_b^y)_{b\in\mathcal B}$
on $\mathcal H_B$ for each $x\in\mathcal X$ and $y\in\mathcal Y$, i.e.,
\[
    A_a^x\succeq0,\qquad
    \sum_a A_a^x=I_{\mathcal H_A},\qquad
    B_b^y\succeq0,\qquad
    \sum_b B_b^y=I_{\mathcal H_B}.
\]
The probability of the answers $(a,b)$ is
\begin{equation}
    \label{eq:entangled-correlation}
    p(a,b\mid x,y)=\bra{\psi}A_a^x\otimes B_b^y\ket{\psi}.
\end{equation}
The measurements are \emph{projective} if all $A_a^x$ and $B_b^y$ are
orthogonal projections.
\end{definition}

The acceptance probability of a strategy is
\begin{equation}
    \label{eq:game-acceptance-probability}
    \mathbb E_{(x,y)\sim\mu}
    \sum_{a,b}V(x,y,a,b)\,p(a,b\mid x,y),
\end{equation}
and its \emph{loss} is one minus this probability. The \emph{entangled
value} $\omega^*(\mathcal G)$ is the supremum of
\cref{eq:game-acceptance-probability} over all finite-dimensional entangled
strategies. The supremum need not be attained.

\paragraph{Complexity classes.}
Let $\mathrm{RE}$ denote the class of semidecidable languages, and
$\Pi^0_2$ the class of languages of the form
\[
    \{x:\forall n\ \exists t\ R(x,n,t)\}
\]
with $R$ decidable. Deciding whether a given Turing machine halts on the
empty input is complete for $\mathrm{RE}$, and deciding whether it halts on
every input is complete for $\Pi^0_2$.

\begin{definition}[$\mathrm{MIP}^*$ and $\mathrm{MIP}^*_0$]
\label[definition]{def:mip-star}
Consider an interactive proof system with a classical polynomial-time
verifier and several provers who share entanglement but cannot communicate.
For an input $x$, let $\omega^*(x)$ be the supremum of the acceptance
probability over all finite-dimensional strategies of the provers.
\begin{enumerate}[label=(\roman*),nosep]
    \item A language $L$ is in $\mathrm{MIP}^*$ if such a system satisfies
    $\omega^*(x)\geq2/3$ for $x\in L$ and $\omega^*(x)\leq1/3$ for
    $x\notin L$.
    \item A language $L$ is in $\mathrm{MIP}^*_0$ if such a system satisfies
    $\omega^*(x)=1$ for $x\in L$ and $\omega^*(x)<1$ for $x\notin L$.
\end{enumerate}
\end{definition}

All proof systems in this paper are given by two-player one-round games
$\mathcal G_x$, whose questions can be sampled and whose acceptance function
can be evaluated in polynomial time in $|x|$. If there is a constant
$\delta>0$ such that $\omega^*(\mathcal G_x)=1$ for $x\in L$ and
$\omega^*(\mathcal G_x)\leq1-\delta$ for $x\notin L$, then
$L\in\mathrm{MIP}^*$, since a constant number of sequential repetitions
reduces the value in the second case below $1/3$.

\subsection{Words and group presentations}
\label{subsec:prelim-presentations}

A \emph{word} over $\mathcal S\cup\mathcal S^{-1}$ is a finite sequence of
symbols $s\in\mathcal S$ and formal inverses $s^{-1}$. If each symbol is
assigned an element of a group, a word is evaluated by multiplying the
corresponding elements. A \emph{word relation} is an equation between two
words.

\begin{definition}[Group presentation]
\label[definition]{def:group-presentation}
A presentation $H=\langle\mathcal S\mid\mathcal R\rangle$ defines the group
generated by $\mathcal S$ subject to the word relations in $\mathcal R$. A
group obtained by imposing additional word relations on $H$ is called a
\emph{quotient} of $H$.

A group is \emph{finitely generated} if it admits a presentation with finite
$\mathcal S$, and \emph{finitely presented} if it admits a presentation with
both $\mathcal S$ and $\mathcal R$ finite. A finitely presented group
$\widehat H$ is a \emph{finitely presented cover} of $H$ if $H$ is a quotient
of $\widehat H$.
\end{definition}

For example, $\mathbb Z^2=\langle a,b\mid ab=ba\rangle$ is finitely
presented. A finitely generated group need not be finitely presented, but
keeping only finitely many of its defining relations gives a finitely
presented cover.

A finitely generated group $H$ has a \emph{decidable word problem} if there
is an algorithm that decides, for any word $w$ over its generators and their
inverses, whether $w=1_H$.

\subsection{Matrix groups over noncommutative rings}
\label{subsec:prelim-rings}

We use matrix groups over the following two rings.

\begin{definition}[Group ring]
\label[definition]{def:group-ring}
The group ring $\mathbb Z[G]$ of a group $G$ consists of formal
sums\footnote{Even when $G$ is a matrix group, addition in $\mathbb Z[G]$ is
formal and does not inherit the additive relations among matrices in $G$.}
$\sum_{g\in G}a_g g$ with $a_g\in\mathbb Z$, where only finitely many
coefficients are nonzero. Addition is defined coefficientwise, and
multiplication is induced by the group operation, i.e.,
\[
    \left(\sum_{g\in G}a_g g\right)
    \left(\sum_{h\in G}b_h h\right)
    =
    \sum_{g,h\in G}a_gb_h(gh).
\]
We identify each $g\in G$ with the corresponding element of $\mathbb Z[G]$.
\end{definition}

\begin{definition}[Free associative ring]
\label[definition]{def:free-associative-ring}
The free associative ring $\mathbb Z\langle x_1,\ldots,x_m\rangle$ consists
of finite integer linear combinations of words in $x_1,\ldots,x_m$. Addition
is defined coefficientwise, and multiplication is induced by concatenation
of words, with the empty word representing $1$.
\end{definition}

\begin{definition}[Elementary group]
\label[definition]{def:elementary-group}
Let $R$ be a ring with identity. The elementary group $\mathrm{EL}_d(R)$ is
the group generated by the elementary matrices
\[
    I_d+aE_{ij},
    \qquad i,j\in[d],\ i\neq j,\ a\in R,
\]
under matrix multiplication.
\end{definition}

\begin{definition}[Steinberg group]
\label[definition]{def:steinberg-group}
Let $R$ be a ring with identity and $d\geq3$. The Steinberg group
$\mathrm{St}_d(R)$ is generated by symbols $u_{ij}(a)$, $i,j\in[d]$,
$i\neq j$, $a\in R$, subject to the relations
\begin{align*}
    u_{ij}(a)u_{ij}(b)
    &=u_{ij}(a+b),\\
    [u_{ij}(a),u_{k\ell}(b)]
    &=1
    &&\text{if }i\neq\ell,\ j\neq k,\\
    [u_{ij}(a),u_{jk}(b)]
    &=u_{ik}(ab)
    &&\text{if }i\neq k.
\end{align*}
\end{definition}

The elementary matrices satisfy these relations under the correspondence
$u_{ij}(a)\mapsto I_d+aE_{ij}$, so $\mathrm{EL}_d(R)$ is a quotient of
$\mathrm{St}_d(R)$. For example, for distinct $i,j,k$,
\[
    [I_d+aE_{ij},I_d+bE_{jk}]=I_d+abE_{ik}.
\]

\subsection{Property (T)}
\label{subsec:prelim-property-T}

\begin{definition}[Kazhdan's property (T)]
\label[definition]{def:property-T}
A group $\Gamma$ with a finite generating set $\mathcal S$ has property (T)
if there exists a constant $\kappa>0$ such that every unitary representation
$\pi:\Gamma\to\mathrm U(\mathcal H)$ on a Hilbert space $\mathcal H$ without
nonzero invariant vectors satisfies
\[
    \max_{s\in\mathcal S}\norm{\pi(s)\xi-\xi}
    \geq\kappa\norm{\xi}
    \qquad\text{for all }\xi\in\mathcal H.
\]
Such a constant $\kappa$ is called a \emph{Kazhdan constant} for
$(\Gamma,\mathcal S)$.
\end{definition}

Whether $\Gamma$ has property (T) does not depend on the choice of
$\mathcal S$, although $\kappa$ does. We use property (T) in the following
form, in which generators that almost fix a vector force the whole group to
almost fix it.

\begin{fact}[Quantitative property (T)]
\label[fact]{fact:quantitative-property-T}
Let $\Gamma$ have property (T) with Kazhdan constant $\kappa$ for a finite
generating set $\mathcal S$. For a unitary representation
$\pi:\Gamma\to\mathrm U(\mathcal H)$, let
$\mathcal H^\Gamma:=\set{\xi\in\mathcal H:\pi(g)\xi=\xi\text{ for all }
g\in\Gamma}$ be the invariant subspace. Then, for all $\xi\in\mathcal H$,
\[
    \operatorname{dist}(\xi,\mathcal H^\Gamma)
    \leq
    \frac{1}{\kappa}
    \max_{s\in\mathcal S}\norm{\pi(s)\xi-\xi}.
\]
Consequently, for all $\xi\in\mathcal H$ and $g\in\Gamma$,
\[
    \norm{\pi(g)\xi-\xi}
    \leq
    \frac{2}{\kappa}
    \max_{s\in\mathcal S}\norm{\pi(s)\xi-\xi}.
\]
\end{fact}

\begin{fact}[Closure properties]
\label[fact]{fact:property-T-closure}
Property (T) is preserved under quotients and finite direct products.
\end{fact}

\begin{fact}[Property (T) of elementary and Steinberg groups]
\label[fact]{fact:steinberg-property-T}
Let $R$ be a finitely generated ring with identity and $d\geq3$. Then
$\mathrm{EL}_d(R)$ and $\mathrm{St}_d(R)$ have property (T)
\cite[Theorems~1.1 and~6.2]{ershov2010property}. If $R$ is generated by
$x_1,\ldots,x_m$, then $\mathrm{St}_d(R)$ is generated by the finite set
\[
    \{u_{ij}(a):i,j\in[d],\ i\neq j,\ a\in\{1,x_1,\ldots,x_m\}\}.
\]
\end{fact}

\subsection{Approximate actions on finite sets}
\label{subsec:prelim-permutations}

\begin{definition}[Normalized Hamming distance]
\label[definition]{def:hamming-distance}
For two maps $u,v:X\to Y$, where $X$ is a finite nonempty set, their
\emph{normalized Hamming distance} is
\begin{equation}
    \label{eq:normalized-hamming-distance}
    d_H(u,v):=\Pr_{x\sim X}[u(x)\neq v(x)].
\end{equation}
\end{definition}

\begin{fact}[Bi-invariance of normalized Hamming distance]
\label[fact]{fact:hamming-bi-invariance}
For any $u,v,p,q\in\Sym(X)$,
\[
    d_H(p\circ u\circ q,p\circ v\circ q)=d_H(u,v),
    \qquad
    d_H(u^{-1},v^{-1})=d_H(u,v).
\]
By the triangle inequality,
$d_H(u\circ v,p\circ q)\leq d_H(u,p)+d_H(v,q)$.
\end{fact}

A sofic approximation of a group is a sequence of finite sets on which the
generators act by permutations that satisfy each fixed relation at almost
every point, and in which each fixed nontrivial element moves almost every
point.

\begin{definition}[Sofic approximation]
\label[definition]{def:sofic-approximation}
Let $\Gamma$ be a group with a finite generating set $\mathcal S$. Consider a
sequence of finite nonempty sets $X_n$ with permutations
$\sigma_{s,n}\in\Sym(X_n)$ for $s\in\mathcal S$. For a word
$w=s_1\cdots s_\ell$ over $\mathcal S\cup\mathcal S^{-1}$, let
\[
    \sigma_{w,n}:=\sigma_{s_\ell,n}\circ\cdots\circ\sigma_{s_1,n},
    \qquad
    \sigma_{s^{-1},n}:=\sigma_{s,n}^{-1}.
\]
The sequence is a \emph{sofic approximation} of $\Gamma$ if, for every fixed
word $w$,
\begin{subequations}
\begin{align}
    \lim_{n\to\infty}
    \Pr_{x\sim X_n}[\sigma_{w,n}(x)=x]
    &=1\qquad\text{if }w=\id_\Gamma,
    \label{eq:sofic-relations}\\
    \lim_{n\to\infty}
    \Pr_{x\sim X_n}[\sigma_{w,n}(x)=x]
    &=0\qquad\text{if }w\neq\id_\Gamma.
    \label{eq:sofic-freeness}
\end{align}
\end{subequations}
\end{definition}

\begin{definition}[Edge expansion]
\label[definition]{def:edge-expansion}
Let $G=(V,E)$ be a finite graph, possibly directed and with multiple edges.
For $Y\subseteq V$, let $\partial Y$ denote the set of edges from $Y$ to
$V\setminus Y$. The \emph{edge expansion} of $G$ is
\[
    h(G):=
    \min_{\substack{Y\subseteq V\\
                    0<|Y|\leq|V|/2}}
    \frac{|\partial Y|}{|Y|}.
\]
\end{definition}

\subsection{Commutative matrix algebras}
\label{subsec:prelim-algebras}

\begin{definition}[Commutative matrix algebra]
\label[definition]{def:commutative-matrix-algebra}
A \emph{unital matrix algebra} $\mathcal A\subseteq\mathbb C^{N\times N}$ is
a complex linear subspace that contains $I_N$ and is closed under matrix
multiplication and taking adjoints. It is \emph{commutative} if $AB=BA$ for
all $A,B\in\mathcal A$.
\end{definition}

\begin{fact}[Structure of commutative matrix algebras]
\label[fact]{fact:commutative-algebra-structure}
Let $\mathcal A\subseteq\mathbb C^{N\times N}$ be a commutative unital
matrix algebra. There exist nonzero pairwise orthogonal projections
$P_1,\ldots,P_m\in\mathcal A$ such that
\[
    \sum_{j=1}^mP_j=I_N,
    \qquad
    \mathcal A=
    \left\{\sum_{j=1}^m a_jP_j:a_j\in\mathbb C\right\}.
\]
They are unique up to order and are called the \emph{minimal projections} of
$\mathcal A$.
\end{fact}

\section{Arithmetic tests}\label{mipadd:sec:numbers}

We construct the classical table tests outlined in Section~2.1.
The verifier reads a constant number of entries in each test.
Our goal is to recover an integer solution for the specified machine
whenever every test has small failure probability.

\subsection{The arithmetic constraints}

Let $E=(1e)_2$ be the positive integer encoding the machine $e$.
Recall the fixed polynomial $P$ from Section~2.1. Introducing variables
for the intermediate values in $P(E,z_1,\ldots,z_k)=0$ gives a fixed
system $\mathcal S$ of integer equations
\[
 y_i=0,\quad y_i=1,\quad y_i=y_j,\quad
 y_h=y_i+y_j,\quad y_h=y_i y_j .
\]
Here a negative is obtained by setting a sum to zero, and fixed
integer coefficients are built from zero and one. The distinguished
variable $y_E$ is left free. Thus $e$ halts on the empty input
exactly when $\mathcal S$ admits a solution with $y_E=E$.

\paragraph{Scaling the witness.}
Given a solution, choose a positive rational $d$ small enough that
$x_i=dy_i$ lies in $(-1/4,1/4)$ for every $i$. The equations become
\[
\begin{array}{c|ccccc}
 & y_i=0 & y_i=1 & y_i=y_j & y_h=y_i+y_j & y_h=y_iy_j\\ \hline
 & x_i=0 & x_i=d & x_i=x_j & x_h=x_i+x_j & dx_h=x_ix_j .
\end{array}
\]
To recover $y_i=x_i/d$ from a proposed solution, we must rule out
$d=0$. We therefore introduce a rational $a$ and require
\[
    d+a^2=\kappa,\qquad \kappa=1/32.
\]
Since $\kappa$ is not a rational square, every rational solution has
$d\ne0$. Conversely, by choosing $a$ rational just below $\sqrt\kappa$,
we can make $d$ positive and arbitrarily small.

Introduce one variable for the common value of $dx_h$ and $x_ix_j$
in each product equation, and another for $a^2$. Write
$r_1,\ldots,r_m$ for all the rational variables, including $d$ and
the auxiliaries. We number them so that $r_i=x_i$ for each original
variable, in particular $r_E=x_E$. We use $d$ itself as a subscript
for the scale. In addition to the rational equations we must check
\[
    r_i/d\in\mathbb Z\quad\text{for each original variable},
    \qquad r_E=Ed.
\]

\subsection{The table tests}\label{mipadd:sec:tables}

A table stores one letter from a fixed finite alphabet at each
argument. All internal arguments are residues in $\mathbb Z_M$ for
a common positive integer $M$. The displayed arguments specify
precisely which coordinates an entry may depend on. A constant
is a table with no arguments.
All samples are uniform and independent unless a dependence is
displayed. Arithmetic on table arguments is modulo $M$.

\subsubsection{Encoding a rational number and checking sums}

Set $\Delta=2^{-50}$. For the honest encoding of $r_j$, choose $M$ with
$Mr_j\in\mathbb Z$ and encode it directly by
\[
 W_j(t)=\operatorname{Round}_\Delta(tr_j\bmod 1).
\]
The rounding is to the nearest point of
$\Delta\mathbb Z/\mathbb Z$ on the circle $\mathbb T=\mathbb R/\mathbb Z$.
At a tie we round in the positive direction. We write
$x\simeq y$ if $\|x-y\|_{\mathbb T}\le10\Delta$, where the norm
is distance to the nearest integer.

\paragraph{The character test.}
Pick $t,u$ independently and uniformly in $\mathbb Z_M$. Read three
tables $W_j^1,W_j^2,W_j^3:\mathbb Z_M\to\Delta\mathbb Z/\mathbb Z$
and check
\begin{equation}\label{at:character}
 W_j^3(t+u)\simeq W_j^1(t)+W_j^2(u).
\end{equation}
An honest assignment uses the same function three times. In the
soundness proof the tables can be different. We will show that they
still determine a common frequency.

Each copy has one prescribed argument, $t$, $u$ or $t+u$, as
required by the table model in Section~5. We use the same convention for every phase table $P$ introduced
below. Supply three copies, apply \eqref{at:character} to them, and
write $P$ for $P^1$ in all other tests. For a table $P(z,t)$ apply
the test to the last argument with the same $z$ in all three entries.
Write $\partial P(z,t)=P(z,t+1)-P(z,t)$, omitting $z$ when absent.

\paragraph{Selecting the real representative.}
Supply a constant $a_j$ on the real grid
$\Delta\mathbb Z\cap[-3/16,3/16]$ and test
\[
 \partial W_j(t)\simeq a_j .
\]
The gap between $3/16$ and $1/4$ leaves room for decoding error. For a variable required to equal
$\kappa$, also check
\[
 32W_j(t)=0\pmod1,\qquad |a_j-\kappa|\le 1/128 .
\]
The first test isolates multiples of $1/32$ and the second selects
the desired one. For the other linear equations use a common
uniform $t$ and compare the entries directly.
\[
\begin{array}{c|c|c}
 r_i=0 & r_i=r_j & r_h=r_i+r_j\\ \hline
 W_i(t)\simeq0 & W_i(t)\simeq W_j(t)& W_h(t)\simeq W_i(t)+W_j(t).
\end{array}
\]

\subsubsection{Checking products}

Clearing the denominator of $r_i$ turns $r_h=r_ir_j$ into
$Mr_h=(Mr_i)r_j$. We can therefore check the product by adding
$r_h$ at every step and subtracting $r_j$ at each forward crossing
of zero, with the opposite correction at a backward crossing.
Write $\{x\}=x-\lfloor x\rfloor$ and set
\[
 c_i(n)=\{nr_i\}+r_i-\{(n+1)r_i\},\qquad
 C_i(n,\ell)=\{nr_i\}+\{\ell r_i\}-\{(n+\ell)r_i\}.
\]
The second correction accounts for the crossing when we add two
positions. The honest prefix sums satisfy
\[
 F(z)=\sum_{k=0}^{z-1}(r_h-c_i(k)r_j)
     =zr_h-\lfloor zr_i\rfloor r_j=\{zr_i\}r_j.
\]
Consequently, extending a prefix by one step and combining two
prefixes give, respectively,
\begin{align*}
 F(n+1)-F(n)&=r_h-c_i(n)r_j,\\
 F(n+\ell)-F(n)-F(\ell)&=-C_i(n,\ell)r_j .
\end{align*}
The honest table $Q(z,t)=\operatorname{Round}_\Delta(tF(z)\bmod 1)$
encodes one prefix sum in each row.

\paragraph{Computing the corrections.}
Draw $n,\ell,t,u$ independently and uniformly in $\mathbb Z_M$.
Write $z_X=n$, $z_Y=\ell$, $z_S=n+\ell$. For each variable $i$
use position tables $b_{v,i}(z_v)$ for $v=X,Y,S$. Their honest
entries are $\{z_v r_i\}$ rounded on the real grid
$[0,1]\cap\Delta\mathbb Z$. These are the copies of $W_i$ read
along the position coordinate in Section~2.1. We allow both
endpoints to distinguish a position rounded up to one from zero.
Compute
\begin{align*}
 c_i&=\operatorname{nint}\bigl(b_{X,i}(n)-b_{X,i}(n+1)\bigr),\\
 C_i&=\operatorname{nint}\bigl(b_{X,i}(n)+b_{Y,i}(\ell)-b_{S,i}(n+\ell)\bigr).
\end{align*}
Here $\operatorname{nint}$ rounds to the nearest integer. The step
calculation needs only the two displayed entries because the omitted
term $r_i$ has magnitude below $1/4$ in an honest assignment.

\paragraph{The six-entry test.}
Use three versions $Q_X,Q_Y,Q_S$ of $Q$, one per position argument.
The step check from the overview is
\begin{equation}\label{at:productstep}
 Q_X(n+1,t)\simeq Q_X(n,t)+W_h(t)-c_iW_j(t).
\end{equation}
The two position entries used for $c_i$ bring the total to six.
A single incorrect step would be seen with probability only $1/M$.
To control the increments over the whole cycle, we also test
\[
 Q_S(n+\ell,t)\simeq Q_X(n,t)+Q_Y(\ell,t)-C_iW_j(t).
\]

\paragraph{Tying the rows to the positions.}
We need the rounded positions to give exact integer corrections
after decoding. Supply phase tables $B_{v,i}(z,t)$ with honest
entries $\operatorname{Round}_\Delta(t\{zr_i\}\bmod1)$ and check
\begin{align*}
 B_{X,i}(n+1,t)-B_{X,i}(n,t)&\simeq W_i(t),\\
 B_{S,i}(n+\ell,t)&\simeq B_{X,i}(n,t)+B_{Y,i}(\ell,t),\\
 \partial B_{v,i}(z_v,t)&\simeq b_{v,i}(z_v).
\end{align*}
Use these checks for every variable, including $d$, since we will
reuse the corrections for integrality. Finally, for each product test
\begin{equation}\label{at:anchor}
 \partial Q_X(n,t)\simeq b_{X,i}(n)a_j .
\end{equation}
This last comparison uses just two rounded numbers on the right.
Their product is computable by a fixed finite predicate. It gives
a coarse estimate of $F(n)$, sufficient to exclude a spurious
linear term. The step check then determines the product exactly.

\subsubsection{Checking integrality}\label{mipadd:sec:valuation}

Fix an original variable $y_i$. If $y_i=r_i/d$ is an integer,
then $V_i=2^{y_i}$ is a nonzero rational satisfying
\[
 V_i^{Md}=2^{Mr_i}.
\]
Conversely, comparing the exponents of $2$ on the two sides forces
$r_i/d$ to be an integer. To avoid using either large exponent
in a test, use $\sum_z c_i(z)=Mr_i$ and $\sum_z c_d(z)=Md$.
The desired identity says precisely that the prefix product
\[
 G_i(z)=\prod_{k=0}^{z-1}2^{-c_i(k)}V_i^{c_d(k)}
\]
returns to one after a full period. As for prefix sums, we check
both a single step and a sum of two random positions.
Write $G_{i,X},G_{i,Y},G_{i,S}$ for the three versions of $G_i$.
We require all their values and $V_i$ to be nonzero rationals and check
\begin{align}
 G_{i,X}(n+1)&=G_{i,X}(n)\,2^{-c_i}V_i^{c_d},
       \label{mipadd:eq:integer-step}\\
 G_{i,S}(n+\ell)&=G_{i,X}(n)G_{i,Y}(\ell)\,2^{-C_i}V_i^{C_d}.
       \label{mipadd:eq:integer-sum}
\end{align}
Here the verifier computes the corrections from the same position entries
as in the product tests.

\paragraph{Scaling a second time.}
The values $G_{i,v}(z)$ and $V_i$ can be arbitrarily large. For each
fixed pair $(n,\ell)$, however, the two displayed equations involve
only a constant number of rational values. We apply the rational
tests a second time, using fresh uniform arguments $n',\ell',t',u'$.
We call these the inner tests.
A fresh common scale $d'=\kappa-(a')^2$ lets us encode $d'V_i$,
$d'G_{i,v}(z)$ and $d'$ in the tables
$W_{V_i}(t')$, $W_{G_{i,v}}(z,t')$ and $W_{d'}(t')$, respectively.
For any raw value $R$ write $b_R=d'R$. Represent one by $d'$,
form two by addition, and translate $R+S=T$ and $RS=T$ into
$b_R+b_S=b_T$ and $b_Rb_S=d'b_T$. To require $R\ne0$,
introduce $S$ and check $b_Rb_S=(d')^2$. Apply this to $V_i$ and
every prefix product. As before, split each equality of products
using a common auxiliary variable.

\paragraph{One value at each argument.}
For example, the three phase tables encoding the scaled value of
$G_{i,X}(n)$ are read at
\[
 (n,t'),\qquad (n,u'),\qquad (n,t'+u').
\]
Their rounded real value depends only on $n$. To read $G_{i,X}(n+1)$, shift the
first argument of these same tables by one. This ensures that a
value used on the right of one step is the value used on the left
of the preceding step. Use $\ell$ for $G_{i,Y}$ and $n+\ell$ for $G_{i,S}$.
The tables for $V_i$ and the inner scale have no outer argument.
Intermediate values local to a single equation may depend on
$(n,\ell)$. In each case the inner tests use exactly the arguments
of the rational tests above, with primes added.

\paragraph{Selecting the equation.}
Even for arbitrary position entries, the computed corrections belong
to $\{-2,-1,0,1,2\}$. For each of the 25 possible pairs $(p,q)$,
move negative powers to the other side before multiplying.
For example, $(C_i,C_d)=(1,-1)$ gives
\[
  2V_iG_{i,S}(n+\ell)=G_{i,X}(n)G_{i,Y}(\ell).
\]
Compute both sides for every pair using the inner arithmetic tests.
Check their equality only when the outer corrections select that pair.
Thus fixing $(n,\ell)$ determines the entire list of active equations
before any inner argument is sampled.

\subsubsection{Checking the machine code}\label{mipadd:sec:coef}

We now force $r_E=Ed$. Use one phase table $T_a$ for each public
index $a\in\{0,\ldots,2E\}$. Its intended row is
\[
 T_a(t)=\operatorname{Round}_\Delta(tad\bmod 1).
\]
Here $a$ selects a table while $t$ selects an entry inside it.
A public index has $O(|e|+1)$ bits independently of $M$.
The tables encode an arithmetic progression. We compare its increments
over one step and over $E$ steps, and check additivity at random
indices so that a single bad step cannot hide a wrong value of $r_E$.

\paragraph{Tests.}
For a uniform index $j$ between $0$ and $2E$ apply the character
test to $T_j$ and check $\|\partial T_j(t)\|_{\mathbb T}\le1/8$.
Independently of the internal arguments, take $a,b$ uniform in
$\{0,\ldots,E\}$ and check
\begin{align}
 T_{a+1}(t)&\simeq T_a(t)+W_d(t),\label{at:indexone}\\
 T_{a+E}(t)&\simeq T_a(t)+W_E(t),\label{at:indexE}\\
 T_{a+b}(t)&\simeq T_a(t)+T_b(t).\label{at:indexsum}
\end{align}
The subscripts use ordinary integer addition. In particular $W_E$
encodes the proposed $r_E$, while $T_E$ is the member of the
progression at index $E$.

\paragraph{Bounded-time sampling.}
For a public range of size $N$, draw $\lceil\log_2 N\rceil$ fair bits
and accept immediately if the resulting integer is at least $N$.
Conditional on proceeding, the index is exactly uniform. With at most
two such draws, the probability of proceeding is at least $1/4$.
This implementation takes worst-case polynomial time in $|e|+1$.
Only the public indices are sampled this way.

\subsection{Arithmetic reduction}

\paragraph{Which entries must the game recover?}
All internal arguments used above come from the same eight
independent uniform residues
\[
 (n,\ell,t,u,n',\ell',t',u')\in\mathbb Z_M^8 .
\]
For example, the outer sum check reads a row at $n+\ell$, and
the inner character test for $G_{i,S}(n+\ell)$ reads an entry at
$(n+\ell,t'+u')$. The latter entry must be identical whenever
both sums agree, even if the four summands differ. In general each
argument selects a coordinate or sums a disjoint pair, with fixed
unit shifts where needed. Each such list of arguments can take
every possible value by setting one summand of each pair to zero.
Public indices only select which table to read. These are the
coordinate restrictions used in the recovery of arithmetic tables
from colored permutation models.

Count each comparison as one test type, with the public indices
sampled within the test. For a collection of tables $\mathsf A$ let
\[
  \lambda_e(\mathsf A)=\max_{T\in\mathcal T_e}\Pr[T(\mathsf A)=0],
\]
where $\mathcal T_e$ is the list of test types just described.
The probability includes the public sampling procedure.
Only the ranges of the public indices and the corresponding index
arithmetic depend on $e$. The number of types, the alphabets and
the number of entries read by each test are bounded by absolute constants.

\begin{theorem}[Arithmetic reduction]\label{mipadd:thm:reduction}
There is an absolute constant $\varepsilon_*>0$ such that for every
machine $e$ with code $E=(1e)_2$ the following hold.
\begin{enumerate}[label=(\roman*)]
\item \textbf{Completeness.}
If $e$ halts on the empty input, there exist a period $M$ and
tables $\mathsf A$ of period $M$ with $\lambda_e(\mathsf A)=0$.
\item \textbf{Soundness.}
For any period $M$, if $\lambda_e(\mathsf A)<\varepsilon_*$,
then the tables determine an integer solution of $\mathcal S$
with $y_E=E$. In particular, if $e$ does not halt on the empty
input, every collection of tables satisfies
$\lambda_e(\mathsf A)\ge\varepsilon_*$.
\end{enumerate}
\end{theorem}

\subsection{Completeness of Theorem~\ref{mipadd:thm:reduction}}

Suppose $e$ halts on the empty input. Fix an integer solution of
$\mathcal S$ with $y_E=E$. Choose $a$ rational just below
$\sqrt\kappa<3/16$ so that $d=\kappa-a^2>0$ satisfies
\[
    |dy_i|<3/16\quad\text{for all }i,\qquad 2Ed<1/16.
\]
All the auxiliary products also have magnitude below $3/16$.
Choose a common denominator $M_0$ of these rational values, including
$d$ and $\kappa$.

\paragraph{The rational tables.}
Use the prescribed rounded entries in all copies of each table.
In particular, take $a_j$ to be the nearest grid point to $r_j$.
Every position $\{zr_i\}$ has denominator dividing $M_0$.
The same holds for $F(z)$ because
$M_0 F(z)=zM_0r_h-\lfloor zr_i\rfloor M_0r_j$ is integral.
Thus all rows have period $M_0$. Before rounding, the character,
linear and position checks hold modulo one, and the two prefix
identities give the product checks.
Rounding perturbs a sum correction by at most $3\Delta/2$
and a step correction by at most $\Delta$ in addition to the
omitted $r_i$. Both therefore round to the correct integer.
Each linear comparison accumulates at most seven rounding errors
of size $\Delta/2$. In \eqref{at:anchor} the right side differs
from $F(n)$ by at most $\Delta$ and differencing adds at most
$\Delta$. The phase $t/32$ lies exactly on the grid.
Hence all these tests pass pointwise. The same argument works for
any system of the indicated rational equations with a solution
bounded by $3/16$.

\paragraph{The machine code.}
Set $T_a(t)=\operatorname{Round}_\Delta(tad\bmod 1)$.
The period $M_0$ clears the denominators of every $ad$. All three identities hold
before rounding, and the derivative has magnitude at most
$1/16+\Delta$ modulo one after rounding.

\paragraph{The integrality tables.}
Set $V_i=2^{y_i}$ and use the same prefix product in all three copies.
Summing the corrections up to $z$ gives
\[
 G_i(z)=2^{-\lfloor zr_i\rfloor+y_i\lfloor zd\rfloor}
       =2^{\{zr_i\}-y_i\{zd\}}.
\]
The first expression shows that $G_i(z)$ is a nonzero rational.
The second shows that it is periodic modulo $M_0$ and satisfies
both \eqref{mipadd:eq:integer-step} and \eqref{mipadd:eq:integer-sum}.

\paragraph{A common period.}
There are finitely many pairs of outer positions modulo $M_0$.
List all the raw values needed for these pairs, including inverses
and intermediate values for every choice of corrections.
Choose a single rational $a'$ just below $\sqrt\kappa$ so that
$d'=\kappa-(a')^2>0$ scales every value on this list into
$(-3/16,3/16)$. Apply the rational construction to the scaled
equations with one common denominator $M_1$ for all pairs.
Finally let $M=\operatorname{lcm}(M_0,M_1)$. Reduce the outer
arguments modulo $M_0$ and the inner arguments modulo $M_1$.
These reductions preserve sums and unit shifts, so every test still
passes at every sample. This proves completeness.\hfill$\square$

\subsection{Soundness of Theorem~\ref{mipadd:thm:reduction}}

Let $K_{\rm in}\ge1$ be the fixed number of inner test types,
including the conditional equalities. Set
\[
 \tau=10^{-20},\qquad \varepsilon_*=\frac{\tau}{2000K_{\rm in}}.
\]
Suppose $\lambda_e(\mathsf A)<\varepsilon_*$. We first decode the
rational equations. We then use the same decoding argument on the
inner tables to prove integrality. Finally we identify the input.

\subsubsection{Decoding rational numbers and sums}

We give the argument for any fixed system of rational equations
whose individual tests fail with probability at most $\tau$.
Write $\mathrm e(x)=\exp(2\pi i x)$ and use normalized $L^2$ norms.

\paragraph{Fitting one row.}
Fix any extra argument $z$ and let $a,b,c$ be the exponentials of
the three rows in \eqref{at:character}. Write
$\eta=\mathbb E_{t,u}|c(t+u)-a(t)b(u)|^2$.
For a character $\chi$ of $\mathbb Z_M$ write
$\widehat f(\chi)=\mathbb E_t f(t)\overline{\chi(t)}$.
Expanding the square and applying Cauchy--Schwarz and Parseval gives
\[
 1-\eta/2
 \le\sum_\chi|\widehat c(\chi)\widehat a(\chi)\widehat b(\chi)|
 \le\max_\chi|\widehat c(\chi)|.
\]
Choose a maximizing character $\chi(t)=\mathrm e(tp)$.
Here $Mp$ is an integer. Break ties by choosing the smallest
$p$ in $[0,1)$. For a suitable unit scalar
$\gamma$, $\|c-\gamma\chi\|_2\le\sqrt\eta$. Hence
$\|\gamma\chi(t+u)-a(t)b(u)\|_2\le2\sqrt\eta$.
Expanding again yields
$|\widehat a(\chi)\widehat b(\chi)|\ge1-2\eta$.
Each factor has magnitude at most one, so $a$ and $b$ are each
within $2\sqrt\eta$ of a unit multiple of $\chi$.

\paragraph{Two consequences used below.}
Put $q=10^{-8}$. A passing comparison has chordal error at most
$20\pi\Delta$, and a failing one has error at most two. Hence
$\sqrt{\mathbb E_z\eta}\le20\pi\Delta+2\sqrt\tau<q$.
Averaging the squared row estimates gives
\begin{equation}\label{at:fit}
 \|\mathrm e(P(z,t))-\gamma_z\mathrm e(tp_P(z))\|_2\le 2q .
\end{equation}
The norm includes $z$ when present. The frequency $p_P(z)$ is
determined by the third row alone. We use this fact whenever the
same row appears in different tests.

\begin{enumerate}
\item \emph{Linear comparisons give exact frequency identities.}
For example, replacing the three terms in the addition test by
their fitted characters gives frequency $r_h-r_i-r_j$, where
$r_j=p_{W_j}$. If this frequency is nonzero modulo one, the
squared distance of the fitted product from one is exactly two,
regardless of the constant multipliers.

More generally, a comparison with at most seven factors, counting
multiplicity, has fitted error at most $q+14q$ by the triangle
inequality. The carries are independent of $t$ and each sampled row
has its prescribed uniform marginal. Thus the frequency identity
fails on at most $(15q)^2/2<10^{-12}$ of the outer samples.
With no outer argument the identity holds exactly.
\item \emph{Differences recover real representatives.}
In the quotient of consecutive fitted values the multiplier cancels.
Thus $\|\mathrm e(\partial P)-\mathrm e(p_P)\|_2\le4q$.
If the test compares $\partial P$ with a rounded real value $b$, then
$\|\mathrm e(b)-\mathrm e(p_P)\|_2\le5q$.
Choose the real lift $s$ of $p_P$ nearest $b$, breaking ties
consistently. Since $|\mathrm e(x)-1|\ge4\|x\|_{\mathbb T}$,
\[
 \Pr[|s-b|>1/32]\le(40q)^2<10^{-12}.
\]
For the scalar table with constant bin $a_j$ we get $|r_j-a_j|\le5q/4$ directly.
\end{enumerate}

\paragraph{Constants and sums.}
Choose $r_j$ to be the lift nearest $a_j$. Then
$|r_j|\le3/16+5q/4<1/4$. For a constant constraint,
raising the fitted character to the 32nd power gives
\[
 \|\gamma^{32}\mathrm e(32tr_j)-1\|_2
 \le64q+2\sqrt\tau<\sqrt2 .
\]
Hence $32r_j$ is integral. Since $|r_j-\kappa|\le1/128+5q/4<1/64$,
we have $r_j=\kappa$. Each other linear identity holds modulo one
and its discrepancy has magnitude strictly less than one. Thus it
holds over the reals.

\paragraph{The decoded corrections.}
Let $s_{v,i}$ be the real lift of $p_{B_{v,i}}$ nearest $b_{v,i}$.
Whenever the corresponding frequency identity for $B$ holds,
the right side below is an integer. We claim that it equals
the correction computed by the verifier on most samples.
\begin{align}
 c_i&=s_{X,i}(n)+r_i-s_{X,i}(n+1),\label{at:stepcarry}\\
 C_i&=s_{X,i}(n)+s_{Y,i}(\ell)-s_{S,i}(n+\ell).\label{at:sumcarry}
\end{align}
When the position lifts are within $1/32$ of their rounded values, these integers
differ from the expressions rounded by the verifier by at most
$2/32+|r_i|<1/2$ and $3/32<1/2$, respectively. This proves both
equalities outside a fraction $10^{-10}$ each by the preceding
bounds and a union bound.
The lifts $s_{v,i}(z)$ need not equal the honest positions
$\{zr_i\}$. Only the two displayed identities will be used below.

\subsubsection{Recovering exact products}

We need a simple fact about functions that satisfy a sum equation
on most pairs. Its conclusion controls every fixed shift, including
the shift by one.

\begin{lemma}\label{mipadd:lem:increments}
Let $G$ be a finite abelian group, let $A$ be an abelian group, and
let $a,b,c:G\to A$. Suppose that
\[
 \Pr_{x,y\text{ uniform in }G}[a(x)+b(y)=c(x+y)]\ge1-\delta,
 \qquad 6\delta<1.
\]
There is a homomorphism $H:G\to A$ such that for every fixed $s\in G$,
\[
 \Pr_x[a(x+s)-a(x)=H(s)]\ge1-2\delta.
\]
\end{lemma}
\begin{proof}
For $s\in G$, define $\Delta_s a(x)=a(x+s)-a(x)$, and define
$\Delta_s b$ likewise. The pairs $(x+s,y)$ and $(x,y+s)$ have the
same sum and each is uniform in $G^2$. Both assumed equations hold
with probability at least $1-2\delta$, so
$\Delta_s a(x)=\Delta_s b(y)$ with at least that probability.
The two increments are independent random variables. Their agreement
probability is at most the largest probability of any value of
$\Delta_s a(x)$. Consequently one value, denoted $H(s)$, occurs
with probability at least $1-2\delta$.

For fixed $s,t$, the identity
\[
 \Delta_{s+t}a(x)=\Delta_s a(x)+\Delta_t a(x+s)
\]
holds for every $x$. Each of the three increments equals its selected
value except on a fraction at most $2\delta$ of $x$. Since
$6\delta<1$, at least one $x$ has all three selected values.
Thus $H(s+t)=H(s)+H(t)$.

\end{proof}

\paragraph{Applying the shift lemma.}
Write $p_v(z)=p_{Q_v}(z)$ and subtract the intended frequency.
\[
 D_v(z)=p_v(z)-s_{v,i}(z)r_j\quad\text{in }\mathbb T .
\]
The decoded sum and step checks, with \eqref{at:stepcarry}
and \eqref{at:sumcarry} substituted, give
\[
 D_S(n+\ell)=D_X(n)+D_Y(\ell),\qquad
 D_X(n+1)-D_X(n)=r_h-r_ir_j .
\]
Each equality fails on at most $\delta=10^{-5}$ of its samples.
Lemma~\ref{mipadd:lem:increments} gives a homomorphism $H:\mathbb Z_M\to\mathbb T$
that describes the increments of $D_X$.

We now use \eqref{at:anchor}. The difference estimate above applies
also to the real number $b_{X,i}(n)a_j$, which is independent of $t$.
Except on a fraction $2\cdot10^{-12}$ of the positions,
\[
 \|D_X(n)\|_{\mathbb T}
 \le 1/32+|r_j|/32+|b_{X,i}(n)|\,5q/4<1/16.
\]
For every shift $s$, choose $n$ where both endpoints satisfy this
bound and the shift lemma gives $D_X(n+s)-D_X(n)=H(s)$.
Thus $\|H(s)\|_{\mathbb T}<1/8$ for every $s$. The character
$\mathrm e\circ H$ has positive real part everywhere, so it cannot
be nontrivial. With $s=1$, a correct step now gives
$r_h=r_ir_j$ modulo one. Since $|r_h|+|r_ir_j|<1$, this proves
$r_h=r_ir_j$ over the reals.

We record the conclusion for use with the inner tables.
\begin{lemma}[Rational decoding]\label{mipadd:lem:arith}
Consider a system of equalities, sums and products with constants
$0$ and $\kappa$. If each rational test fails with probability
at most $\tau$, the decoded values solve that system exactly and satisfy
$|r_j|<1/4$. Each value is determined by its own phase tables and
its rounded real representative.
\end{lemma}
In particular the outer equations hold with $d=\kappa-a^2\ne0$.

\subsubsection{Recovering the integers}

\paragraph{Decoding the inner tables.}
Fix the outer pair $(n,\ell)$ and consider failure probabilities
over the inner arguments alone. By Markov's inequality and a union
bound, the fraction of pairs for which some conditional failure
probability exceeds $\tau$ is at most
\[
 K_{\rm in}\lambda_e(\mathsf A)/\tau\le 1/2000.
\]
On every remaining pair Lemma~\ref{mipadd:lem:arith} recovers the
selected equations exactly. The decoder for a shared value uses the
same rows and rounded real value on every occurrence. In particular $d'\ne0$
and $V_i\ne0$ are common to all good pairs. Divide by $d'$ to obtain
the raw values. Any zero value of $G_{i,v}$ left at an unconstrained
argument may be replaced by one, since the inverse test excludes it
on every good pair.

\paragraph{Comparing exponents of two.}
The decoded step equation depends only on $n$, so its failure
fraction over pairs equals that over $n$. Adding the error of two
outer carries gives at most $1/2000+2\cdot10^{-10}<10^{-3}$
for either equation together with its correction identities.
For nonzero $V\in\mathbb Q$, let $\operatorname{ord}_2(V)$ be
the unique integer $k$ such that $V=2^k p/q$ for odd integers
$p,q$. These exponents add under multiplication. We use this fact only
after decoding. The tests themselves check rational equations.

\begin{lemma}[Robust integrality]\label{mipadd:lem:integer}
Suppose \eqref{mipadd:eq:integer-sum} and both of its carry identities
hold on at least $1-\delta$ of the pairs, and
\eqref{mipadd:eq:integer-step} and both of its carry identities
hold on at least $1-\delta$ of the steps. If $6\delta<1$, then
$r_i/d=\operatorname{ord}_2(V_i)$.
\end{lemma}
\begin{proof}
Put $k=\operatorname{ord}_2(V_i)$ and define
\[
 D_v(z)=\operatorname{ord}_2(G_{i,v}(z))-s_{v,i}(z)+k s_{v,d}(z).
\]
Applying $\operatorname{ord}_2$ to both equations and substituting the corrections gives
\[
 D_S(n+\ell)=D_X(n)+D_Y(\ell),\qquad
 D_X(n+1)-D_X(n)=-r_i+kd
\]
on the respective good samples. Every homomorphism from $\mathbb Z_M$
to $(\mathbb R,+)$ vanishes. Lemma~\ref{mipadd:lem:increments}
therefore gives a zero step difference on at least $1-2\delta$
of the steps. At least one such step satisfies the second equality,
which gives the claim.
\end{proof}
Applying this lemma with $\delta=10^{-3}$ shows that
$y_i=r_i/d$ is an integer for every original variable.

\subsubsection{Recovering the machine code}

Conditional on proceeding past public sampling, the failure
probability of each code test is at most $4\varepsilon_*\le\tau$.
Let $v_j\in[-1/2,1/2)$ be the frequency
decoded from $T_j$. We first show that, for each line separately,
\begin{equation}\label{at:indexreal}
 v_{a+b}=v_a+v_b,\qquad
 v_{a+1}=v_a+d,\qquad
 v_{a+E}=v_a+r_E
\end{equation}
holds over the reals outside a fraction $\varepsilon=10^{-5}$ of
its samples.

Indeed, \eqref{at:fit} applies on average over uniform $j$.
Each subscript in the comparisons has point probabilities at most
$1/(E+1)$, less than twice the uniform mass on $\{0,\ldots,2E\}$.
Thus each occurrence has fitted error at most $2\sqrt2 q$ in
normalized $L^2$. Orthogonality bounds the failure of each frequency
identity modulo one by $(q+6\sqrt2 q)^2/2$. For uniform $j$, the
fraction with $|v_j|>1/6$ is at most $\tau+(24q)^2$. Indeed,
on a passing derivative comparison at such an index the chordal
error is at least $4(1/6-1/8)=1/6$, whereas its $L^2$ norm is at
most $4q$. Discarding large frequencies in a comparison therefore
costs at most $6(\tau+(24q)^2)$. The total is below $\varepsilon$.
On the remaining samples every discrepancy is an integer of
magnitude at most $2/6+1/4<1$, proving \eqref{at:indexreal}.

\paragraph{Reducing the interval to a cycle.}
To compare the two shifts without iterating either test, define
\[
 \beta(a)=v_a-\frac{a}{E}r_E,\qquad 0\le a<E .
\]
Regard $\beta$ as a function on $\mathbb Z_E$ and write $[s]_E$
for the residue in $\{0,\ldots,E-1\}$. For independent uniform
$a,b<E$, the first identity in \eqref{at:indexreal} fails on at
most $4\varepsilon$ of the pairs by restriction of its domain.
If $a+b\ge E$, also use the third identity at $c=a+b-E$ to get
$v_{a+b}=v_c+r_E$. Each possible $c$ occurs for at most $E$
of the $E^2$ pairs, so this costs at most $2\varepsilon$ more.
In either case we obtain
\[
 \beta([a+b]_E)=\beta(a)+\beta(b)
\]
outside a fraction $6\varepsilon$ of pairs.

Apply Lemma~\ref{mipadd:lem:increments} with target $\mathbb R$.
Since $\mathbb Z_E$ is finite, $\beta([a+1]_E)=\beta(a)$ outside
a fraction $12\varepsilon$ of the indices. If $E\ge2$, discard
$a=E-1$ and the indices where the unit shift in
\eqref{at:indexreal} fails. The discarded fraction, including the
shift-lemma exceptions, is at most $1/E+14\varepsilon<1$.
At any remaining index
\[
 d=v_{a+1}-v_a=r_E/E .
\]
For $E=1$ the last two comparisons in \eqref{at:indexreal} have
the same left side and hold simultaneously somewhere, so $d=r_E$
directly. All estimates are independent of $E$.

\paragraph{Finishing the proof.}
The decoded integers $y_i=r_i/d$ satisfy $\mathcal S$ by division
of the scaled equations by $d$ for sums and equalities and by $d^2$
for products. The code tests give $y_E=r_E/d=E$ on this same
assignment. Thus $e$ halts on the empty input, proving soundness.
\hfill$\square$

\subsection{The additional test for totality}

For the zero-gap variant, replace the halting predicate by the
recursively enumerable predicate that $e$ halts on every input
from $0$ through $N$, with $N$ a nonnegative integer variable.
The same reduction applies with $N$ constrained by four squares.
Introduce one extra rational $\rho$ and check
\[
 8\rho(r_N+d)=d,\qquad r_N=dN .
\]
Here the second identity describes the scaled variable. To implement
the first, form the sum and product and double the product three
times. In an honest assignment choose $d$ sufficiently small for
all new intermediate values. Since $\rho=1/(8(N+1))\le1/8$,
it also fits the prescribed range.

Add the test $W_\rho(t+1)=W_\rho(t)$ and write $\eta$ for its failure
probability. For honest tables, a traversal of $8(N+1)$ consecutive
positions crosses each rounding boundary at most once, so
$\eta\le 2^{50}/(8(N+1))$ with a consistent choice of rounding
direction at ties. Thus a total machine admits arbitrarily small
losses.

Conversely, once the other losses are below their fixed threshold,
decoding gives an actual certified prefix and the exact value of
$\rho$. Put $h=4(N+1)$. The fitted character in \eqref{at:fit}
changes sign under translation by $h$. By the triangle inequality,
\[
 2-4q\le
 \|\mathrm e(W_\rho(t+h))-\mathrm e(W_\rho(t))\|_2
 \le 2\sqrt{h\eta}.
\]
The last bound follows because a difference requires at least one
change among the $h$ successive steps. Hence $\eta\ge(1-2q)^2/h
\ge\rho$. Vanishing loss forces the certified prefix lengths to
diverge. This extra test is omitted in the perfect-completeness
reduction of Theorem~\ref{mipadd:thm:reduction}.

\section{Arithmetic Tables and Colored Permutation Models}
\label{sec:unitary-to-arithmetic}
In this section, we establish the correspondence between
arithmetic tables and colored permutation models, which
serve as an intermediate representation for the matrix
and nonlocal game constructions in
\cref{sec:matrix-realization,sec:nonlocal-game-compiler}.

This section's main result, \cref{thm:table-realization-recovery},
shows that arithmetic tables can be realized as colored
permutation models while exactly preserving local test
acceptance probabilities, and conversely, that arithmetic
tables can be recovered from approximately satisfying
models with vanishing test failure probabilities.
The main challenge is to recover a common period and
control the recovery errors uniformly, without any
a priori bound on the period.

Finally, \cref{cor:indexed-table-recovery} extends this
result to indexed families of arithmetic tables, as
required in \cref{sec:indexed-arithmetic-tables}.

\subsection{Arithmetic Tables and Local Tests}
\label{subsec:arithmetic-tables}

We first formalize the structure of the arithmetic tables
and local tests introduced in previous sections.

\begin{definition}[Arithmetic tables]
\label[definition]{def:arithmetic-tables}
A collection of $q$ arithmetic tables consists of a common
sampling space $(\mathbb Z/M\mathbb Z)^r$, where $r$ is
the sampling dimension and $M$ is the common period,
together with a family of triples
\((\mathcal A_i,v_i,f_i)_{i=1}^q,\)
where
\begin{itemize}
    \item $\mathcal A_i$ is the finite alphabet of the
    $i$-th table;

    \item $v_i:\mathbb Z^r\to\mathbb Z^{s_i}$ is a
    surjective integer linear map, called the coordinate map of the
    $i$-th table, where $0\leq s_i\leq r$ is the number of
    coordinates;

    \item $f_i:(\mathbb Z/M\mathbb Z)^{s_i}\to\mathcal A_i$
    is the $i$-th table, whose value at a sampling point
    $a\in(\mathbb Z/M\mathbb Z)^r$ is given by $f_i(v_i(a))$
    and thus depends only on the coordinate tuple $v_i(a)$.
\end{itemize}
Here $M$ is a positive integer. We also use $v_i$ to denote
its reduction modulo $M$. We denote the collection by
\(\mathsf A=\bigl(r,M,(\mathcal A_i,v_i,f_i)_{i=1}^q\bigr).\)
\end{definition}

We impose arithmetic constraints on these tables through
local tests. Each test reads a bounded number of entries
at prescribed offsets from a common sampling point.

\begin{definition}[Local arithmetic test]
\label[definition]{def:local-arithmetic-test}
A local arithmetic test is specified by $k$ queries
\[
    (i_1,b^{(1)}),\ldots,(i_k,b^{(k)})
\]
and a predicate
\(F:\mathcal A_{i_1}\times\cdots\times\mathcal A_{i_k} \to\{0,1\}\),
where each query $(i_j,b^{(j)})$ consists of a table
index $i_j\in\{1,\ldots,q\}$ and an offset
$b^{(j)}\in\mathbb Z^r$.

Given arithmetic tables as in \cref{def:arithmetic-tables},
the test samples $a\in(\mathbb Z/M\mathbb Z)^r$
uniformly and accepts iff
\[
    F\bigl(
        f_{i_1}(v_{i_1}(a+b^{(1)})),\ldots,
        f_{i_k}(v_{i_k}(a+b^{(k)}))
    \bigr)=1,
\]
where the coordinate shifts are taken modulo $M$.
\end{definition}

Throughout this section, we fix the sampling dimension $r=8$,
the alphabets and coordinate maps $(\mathcal A_i,v_i)_{i=1}^q$,
and a finite collection $\mathcal T$ of local arithmetic tests.
Importantly, the common period $M$ is not fixed in advance
and may be arbitrarily large. The table functions $f_i$ are
also allowed to vary.

\subsection{Algebraic Structure for Arithmetic Tables}
\label{subsec:permutation-models-for-tables}

A strategy for a nonlocal game provides quantum measurements rather
than arithmetic tables. To bridge this gap, we introduce an intermediate
combinatorial object, a \emph{colored permutation model}: a finite set
equipped with permutations and color functions. Our goal is to use the
permutations to represent coordinate translations and the color
functions to represent arithmetic tables.

\paragraph{Connection to arithmetic tables.}
The arithmetic tables of \cref{def:arithmetic-tables} have two
important structural properties.

\begin{itemize}
    \item \textbf{Coordinate translations.}
    For $b\in\mathbb Z^r$, let $T_b(a)=a+b$ denote
    the translation by $b$, modulo $M$.
    These translations satisfy
\(T_b\circ T_{b'}=T_{b+b'}=T_{b'}\circ T_b\)
    for all $b,b'\in\mathbb Z^r$.

    \item \textbf{Coordinate invariance.}
    Each table $f_i$ depends on the sampling root $a$
    only through its coordinate tuple $v_i(a)$.
    In particular,
    \(f_i(v_i(a+b))=f_i(v_i(a))\) for all \(b\in\ker v_i\).
\end{itemize}
To capture these properties in a colored permutation model,
we use group relations to enforce the algebraic structure
of coordinate translations, and color invariance under
specified subgroups to enforce coordinate-map dependence.

We first specify the group $K$ encoding coordinate translations
and its subgroups $K_i$ encoding coordinate invariance. These groups and
their generating sets will be fixed before defining the colored
permutation model and its tests.

\subsubsection{Sampling group}
\label{subsubsec:sampling-group}
\begin{definition}[Sampling group]
\label[definition]{def:sampling-group}
For the sampling dimension $r=8$, define the sampling group
\[
    K :=
    \left\{
    \begin{pmatrix}
        1 & A & Z \\
        0 & S & B \\
        0 & 0 & I_r
    \end{pmatrix}
    \right\},
\]
where
\(S\in\mathrm{SL}_3(\mathbb Z)\), \(A\in\mathbb Z^{1\times 3}\), \(B\in\mathbb Z^{3\times r}\), \(Z\in\mathbb Z^{1\times r}\),
and \(
    \mathrm{SL}_3(\mathbb Z)
    :=\{S\in\mathbb Z^{3\times 3}:\det(S)=1\}.
\)
Here $I_r$ is the $r\times r$ identity matrix. The group operation is matrix multiplication.
\end{definition}
The construction of $K$ is related to that of
the classical Heisenberg group. It is straightforward to verify that $K$ is a group
under matrix multiplication. Moreover, $K$ is finitely
generated.
\begin{fact}[Generators of $K$]
\label[fact]{fact:sampling-generators}
The group $K$ is generated by
\[
    \mathcal S :=
    \left\{
        I_{r+4}+E_{ij}:
        1\leq i\leq 4,\;
        2\leq j\leq r+4,\;
        i\neq j
    \right\},
\]
where $E_{ij}$ denotes the $(r+4)\times(r+4)$ matrix
with a single $1$ at entry $(i,j)$ and zeros elsewhere.
In particular, $|\mathcal S|=4r+9$.
\end{fact}
\begin{fact}[Central subgroup]
\label[fact]{fact:central-subgroup}
The subgroup
\[
    D :=
    \left\{
    \begin{pmatrix}
        1 & 0 & Z\\
        0 & I_3 & 0\\
        0 & 0 & I_r
    \end{pmatrix}
    \;\middle|\;
    Z\in\mathbb Z^{1\times r}
    \right\}
\]
is an abelian central subgroup of $K$ isomorphic to $\mathbb Z^r$.
It is generated by
\(g_j:=I_{r+4}+E_{1,j+4}\), \(j=1,\ldots,r\).
\end{fact}
\begin{remark}
\label[remark]{rem:why-property-T}
For exact group actions, $\mathbb Z^r$ itself suffices
to model coordinate translations.
However, in the soundness analysis, the group relations
are satisfied only approximately.
We therefore embed $\mathbb Z^r$ as a central subgroup
of a larger group $K$ with Kazhdan's property (T),
which provides the expansion and rigidity used in
our rounding argument.
\end{remark}
Under the identification $D\cong\mathbb Z^r$,
multiplication in $D$ corresponds to addition of
coordinate shifts. For each $b=(b_1,\ldots,b_r)\in\mathbb Z^r$,
define the word
\begin{equation}
    \label{eq:coordinate-word}
    w(b):=g_1^{b_1}\cdots g_r^{b_r}.
\end{equation}

\subsubsection{Coordinate stabilizers}
\label{subsubsec:coordinate-stabilizers}
Having encoded coordinate translations, we next
construct subgroups that capture coordinate invariance.

\begin{definition}[Coordinate stabilizer]
\label[definition]{def:coordinate-stabilizer}
For each coordinate map $v_i:\mathbb Z^r\to\mathbb Z^{s_i}$, with $K$ as in \cref{def:sampling-group},
define
\[
    K_i :=
    \left\{
    \begin{pmatrix}
        1 & A & Z\\
        0 & S & B\\
        0 & 0 & I_r
    \end{pmatrix}
    \in K
    \;\middle|\;
    Z,B_{1,:},B_{2,:},B_{3,:}\in\ker v_i
    \right\},
\]
where $B_{j,:}$ denotes the $j$-th row of $B$.
\end{definition}

\begin{remark}
Here the condition $Z\in\ker v_i$ captures coordinate invariance
under central translations. The additional restrictions
on the rows of $B$ ensure that right multiplication by
elements of $K_i$ preserves $v_i(Z)$
in the completeness construction of
\cref{subsubsec:table-completeness}.
\end{remark}
\begin{fact}[Generators of $K_i$]
\label[fact]{fact:coordinate-generators}
Fix a basis $u_1,\ldots,u_{r-s_i}\in\mathbb Z^r$
of $\ker v_i$ over $\mathbb Z$, and let $(u_\ell)_j$
denote the $j$-th coordinate of $u_\ell$.
Then $K_i$ (defined in \cref{def:coordinate-stabilizer}) is a subgroup of $K$ generated by
\[
\begin{aligned}
    \mathcal S_i
    :=\;&
    \left\{
        I_{r+4}+E_{ab}
        \;\middle|\;
        1\leq a\leq 4,\;
        2\leq b\leq 4,\;
        a\neq b
    \right\}
    \cup
    \left\{
        I_{r+4}+\sum_{j=1}^r (u_\ell)_j E_{a,j+4}
        \;\middle|\;
        1\leq a\leq 4,\;
        1\leq\ell\leq r-s_i
    \right\}.
\end{aligned}
\]
Moreover, under the identification $D\cong\mathbb Z^r$ from \cref{fact:central-subgroup},
\(K_i\cap D=\ker v_i.\)
\end{fact}
Since $K_i\cap D=\ker v_i$, testing color invariance
under the coordinate translations in $K_i\cap D$
is equivalent to testing invariance under all translations
in $\ker v_i$. For an exact group action, it suffices
to test color invariance under the generators of $K_i$,
represented by the words in $\mathcal W_i$.

\begin{definition}[Word representatives of coordinate stabilizer generators]
\label[definition]{def:coordinate-generator-words}
Since $\mathcal S$ generates $K$, for each $h\in\mathcal S_i$,
we may choose any word $w_h$ over $\mathcal S\cup\mathcal S^{-1}$
representing $h$ in $K$.

For $h\in\mathcal S_i\cap D$, we make a specific choice.
By \cref{fact:coordinate-generators}, each such $h$ has the form
\[
    h=I_{r+4}+\sum_{j=1}^r(u_\ell)_jE_{1,j+4}
\]
for some $\ell\in\{1,\ldots,r-s_i\}$.
By \cref{fact:central-subgroup,eq:coordinate-word},
$w(u_\ell)$ represents precisely this element $h$ in $K$.
We therefore choose $w_h:=w(u_\ell)$.

Define $\mathcal W_i:=\{w_h\mid h\in\mathcal S_i\}$.
In particular, $w(u_\ell)\in\mathcal W_i$ for every
$\ell\in\{1,\ldots,r-s_i\}$.
\end{definition}

\subsection{Colored Permutation Models}
\label{subsec:colored-permutation-models}

With $K$, its generating set $\mathcal S$, and the coordinate stabilizers
$K_i$ specified in \cref{subsec:permutation-models-for-tables},
we now define the colored permutation model. The alphabets are those
of the arithmetic tables in \cref{def:arithmetic-tables}.

\begin{definition}[Colored Permutation Model]
\label[definition]{def:colored-permutation-model}
A \emph{colored permutation model} is described by a tuple
\(\bigl(X,(\sigma_s)_{s\in\mathcal S}, (c_i)_{i=1}^q\bigr),\)
where
\begin{itemize}[beginpenalty=10000]
    \item $X$ is a finite nonempty set;

    \item $\sigma_s:X\to X$ is a permutation for each
    $s\in\mathcal S$, where $\mathcal S$ is the generating set
    of $K$ given in \cref{fact:sampling-generators};

    \item $c_i:X\to\mathcal A_i$ is a color function
    for each $i\in\{1,\ldots,q\}$.
\end{itemize}

For a word $w=s_1\cdots s_\ell$ over
$\mathcal S\cup\mathcal S^{-1}$, define
\(\sigma_w=\sigma_{s_\ell}\circ\cdots\circ\sigma_{s_1},\)
where $\sigma_{s^{-1}}=\sigma_s^{-1}$ for each formal
inverse symbol $s^{-1}$. For the empty word, $\sigma_w=\mathrm{id}_X$.
\end{definition}

The group $K$, the coordinate stabilizers $K_i$, and the alphabets
are fixed; only $X$, the permutations $\sigma_s$, and the color
functions $c_i$ are part of the model to be constructed.
We consider three types of tests, each sampling a uniformly
random point $x\in X$.

We consider three types of tests, each sampling a uniformly
random point $x\in X$.

\paragraph{Group relation tests.}
The permutations $\sigma_s$ are not assumed to define a right
action of $K$ on $X$. To enforce the group relations approximately,
for a given word $w$ representing $\mathrm{id}_K$,
the test accepts iff
\(\sigma_w(x)=x.\)

\paragraph{Color invariance tests.}
For a given $i\in\{1,\ldots,q\}$ and $w\in\mathcal W_i$
(defined in \cref{def:coordinate-generator-words}),
the test accepts iff
\(c_i(\sigma_w(x))=c_i(x).\)
These tests enforce color invariance under the coordinate
stabilizers $K_i$.

\paragraph{Local color tests.}
We represent the arithmetic query $f_i(v_i(a+b))$
by the color query $c_i(\sigma_{w(b)}(x))$.Given a local arithmetic test $T$ with queries
\((i_1,b^{(1)}),\ldots,(i_k,b^{(k)})\)
and predicate $F$, the corresponding local color test,
denoted by $T^{\mathrm{col}}$, accepts iff
\[
    F\bigl(
        c_{i_1}(\sigma_{w(b^{(1)})}(x)),\ldots,
        c_{i_k}(\sigma_{w(b^{(k)})}(x))
    \bigr)=1.
\]
Both tests return $1$ on acceptance and $0$ on rejection.
For arithmetic tables $\mathsf A$ and a colored permutation
model $\mathsf P$, the random variables $T(\mathsf A)$ and
$T^{\mathrm{col}}(\mathsf P)$ are evaluated using their
respective uniform sampling points.
\subsection{Realization and Recovery of Arithmetic Tables}
\label{subsec:table-realization-recovery}

With the sampling group $K$, the coordinate stabilizers $K_i$,
and the corresponding local color tests defined above,
we now establish the correspondence between arithmetic
tables and colored permutation models.

\begin{theorem}[Realization and recovery of arithmetic tables]
\label[theorem]{thm:table-realization-recovery}
For the fixed alphabets, coordinate maps, and local arithmetic tests
$\mathcal T$, consider the arithmetic tables and colored
permutation models of \cref{def:arithmetic-tables,def:colored-permutation-model},
with the groups and tests specified above.

\begin{enumerate}[label=(\roman*)]
    \item \textbf{Completeness.}
    For any collection of arithmetic tables
\(\mathsf A =\bigl(r,M,(\mathcal A_i,v_i,f_i)_{i=1}^q\bigr),\)
    there exists a colored permutation model
\(\mathsf P =\bigl(X,(\sigma_s)_{s\in\mathcal S}, (c_i)_{i=1}^q\bigr)\)
    satisfying:
    \begin{itemize}
        \item \textbf{Group relations:}
        \begin{equation}
            \label{eq:completeness-group-relations}
            \sigma_w=\mathrm{id}_X
            \qquad\text{for every word }w=\mathrm{id}_K.
        \end{equation}

        \item \textbf{Color invariance:}
        \begin{equation}
            \label{eq:completeness-color-invariance}
            c_i\circ\sigma_w=c_i
            \qquad
            \text{for all }i\in\{1,\ldots,q\},
            \ w\in\mathcal W_i.
        \end{equation}

        \item \textbf{Local tests:}
        \begin{equation}
            \label{eq:completeness-local-tests}
            \Pr[T^{\mathrm{col}}(\mathsf P)=0]
            =
            \Pr[T(\mathsf A)=0]
            \qquad\text{for all }T\in\mathcal T.
        \end{equation}
    \end{itemize}

    \item \textbf{Soundness.}
    Let
\(\mathsf P_n =\bigl(X_n,(\sigma_{s,n})_{s\in\mathcal S}, (c_{i,n})_{i=1}^q\bigr)\)
    be a sequence of colored permutation models. Suppose that,
    as $n\to\infty$, the following hold:
    \begin{itemize}
        \item \textbf{Group relations:}
        For every fixed word $w=\mathrm{id}_K$,
        \begin{equation}
            \label{eq:soundness-group-relations}
            \Pr_{x\sim X_n}
            [\sigma_{w,n}(x)\neq x]
            \longrightarrow 0.
        \end{equation}

        \item \textbf{Color invariance:}
        For every $i\in\{1,\ldots,q\}$ and
        $w\in\mathcal W_i$,
        \begin{equation}
            \label{eq:soundness-color-invariance}
            \Pr_{x\sim X_n}
            [c_{i,n}(\sigma_{w,n}(x))\neq c_{i,n}(x)]
            \longrightarrow 0.
        \end{equation}

        \item \textbf{Local tests:}
        For every $T\in\mathcal T$,
        \begin{equation}
            \label{eq:soundness-local-tests}
            \Pr[T^{\mathrm{col}}(\mathsf P_n)=0]
            \longrightarrow 0.
        \end{equation}
    \end{itemize}

    Then, along a subsequence $(n_j)_{j\geq 1}$,
    there exist arithmetic tables
\(\mathsf A_{n_j} =\bigl(r,M_{n_j}, (\mathcal A_i,v_i,f_{i,n_j})_{i=1}^q\bigr)\)
    such that, for every $T\in\mathcal T$,
    \begin{equation}
        \label{eq:soundness-table-recovery}
        \Pr[T(\mathsf A_{n_j})=0]
        \longrightarrow 0
        \qquad\text{as }j\to\infty.
    \end{equation}
\end{enumerate}
\end{theorem}

\subsection{Completeness of \cref{thm:table-realization-recovery}}
\label{subsubsec:table-completeness}

Given arithmetic tables
\(\mathsf A= \bigl(r,M,(\mathcal A_i,v_i,f_i)_{i=1}^q\bigr)\),
let
\(\rho_M:K\to \mathrm{GL}_{r+4}(\mathbb Z/M\mathbb Z)\),
\(\rho_M(g):=g\bmod M\),
be the group homomorphism obtained by reducing
each matrix entry modulo $M$.
We construct a colored permutation model
\(\mathsf P= \bigl(X,(\sigma_s)_{s\in\mathcal S},(c_i)_{i=1}^q\bigr)\)
as follows:
\begin{itemize}
    \item $X:=\rho_M(K)$.

    \item For each generator $s\in\mathcal S$, where
    $\mathcal S$ is the generating set of $K$ given in
    \cref{fact:sampling-generators}, define
    \(\sigma_s:X\to X\), \(\sigma_s(x):=x\rho_M(s)\).

    \item For each $i\in\{1,\ldots,q\}$, define
    \(c_i(x):=f_i(v_i(Z(x))),\)
    where $Z(x)$ denotes the upper-right $1\times r$
    block of $x$.
\end{itemize}

\paragraph{Group relation tests.}
Since $\rho_M$ is a group homomorphism, for any word
$w$ over $\mathcal S\cup\mathcal S^{-1}$, we have
\(\sigma_w(x)=x\rho_M(w),\)
where $\rho_M(w)$ denotes the reduction modulo $M$
of the group element represented by $w$.
Thus, for every word $w=\mathrm{id}_K$,
\(\sigma_w(x)=x\) for all \(x\in X\).

\paragraph{Color invariance tests.}
For any $h\in K_i$, matrix multiplication gives
\(Z(x\rho_M(h))=Z(x)+Z(h)+A(x)B(h)\pmod M\),
where $A(x)$, $Z(h)$, and $B(h)$ denote the
corresponding blocks of $x$ and $h$.
By \cref{def:coordinate-stabilizer}, $Z(h)$ and every
row of $B(h)$ belong to $\ker v_i$. Hence,
\(v_i(Z(x\rho_M(h)))=v_i(Z(x)).\)
Consequently, for every $w\in\mathcal W_i$,
\(c_i(\sigma_w(x))=f_i(v_i(Z(x\rho_M(w))))
=f_i(v_i(Z(x)))=c_i(x)\).

\paragraph{Local color tests.}
For every offset $b\in\mathbb Z^r$, the word $w(b)$
defined in \cref{eq:coordinate-word} satisfies
\(Z(\sigma_{w(b)}(x))=Z(x)+b\pmod M.\)
Since $\sigma_{w(b)}$ is a permutation of $X$,
the distribution of $Z(x)$ for uniform $x\in X$ is
invariant under every translation in
$(\mathbb Z/M\mathbb Z)^r$ and is therefore uniform.
Taking $a=Z(x)$, every color query agrees exactly
with its corresponding arithmetic query:
\(c_i(\sigma_{w(b)}(x))=f_i(v_i(a+b)).\)
Since all queries share the same sampling root $a=Z(x)$
and both tests use the same predicate $F$, we obtain
\(\Pr[T^{\mathrm{col}}(\mathsf P)=0]
=\Pr[T(\mathsf A)=0]\) for all \(T\in\mathcal T\).
This proves completeness of \cref{thm:table-realization-recovery}.

\subsection{Soundness of \cref{thm:table-realization-recovery}}
\label{subsubsec:table-soundness}

Throughout the soundness proof, all asymptotic notation
is with respect to $n\to\infty$.
Let $(\mathsf P_n)$ be a sequence of colored permutation
models satisfying the soundness hypotheses of
\cref{thm:table-realization-recovery}.

To motivate the recovery argument, we first consider
the case where the group relation and color invariance
conditions hold exactly, and omit the subscript $n$.
Since $D$ is abelian, the permutations
$\sigma_{g_1},\ldots,\sigma_{g_r}$ commute.
As $X$ is finite, there exists a common period $M$ such that
\(\sigma_{g_j}^{M}=\mathrm{id}_X\)
for all $j\in\{1,\ldots,r\}$.
These permutations define an action of
$(\mathbb Z/M\mathbb Z)^r$ on $X$ via
\(a\mapsto\sigma_{w(a)}\).

Since $c_i$ is invariant under $K_i$ and
$K_i\cap D=\ker v_i$, the function
\(a\mapsto c_i(\sigma_{w(a)}(x))\)
depends only on $v_i(a)$.
Here, by surjectivity of $v_i$, its kernel modulo $M$
is the reduction of $\ker v_i$.
Thus, for each root $x\in X$, we can define arithmetic
tables $f_{i,x}$ by
\(f_{i,x}(v_i(a)):=c_i(\sigma_{w(a)}(x))\),
yielding a collection of arithmetic tables $\mathsf A_x$
with common period $M$.
Since $\sigma_{w(a)}$ is a permutation for every $a$,
averaging over the root $x$ preserves the local test
failure probabilities. We can therefore choose a common
root whose arithmetic tables have small total test failure
probability.

In the approximate case, two difficulties arise:
\begin{enumerate}[label=(\roman*)]
\item The permutations corresponding to the central
generators $g_1,\ldots,g_r$ only \emph{approximately commute}.
Since the sampling period may be arbitrarily large,
small commutation errors may accumulate when composing
long coordinate shifts.

\item Color invariance is tested only on the generators
of $K_i$. Small invariance errors may accumulate along
words, so that \emph{long coordinate shifts in $\ker v_i$
may significantly change the color values}.
\end{enumerate}
Since the common period may be arbitrarily large,
neither difficulty can be resolved by accumulating
errors along words. Instead, we exploit property (T)
of $K$ and $K_i$ to obtain uniform error bounds
from approximate relations on fixed generating sets,
without dependence on word length.

We proceed in four steps, using Kun's expander decomposition
theorem and the approximate centralizer results presented
by Alekseev and Thom~\cite{alekseev-thom}.

\paragraph{Step 1: Extraction of an expanding component.}
To meet the hypotheses of the approximate centralizer
results \cite{alekseev-thom},
we obtain an expanding sofic approximation of $K$
while preserving low test failure probabilities
(\cref{prop:expanding-component}).

\paragraph{Step 2: Recovery of a common period and coordinate translations.}
Since $D$ is central in $K$, the permutations $\sigma_{g_j,n}$
are approximate centralizers. We apply the results of \cite{alekseev-thom} to recover a common period $M_n$ and coordinate
translations $U_n$ with uniformly small multiplication errors
(\cref{prop:finite-coordinate-translations}).

\paragraph{Step 3: Recovery of coordinate invariance.}
Using property (T) of the coordinate stabilizers \(K_i\), we recover
uniform color invariance under kernel translations
(\cref{prop:coordinate-invariance}).

\paragraph{Step 4: Recovery of arithmetic tables.}
We round the color functions to arithmetic tables while
preserving low local test failure probabilities
(\cref{subsubsec:arithmetic-table-recovery}).
\subsubsection{Step 1: Reduction to expanding permutation models}

In Step 2, we will apply the results of Alekseev
and Thom~\cite{alekseev-thom} on approximate
centralizers, which require sofic approximations
with uniformly positive edge expansion.
In this step, we reduce to colored permutation
models satisfying these conditions.

\begin{definition}[Permutation graph]
\label[definition]{def:permutation-graph}
Given a colored permutation model
\(
    \mathsf P=\bigl(X,(\sigma_s)_{s\in\mathcal S},
    (c_i)_{i=1}^q\bigr),
\)
its \emph{permutation graph} $G_{\mathsf P}$ is the
labelled directed graph with vertex set $X$ and an edge
\(
    x\xrightarrow{s}\sigma_s(x)
\)
for each $x\in X$ and
$s\in\mathcal S\cup\mathcal S^{-1}\cup\{\id_K\}$,
where $\sigma_{\id_K}=\id_X$.
Edges with different labels are counted separately,
even if they have the same endpoints.
\end{definition}

We will use Kun's expander decomposition theorem
\cite[Theorem~2.5]{alekseev-thom}, which applies to
sofic approximations of groups with property (T).

\begin{lemma}[Property (T) of the sampling groups]
\label[lemma]{lem:sampling-property-T}
The sampling group $K$ and the coordinate stabilizers
$K_i$, $i\in[q]$, defined in
\cref{def:sampling-group,def:coordinate-stabilizer},
have Kazhdan's property (T).
\end{lemma}

The proof is deferred to \cref{app:group-property-T}.

The group relation tests guarantee
\cref{eq:sofic-relations}, but not
\cref{eq:sofic-freeness}.
To obtain a sofic approximation, we add a finite group
coordinate to each sampling point.
This coordinate distinguishes nonidentity group elements,
while the colors remain independent of it.

\begin{lemma}[Enlargement to a sofic approximation]
\label[lemma]{lem:sofic-enlargement}
Let
\(
    \mathsf P_n=\bigl(X_n,(\sigma_{s,n})_{s\in\mathcal S},
    (c_{i,n})_{i=1}^q\bigr)
\)
be a sequence of colored permutation models satisfying
\cref{eq:sofic-relations} with respect to $K$.
Then there exist enlarged colored permutation models
\(
    \widehat{\mathsf P}_n
    =\bigl(\widehat X_n,(\widehat\sigma_{s,n})_{s\in\mathcal S},
    (\widehat c_{i,n})_{i=1}^q\bigr)
\)
such that:
\begin{enumerate}[label=(\roman*)]
    \item Their underlying permutation models form a
    sofic approximation of $K$.

    \item For each $n$, every group relation test,
    color invariance test, and local color test has the
    same failure probability on $\widehat{\mathsf P}_n$
    as on $\mathsf P_n$.
\end{enumerate}
\end{lemma}
\begin{proof}
Let $L_n\to\infty$ be a sequence of positive integers
and let $Q_n:=\rho_{L_n}(K)$ be the finite image of $K$
modulo $L_n$.
Define
\[
\begin{aligned}
    \widehat X_n&:=X_n\times Q_n,\qquad
    \widehat\sigma_{s,n}(x,h)
    :=\bigl(\sigma_{s,n}(x),h\rho_{L_n}(s)\bigr),\qquad
    \widehat c_{i,n}(x,h):=c_{i,n}(x),
\end{aligned}
\]
where $x\in X_n$, $h\in Q_n$, and $s\in\mathcal S$.
Since $\rho_{L_n}$ is a group homomorphism, for every
word $w$ we have
\(
    \widehat\sigma_{w,n}(x,h)
    =\bigl(\sigma_{w,n}(x),h\rho_{L_n}(w)\bigr).
\) 
If $w=\id_K$, then $\rho_{L_n}(w)=\id_{Q_n}$, so
\[
    \widehat\sigma_{w,n}(x,h)=(x,h)
    \iff \sigma_{w,n}(x)=x.
\]
Moreover, for every color index $i$ and word $w$,
\[
    \widehat c_{i,n}(\widehat\sigma_{w,n}(x,h))
    =c_{i,n}(\sigma_{w,n}(x)).
\]
Since uniform sampling from $\widehat X_n$ induces
uniform sampling from $X_n$, all three types of tests
have exactly the same failure probabilities as before.
In particular, \cref{eq:sofic-relations} is preserved.

For any fixed word $w\neq\id_K$, since $L_n\to\infty$,
we have $\rho_{L_n}(w)\neq\id_{Q_n}$ for all
sufficiently large $n$. Hence,
$\widehat\sigma_{w,n}(x,h)\neq(x,h)$ for every
$(x,h)\in\widehat X_n$.
Thus, \cref{eq:sofic-freeness} also holds, and the
enlarged permutation models form a sofic approximation
of $K$.
\end{proof}

We now apply expander decomposition to the enlarged
models and select a single expanding component while
preserving the soundness hypotheses.

\begin{proposition}[Reduction to expanding permutation models]
\label[proposition]{prop:expanding-component}
Let $(\mathsf P_n)_{n\geq1}$ be a sequence of colored
permutation models satisfying the soundness hypotheses
of \cref{thm:table-realization-recovery}.
Then there exists a sequence of colored permutation
models $(\widetilde{\mathsf P}_n)_{n\geq1}$ such that:
\begin{enumerate}[label=(\roman*)]
    \item $(\widetilde{\mathsf P}_n)_{n\geq1}$ satisfies
    the same soundness hypotheses.

    \item Its underlying permutation models form a
    sofic approximation of $K$.

    \item There exists a constant $h_0>0$ such that
    $h(G_{\widetilde{\mathsf P}_n})\geq h_0$ for all $n$,
    where $h$ is defined in \cref{def:edge-expansion}.
\end{enumerate}
\end{proposition}
\begin{proof}
Let $(\widehat{\mathsf P}_n)_{n\geq1}$ be the enlarged
models given by \cref{lem:sofic-enlargement}.

\paragraph{Expander decomposition.}
Since $K$ has property (T) by
\cref{lem:sampling-property-T}, we can apply Kun's
expander decomposition theorem
\cite[Theorem~2.5]{alekseev-thom} to their underlying
permutation models.
Keeping the color functions unchanged, we obtain models
\[
    \mathsf P_n^\sharp
    :=\bigl(\widehat X_n,
    (\sigma_{s,n}^{\sharp})_{s\in\mathcal S},
    (\widehat c_{i,n})_{i=1}^q\bigr)
\]
such that the maximum fraction of points
on which a generator permutation is modified
\begin{equation}
    \label{eq:expander-small-modification}
    \delta_n:=
    \max_{s\in\mathcal S}
    d_H(\sigma_{s,n}^{\sharp},\widehat\sigma_{s,n})
    =o(1).
\end{equation}
Moreover, there exist a constant $h_0>0$ and a
collection $\mathcal C_n$ of vertex sets of connected
components of $G_{\mathsf P_n^\sharp}$ such that
\begin{equation}
    \label{eq:expander-coverage}
    \Pr_{x\sim\widehat X_n}
    \left[x\in\bigcup_{C\in\mathcal C_n}C\right]
    =1-o(1),
\end{equation}
and
\begin{equation}
    \label{eq:expander-uniform-expansion}
    h(G_{\mathsf P_n^\sharp}[C])\geq h_0
    \qquad\text{for all } C\in\mathcal C_n,
\end{equation}
where $G_{\mathsf P_n^\sharp}[C]$ is the subgraph
induced by $C$.

\paragraph{Preservation of the tests and sofic approximation.}
By \cref{fact:hamming-bi-invariance}, the bound in
\cref{eq:expander-small-modification} also holds
for inverse generators.
Repeatedly applying the composition bound in
\cref{fact:hamming-bi-invariance}, for every fixed word
$w=s_1\cdots s_\ell$ over
$\mathcal S\cup\mathcal S^{-1}$ we obtain
\begin{equation}
    \label{eq:expander-word-modification}
    d_H(\sigma_{w,n}^{\sharp},\widehat\sigma_{w,n})
    \leq \ell\delta_n=o(1).
\end{equation}
Since the color functions are unchanged and each
fixed test involves only finitely many words,
\cref{eq:expander-word-modification} implies that
its failure probability changes by at most $o(1)$.
Thus, $(\mathsf P_n^\sharp)_{n\geq1}$ still satisfies
the soundness hypotheses of
\cref{thm:table-realization-recovery}.
The same estimate gives, for every fixed word $w$,
\[
    \lim_{n\to\infty}
    \Pr_{x\sim\widehat X_n}
    [\sigma_{w,n}^{\sharp}(x)=x]
    =
    \begin{cases}
        1, & w=\id_K,\\
        0, & w\neq\id_K.
    \end{cases}
\]
Hence, the modified permutation models still form a
sofic approximation of $K$.

\paragraph{Selection of an expanding component.}
For each $C\in\mathcal C_n$, define the restricted
colored permutation model
\[
    \mathsf P_{n,C}
    :=\bigl(C,(\sigma_{s,n}^{\sharp}|_C)_{s\in\mathcal S},
    (\widehat c_{i,n}|_C)_{i=1}^q\bigr).
\]
Since $C$ is a connected component, each
$\sigma_{s,n}^{\sharp}|_C$ is a permutation of $C$.

We next show that there exists a component
on which every fixed test and both sofic approximation
conditions have error $o(1)$.
For each word $w$ over $\mathcal S\cup\mathcal S^{-1}$,
define a check that samples $x$ uniformly and accepts
if and only if
\(
    \sigma_w(x)=x\Longleftrightarrow w=\id_K.
\)
Together with the color invariance tests and local
color tests, these form a countable collection of checks,
enumerated as $\{B_j:j\geq1\}$.
Define the weighted error of any colored permutation
model $\mathsf Q$ by
\[
    E(\mathsf Q)
    :=\sum_{j=1}^{\infty}2^{-j}\Pr[B_j(\mathsf Q)=0].
\]
By the preceding argument,
$\Pr[B_j(\mathsf P_n^\sharp)=0]=o(1)$
for every fixed $j$.
Since each summand is bounded by $2^{-j}$,
the dominated convergence theorem gives
$E(\mathsf P_n^\sharp)=o(1)$.

Since each $C\in\mathcal C_n$ is invariant under all
generator permutations, for every $j$ we have
\begin{equation}
    \label{eq:component-conditional-error}
    \Pr[B_j(\mathsf P_{n,C})=0]
    =\Pr[B_j(\mathsf P_n^\sharp)=0\mid x\in C].
\end{equation}
Multiplying \cref{eq:component-conditional-error}
by $|C|$ and summing over the disjoint components gives
\begin{equation}
    \label{eq:component-check-error}
    \sum_{C\in\mathcal C_n}|C|
    \Pr[B_j(\mathsf P_{n,C})=0]
    \leq |\widehat X_n|\Pr[B_j(\mathsf P_n^\sharp)=0].
\end{equation}
Multiplying \cref{eq:component-check-error} by $2^{-j}$
and summing over $j$ yields
\begin{equation}
    \label{eq:component-weighted-error}
    \sum_{C\in\mathcal C_n}|C|E(\mathsf P_{n,C})
    \leq |\widehat X_n|E(\mathsf P_n^\sharp).
\end{equation}
By \cref{eq:expander-coverage}, the size-weighted
average error over these components satisfies
\[
    \frac{\sum_{C\in\mathcal C_n}|C|E(\mathsf P_{n,C})}
    {\sum_{C\in\mathcal C_n}|C|}
    \leq (1+o(1))E(\mathsf P_n^\sharp)=o(1).
\]
Hence, for all sufficiently large $n$, we may choose
$C_n^\star\in\mathcal C_n$ such that
$E(\mathsf P_{n,C_n^\star})=o(1)$.

Define $\widetilde{\mathsf P}_n:=\mathsf P_{n,C_n^\star}$.
For every fixed $j$,
\[
    \Pr[B_j(\widetilde{\mathsf P}_n)=0]
    \leq 2^j E(\widetilde{\mathsf P}_n)=o(1).
\]
Thus, the selected models satisfy the soundness
hypotheses of \cref{thm:table-realization-recovery}
and their underlying permutation models form a sofic
approximation of $K$.
Finally, \cref{eq:expander-uniform-expansion} gives
$h(G_{\widetilde{\mathsf P}_n})\geq h_0$.
The finitely many initial models can be chosen to be
any one of the selected expanding models.
\end{proof}
\subsubsection{Step 2: Recovery of a common period and coordinate translations}
\label{subsubsec:coordinate-recovery}

By \cref{prop:expanding-component}, we may assume
without loss of generality that the underlying
permutation models form a sofic approximation of $K$
and satisfy $h(G_{\mathsf P_n})\geq h_0$
for some constant $h_0>0$.

Our goal is to recover a common period $M_n$ and
coordinate translations indexed by
$(\mathbb Z/M_n\mathbb Z)^r$,
with uniformly $o(1)$ multiplication errors.
Since $D$ is a central subgroup of $K$,
each $\sigma_{g_j,n}$ approximately commutes with
all generator permutations $\sigma_{s,n}$ by
\cref{eq:sofic-relations}.
This motivates the following definition.

\begin{definition}[Approximate centralizers]
\label[definition]{def:approximate-centralizer}
Given a sequence of colored permutation models
\(
    \mathsf P_n
    =
    \bigl(X_n,(\sigma_{s,n})_{s\in\mathcal S},
    (c_{i,n})_{i=1}^q\bigr),
\)
the \emph{commutation defect} of a permutation
$u:X_n\to X_n$ is defined as
\begin{equation}
    \label{eq:commutation-defect}
    \Delta_n(u):=
    \sum_{s\in\mathcal S}
    \Pr_{x\sim X_n}
    [u(\sigma_{s,n}(x))\neq\sigma_{s,n}(u(x))].
\end{equation}

A sequence of permutations $(u_n)_{n\geq 1}$,
with $u_n:X_n\to X_n$, is called a sequence of
\emph{approximate centralizers} of
$(\mathsf P_n)_{n\geq 1}$ if
\begin{equation}
    \label{eq:approximate-centralizer}
    \Delta_n(u_n)=o(1).
\end{equation}
\end{definition}

The set of permutations with commutation defect at most
a given threshold need not form a group under composition since the error may accumulate.
However, under the conditions established in
\cref{prop:expanding-component},
Alekseev and Thom~\cite{alekseev-thom} show that
a finite group structure can be recovered by grouping
nearby approximate centralizers into classes and defining
multiplication on these classes.
\begin{lemma}[Finite groups of approximate centralizers]
\label[lemma]{lem:finite-centralizer-group}
Let $K$ be a group with property (T).
Let $(\mathsf P_n)_{n\geq 1}$ be a sequence of colored
permutation models whose underlying permutation models
form a sofic approximation of $K$ with uniformly
positive edge expansion, i.e.,
\(\inf_{n\geq 1}h(G_{\mathsf P_n})>0.\)

Then there exist finite groups $H_n$ and maps
\(\theta_n:H_n\to\Sym(X_n)\), \(\theta_n(\id_{H_n})=\id_{X_n}\),
satisfying the following properties.

\begin{enumerate}[label=(\roman*)]
    \item \emph{Uniform approximate multiplication.}
    \begin{equation}
        \label{eq:centralizer-multiplication}
        \max_{a,b\in H_n}
        d_n(\theta_n(ab),
        \theta_n(a)\circ\theta_n(b))
        =o(1).
    \end{equation}

    \item \emph{Uniform approximate centrality.}
    \begin{equation}
        \label{eq:centralizer-commutation}
        \max_{a\in H_n}\Delta_n(\theta_n(a))
        =o(1).
    \end{equation}

    \item \emph{Separation.}
    \begin{equation}
        \label{eq:centralizer-separation}
        \min_{\substack{a,b\in H_n\\a\neq b}}
        d_n(\theta_n(a),\theta_n(b))
        \geq 1-o(1).
    \end{equation}

    \item \emph{Capture of approximate centralizers.}
    For every sequence of permutations
    $u_n\in\Sym(X_n)$ satisfying $\Delta_n(u_n)=o(1)$,
    \begin{equation}
        \label{eq:centralizer-capture}
        \min_{a\in H_n}d_n(u_n,\theta_n(a))
        =o(1).
    \end{equation}
\end{enumerate}
\end{lemma}

The proof is deferred to \cref{app:finite-centralizer-group}.

Intuitively, each element of $H_n$ represents a class
of approximate centralizers that are close to each other
in Hamming distance, and $\theta_n$ selects a representative
permutation from each class.
In particular, each central generator permutation
$\sigma_{g_j,n}$ can be approximated by $\theta_n(h_{j,n})$
for some $h_{j,n}\in H_n$.

The key observation is that $h_{1,n},\ldots,h_{r,n}$
commute exactly in $H_n$ and hence generate a finite
abelian group, from which we obtain a common period $M_n$.
Mapping its elements back to permutations of $X_n$
via $\theta_n$, we obtain the coordinate translations
$U_n(a)$ for $a\in(\mathbb Z/M_n\mathbb Z)^r$.
The following proposition summarizes their properties.

\begin{proposition}[Recovery of a common period and coordinate translations]
\label[proposition]{prop:finite-coordinate-translations}
Let $(\mathsf P_n)_{n\geq1}$ be a sequence of colored
permutation models satisfying the conclusions of
\cref{prop:expanding-component}.
Then there exist positive integers $M_n$ and maps
\(U_n:(\mathbb Z/M_n\mathbb Z)^r\to\Sym(X_n)\)
with $U_n(0)=\id_{X_n}$, satisfying the following properties.

\begin{enumerate}
    \item \emph{Uniform approximate multiplication.}
    \begin{equation}
        \label{eq:translation-multiplication}
        \max_{a,b\in(\mathbb Z/M_n\mathbb Z)^r}
        d_H\bigl(U_n(a+b),U_n(b)\circ U_n(a)\bigr)
        =o(1).
    \end{equation}

    \item \emph{Uniform approximate centrality.}
    \begin{equation}
        \label{eq:translation-centrality}
        \max_{a\in(\mathbb Z/M_n\mathbb Z)^r}
        \Delta_n(U_n(a))=o(1).
    \end{equation}

    \item \emph{Compatibility with fixed offsets.}
    For every fixed $b\in\mathbb Z^r$, with $w(b)$ defined
    in \cref{eq:coordinate-word},
    \begin{equation}
        \label{eq:translation-compatibility}
        d_H\bigl(U_n(b\bmod M_n),\sigma_{w(b),n}\bigr)
        =o(1).
    \end{equation}
\end{enumerate}
\end{proposition}
\begin{proof}
By \cref{prop:expanding-component,lem:sampling-property-T},
we can apply \cref{lem:finite-centralizer-group} to obtain
finite groups $H_n$ and maps $\theta_n:H_n\to\Sym(X_n)$.

\paragraph{Recovery of commuting generators.}
By centrality of $g_j$ (\cref{fact:central-subgroup}) and
\cref{eq:sofic-relations}, $\sigma_{g_j,n}$ approximately
commutes with every $\sigma_{s,n}$, $s\in\mathcal S$.
Since $\mathcal S$ is fixed and finite, the definition of
$\Delta_n$ gives $\Delta_n(\sigma_{g_j,n})=o(1)$ for $j\in[r]$.
By the capture property (\cref{eq:centralizer-capture}),
there exist $h_{1,n},\ldots,h_{r,n}\in H_n$ such that
\begin{equation}
    \label{eq:central-generator-recovery}
    d_H\bigl(\theta_n(h_{j,n}),\sigma_{g_j,n}\bigr)
    =o(1),
    \qquad j\in[r].
\end{equation}
Since $g_j\in\mathcal S$, we have
\begin{equation}
    \label{eq:central-generator-commutation}
    d_H\bigl(
        \sigma_{g_i,n}\circ\sigma_{g_j,n},
        \sigma_{g_j,n}\circ\sigma_{g_i,n}
    \bigr)
    \leq \Delta_n(\sigma_{g_i,n})=o(1).
\end{equation}
For brevity, write $u\approx v$ if $d_H(u,v)=o(1)$.
Then, for every $i,j\in[r]$,
\begin{equation}
    \label{eq:recovered-generator-commutation}
    \begin{aligned}
        \theta_n(h_{i,n}h_{j,n})
        &\approx \theta_n(h_{i,n})\circ\theta_n(h_{j,n})
        \approx \sigma_{g_i,n}\circ\sigma_{g_j,n}\\
        &\approx \sigma_{g_j,n}\circ\sigma_{g_i,n}
        \approx \theta_n(h_{j,n})\circ\theta_n(h_{i,n})
        \approx \theta_n(h_{j,n}h_{i,n}).
    \end{aligned}
\end{equation}
Here, the first and last approximations follow from
\cref{eq:centralizer-multiplication}, the second and fourth
from \cref{eq:central-generator-recovery,fact:hamming-bi-invariance},
and the third from the preceding commutation estimate.
Since $\theta_n(h_{i,n}h_{j,n})\approx\theta_n(h_{j,n}h_{i,n})$,
the separation property (\cref{eq:centralizer-separation})
implies that $h_{i,n}h_{j,n}=h_{j,n}h_{i,n}$
for all $i,j\in[r]$ and all sufficiently large $n$.
Thus, these elements generate a finite abelian group
\(A_n:=\langle h_{1,n},\ldots,h_{r,n}\rangle\leq H_n.\)

\paragraph{Recovery of a common period and coordinate translations.}
Let $M_n$ be the least common multiple of the orders
of $h_{1,n},\ldots,h_{r,n}$.
Define $\rho_n:(\mathbb Z/M_n\mathbb Z)^r\to A_n$ by
$\rho_n(a):=h_{1,n}^{a_1}\cdots h_{r,n}^{a_r}$
for $a=(a_1,\ldots,a_r)$.
Since these elements commute and their orders divide
$M_n$, this is a well-defined group homomorphism onto $A_n$.
Define the coordinate translations by
\begin{equation}
    \label{eq:recovered-coordinate-translation}
    U_n(a):=\theta_n(\rho_n(a)),
    \qquad a\in(\mathbb Z/M_n\mathbb Z)^r.
\end{equation}
By construction, $U_n(0)=\id_{X_n}$.

\paragraph{Uniform multiplication and centrality.}
Since $\rho_n$ is a homomorphism and $A_n$ is abelian,
\(
    U_n(a+b)=\theta_n(\rho_n(b)\rho_n(a))
    \approx U_n(b)\circ U_n(a).
\)
This approximation is uniform in $a,b$ by
\cref{eq:centralizer-multiplication},
establishing \cref{eq:translation-multiplication}.
Since $U_n(a)\in\theta_n(H_n)$, the uniform approximate
centrality property (\cref{eq:centralizer-commutation}) gives
\[
    \max_{a\in(\mathbb Z/M_n\mathbb Z)^r}
    \Delta_n(U_n(a))
    \leq \max_{h\in H_n}\Delta_n(\theta_n(h))
    =o(1),
\]
establishing \cref{eq:translation-centrality}.

\paragraph{Compatibility with fixed offsets.}
To handle negative coordinates, first note that
\cref{eq:centralizer-multiplication} gives
\(
    \theta_n(h_{j,n}^{-1})\circ\theta_n(h_{j,n})
    \approx\theta_n(\id_{H_n})=\id_{X_n}.
\)
By Hamming bi-invariance and
\cref{eq:central-generator-recovery}, we obtain
\(
    \theta_n(h_{j,n}^{-1})
    \approx\theta_n(h_{j,n})^{-1}
    \approx\sigma_{g_j,n}^{-1}.
\)
Fix $b=(b_1,\ldots,b_r)\in\mathbb Z^r$.
Since $\sum_{j=1}^r|b_j|$ is independent of $n$,
repeated applications of
\cref{eq:centralizer-multiplication,eq:central-generator-recovery}
and the preceding inverse estimate incur total error $o(1)$.
Using the commutativity of $A_n$, we obtain
\[
\begin{aligned}
    U_n(b\bmod M_n)=\theta_n(h_{r,n}^{b_r}\cdots h_{1,n}^{b_1})\approx\sigma_{g_r,n}^{b_r}\circ\cdots
        \circ\sigma_{g_1,n}^{b_1}
    =\sigma_{w(b),n},
\end{aligned}
\]
where the last equality follows from \cref{eq:coordinate-word},
establishing \cref{eq:translation-compatibility}.

For the finitely many indices where the recovered
generators may not commute, take $M_n=1$ and
$U_n(0)=\id_{X_n}$.
\end{proof}

\subsubsection{Step 3: Recovery of coordinate invariance.}

By \cref{prop:finite-coordinate-translations}, we have
recovered a common period $M_n$ and an approximate
coordinate action $U_n$ on $X_n$.
Our next goal is to recover coordinate invariance: for each
coordinate map $v_i$, the color $c_{i,n}$ should be approximately
invariant under every coordinate translation in the
kernel of $v_i$ modulo $M_n$.

Recall that $K_i\cap D=\ker v_i$ (\cref{fact:coordinate-generators}).
Thus, for an exact group action, color invariance under
the generators of $K_i$ implies color invariance under
all coordinate translations in $\ker v_i$. In the approximate case, however, the color invariance
tests only guarantee that the endpoints of the edges
corresponding to the generators of $K_i$ have the same
color with probability $1-o(1)$.
To avoid the accumulation of errors under composition,
we use the expanding components of the permutation
model restricted to $K_i$. Expansion allows us
to approximate $c_{i,n}$ by a function that is constant on
each component, with error $o(1)$ over $X_n$.
It therefore suffices to show that coordinate translations
in the kernel of $v_i$ modulo $M_n$ map all but an $o(1)$
fraction of points to their original components.

We first apply expander decomposition to the permutation
model restricted to each coordinate stabilizer $K_i$.
By modifying only a small fraction of the generator edges,
we obtain a partition of $X_n$ into expanding components.
Unlike Step 1, we retain all components.

\begin{lemma}[Expander decomposition for coordinate stabilizers]
\label[lemma]{lem:coordinate-expander-decomposition}
Let $(\mathsf P_n)_{n\geq 1}$ be a sequence of colored
permutation models satisfying the conclusions of
\cref{prop:expanding-component}.
For each coordinate stabilizer $K_i$, there exist modified
permutations
\(\tau_{i,w,n}\in\Sym(X_n)\), \(w\in\mathcal W_i\),
satisfying
\begin{equation}
    \label{eq:coordinate-generator-modification}
    \max_{w\in\mathcal W_i}
    d_n(\tau_{i,w,n},\sigma_{w,n})=o(1).
\end{equation}
Let $G_{i,n}$ be the permutation graph generated by
these modified permutations and their inverses.
Then every connected component of $G_{i,n}$ is either
a singleton or has edge expansion at least a common constant $h_i>0$.
\end{lemma}
\begin{proof}
Since $K_i$ is a subgroup of $K$, the permutations
$(\sigma_{w,n})_{w\in\mathcal W_i}$ form a sofic
approximation of $K_i$ with respect to its fixed
generators.
Moreover, $K_i$ has property (T) by
\cref{lem:sampling-property-T}.
Applying Kun's expander decomposition theorem
\cite[Theorem~2.5]{alekseev-thom}
gives the modified permutations satisfying
\cref{eq:coordinate-generator-modification}.

The resulting connected components are either
expanders with a common positive expansion bound
or singleton components.
\end{proof}

The following lemma shows how expansion allows us
to approximate a function by one that is constant on
each connected component.
The following lemma formalizes this observation.
\begin{lemma}[Rounding on expanding components]
\label[lemma]{lem:component-rounding}
Let $X$ be a finite nonempty set, and let $G$ be the
permutation graph generated by permutations
$\tau_1,\ldots,\tau_m\in\Sym(X)$ and their inverses.
Suppose that every non-singleton connected component
of $G$ has edge expansion at least $h_0>0$.

Let $\mathcal C$ be the set of connected components
of $G$, and let $P:X\to\mathcal C$ map each point
to its component.
For any function $f:X\to\mathcal A$ with a finite
alphabet $\mathcal A$, there exists a function
$\bar f:\mathcal C\to\mathcal A$ such that
\begin{equation}
    \label{eq:component-rounding}
    \Pr_{x\sim X}[f(x)\neq\bar f(P(x))]
    \leq
    \frac{2}{h_0}\sum_{j=1}^m
    \Pr_{x\sim X}[f(\tau_j(x))\neq f(x)].
\end{equation}
\end{lemma}

\begin{proof}
For each connected component $C\in\mathcal C$, let
$\bar f(C)$ be a most frequent value of $f$ on $C$.
For each $\alpha\in\mathcal A$, define
\(Y_{C,\alpha}:=\{x\in C:f(x)=\alpha\}.\)
For every $\alpha\neq\bar f(C)$, we have
$|Y_{C,\alpha}|\leq |C|/2$.
By the expansion property,
\begin{equation}
    \label{eq:color-class-expansion}
    h_0|Y_{C,\alpha}|
    \leq |\partial Y_{C,\alpha}|.
\end{equation}
Since every edge leaving $Y_{C,\alpha}$ connects
two points with different values of $f$, summing
\cref{eq:color-class-expansion} over all non-majority
color classes gives
\[
\begin{aligned}
    h_0|\{x\in X:f(x)\neq\bar f(P(x))\}|
    &=h_0\sum_{C\in\mathcal C}
    \sum_{\alpha\neq\bar f(C)}|Y_{C,\alpha}|
    \\
    &\leq\sum_{C\in\mathcal C}
    \sum_{\alpha\neq\bar f(C)}|\partial Y_{C,\alpha}|
    \leq 2\sum_{j=1}^m
    |\{x\in X:f(\tau_j(x))\neq f(x)\}|,
\end{aligned}
\]
where the factor $2$ accounts for the inverse
generator edges.
Dividing both sides by $h_0|X|$ gives
\cref{eq:component-rounding}.
\end{proof}

Recall that we have partitioned $X_n$ into expanding
components. For the coordinate translations $U_n(a)$
given by \cref{prop:finite-coordinate-translations},
we distinguish two properties with respect to this
partition:
\begin{itemize}
    \item \emph{Preserving the partition:}
    $U_n(a)$ maps points in each component into a single
    component, possibly different from the original one.

    \item \emph{Fixing each component:}
    $U_n(a)$ maps every point into its original component.
\end{itemize}

The following lemma uses approximate preservation of
the partition to extend approximate component invariance
from the generators of a subgroup to the entire subgroup.

\begin{lemma}[Extension of partition invariance]
\label[lemma]{lem:uniform-partition-preservation}
Let $B_n$ be a sequence of finite abelian groups,
and let $X_n$ be finite nonempty sets.
Let $\mathcal C_n$ be a partition of $X_n$, and let
$P_n:X_n\to\mathcal C_n$ map each point to its part.

Consider maps
\(U_n:B_n\to\Sym(X_n)\)
with $U_n(0)=\id_{X_n}$, and elements
$b_{1,n},\ldots,b_{k,n}\in B_n$, where $k$ is fixed.
Suppose that the following properties hold.

\begin{enumerate}
    \item \emph{Uniform Approximate multiplication.}
    \begin{equation}
        \label{eq:partition-action-multiplication}
        \max_{a,b\in B_n}
        d_n\bigl(U_n(a+b),U_n(b)\circ U_n(a)\bigr)
        =o(1).
    \end{equation}
\item \emph{Uniform approximate preservation of the partition.}
The permutations $U_n(a)$ approximately induce maps
$F_{n,a}:\mathcal C_n\to\mathcal C_n$, $a\in B_n$,
on the partition, in the sense that
\begin{equation}
    \label{eq:partition-preservation}
    \max_{a\in B_n}
    \Pr_{x\sim X_n}
    [P_n(U_n(a)(x))\neq F_{n,a}(P_n(x))]
    =o(1).
\end{equation}

    \item \emph{Approximate fixing of parts by generators.}
    \begin{equation}
        \label{eq:partition-generator-invariance}
        \max_{j\in[k]}
        \Pr_{x\sim X_n}
        [P_n(U_n(b_{j,n})(x))\neq P_n(x)]
        =o(1).
    \end{equation}
\end{enumerate}

Then \cref{eq:partition-generator-invariance} extends
to the group generated by
$b_{1,n},\ldots,b_{k,n}$:
\begin{equation}
    \label{eq:partition-subgroup-invariance}
    \max_{b\in\langle b_{1,n},\ldots,b_{k,n}\rangle}
    \Pr_{x\sim X_n}
    [P_n(U_n(b)(x))\neq P_n(x)]
    =o(1).
\end{equation}
\end{lemma}

The proof is deferred to
\cref{app:uniform-partition-preservation}.

We now combine \cref{lem:coordinate-expander-decomposition,lem:component-rounding,lem:uniform-partition-preservation}
to recover coordinate invariance.

\begin{proposition}[Recovery of coordinate invariance]
\label[proposition]{prop:coordinate-invariance}
Let $(\mathsf P_n)_{n\geq1}$ be a sequence of colored
permutation models satisfying the conclusions of
\cref{prop:expanding-component}.
Let $M_n$ and $U_n$ be given by
\cref{prop:finite-coordinate-translations}.
Then, for every $i\in[q]$,
\begin{equation}
    \label{eq:uniform-coordinate-invariance}
    \max_{\substack{b\in(\mathbb Z/M_n\mathbb Z)^r\\
                    v_i(b)=0}}
    \Pr_{x\sim X_n}
    [c_{i,n}(U_n(b)(x))\neq c_{i,n}(x)]
    =o(1).
\end{equation}
\end{proposition}

\begin{proof}
Fix $i\in[q]$.
Let $(\tau_{i,w,n})_{w\in\mathcal W_i}$ and $G_{i,n}$
be given by \cref{lem:coordinate-expander-decomposition}.
Let $\mathcal C_{i,n}$ be the set of connected components
of $G_{i,n}$, and let $P_{i,n}:X_n\to\mathcal C_{i,n}$
map each point to its component.

\paragraph{Color rounding.}
Since the color invariance tests have error $o(1)$
(\cref{eq:soundness-color-invariance}) and the generator
modifications affect only an $o(1)$ fraction of points
(\cref{eq:coordinate-generator-modification}), we have
\(
    \Pr_{x\sim X_n}
    [c_{i,n}(\tau_{i,w,n}(x))\neq c_{i,n}(x)]=o(1)
\)
for every $w\in\mathcal W_i$.
Applying \cref{lem:component-rounding} to $c_{i,n}$,
we obtain a function
$\bar c_{i,n}:\mathcal C_{i,n}\to\mathcal A_i$
such that
\begin{equation}
    \label{eq:coordinate-color-rounding}
    \Pr_{x\sim X_n}
    [c_{i,n}(x)\neq\bar c_{i,n}(P_{i,n}(x))]
    =o(1).
\end{equation}
It remains to show that translations in the kernel
of $v_i$ modulo $M_n$ approximately fix the components.

\paragraph{Preservation of the partition.}
The translations $U_n(a)$ approximately commute with
all generator permutations, uniformly in $a$
(\cref{eq:translation-centrality}).
Since each $w\in\mathcal W_i$ has fixed length, we have
\(
    d_H(U_n(a)\circ\sigma_{w,n},
    \sigma_{w,n}\circ U_n(a))=o(1)
\)
uniformly in $a$.
By the $o(1)$ modification bound
(\cref{eq:coordinate-generator-modification}) and
Hamming bi-invariance, we obtain
\begin{equation}
    \label{eq:coordinate-translation-commutation}
    \max_{a\in(\mathbb Z/M_n\mathbb Z)^r}
    d_H\bigl(U_n(a)\circ\tau_{i,w,n},
    \tau_{i,w,n}\circ U_n(a)\bigr)
    =o(1).
\end{equation}
By construction, $P_{i,n}\circ\tau_{i,w,n}=P_{i,n}$.
Thus, for every $a\in(\mathbb Z/M_n\mathbb Z)^r$,
\[
\begin{aligned}
    \Pr_{x\sim X_n}\big[
        P_{i,n}(U_n(a)(\tau_{i,w,n}(x)))
        \neq P_{i,n}(U_n(a)(x))
    \big]\leq
    d_H\bigl(U_n(a)\circ\tau_{i,w,n},
    \tau_{i,w,n}\circ U_n(a)\bigr)=o(1).
\end{aligned}
\]

The function $P_{i,n}\circ U_n(a)$ records the component
reached under $U_n(a)$.
Applying \cref{lem:component-rounding} to this function,
with fixed expansion bound $h_i>0$ and fixed generator
set $\mathcal W_i$, we obtain maps
$F_{i,n,a}:\mathcal C_{i,n}\to\mathcal C_{i,n}$ such that
\begin{equation}
    \label{eq:coordinate-partition-preservation}
    \max_{a\in(\mathbb Z/M_n\mathbb Z)^r}
    \Pr_{x\sim X_n}
    [P_{i,n}(U_n(a)(x))\neq F_{i,n,a}(P_{i,n}(x))]
    =o(1).
\end{equation}

\paragraph{Fixing components under kernel translations.}
By surjectivity of $v_i$, the reductions modulo $M_n$
of the basis $u_1,\ldots,u_{r-s_i}$ of $\ker v_i$
(from \cref{fact:coordinate-generators}) generate the kernel
of $v_i$ modulo $M_n$.

If $r=s_i$, the modular kernel is trivial, and
\cref{eq:kernel-component-invariance} below follows
from $U_n(0)=\id_{X_n}$.
Henceforth, assume $r>s_i$.
Since every modified generator $\tau_{i,w,n}$ fixes
each component, the modification bound
(\cref{eq:coordinate-generator-modification}) gives,
for each $w\in\mathcal W_i$,
\begin{equation}
    \label{eq:coordinate-generator-component-invariance}
    \Pr_{x\sim X_n}
    [P_{i,n}(\sigma_{w,n}(x))\neq P_{i,n}(x)]
    =o(1).
\end{equation}
Recall that $w(u_\ell)\in\mathcal W_i$ for every
$\ell\in[r-s_i]$ (\cref{def:coordinate-generator-words}).
By compatibility with fixed offsets
(\cref{eq:translation-compatibility}),
$U_n(u_\ell\bmod M_n)$ is at Hamming distance $o(1)$
from $\sigma_{w(u_\ell),n}$.
Combining this with the preceding estimate gives
\begin{equation}
    \label{eq:kernel-generator-invariance}
    \max_{\ell\in[r-s_i]}
    \Pr_{x\sim X_n}
    [P_{i,n}(U_n(u_\ell\bmod M_n)(x))
        \neq P_{i,n}(x)]
    =o(1).
\end{equation}

The uniform multiplication bound
(\cref{eq:translation-multiplication}), partition preservation
bound (\cref{eq:coordinate-partition-preservation}), and
kernel generator invariance bound
(\cref{eq:kernel-generator-invariance}) verify the three
hypotheses of \cref{lem:uniform-partition-preservation}.
Applying it with $B_n=(\mathbb Z/M_n\mathbb Z)^r$ and
subgroup generators $u_\ell\bmod M_n$ gives
\begin{equation}
    \label{eq:kernel-component-invariance}
    \max_{\substack{b\in(\mathbb Z/M_n\mathbb Z)^r\\
                    v_i(b)=0}}
    \Pr_{x\sim X_n}
    [P_{i,n}(U_n(b)(x))\neq P_{i,n}(x)]
    =o(1).
\end{equation}

\paragraph{Recovery of coordinate invariance.}
For every $b\in(\mathbb Z/M_n\mathbb Z)^r$ with
$v_i(b)=0$, consider the chain of equalities
\[
\begin{aligned}
    c_{i,n}(U_n(b)(x))=\bar c_{i,n}(P_{i,n}(U_n(b)(x)))=\bar c_{i,n}(P_{i,n}(x))=c_{i,n}(x).
\end{aligned}
\]
By the color rounding estimate
(\cref{eq:coordinate-color-rounding}) and the fact that
$U_n(b)$ is a permutation, the first and last equalities
each fail with probability $o(1)$.
The second equality fails with probability $o(1)$ by
\cref{eq:kernel-component-invariance}.
All three error bounds are uniform in $b$.
The union bound gives \cref{eq:uniform-coordinate-invariance}.
\end{proof}
\subsubsection{Step 4: Recovery of arithmetic tables}
\label{subsubsec:arithmetic-table-recovery}

We now construct arithmetic tables with common sampling
space $(\mathbb Z/M_n\mathbb Z)^r$ and show that every
local arithmetic test accepts with probability $1-o(1)$.

\begin{proof}[Completion of the soundness proof of
\cref{thm:table-realization-recovery}]
\leavevmode\par

\textbf{(i) Construction of candidate tables.}
Using $M_n$ and $U_n$ from
\cref{prop:finite-coordinate-translations}, for each
root $x\in X_n$ and $i\in[q]$, define a candidate table
$T_{i,n,x}:(\mathbb Z/M_n\mathbb Z)^r\to\mathcal A_i$ by
\begin{equation}
    \label{eq:candidate-table}
    T_{i,n,x}(a):=c_{i,n}(U_n(a)(x)).
\end{equation}
The candidate table may still depend on the full
coordinate $a$, rather than only on $v_i(a)$.

\medskip
\noindent\textbf{(ii) Rounding on coordinate-map fibers.}
Fix $i\in[q]$. For any $a,b\in(\mathbb Z/M_n\mathbb Z)^r$
with $v_i(b)=0$, since $U_n(a)$ is a permutation,
\begin{equation}
    \label{eq:candidate-kernel-invariance}
    \begin{aligned}
        \Pr_{x\sim X_n}
        [T_{i,n,x}(a+b)\neq T_{i,n,x}(a)]\leq d_H(U_n(a+b),U_n(b)\circ U_n(a))+\Pr_{x\sim X_n}
        [c_{i,n}(U_n(b)(x))\neq c_{i,n}(x)]
        =o(1).
    \end{aligned}
\end{equation}
The final estimate is uniform in $a,b$ by approximate
multiplication (\cref{eq:translation-multiplication})
and coordinate invariance
(\cref{eq:uniform-coordinate-invariance}).

Sample $x$, $a$, and $b$ independently and uniformly
from $X_n$, $(\mathbb Z/M_n\mathbb Z)^r$, and the
kernel of $v_i$ modulo $M_n$, respectively.
Conditioned on $v_i(a)=z$, the points $a$ and $a+b$
are independent uniform points in the fiber $v_i^{-1}(z)$.

Define the arithmetic table
$f_{i,n,x}:(\mathbb Z/M_n\mathbb Z)^{s_i}\to\mathcal A_i$
by taking $f_{i,n,x}(z)$ to be a most frequent value
of $T_{i,n,x}$ on the fiber $v_i^{-1}(z)$.
The most frequent color minimizes disagreement with a
uniform sample from the fiber. Comparing instead with
an independent sample and using
\cref{eq:candidate-kernel-invariance}, we obtain
\begin{equation}
    \label{eq:table-fiber-rounding}
    \begin{aligned}
        \Pr_{x,a}[T_{i,n,x}(a)\neq f_{i,n,x}(v_i(a))]\leq
        \Pr_{x,a,b}[T_{i,n,x}(a)\neq T_{i,n,x}(a+b)]
        =o(1).
    \end{aligned}
\end{equation}

\medskip
\noindent\textbf{(iii) Transfer of local tests.}
For each $x\in X_n$, let
\(
    \mathsf A_{n,x}:=
    \bigl(r,M_n,(\mathcal A_i,v_i,f_{i,n,x})_{i=1}^q\bigr)
\)
be the resulting collection of arithmetic tables.
We first compare candidate table queries with the
corresponding color queries.
For any fixed offset $b\in\mathbb Z^r$, approximate
multiplication (\cref{eq:translation-multiplication})
and compatibility with fixed offsets
(\cref{eq:translation-compatibility}) give
\begin{equation}
    \label{eq:candidate-query-compatibility}
    \begin{aligned}
        &\Pr_{x,a}\big[
            T_{i,n,x}(a+b)
            \neq c_{i,n}(\sigma_{w(b),n}(U_n(a)(x)))
        \big]\\
        &\leq
        \max_a d_H\bigl(
            U_n(a+b),
            U_n(b\bmod M_n)\circ U_n(a)
        \bigr)\\
        &\quad+
        d_H\bigl(
            U_n(b\bmod M_n),\sigma_{w(b),n}
        \bigr)
        =o(1).
    \end{aligned}
\end{equation}
Since $a+b$ is uniform on the sampling space,
the rounding estimate \cref{eq:table-fiber-rounding}
also applies at $a+b$. Combining the two estimates,
we obtain
\begin{equation}
    \label{eq:arithmetic-query-compatibility}
    \Pr_{x,a}\big[
        f_{i,n,x}(v_i(a+b))
        \neq c_{i,n}(\sigma_{w(b),n}(U_n(a)(x)))
    \big]=o(1).
\end{equation}

Now fix a local arithmetic test $T\in\mathcal T$
with fixed queries
$(i_1,b^{(1)}),\ldots,(i_k,b^{(k)})$.
By query compatibility
(\cref{eq:arithmetic-query-compatibility}) and the union
bound over these $k$ queries, all queried table values
agree with the corresponding color values at the root
$U_n(a)(x)$ except with probability $o(1)$.
As $U_n(a)$ is a permutation, this root is uniform
on $X_n$. The local test hypothesis
\cref{eq:soundness-local-tests} then gives
\begin{equation}
    \label{eq:average-table-test-failure}
    \mathbb E_{x\sim X_n}
    \Pr[T(\mathsf A_{n,x})=0]
    \leq
    \Pr[T^{\mathrm{col}}(\mathsf P_n)=0]+o(1)
    =o(1).
\end{equation}

\medskip
\noindent\textbf{(iv) Existence of a common root.}
Since $\mathcal T$ is fixed and finite,
\[
    \mathbb E_{x\sim X_n}
    \sum_{T\in\mathcal T}
    \Pr[T(\mathsf A_{n,x})=0]
    =o(1).
\]
By averaging, there exists a root $x_n\in X_n$ such
that the total test failure is $o(1)$.
Taking $\mathsf A_n:=\mathsf A_{n,x_n}$, we obtain
$\Pr[T(\mathsf A_n)=0]=o(1)$ for every $T\in\mathcal T$,
as required by \cref{eq:soundness-table-recovery}.
\end{proof}

\subsection{Extension to indexed families of colors}
\label{subsec:indexed-color-extension}
We extend \cref{thm:table-realization-recovery} to
the setting where the number of color functions and
test instances may grow with $n$, while the coordinate
maps, alphabets, and local test types remain fixed.

For each $i\in[q]$, we replace the single color function
$c_{i,n}$ by an indexed family of color functions
\[
    c_{i,n,\ell}:X_n\to\mathcal A_i,
    \qquad \ell\in L_{i,n},
\]
where $L_{i,n}$ is a finite index set whose size need
not be bounded independently of $n$.
All color functions in this family share the same
coordinate map $v_i$ and alphabet $\mathcal A_i$.

For each fixed test type $T\in\mathcal T$ with queries
$(i_1,b^{(1)}),\ldots,(i_k,b^{(k)})$,
a test instance $\xi=(\ell_1,\ldots,\ell_k)$ specifies
an index $\ell_j\in L_{i_j,n}$ for each query,
while the coordinate maps, offsets, and predicate
remain unchanged.
Let $\nu_{T,n}$ be a distribution over the test instances,
and let $\mu_{T,j,n}$ denote the marginal distribution
of $\ell_j$ under $\xi\sim\nu_{T,n}$.

Rather than requiring an $o(1)$ error for every
individual color function and test instance, we require
only an average error of $o(1)$ under the corresponding
distributions.

\begin{corollary}[Recovery of indexed arithmetic tables]
\label[corollary]{cor:indexed-table-recovery}
The completeness statement of
\cref{thm:table-realization-recovery} extends to
indexed families of arithmetic tables.

For soundness, suppose that the indexed models
$(\mathsf P_n)$ satisfy the group relation condition
\cref{eq:soundness-group-relations} and the following
averaged conditions:
\begin{enumerate}
    \item \emph{Average color invariance.}
    For each test type $T\in\mathcal T$, each query position
    $j$ of coordinate-map type $i$, and each $w\in\mathcal W_i$,
    \begin{equation}
        \label{eq:indexed-color-invariance}
        \mathbb E_{\ell\sim\mu_{T,j,n}}
        \Pr_{x\sim X_n}
        [c_{i,n,\ell}(\sigma_{w,n}(x))
        \neq c_{i,n,\ell}(x)]
        =o(1).
    \end{equation}

    \item \emph{Average local test failure.}
    For each $T\in\mathcal T$,
    \begin{equation}
        \label{eq:indexed-local-tests}
        \mathbb E_{\xi\sim\nu_{T,n}}
        \Pr[T_\xi^{\mathrm{col}}(\mathsf P_n)=0]
        =o(1),
    \end{equation}
    where $T_\xi^{\mathrm{col}}$ is the local color
    test corresponding to instance $\xi$.
\end{enumerate}

Then, along a subsequence, there exist indexed
arithmetic tables
\(
    f_{i,n,\ell}:(\mathbb Z/M_n\mathbb Z)^{s_i}
    \to\mathcal A_i,
\)
$i\in[q]$, $\ell\in L_{i,n}$, with a common period
$M_n$, such that for each $T\in\mathcal T$,
\begin{equation}
    \label{eq:indexed-table-recovery}
    \mathbb E_{\xi\sim\nu_{T,n}}
    \Pr[T_\xi(\mathsf A_n)=0]=o(1),
\end{equation}
where $\mathsf A_n$ denotes the resulting collection
of indexed arithmetic tables.
\end{corollary}

\begin{proof}
The completeness construction uses the same permutation
action for all indexed tables, preserving each test
instance's acceptance probability. For soundness,
we modify the preceding four steps as follows.

\medskip
\noindent\textbf{Steps 1 and 2.}
In \cref{prop:expanding-component}, replace the
individual color and local test errors by the averaged
errors in \cref{eq:indexed-color-invariance,eq:indexed-local-tests}.
The enlargement preserves these errors, and the generator
modifications add at most $o(1)$ uniformly over test
instances, since the words involved are fixed.
There are only a fixed number of averaged error quantities,
so the same component selection argument applies.
The recovery of coordinate translations in
\cref{prop:finite-coordinate-translations} is unchanged,
as it depends only on the underlying permutations.

\medskip
\noindent\textbf{Step 3.}
For each $i$, the decomposition in
\cref{lem:coordinate-expander-decomposition} gives a
common partition $P_{i,n}$ for all indexed colors.
By \cref{lem:component-rounding}, choose functions
$\bar c_{i,n,\ell}:\mathcal C_{i,n}\to\mathcal A_i$
by rounding each $c_{i,n,\ell}$. For any query marginal
$\mu=\mu_{T,j,n}$ of type $i$, the average rounding error
satisfies
\[
\begin{aligned}
    &\mathbb E_{\ell\sim\mu}
    \Pr_{x\sim X_n}
    [c_{i,n,\ell}(x)
        \neq\bar c_{i,n,\ell}(P_{i,n}(x))]\\
    &\leq\frac{2}{h_i}
    \sum_{w\in\mathcal W_i}
    \mathbb E_{\ell\sim\mu}\Pr_{x\sim X_n}
    [c_{i,n,\ell}(\tau_{i,w,n}(x))
        \neq c_{i,n,\ell}(x)]
    =o(1),
\end{aligned}
\]
since the average color invariance errors
(\cref{eq:indexed-color-invariance}) increase by at most
$o(1)$ under the generator modifications
(\cref{eq:coordinate-generator-modification}).
As in \cref{prop:coordinate-invariance}, a color
disagreement under $U_n(b)$ requires a rounding error
at $x$ or $U_n(b)(x)$, or a change of component.
Since $U_n(b)$ is a permutation, the two rounding
errors have the same probability. Maximizing over
$b\in(\mathbb Z/M_n\mathbb Z)^r$ with $v_i(b)=0$
and averaging over $\ell$ gives
\begin{equation}
    \label{eq:indexed-coordinate-invariance}
    \begin{aligned}
        &\mathbb E_{\ell\sim\mu}
        \max_{b:\,v_i(b)=0}\Pr_{x\sim X_n}
        [c_{i,n,\ell}(U_n(b)(x))\neq c_{i,n,\ell}(x)]\\
        &\leq 2\mathbb E_{\ell\sim\mu}\Pr_{x\sim X_n}
        [c_{i,n,\ell}(x)
            \neq\bar c_{i,n,\ell}(P_{i,n}(x))]
        +\max_{b:\,v_i(b)=0}\Pr_{x\sim X_n}
        [P_{i,n}(U_n(b)(x))\neq P_{i,n}(x)]
        =o(1).
    \end{aligned}
\end{equation}
Here the component invariance error is independent
of $\ell$ and is uniformly $o(1)$ by
\cref{eq:kernel-component-invariance}.

\medskip
\noindent\textbf{Step 4.}
For each $i,\ell,x$, define the candidate table
$T_{i,n,\ell,x}(a):=c_{i,n,\ell}(U_n(a)(x))$,
and let $f_{i,n,\ell,x}(z)$ be a most frequent value
of $T_{i,n,\ell,x}$ on the fiber $v_i^{-1}(z)$.
Using approximate multiplication
(\cref{eq:translation-multiplication}) and the averaged
coordinate invariance (\cref{eq:indexed-coordinate-invariance}),
the fiber rounding argument in \cref{eq:table-fiber-rounding}
gives, for each query marginal $\mu$,
\[
    \mathbb E_{\ell\sim\mu}\Pr_{x,a}
    [T_{i,n,\ell,x}(a)
        \neq f_{i,n,\ell,x}(v_i(a))]
    =o(1).
\]

The candidate query compatibility estimate
\cref{eq:candidate-query-compatibility} holds uniformly
over $\ell$, since its error bound depends only on the
permutations. For each query position $j$, the rounding
error averaged under $\xi\sim\nu_{T,n}$ is precisely
its average under $\mu_{T,j,n}$, and remains $o(1)$
at the shifted sampling point.
Thus, by the union bound over the fixed number of queries,
all queried table values agree with the corresponding
color values at the uniform root $U_n(a)(x)$ except
with probability $o(1)$.
Writing $\mathsf A_{n,x}$ for the resulting collection
of indexed tables, the average local test hypothesis
\cref{eq:indexed-local-tests} gives
\[
    \mathbb E_{x\sim X_n}
    \mathbb E_{\xi\sim\nu_{T,n}}
    \Pr[T_\xi(\mathsf A_{n,x})=0]=o(1).
\]
Since $\mathcal T$ is fixed and finite, averaging the
sum over test types gives a common root $x_n\in X_n$
with average failure probability $o(1)$ for each
$T\in\mathcal T$. Taking $\mathsf A_n=\mathsf A_{n,x_n}$
establishes \cref{eq:indexed-table-recovery}.
\end{proof}

\section{Matrix realization of bit tables}
\label{sec:matrix-realization}

By \cref{thm:table-realization-recovery}, it suffices to
work with colored permutation models instead of arithmetic
tables. We now realize these models by finite-dimensional
unitary matrices, so that the corresponding matrix relations
can be tested by a nonlocal game in the next section.

Since the alphabets $\mathcal A_i$ are fixed and finite,
we can encode each color by a fixed-length bit string,
assign all its bits the same coordinate map, and rewrite
the local predicates by decoding the queried bit strings.
Unused bit strings may be decoded to arbitrary colors.
This preserves perfect completeness, with at most
constant-factor changes in the error bounds.
Henceforth, after reindexing, we write $b$ for the number
of bit functions and assume $\mathcal A_i=\{0,1\}$,
$i\in[b]$. The coordinate maps $v_i$ and the corresponding
sets of words $\mathcal W_i$ are reindexed accordingly.

In \cref{subsec:unitary-matrix-models,subsec:matrix-local-tests},
we introduce unitary matrix models and express coordinate
invariance and local tests in matrix form.
For the subsequent nonlocal game construction, we need
a finite set of matrix relations. Therefore,
in \cref{subsec:auxiliary-group-relations,subsec:finite-structural-relations},
we obtain such relations using a finite presentation of
the sampling group and an auxiliary group that enforces
the commutativity of all translated bit matrices.
Finally, in \cref{subsec:permutation-realization-recovery,subsec:matrix-completeness,subsec:matrix-soundness},
we establish the realization of colored permutation
models by unitary matrices and their recovery from
approximately satisfying matrix models.

Throughout this section, let $G=K$ be the sampling group
in \cref{def:sampling-group}, with generating set
$\mathcal S$.

\subsection{Unitary matrix models}
\label{subsec:unitary-matrix-models}

For a colored permutation model
\(\mathsf P=(X,(\sigma_s)_{s\in\mathcal S},(c_i)_{i=1}^b),\)
the ideal matrix representation of its permutations and
bit functions on $\mathbb C^X$ is given by
\begin{equation}
    \label{eq:ideal-matrix-representation}
    U_s|x\rangle=|\sigma_s^{-1}(x)\rangle,
    \qquad
    Z_i|x\rangle=(-1)^{c_i(x)}|x\rangle.
\end{equation}
Under the word convention of
\cref{def:colored-permutation-model}, the use of inverse
permutations gives $U_w^*|x\rangle=|\sigma_w(x)\rangle$,
where $U_w$ denotes the corresponding matrix product.
Thus translating a bit function corresponds to
conjugating its bit matrix:
\begin{equation}
    \label{eq:translated-bit-matrix}
    U_w Z_i U_w^*|x\rangle
    =(-1)^{c_i(\sigma_w(x))}|x\rangle.
\end{equation}
In particular, all translated bit matrices are
diagonal in the same basis and hence commute.

Since the sampling group is infinite, directly testing
the commutativity of all translated bit matrices would
require infinitely many tests. To enforce this commutativity through \emph{finitely many}
word relations, we will encode the translated bits in
the center of a group generated by auxiliary unitaries.
We therefore represent each bit matrix by a fixed word
in these unitaries. The auxiliary generators and bit
words will be specified in \cref{subsec:auxiliary-group-relations}.

\begin{definition}[Unitary matrix model]
\label[definition]{def:unitary-matrix-model}
Let $\mathcal S_{\mathrm{aux}}$ be a fixed finite set
of auxiliary generator symbols, disjoint from $\mathcal S$,
and let $z_1,\ldots,z_b$ be fixed words over
$\mathcal S_{\mathrm{aux}}\cup\mathcal S_{\mathrm{aux}}^{-1}$.
A unitary matrix model (UMM) is a tuple
\begin{equation}
    \label{eq:unitary-matrix-model}
    \mathsf U=\bigl(
        N,(U_s)_{s\in\mathcal S},
        (U_t)_{t\in\mathcal S_{\mathrm{aux}}}
    \bigr),
\end{equation}
where $N$ is a positive integer and all matrices
$U_s,U_t$ belong to $\mathrm U(N)$.

Write $\widetilde{\mathcal S}:=
\mathcal S\cup\mathcal S_{\mathrm{aux}}$.
For a word $w=s_1\cdots s_\ell$ over
$\widetilde{\mathcal S}\cup\widetilde{\mathcal S}^{-1}$, define
\begin{equation}
    \label{eq:unitary-word-evaluation}
    U_w:=U_{s_1}\cdots U_{s_\ell},
    \qquad U_{s^{-1}}:=U_s^*,
    \qquad U_1:=I_N,
\end{equation}
where $1$ denotes the empty word.
For each $i\in[b]$, define the bit matrix
\begin{equation}
    \label{eq:bit-matrix}
    Z_i:=U_{z_i}.
\end{equation}
\end{definition}

No group relations are imposed in this definition.
In particular, the bit matrices need not be Hermitian
or commute. These properties will be imposed through
word relations on $\mathsf U$.

\subsection{Matrix formulation of local tests}
\label{subsec:matrix-local-tests}

\noindent\textbf{Local tests.}
Recall that a local arithmetic test $T\in\mathcal T$
specifies queries
$(i_1,b^{(1)}),\ldots,(i_k,b^{(k)})$
and a predicate $F:\{0,1\}^k\to\{0,1\}$.
By \cref{eq:translated-bit-matrix}, the bit matrix
corresponding to the $j$-th query is
\begin{equation}
    \label{eq:queried-bit-matrices}
    A_j:=U_{w(b^{(j)})}Z_{i_j}U_{w(b^{(j)})}^*,
    \qquad j\in[k],
\end{equation}
where $w(b^{(j)})$ is the coordinate word in
\cref{eq:coordinate-word}.

For $A\in\mathrm U(N)$ and $\beta\in\{0,1\}$, define
\begin{equation}
    \label{eq:bit-projection}
    P_\beta(A):=\frac{I_N+(-1)^\beta A}{2}.
\end{equation}
If $A^2=I_N$, then $P_\beta(A)$ is the orthogonal
projection onto the eigenspace with eigenvalue
$(-1)^\beta$, corresponding to bit value $\beta$.

If $A_1,\ldots,A_k$ are commuting Hermitian unitaries,
the products $P_{\beta_1}(A_1)\cdots P_{\beta_k}(A_k)$,
$\beta\in\{0,1\}^k$, form a joint projective measurement
of the queried bits. We use the contributions of the
rejecting assignments to define a residual for general UMMs.

\begin{definition}[Matrix formulation of a local test]
\label[definition]{def:local-matrix-test}
Given a local arithmetic test $T$ and a UMM $\mathsf U$,
with queried bit matrices $A_1,\ldots,A_k$ defined in
\cref{eq:queried-bit-matrices}, define the squared
residual of the corresponding matrix test by
\begin{equation}
    \label{eq:matrix-test-residual}
    \operatorname{err}_T(\mathsf U)
    :=\sum_{\substack{\beta\in\{0,1\}^k\\F(\beta)=0}}
    \left\|P_{\beta_1}(A_1)\cdots
                P_{\beta_k}(A_k)\right\|_2^2.
\end{equation}
The factors are multiplied in the query order.
\end{definition}

When the queried bit matrices are commuting Hermitian
unitaries, using $\|P\|_2^2=\tau(P)$ for any orthogonal
projection $P$, we obtain
\begin{equation}
    \label{eq:matrix-test-rejection-probability}
    \operatorname{err}_T(\mathsf U)
    =\Pr_{\beta}[F(\beta)=0],
\end{equation}
where $\beta$ is sampled according to
\(
    \Pr[\beta]=\tau\bigl(
        P_{\beta_1}(A_1)\cdots P_{\beta_k}(A_k)
    \bigr).
\)
In the ideal representation
(\cref{eq:ideal-matrix-representation,eq:translated-bit-matrix}),
these projections are diagonal, so the above
distribution is precisely that of the queried bits at
a uniform point of $X$. Thus, whenever a UMM realizes
the ideal sampling and bit matrices of $\mathsf P$,
\begin{equation}
    \label{eq:matrix-color-test-equivalence}
    \operatorname{err}_T(\mathsf U)
    =\Pr[T^{\mathrm{col}}(\mathsf P)=0].
\end{equation}
The equality also holds after tensoring the ideal
matrices with an identity matrix on an auxiliary space.

\medskip
\noindent\textbf{Coordinate invariance.}
The matrix relations corresponding to coordinate
invariance are
\begin{equation}
    \label{eq:matrix-coordinate-invariance}
    U_wZ_iU_w^*=Z_i,
    \qquad i\in[b],\quad w\in\mathcal W_i.
\end{equation}
In the ideal representation, the diagonal entries
of $U_wZ_iU_w^*-Z_i$ are zero when the two bits agree
and $\pm2$ otherwise. Hence
\begin{equation}
    \label{eq:matrix-color-invariance-equivalence}
    \|U_wZ_iU_w^*-Z_i\|_2^2
    =4\Pr_{x\sim X}[c_i(\sigma_w(x))\neq c_i(x)].
\end{equation}
Therefore, it remains to construct structural relations that
enforce the commutativity of the translated bit matrices, which will allow us to recover colored permutation models
with $o(1)$ test failure probabilities from UMMs
with $o(1)$ matrix residuals.
\subsection{Auxiliary group construction}
\label{subsec:auxiliary-group-relations}

\subsubsection{Encoding translated bits in a common center}
\label{subsubsec:auxiliary-encoding}

To enforce the commutativity of all translated bit
matrices, we require them to lie in the center
of a common group.
Let
\(\Gamma:=\langle U_t:t\in\mathcal S_{\mathrm{aux}}\rangle\)
be the group generated by the auxiliary unitaries,
and let $Z(\Gamma)$ denote its center.
In an exact solution, the group relations of $G$
ensure that $U_g$ is well-defined for each $g\in G$.
We seek the following additional properties:
\begin{equation}
    \label{eq:auxiliary-group-target-properties}
    Z_i\in Z(\Gamma),\quad Z_i^2=I_N,
    \qquad U_g\Gamma U_g^*=\Gamma,
    \qquad i\in[b],\quad g\in G.
\end{equation}
Under these conditions, conjugation by $U_g$
also preserves the center:
\[
    U_g Z(\Gamma) U_g^*=Z(\Gamma),
\] so every translated bit matrix
$U_gZ_iU_g^*$ also belongs to $Z(\Gamma)$ and squares
to $I_N$. Thus all translated bit matrices are commuting
Hermitian unitaries.
We also require $\Gamma$ to have property (T) for the
recovery of a commutative algebra in the approximate case.

Centrality of $Z_i$ can be tested on the auxiliary
generators, and the involution condition $Z_i^2=I_N$
is a single relation for each $i$.
To enforce normalization: $U_g\Gamma U_g^*=\Gamma$, we need a word $w$
over $\mathcal S_{\mathrm{aux}}\cup\mathcal S_{\mathrm{aux}}^{-1}$ for
each $g\in\mathcal S\cup\mathcal S^{-1}$ and
$t\in\mathcal S_{\mathrm{aux}}$, such that
\begin{equation}
    \label{eq:auxiliary-normalization-template}
    U_gU_tU_g^*=U_w.
\end{equation}
These relations ensure that $U_g\Gamma U_g^*\subseteq\Gamma$.
Since these relations are imposed for both $\mathcal S$ and $\mathcal S^{-1}$, they imply
$U_g\Gamma U_g^*=\Gamma$ for all $g\in G$.
The words $w$ must be fixed independently of the model,
while allowing every colored permutation model satisfying
the group relations of $G$ to be realized by matrices.

To specify the word relations independently of the UMM,
we construct a fixed group $J$ whose central elements
encode \emph{a single bit function and all its translates}.
We use one copy of $J$ for each $i\in[b]$.
The generators of $J$ will specify the auxiliary
unitaries, while an action of $G$ on $J$ by automorphisms
will determine the conjugation words in
\cref{eq:auxiliary-normalization-template}.

\begin{definition}[Auxiliary group]
\label[definition]{def:auxiliary-group}
Let $R=\mathbb Z[G]$ be the group ring of $G$
(\cref{def:group-ring}), and let $\mathrm{EL}_3(R)$
be the elementary group from \cref{def:elementary-group}.
Define the auxiliary group
\begin{equation}
    \label{eq:auxiliary-group}
    J:=\left\{
    \begin{pmatrix}
        1&A&Z\\
        0&S&B\\
        0&0&1
    \end{pmatrix}
    :
    \begin{array}{l}
        S\in\mathrm{EL}_3(R),
        A\in R^{1\times3},\\
        B\in R^{3\times1},
        Z\in R
    \end{array}
    \right\}.
\end{equation}
For each $c\in R$, define
\begin{equation}
    \label{eq:auxiliary-central-element}
    z(c):=\begin{pmatrix}
        1&0&c\\
        0&I_3&0\\
        0&0&1
    \end{pmatrix}.
\end{equation}
Direct matrix multiplication shows that
$z(c)\in Z(J)$ for every $c\in R$.
\end{definition}

The group ring $R$ provides a distinct central element
$z(g)$ for each $g\in G$.
In the matrix realization, the central elements
$z(1)$ and $z(g^{-1})$ in the $i$-th copy of $J$
will be represented by the bit matrices $Z_i$ and
$U_gZ_iU_g^*$, respectively.
The row and column blocks generate the central elements
through commutators, while the middle block
$\mathrm{EL}_3(R)$ is used to establish finite generation
and property (T) for $J$.

To implement translations by conjugation, we need an
action of $G$ on $J$ sending $z(1)$ to $z(g^{-1})$.
For each $g\in G$, define $\alpha_g:J\to J$ by
\begin{equation}
    \label{eq:auxiliary-automorphism}
    \alpha_g\left(\begin{pmatrix}
        1&A&Z\\
        0&S&B\\
        0&0&1
    \end{pmatrix}\right)
    :=\begin{pmatrix}
        1&A&Zg^{-1}\\
        0&S&Bg^{-1}\\
        0&0&1
    \end{pmatrix},
\end{equation}
where $Bg^{-1}$ denotes entrywise right multiplication
by $g^{-1}$ in $R$.
Right multiplication of both $B$ and $Z$ respects
block multiplication, including the cross term $AB'$,
where $B'$ is the column block of the second factor.
Thus $\alpha_g$ is an automorphism with inverse
$\alpha_{g^{-1}}$.
Since $h^{-1}g^{-1}=(gh)^{-1}$, we have
$\alpha_g\circ\alpha_h=\alpha_{gh}$.
In particular, the action on the central elements is
\begin{equation}
    \label{eq:auxiliary-center-action}
    \alpha_g(z(c))=z(cg^{-1}),
    \qquad c\in R,\quad g\in G.
\end{equation}
In particular $\alpha_g(z(1))=z(g^{-1})$, as required for
encoding the translated bits.

\subsubsection{Auxiliary generators and bit words}
\label{subsubsec:auxiliary-group-generators}

To specify $\mathcal S_{\mathrm{aux}}$ and the bit words
$z_1,\ldots,z_b$ in \cref{def:unitary-matrix-model},
we give a finite generating set of $J$ and express
$z(1)$ as a word in these generators.

\begin{fact}[Finite generators and a bit word]
\label[fact]{fact:auxiliary-generators}
For each $j\in[3]$, define
\begin{equation}
    \label{eq:auxiliary-row-column-generators}
    a_j:=\begin{pmatrix}
        1&e_j^\top&0\\
        0&I_3&0\\
        0&0&1
    \end{pmatrix},
    \qquad
    b_j:=\begin{pmatrix}
        1&0&0\\
        0&I_3&e_j\\
        0&0&1
    \end{pmatrix}.
\end{equation}
For $j,k\in[3]$ with $j\neq k$ and $c\in R$, define
\begin{equation}
    \label{eq:auxiliary-middle-generator}
    t_{jk}(c):=\begin{pmatrix}
        1&0&0\\
        0&I_3+cE_{jk}&0\\
        0&0&1
    \end{pmatrix}.
\end{equation}
Then $J$ is generated by the finite set
\begin{equation}
    \label{eq:auxiliary-generating-set}
    \mathcal S_J:=\{a_j,b_j:j\in[3]\}
    \cup\left\{
        t_{jk}(c):
        \begin{array}{l}
            j,k\in[3],\ j\neq k,\\
            c\in\{1\}\cup\mathcal S\cup\mathcal S^{-1}
        \end{array}
    \right\}.
\end{equation}
Moreover,
\begin{equation}
    \label{eq:auxiliary-bit-word}
    z(1)=a_1b_1a_1^{-1}b_1^{-1}.
\end{equation}
\end{fact}
\Cref{eq:auxiliary-bit-word} follows by direct matrix
multiplication.
Finite generation is proved in
\cref{app:finite-generating-sets}.

We now specify the parameters of the UMM in
\cref{def:unitary-matrix-model}.
For each bit function $c_i$, $i\in[b]$, take a separate
copy $\mathcal S_J^{(i)}$ of $\mathcal S_J$, with disjoint
generator symbols. For a word $u$ over
$\mathcal S_J\cup\mathcal S_J^{-1}$, write $u^{(i)}$
for the corresponding word in the $i$-th copy.
Define
\begin{equation}
    \label{eq:auxiliary-generators}
    \mathcal S_{\mathrm{aux}}
    :=\bigsqcup_{i=1}^b\mathcal S_J^{(i)}.
\end{equation}
Each symbol $t\in\mathcal S_{\mathrm{aux}}$ specifies
one auxiliary unitary $U_t$.
By \cref{eq:auxiliary-bit-word}, we choose the bit words
\begin{equation}
    \label{eq:designated-bit-words}
    z_i:=a_1^{(i)}b_1^{(i)}
          (a_1^{(i)})^{-1}(b_1^{(i)})^{-1},
    \qquad i\in[b].
\end{equation}
The corresponding bit matrices are
\[
    Z_i=U_{z_i}
    =U_{a_1^{(i)}}U_{b_1^{(i)}}
     U_{a_1^{(i)}}^*U_{b_1^{(i)}}^*,
    \qquad i\in[b].
\]
\subsection{Finite structural relations}
\label{subsec:finite-structural-relations}

\subsubsection{Finite presentations and conjugation words}
\label{subsubsec:finite-group-relations}
\label{subsubsec:auxiliary-conjugation-words}

The finite generating sets $\mathcal S$ and $\mathcal S_J$
specify the sampling and auxiliary unitaries, respectively,
but do not specify a finite list of defining relations.
For the sampling group $G$, we use a finite presentation.
For the auxiliary group $J$, we do not need a finite presentation
of $J$ itself. Instead, we construct a finitely presented group
$\widehat J$ with property (T) such that $J$ is a
quotient of $\widehat J$.

The defining relations $\mathcal R_J$ of $\widehat J$
are valid in $J$, allowing the completeness construction
to use the explicit structure of $J$.
For soundness, property (T) of $\widehat J$ will be used
to recover a common commutative algebra from auxiliary
unitaries approximately satisfying $\mathcal R_J$.
\begin{lemma}[Finite presentations and property (T)]
\label[lemma]{lem:auxiliary-group-cover}
The following statements hold.
\begin{enumerate}
    \item The sampling group $G$ admits an effectively
    constructible (i.e., by a terminating algorithm)
    finite presentation
    \begin{equation}
        \label{eq:sampling-group-presentation}
        G=\langle\mathcal S\mid\mathcal R_G\rangle.
    \end{equation}

    \item The auxiliary group $J$ has a decidable word problem
    and property (T).

    \item There exists an effectively constructible finite
    set $\mathcal R_J$ of word relations valid in $J$ such
    that
    \begin{equation}
        \label{eq:auxiliary-group-cover}
        \widehat J:=\langle\mathcal S_J\mid\mathcal R_J\rangle
    \end{equation}
    has property (T), and $J$ is a quotient of $\widehat J$.
\end{enumerate}
\end{lemma}

Part (i) is proved in \cref{app:sampling-group-presentation},
part (ii) in \cref{app:word-problem,app:group-property-T},
and part (iii) in \cref{app:auxiliary-group-cover}.

To specify the normalization relations in
\cref{eq:auxiliary-normalization-template}, for each
$g\in\mathcal S\cup\mathcal S^{-1}$ and $t\in\mathcal S_J$,
choose a word $w_{g,t}$ over
$\mathcal S_J\cup\mathcal S_J^{-1}$ such that
\begin{equation}
    \label{eq:auxiliary-conjugation-word}
    w_{g,t}=\alpha_g(t)\qquad\text{in }J.
\end{equation}
Such a word can be found by enumerating words and using
the decidable word problem of $J$
(\cref{lem:auxiliary-group-cover}).
The search terminates since $\mathcal S_J$ generates $J$
(\cref{fact:auxiliary-generators}).
Write $w_{g,t}^{(i)}$ for the corresponding word in
the $i$-th copy.

\subsubsection{Structural relations and their consequences}
\label{subsubsec:structural-relations}

\begin{definition}[Structural relations]
\label[definition]{def:structural-relations}
The structural relations of a UMM $\mathsf U$ are as follows.
\begin{enumerate}
    \item \emph{Sampling group relations.}
    \begin{equation}
        \label{eq:structural-sampling-relations}
        U_u=U_v,\qquad (u=v)\in\mathcal R_G.
    \end{equation}

    \item \emph{Auxiliary group relations.}
    \begin{equation}
        \label{eq:structural-auxiliary-relations}
        U_{u^{(i)}}=U_{v^{(i)}},
        \qquad (u=v)\in\mathcal R_J,\quad i\in[b].
    \end{equation}

    \item \emph{Commutation between copies of the auxiliary group.}
    \begin{equation}
        \label{eq:structural-copy-commutation}
        U_tU_{t'}=U_{t'}U_t,
        \qquad t\in\mathcal S_J^{(i)},\quad
        t'\in\mathcal S_J^{(j)},\quad 1\leq i<j\leq b.
    \end{equation}

    \item \emph{Bit involution and centrality.}
    \begin{equation}
        \label{eq:structural-bit-involution}
        Z_i^2=I_N,\qquad i\in[b],
    \end{equation}
    and
    \begin{equation}
        \label{eq:structural-bit-centrality}
        Z_iU_t=U_tZ_i,
        \qquad i\in[b],\quad t\in\mathcal S_J^{(i)}.
    \end{equation}

    \item \emph{Normalization relations.}
    \begin{equation}
        \label{eq:structural-normalization}
        U_gU_{t^{(i)}}U_g^*=U_{w_{g,t}^{(i)}},
        \qquad \begin{array}{l}
            g\in\mathcal S\cup\mathcal S^{-1},\\
            t\in\mathcal S_J,\quad i\in[b].
        \end{array}
    \end{equation}
\end{enumerate}
Since $Z_i=U_{z_i}$, all these equations are word
relations. Denote the resulting finite collection by
$\mathcal R_{\mathrm{str}}$.
\end{definition}

\medskip
\noindent\textbf{Consequences of the structural relations.}
Suppose that a UMM satisfies all structural relations
exactly, and recall that
$\Gamma=\langle U_t:t\in\mathcal S_{\mathrm{aux}}\rangle$.
The sampling group relations give a unitary
representation of $G$.

The auxiliary group relations and commutation between copies
make $\Gamma$ a quotient of the $b$-fold direct product
$\widehat J^b:=\widehat J\times\cdots\times\widehat J$.
Since property (T) is preserved under finite direct
products and quotients, $\Gamma$ has property (T).

The bit involution and centrality relations, together
with commutation between copies, ensure that each
$Z_i$ is a Hermitian unitary in $Z(\Gamma)$.
The normalization relations for both generators and
their inverses ensure that $U_g\Gamma U_g^*=\Gamma$
for every $g\in G$.

Thus \cref{eq:auxiliary-group-target-properties} holds,
and all translated bit matrices are commuting
Hermitian unitaries.

\medskip
\noindent\textbf{Matrix tests.}
In addition to $\mathcal R_{\mathrm{str}}$, we test
coordinate invariance
(\cref{eq:matrix-coordinate-invariance}) and local
predicates (\cref{def:local-matrix-test}).
For each local test $T\in\mathcal T$ with predicate
$F:\{0,1\}^k\to\{0,1\}$, zero residual is equivalent
to the relations
\begin{equation}
    \label{eq:forbidden-product-relations}
    \prod_{j=1}^k P_{\beta_j}(A_j)=0,
    \qquad \beta\in\{0,1\}^k,\quad F(\beta)=0,
\end{equation}
where $A_j$ are the queried bit matrices and
$P_{\beta_j}(A_j)$ are the factors defined in
\cref{eq:bit-projection}.

\subsection{Realization and recovery of colored permutation models}
\label{subsec:permutation-realization-recovery}

\begin{theorem}[Realization and recovery of colored permutation models]
\label[theorem]{thm:permutation-realization-recovery}
Fix the coordinate maps $(v_i)_{i=1}^b$ and the finite
collection of local tests $\mathcal T$.

\begin{enumerate}
    \item \textbf{Completeness.}
    Let
\(\mathsf P= \bigl(X,(\sigma_s)_{s\in\mathcal S}, (c_i)_{i=1}^b\bigr)\)
    be a CPM satisfying \begin{equation}
    \label{eq:matrix-completeness-group-relations}
    \sigma_w=\operatorname{id}_X
    \qquad
    \text{for every word $w$ representing $1_G$.}
\end{equation}
    Then there exists a UMM $\mathsf U$ satisfying all structural relations $\mathcal R_{\mathrm{str}}$
in \cref{def:structural-relations} exactly,
with the following properties:

    \begin{itemize}
        \item \emph{Preservation of coordinate invariance.}
        For every $i\in[b]$ and $w\in\mathcal W_i$,
        \begin{equation}
            \label{eq:matrix-completeness-coordinate-invariance}
            \|U_wZ_iU_w^*-Z_i\|_2^2
            =
            4\Pr_{x\sim X}
            [c_i(\sigma_w(x))\neq c_i(x)].
        \end{equation}

        \item \emph{Preservation of local tests.}
        For every $T\in\mathcal T$,
        \begin{equation}
            \label{eq:matrix-completeness-local-tests}
            \operatorname{err}_T(\mathsf U)
            =
            \Pr[T^{\mathrm{col}}(\mathsf P)=0].
        \end{equation}
    \end{itemize}

    \item \textbf{Soundness.}
    Let $(\mathsf U_n)_{n\geq 1}$ be a sequence of UMMs
    satisfying
    \begin{equation}
        \label{eq:matrix-soundness-structural-relations}
        \|U_{u,n}-U_{v,n}\|_2=o(1),
        \qquad (u=v)\in\mathcal R_{\mathrm{str}}.
    \end{equation}

    Then, along a subsequence (reindexed by $n$),
    there exist CPMs
\(\mathsf P_n= \bigl(X_n,(\sigma_{s,n})_{s\in\mathcal S}, (c_{i,n})_{i=1}^b\bigr)\)
    with the following properties:

    \begin{itemize}
        \item \emph{Recovery of group relations.}
        For every fixed word $w$ representing the
        identity in $G$,
        \begin{equation}
            \label{eq:matrix-soundness-group-relations}
            \Pr_{x\sim X_n}
            [\sigma_{w,n}(x)\neq x]=o(1).
        \end{equation}

        \item \emph{Recovery of coordinate invariance.}
        For every $i\in[b]$ and $w\in\mathcal W_i$,
        if
        \(\|U_{w,n}Z_{i,n}U_{w,n}^*-Z_{i,n}\|_2 =o(1)\),
        then
        \begin{equation}
            \label{eq:matrix-soundness-coordinate-invariance}
            \Pr_{x\sim X_n}
            [c_{i,n}(\sigma_{w,n}(x))\neq c_{i,n}(x)]
            =o(1).
        \end{equation}

        \item \emph{Preservation of local tests.}
        For every $T\in\mathcal T$,
        \begin{equation}
            \label{eq:matrix-soundness-local-tests}
            \Pr[T^{\mathrm{col}}(\mathsf P_n)=0]
            =
            \operatorname{err}_T(\mathsf U_n)+o(1).
        \end{equation}
    \end{itemize}
\end{enumerate}
\end{theorem}

\subsection{Completeness of \cref{thm:permutation-realization-recovery}}
\label{subsec:matrix-completeness}
Recall that in the ideal matrix representation,
each bit function $c_i$ is represented by the diagonal
matrix with entries $(-1)^{c_i(x)}$.
However, by \cref{eq:bit-matrix,eq:designated-bit-words},
the bit matrix $Z_i$ in a UMM cannot be chosen
independently, but must be realized as
\(Z_i=U_{z_i} =U_{a_1^{(i)}}U_{b_1^{(i)}} U_{a_1^{(i)}}^*U_{b_1^{(i)}}^*.\)
Moreover, the auxiliary unitaries must satisfy the
structural relations in \cref{def:structural-relations}.

The following lemma shows that this can be achieved
by replacing each basis vector $\ket{x}$ with a
subspace $B_x$ of the same nonzero dimension,
while preserving the bit values and the sampling action.
\begin{lemma}[Finite-dimensional realization of bit functions]
\label[lemma]{lem:finite-bit-realization}
Let
\(
    \mathsf P=
    \bigl(X,(\sigma_s)_{s\in\mathcal S},
    (c_i)_{i=1}^b\bigr)
\)
be a CPM satisfying
\cref{eq:matrix-completeness-group-relations}.
For each $g\in G$, write $xg:=\sigma_w(x)$,
where $w$ is any word representing $g$ in $G$.

There exist a finite-dimensional Hilbert space
\(\mathcal H=\bigoplus_{x\in X}B_x,\)
where all $B_x$ have the same nonzero dimension,
and unitary representations
\(U:G\to\mathrm U(\mathcal H)\), \(\pi_i:J\to\mathrm U(\mathcal H)\), \(i\in[b]\),
satisfying the following properties:
\begin{enumerate}
    \item \emph{Realization of bits.}
    For every $x\in X$ and $i\in[b]$,
    \begin{equation}
        \label{eq:honest-bit-matrix}
        \pi_i(z(1))|_{B_x}
        =(-1)^{c_i(x)}I_{B_x}.
    \end{equation}

    \item \emph{Realization of the sampling action.}
    For every $g\in G$ and $x\in X$,
    \begin{equation}
        \label{eq:bit-realization-action}
        U_gB_x=B_{xg^{-1}}.
    \end{equation}

    \item \emph{Compatibility with the auxiliary group.}
    For every $g\in G$, $j\in J$, and $i\in[b]$,
    \begin{equation}
        \label{eq:honest-auxiliary-conjugation}
        U_g\pi_i(j)U_g^*=\pi_i(\alpha_g(j)).
    \end{equation}
    Moreover, the images of $\pi_i$ and $\pi_{i'}$
    commute whenever $i\neq i'$.
\end{enumerate}
\end{lemma}

The proof is deferred to \cref{app:finite-bit-realization}.

\begin{proof}[Proof of completeness in
\cref{thm:permutation-realization-recovery}]
Apply \cref{lem:finite-bit-realization} to the given
CPM $\mathsf P$.
Set $N=\dim\mathcal H$ and define the UMM $\mathsf U$
using the sampling unitaries $U_s$, $s\in\mathcal S$,
and auxiliary unitaries
\(U_{t^{(i)}}:=\pi_i(t)\), \(t\in\mathcal S_J\), \(i\in[b]\).
By \cref{eq:designated-bit-words},
$Z_i=U_{z_i}=\pi_i(z(1))$.
Since $U$ is a representation of $G$, all relations
in $\mathcal R_G$ hold.
Since $\pi_i$ is a representation of $J$ and
$\mathcal R_J$ consists of relations valid in $J$,
all auxiliary group relations hold.
The images of distinct $\pi_i$ commute by
\cref{lem:finite-bit-realization}.
By \cref{eq:honest-bit-matrix}, $Z_i^2=I_N$.
Bit centrality follows from $z(1)\in Z(J)$.
Finally, by
\cref{eq:honest-auxiliary-conjugation,eq:auxiliary-conjugation-word},
\(U_gU_{t^{(i)}}U_g^* =\pi_i(\alpha_g(t)) =U_{w_{g,t}^{(i)}}.\)
Thus all structural relations in
\cref{def:structural-relations} hold exactly.
By \cref{eq:honest-bit-matrix,eq:bit-realization-action},
\begin{equation}
    \label{eq:honest-translated-bit}
    (U_gZ_iU_g^*)|_{B_x}
    =(-1)^{c_i(xg)}I_{B_x}.
\end{equation}
Since all $B_x$ have equal dimensions, each block
has normalized trace weight $1/|X|$.
Consequently, for $i\in[b]$ and $w\in\mathcal W_i$,
\(\|U_wZ_iU_w^*-Z_i\|_2^2 =4\Pr_{x\sim X}[c_i(\sigma_w(x))\neq c_i(x)]\),
establishing \cref{eq:matrix-completeness-coordinate-invariance}.

For each $T\in\mathcal T$, the queried bit matrices
on block $B_x$ give exactly the answers to
$T^{\mathrm{col}}$ at $x$.
Therefore, by \cref{eq:matrix-test-rejection-probability},
\(\operatorname{err}_T(\mathsf U) =\Pr[T^{\mathrm{col}}(\mathsf P)=0],\)
establishing \cref{eq:matrix-completeness-local-tests}.
\end{proof}

\subsection{Soundness of \cref{thm:permutation-realization-recovery}}
\label{subsec:matrix-soundness}

Let $(\mathsf U_n)_{n\geq 1}$ be a sequence of UMMs
satisfying \cref{eq:matrix-soundness-structural-relations}. Our goal is to recover colored permutation models
\(
    \mathsf P_n=
    \bigl(X_n,(\sigma_{s,n})_{s\in\mathcal S},
    (c_{i,n})_{i=1}^b\bigr).
\)
The proof proceeds in three steps.

\begin{itemize}
    \item \textbf{Step 1. Recovery of a commutative algebra.}
    We construct a commutative matrix algebra
    $\mathcal Z_n\subseteq\mathbb C^{N_n\times N_n}$
    and Hermitian unitaries $\widetilde Z_{i,n}\in\mathcal Z_n$
    satisfying
    \(\|Z_{i,n}-\widetilde Z_{i,n}\|_2=o(1)\).
    We also show that conjugation by each sampling
    unitary $U_{s,n}$ approximately preserves $\mathcal Z_n$,
    with a uniform error bound over its Hermitian unitaries. The common eigenbasis of $\mathcal Z_n$ provides
a finite space on which to define the bit functions, allows us to recover the sampling permutations
in Step 2.

    \item \textbf{Step 2. Recovery of a colored permutation model.}
Let $(\ket{x})_{x\in X_n}$ be a common orthonormal
eigenbasis of $\mathcal Z_n$, with $|X_n|=N_n$.
We recover the bit functions $c_{i,n}:X_n\to\{0,1\}$ by
\(\widetilde Z_{i,n}\ket{x} =(-1)^{c_{i,n}(x)}\ket{x}\).
We then construct permutations $\sigma_{s,n}$ on $X_n$
that approximately implement the conjugation action
of $U_{s,n}$ on $\mathcal Z_n$.

    \item \textbf{Step 3. Preservation of relations and tests.}
    We establish the three required properties of $\mathsf P_n$
    in \cref{eq:matrix-soundness-group-relations,eq:matrix-soundness-coordinate-invariance,eq:matrix-soundness-local-tests}.
\end{itemize}

\subsubsection{Step 1. Recovery of a commutative algebra}
\label{subsubsec:matrix-algebra-recovery}

By the property (T) of $\widehat J^b$, we obtain an
approximate spectral gap for the conjugation action
of the auxiliary unitaries. Applying
\cite[Theorem~3.7]{wang2026explicit}, we recover a matrix
algebra $\mathcal C_n$ that approximates their common
commutant.

Each bit matrix $Z_{i,n}$ is approximately contained
in $\mathcal C_n$ and approximately commutes with its
unitaries. This allows us to recover the bit matrices
in the center $\mathcal Z_n:=Z(\mathcal C_n)$.
The normalization relations then give approximate
preservation of $\mathcal Z_n$ under conjugation
by the sampling unitaries.

\begin{proposition}[Recovery of a commutative algebra]
\label[proposition]{prop:commutative-algebra-recovery}
Let $(\mathsf U_n)_{n\geq 1}$ be a sequence of UMMs
satisfying \cref{eq:matrix-soundness-structural-relations}.

There exist commutative unital matrix algebras
$\mathcal Z_n\subseteq\mathbb C^{N_n\times N_n}$
with the following properties.

\begin{enumerate}
    \item \emph{Recovery of bit matrices.}
    There exist Hermitian unitaries
    $\widetilde Z_{i,n}\in\mathcal Z_n$, $i\in[b]$,
    satisfying
    \begin{equation}
        \label{eq:recovered-bit-matrices}
        \|Z_{i,n}-\widetilde Z_{i,n}\|_2=o(1).
    \end{equation}

    \item \emph{Approximate normalization.}
    For each $s\in\mathcal S\cup\mathcal S^{-1}$,
    \begin{equation}
        \label{eq:approximate-algebra-normalization}
        \max_{\substack{D\in\mathcal Z_n\\
                       D=D^*,\ D^2=I_{N_n}}}
        \min_{A\in\mathcal Z_n}
        \|U_{s,n}DU_{s,n}^*-A\|_2=o(1).
    \end{equation}
\end{enumerate}
\end{proposition}

The proof is given in
\cref{app:commutative-algebra-recovery}.

\subsubsection{Step 2. Recovery of a colored permutation model}
\label{subsubsec:matrix-permutation-recovery}

The minimal projections of $\mathcal Z_n$ may have
different ranks. To preserve the normalized trace,
we represent each minimal projection by as many
points as its rank.
We then use the overlaps between these projections
and their conjugates to construct sampling permutations.

\begin{proposition}[Recovery of a colored permutation model]
\label[proposition]{prop:matrix-permutation-recovery}
Let $\mathcal Z_n$ and $\widetilde Z_{i,n}$ be obtained
from \cref{prop:commutative-algebra-recovery}.
Let $P_{1,n},\ldots,P_{m_n,n}$ be the minimal
projections of $\mathcal Z_n$.

Define the finite sampling space
\(X_n:= \{(a,k):a\in[m_n],\ k\in[\operatorname{rank}(P_{a,n})]\}.\)
For each $a\in[m_n]$, choose an orthonormal basis
$(\ket{a,k})_k$ of the range of $P_{a,n}$.
Together, these form a common eigenbasis
$(\ket{x})_{x\in X_n}$ of $\mathcal Z_n$,
with $|X_n|=N_n$.

For a function $f:X_n\to\mathbb C$, write
$D_f:=\sum_{x\in X_n}f(x)\ket{x}\bra{x}$.

There exist CPMs
\(\mathsf P_n= \bigl(X_n,(\sigma_{s,n})_{s\in\mathcal S}, (c_{i,n})_{i=1}^b\bigr)\)
satisfying the following properties.

\begin{enumerate}
    \item \emph{Recovery of bit functions.}
    For every $i\in[b]$ and $x\in X_n$,
    \begin{equation}
        \label{eq:recovered-bit-functions}
        \widetilde Z_{i,n}\ket{x}
        =(-1)^{c_{i,n}(x)}\ket{x}.
    \end{equation}

    \item \emph{Recovery of the sampling action.}
    For every fixed word $w$ over
    $\mathcal S\cup\mathcal S^{-1}$,
    \begin{equation}
        \label{eq:matrix-permutation-transport}
        \max_{\substack{f:X_n\to\{-1,1\}\\
                        D_f\in\mathcal Z_n}}
        \|U_{w,n}D_fU_{w,n}^*
        -D_{f\circ\sigma_{w,n}}\|_2=o(1).
    \end{equation}

    \item \emph{Preservation of the within-block index.}
    Let $\ell_n(a,k):=k$ denote the index of a point
    within its block. For every
    $s\in\mathcal S\cup\mathcal S^{-1}$,
    \begin{equation}
        \label{eq:within-block-number-preservation}
        \Pr_{x\sim X_n}
        [\ell_n(\sigma_{s,n}(x))\neq\ell_n(x)]
        =o(1).
    \end{equation}
\end{enumerate}
\end{proposition}

\begin{proof}
We suppress the subscript $n$.
Since $\widetilde Z_i\in\mathcal Z$ is a Hermitian
unitary, its eigenvalues define the bit function $c_i$
through \cref{eq:recovered-bit-functions}.

\medskip
\noindent\textbf{(i) Matching the minimal projections.} Fix $s\in\mathcal S$ and write $U:=U_s$.
For $a,a'\in[m]$, define
\begin{equation}
    \label{eq:projection-overlap}
    w_a:=\tau(P_a),\qquad
    m_{a'a}:=\tau(P_{a'}UP_aU^*).
\end{equation}
The quantity $m_{a'a}$ measures the overlap between
$UP_aU^*$ and $P_{a'}$.
Since $\sum_aP_a=I_N$,
\(m_{a'a}\geq0\), \(\sum_{a'}m_{a'a}=w_a\), \(\sum_a m_{a'a}=w_{a'}\).
Let $D_\varepsilon:=\sum_a\varepsilon_aP_a$,
where the $\varepsilon_a$ are independent uniform signs.
By \cref{eq:approximate-algebra-normalization},
\(\|E_{\mathcal Z}(UD_\varepsilon U^*)\|_2^2 =1-o(1)\),
where $E_{\mathcal Z}$ is the orthogonal projection
onto $\mathcal Z$ under the normalized
Hilbert--Schmidt inner product.
Using the formula
\[
    E_{\mathcal Z}(UD_\varepsilon U^*)
    =
    \sum_{a'}
    \frac{\sum_a\varepsilon_a m_{a'a}}{w_{a'}}P_{a'},
\]
and averaging over the signs, we obtain
\[
    \sum_{a,a'}\frac{m_{a'a}^2}{w_{a'}}
    =\mathbb E_\varepsilon
    \|E_{\mathcal Z}(UD_\varepsilon U^*)\|_2^2
    =1-o(1).
\]
Applying the same argument to $U^*$ gives
$\sum_{a,a'}m_{a'a}^2/w_a=1-o(1)$.
Consequently,
\[
    \sum_{\substack{a,a'\\m_{a'a}\leq w_{a'}/2}}
    m_{a'a}
    \leq
    2\sum_{a,a'}m_{a'a}
    \left(1-\frac{m_{a'a}}{w_{a'}}\right)
    =o(1).
\]
The analogous bound holds with $w_a$ in place of
$w_{a'}$.
Therefore, the pairs satisfying
\begin{equation}
    \label{eq:matched-projection-pairs}
    m_{a'a}>\frac{w_a}{2},
    \qquad
    m_{a'a}>\frac{w_{a'}}{2}
\end{equation}
form a partial matching with total overlap mass
$1-o(1)$.

\medskip
\noindent\textbf{(ii) Construction of sampling permutations.} For each matched pair $(a,a')$, assign
\((a,k)\longmapsto(a',k)\), \(k\leq\min\{\operatorname{rank}(P_a), \operatorname{rank}(P_{a'})\}\).
The fraction of assigned points is
\[
    \sum_{\text{matched }(a,a')}\min\{w_a,w_{a'}\}
    \geq
    \sum_{\text{matched }(a,a')}m_{a'a}
    =1-o(1).
\]

Complete these assignments to a permutation $\eta_s$
of $X$ and set $\sigma_s:=\eta_s^{-1}$.
Define the corresponding permutation unitary by
$W_s\ket{x}:=\ket{\eta_s(x)}$.

For inverse generators, set
$\sigma_{s^{-1}}:=\sigma_s^{-1}$ and
$W_{s^{-1}}:=W_s^*$.
Since the assigned points preserve their within-block
indices, \cref{eq:within-block-number-preservation} holds.

\medskip
\noindent\textbf{(iii) Comparison of conjugation actions.} Let $A=\sum_a f_aP_a\in\mathcal Z$ be a contraction,
so $|f_a|\leq1$.
Define $B=\sum_{a'}g_{a'}P_{a'}\in\mathcal Z$ by
setting $g_{a'}=f_a$ for each matched pair $(a,a')$,
and $g_{a'}=0$ otherwise.
By \cref{eq:projection-overlap}, we have
\begin{equation}
    \label{eq:common-algebra-approximation}
    \|U_sAU_s^*-B\|_2^2 =\sum_{a,a'}m_{a'a}|f_a-g_{a'}|^2 =o(1), \qquad \|W_sAW_s^*-B\|_2^2=o(1).
\end{equation}
The first bound follows from the unmatched overlap mass,
and the second from the fraction of unassigned points.
The same estimates hold for inverse generators
using the inverse matching.
For a fixed word $w=s_1\cdots s_L$, write
$W_w:=W_{s_1}\cdots W_{s_L}$.
If $w=w's$, then
\[
    \begin{aligned}
        \|U_wAU_w^*-W_wAW_w^*\|_2
        \leq
        \|U_sAU_s^*-B\|_2
        +\|U_{w'}BU_{w'}^*-W_{w'}BW_{w'}^*\|_2
        +\|B-W_sAW_s^*\|_2.
    \end{aligned}
\]
Since $B\in\mathcal Z$ is again a contraction,
induction on the fixed word length gives
\(\|U_wAU_w^*-W_wAW_w^*\|_2=o(1)\).
Taking $A=D_f$ and using
$W_wD_fW_w^*=D_{f\circ\sigma_w}$
establishes \cref{eq:matrix-permutation-transport}.
\end{proof}

\subsubsection{Step 3. Preservation of relations and tests}
\label{subsubsec:matrix-test-transfer}

We now use the CPMs obtained in
\cref{prop:matrix-permutation-recovery}
to establish the soundness conclusions of
\cref{thm:permutation-realization-recovery}.

\begin{proof}[Completion of the soundness proof of
\cref{thm:permutation-realization-recovery}]
\leavevmode

\noindent\textbf{(i) Group relations.} Fix a word $w$ representing the identity in $G$.
Since $w=1_G$ is a fixed consequence of the relations
in $\mathcal R_G$, by
\cref{eq:matrix-soundness-structural-relations},
\(\|U_{w,n}-I_{N_n}\|_2=o(1).\)
Combining this with \cref{eq:matrix-permutation-transport}
gives
\[
    \max_{\substack{f:X_n\to\{-1,1\}\\
                    D_f\in\mathcal Z_n}}
    \|D_f-D_{f\circ\sigma_{w,n}}\|_2=o(1).
\]
Equivalently,
\begin{equation}
    \label{eq:recovered-sign-invariance}
    \max_{\substack{f:X_n\to\{-1,1\}\\
                    D_f\in\mathcal Z_n}}
    \Pr_{x\sim X_n}[f(x)\neq f(\sigma_{w,n}(x))]
    =o(1).
\end{equation}

Recall that each point $x=(a,k)\in X_n$ has a block
index $a_n(x):=a$ and a within-block index $\ell_n(x):=k$.
Choose independent uniform signs $\varepsilon_a$
for $a\in[m_n]$, and set $f_\varepsilon(x)
:=\varepsilon_{a_n(x)}$.
Since $D_{f_\varepsilon}\in\mathcal Z_n$, averaging
\cref{eq:recovered-sign-invariance} over these signs gives
\[
    \frac12\Pr_{x\sim X_n} [a_n(x)\neq a_n(\sigma_{w,n}(x))] = \mathbb E_\varepsilon\Pr_{x\sim X_n} [f_\varepsilon(x)\neq f_\varepsilon(\sigma_{w,n}(x))] =o(1).
\]
Moreover, by \cref{eq:within-block-number-preservation}
and the union bound along the fixed word $w$,
\(\Pr_{x\sim X_n} [\ell_n(x)\neq\ell_n(\sigma_{w,n}(x))] =o(1).\)
Since a point is uniquely determined by these two indices,
\(\Pr_{x\sim X_n}[\sigma_{w,n}(x)\neq x]=o(1)\),
establishing \cref{eq:matrix-soundness-group-relations}.

\medskip
\noindent\textbf{(ii) Coordinate invariance.} For each $i\in[b]$, define $f_{i,n}:X_n\to\{-1,1\}$
by $f_{i,n}(x):=(-1)^{c_{i,n}(x)}$.
By \cref{eq:recovered-bit-functions},
$D_{f_{i,n}}=\widetilde Z_{i,n}$.
Combining \cref{eq:recovered-bit-matrices,eq:matrix-permutation-transport},
we obtain, for every fixed word $w$,
\begin{equation}
    \label{eq:recovered-translated-bits}
    \|U_{w,n}Z_{i,n}U_{w,n}^*
    -D_{f_{i,n}\circ\sigma_{w,n}}\|_2=o(1).
\end{equation}

For $w\in\mathcal W_i$, if the corresponding matrix
invariance residual is $o(1)$, then
\(\|D_{f_{i,n}\circ\sigma_{w,n}}-D_{f_{i,n}}\|_2 \leq \|U_{w,n}Z_{i,n}U_{w,n}^*-Z_{i,n}\|_2+o(1) =o(1)\).
Consequently,
\(\Pr_{x\sim X_n} [c_{i,n}(\sigma_{w,n}(x))\neq c_{i,n}(x)] =o(1),\)
establishing \cref{eq:matrix-soundness-coordinate-invariance}.

\medskip
\noindent\textbf{(iii) Local tests.} Fix $T\in\mathcal T$ with queries
$(i_j,b^{(j)})_{j=1}^k$ and predicate $F$.
For each $j\in[k]$, define
\(A_{j,n}:= U_{w(b^{(j)}),n}Z_{i_j,n}U_{w(b^{(j)}),n}^*\), \(B_{j,n}:= D_{f_{i_j,n}\circ\sigma_{w(b^{(j)}),n}}\).
By \cref{eq:recovered-translated-bits},
$\|A_{j,n}-B_{j,n}\|_2=o(1)$.
For every assignment $\beta\in\{0,1\}^k$,
since all factors are contractions,
\[
    \left\| \prod_{j=1}^k P_{\beta_j}(A_{j,n}) -\prod_{j=1}^k P_{\beta_j}(B_{j,n}) \right\|_2 \leq \frac12\sum_{j=1}^k\|A_{j,n}-B_{j,n}\|_2 =o(1).
\]
Since $k$ is fixed, summing over the forbidden
assignments gives
\[
    \operatorname{err}_T(\mathsf U_n)
    =
    \sum_{\substack{\beta\in\{0,1\}^k\\F(\beta)=0}}
    \left\|
        \prod_{j=1}^k P_{\beta_j}(B_{j,n})
    \right\|_2^2+o(1).
\]

The matrices $B_{j,n}$ realize the queried bits
of the recovered CPM in the common basis
$(\ket{x})_{x\in X_n}$.
Thus, by the same calculation as in
\cref{eq:matrix-color-test-equivalence},
\(\operatorname{err}_T(\mathsf U_n) =\Pr[T^{\mathrm{col}}(\mathsf P_n)=0]+o(1)\).
This establishes \cref{eq:matrix-soundness-local-tests}
and completes the soundness proof.
\end{proof}

Combining the completeness and soundness proofs in
\cref{subsec:matrix-completeness,subsec:matrix-soundness}
completes the proof of
\cref{thm:permutation-realization-recovery}.

\section{Nonlocal Games for Word and Bit Tests}
\label{sec:nonlocal-game-compiler}
By \cref{thm:permutation-realization-recovery},
it suffices to test the following two types of
conditions on a UMM $\mathsf U$ in
\cref{eq:unitary-matrix-model}:
\begin{itemize}[nosep]
    \item \emph{Word relations}:
    the structural relations $\mathcal R_{\mathrm{str}}$
    in \cref{def:structural-relations} and the coordinate
    invariance relations in
    \cref{eq:matrix-coordinate-invariance}.

    \item \emph{Bit tests}:
    the local matrix tests with residuals given by
    \cref{eq:matrix-test-residual}.
\end{itemize}
The words appearing in these tests have bounded
length, and each bit test involves a bounded number
of queried bit matrices.

We now construct a two-player one-round game with
constant answer length to implement these tests,
so that exact matrix solutions give perfect strategies,
and strategies with vanishing loss yield a common UMM
with vanishing mean test residual.

\subsection{Word and bit tests}
\label{subsec:word-bit-tests}

We use UMMs of the form
\[
    \mathsf U=(N,(U_s)_{s\in\mathcal I}),
    \qquad U_s\in\mathrm U(N),
\]
allowing an arbitrary finite set $\mathcal I$ of
unitary symbols in place of $\widetilde{\mathcal S}$
in \cref{eq:unitary-matrix-model}.
Words over $\mathcal I$ and its formal inverses are
evaluated as in \cref{eq:unitary-word-evaluation}.

\begin{definition}[Word and bit tests]
\label[definition]{def:word-bit-tests}
We consider two types of tests on $\mathsf U$.

\begin{enumerate}[label=(\roman*),nosep]
    \item \emph{Word test.}
    Given two words $u,v$, test the relation $U_u=U_v$,
    with squared residual
    \begin{equation}
        \label{eq:word-test-residual}
        \operatorname{err}_T(\mathsf U)
        :=\|U_u-U_v\|_2^2.
    \end{equation}

    \item \emph{Bit test.}
    Given words $w_1,\ldots,w_k$ and a predicate
    $F:\{0,1\}^k\to\{0,1\}$, use the local matrix test
    in \cref{eq:matrix-test-residual} with
    \begin{equation}
        \label{eq:compiler-bit-matrices}
        A_j:=U_{w_j},\qquad j\in[k].
    \end{equation}
\end{enumerate}
\end{definition}

Let $\nu$ be a distribution over word and bit tests.
We measure the average violation of these tests by
\begin{equation}
    \label{eq:mean-compiler-residual}
    \mathbb E_{T\sim\nu}
    \operatorname{err}_T(\mathsf U).
\end{equation}

\begin{theorem}[Game compiler]
\label[theorem]{thm:game-compiler}
Fix $L\in\mathbb N$.
Suppose that every test sampled from $\nu$ involves
words of length at most $L$ and that each bit test
has at most $L$ queried bit matrices.
There is a two-player one-round nonlocal game
$\mathcal G$ with answer length bounded solely in
terms of $L$, satisfying the following properties.

\begin{enumerate}[label=(\roman*),nosep]
    \item \textbf{Completeness.}
    Suppose that a UMM $\mathsf U$ satisfies all
    sampled word relations exactly, and that the
    matrices in \cref{eq:compiler-bit-matrices}
    are commuting Hermitian unitaries in each
    sampled bit test.
    Then $\mathcal G$ admits a finite-dimensional
    entangled strategy with loss at most
    \[
        \mathbb E_{T\sim\nu}
        \operatorname{err}_T(\mathsf U).
    \]

    \item \textbf{Soundness.}
    Let $(\mathcal G_n)_{n\geq1}$ be a sequence of
    such games, associated with unitary symbol sets
    $\mathcal I_n$ and test distributions $\nu_n$.
    If $\omega^*(\mathcal G_n)=1-o(1)$, then there
    exist UMMs
    $\mathsf U_n=(N_n,(U_{s,n})_{s\in\mathcal I_n})$
    satisfying
    \begin{equation}
        \label{eq:compiler-soundness}
        \mathbb E_{T\sim\nu_n}
        \operatorname{err}_T(\mathsf U_n)=o(1).
    \end{equation}
\end{enumerate}

No uniform bound on $|\mathcal I_n|$ is required.
If $\nu$ can be sampled in worst-case polynomial time,
then so can the questions of $\mathcal G$, and the
acceptance decision takes polynomial time.
\end{theorem}

The remainder of this section proves
\cref{thm:game-compiler}.

\subsection{Calibration via the magic square}
\label{subsec:magic-square-calibration}

The word tests in \cref{def:word-bit-tests}
involve general unitaries, which need not themselves
be Hermitian.
To encode these unitaries by binary measurements,
we first construct two pairs of Pauli operators
using the magic square.

\subsubsection{Individual and context questions}

We call a Hermitian unitary a \emph{reflection}.
Its measurement outcomes are signs in $\{-1,1\}$,
with projections $P_0(A)$ and $P_1(A)$ as in
\cref{eq:bit-projection}.

\begin{definition}[Individual and context questions]
\label[definition]{def:compiler-questions}
We use two types of questions.
\begin{itemize}[nosep]
    \item \emph{Individual question.}
    Given a reflection symbol $r$, the player
    returns a sign $b\in\{-1,1\}$.

    \item \emph{Context question.}
    Given a list $C=(r_1,\ldots,r_k)$ of reflection
    symbols, the player returns a list of signs
    $(a_1,\ldots,a_k)\in\{-1,1\}^k$.
\end{itemize}
The consistency check sends $C$ to one player
and $r_j$ to the other, and accepts if $a_j=b$.
The individual question $r_j$ is the same
regardless of the context $C$.
\end{definition}

We first analyze these checks for \emph{tracial
strategies}, in which the players share the
maximally entangled state
\[
    \ket{\Phi_D}
    :=\frac{1}{\sqrt D}\sum_{j=1}^D
    \ket{j}\otimes\ket{j},
\]
use projective measurements, and Bob's measurement
for each question is the transpose of Alice's.
By \cref{eq:entangled-correlation},
the joint probability of outcomes with projections
$P$ and $Q^{\mathsf T}$ is
\begin{equation}
    \label{eq:tracial-joint-probability}
    \bra{\Phi_D}P\otimes Q^{\mathsf T}\ket{\Phi_D}
    =\tau(PQ),
\end{equation}
where $\tau$ is the normalized trace in
\cref{eq:normalized-trace-norm}.

\begin{lemma}[Context consistency]
\label[lemma]{lem:context-consistency}
Consider a tracial strategy with reflections
$A_{r_1},\ldots,A_{r_k}$ for the individual
questions in a context $C=(r_1,\ldots,r_k)$.
If all corresponding consistency checks in
\cref{def:compiler-questions} have zero loss,
then these reflections commute pairwise.
Moreover, the context projection for the answer
$\mathbf a=(a_1,\ldots,a_k)$ is
\begin{equation}
    \label{eq:context-joint-projection}
    P_{\mathbf a}^C
    =\prod_{j=1}^k P_{\beta_j}(A_{r_j}),
    \qquad (-1)^{\beta_j}=a_j.
\end{equation}
\end{lemma}

\begin{proof}
Let
\[
    Q_{C,j}
    :=\sum_{\mathbf a:\,a_j=1}P_{\mathbf a}^C
\]
be the projection corresponding to the $j$-th
context answer being $1$.
By \cref{eq:tracial-joint-probability}, the
disagreement probability is
\begin{equation}
    \label{eq:context-consistency-loss}
    \begin{aligned}
        \Pr[a_j\neq b]
        &=
        \tau\bigl(Q_{C,j}(I-P_0(A_{r_j}))\bigr)\\
        &\quad+
        \tau\bigl((I-Q_{C,j})P_0(A_{r_j})\bigr)\\
        &=
        \|Q_{C,j}-P_0(A_{r_j})\|_2^2.
    \end{aligned}
\end{equation}
At zero loss, $Q_{C,j}=P_0(A_{r_j})$.
Since the projections $Q_{C,j}$ are sums of
projections from the same projective measurement,
they commute pairwise, and hence so do the
reflections $A_{r_j}=2Q_{C,j}-I$.

Finally, multiplying the corresponding marginal
projections of the context measurement gives
\cref{eq:context-joint-projection}.
\end{proof}

\subsubsection{Magic square relations}

Using the consistency checks in
\cref{def:compiler-questions}, we now impose
anticommutation relations through the
Mermin--Peres magic square~\cite{wu2016device}.

\begin{equation}
    \label{eq:magic-square}
    \begin{array}{ccc|c}
        a & b & e & +1\\
        c & d & f & +1\\
        g & h & i & +1\\
        \hline
        +1 & +1 & -1 &
    \end{array}
\end{equation}

Each row and column defines a context.
The product of its three answer signs must equal
the indicated sign in \cref{eq:magic-square}.
Thus the player needs to return only two signs,
with the third determined by the required product.
For each context, we perform the consistency
checks in \cref{def:compiler-questions}
for all three entries.

In each use of the magic square, the symbols
$a,b,c,d$ are specified, and the remaining five
are fresh symbols.
We use the same notation for the reflections
associated with these symbols.

\begin{lemma}[Magic square relations]
\label[lemma]{lem:magic-square-relations}
Given four reflections $a,b,c,d$, the remaining
reflections $e,f,g,h,i$ in
\cref{eq:magic-square} can be chosen so that
all magic square checks have zero loss in a
tracial strategy if and only if
\begin{equation}
    \label{eq:magic-square-anticommutation}
    ad=-da,\qquad bc=-cb,
\end{equation}
and
\begin{equation}
    \label{eq:magic-square-commutation}
    ab=ba,\qquad ac=ca,\qquad
    db=bd,\qquad dc=cd.
\end{equation}
\end{lemma}

\begin{proof}
By \cref{lem:context-consistency}, the reflections
in each row and column commute pairwise,
and their product equals the prescribed sign.

The first two rows and columns give
\cref{eq:magic-square-commutation} and
\[
    e=ab,\qquad f=cd,\qquad
    g=ac,\qquad h=bd.
\]
The last row and column give $i=gh=-ef$, so
\[
    (ac)(bd)=-(ab)(cd).
\]
Multiplying on the left by $a$ and on the right
by $d$ gives $cb=-bc$.
Since $ef=fe$, we also have
\[
    adbc= dacb=-dabc.
\]
Cancelling $bc$ gives $ad=-da$.

Conversely, suppose
\cref{eq:magic-square-anticommutation,eq:magic-square-commutation}
hold.
Set
\[
    e=ab,\quad f=cd,\quad
    g=ac,\quad h=bd,\quad i=gh.
\]
A direct calculation gives
\[
    ef=fe,\qquad gh=hg,\qquad gh=-ef.
\]
Thus each row and column consists of commuting
reflections with the required product.
Their joint projective measurements give a tracial
strategy with zero loss for all consistency checks.
\end{proof}

\subsubsection{Two-qubit calibration}

We apply \cref{lem:magic-square-relations} to
construct two pairs of auxiliary Pauli operators.
Write
\begin{equation}
    \label{eq:pauli-matrices}
    \sigma_X=
    \begin{pmatrix}
        0&1\\
        1&0
    \end{pmatrix},
    \qquad
    \sigma_Z=
    \begin{pmatrix}
        1&0\\
        0&-1
    \end{pmatrix}.
\end{equation}

\begin{corollary}[Two-qubit calibration]
\label[corollary]{cor:two-qubit-calibration}
Apply the magic square in \cref{eq:magic-square}
with
\[
    (a,b,c,d)=(X_1,X_2,Z_2,Z_1).
\]
In a tracial strategy with zero loss for these
checks, the local Hilbert space $\mathcal H$
admits a unitary identification
\begin{equation}
    \label{eq:calibrated-space}
    \mathcal H
    \cong
    \mathbb C^2\otimes\mathbb C^2
    \otimes\mathcal H_{\mathrm{data}},
\end{equation}
under which
\begin{equation}
    \label{eq:calibrated-pauli-operators}
    \begin{aligned}
        X_1&=\sigma_X\otimes I_2\otimes I_{\mathrm{data}},
        \\
        Z_1&=\sigma_Z\otimes I_2\otimes I_{\mathrm{data}},
        \\
        X_2&=I_2\otimes\sigma_X\otimes I_{\mathrm{data}},
        \\
        Z_2&=I_2\otimes\sigma_Z\otimes I_{\mathrm{data}},
    \end{aligned}
\end{equation}
where $I_{\mathrm{data}}$ is the identity on
$\mathcal H_{\mathrm{data}}$.
\end{corollary}

\begin{proof}
By
\cref{eq:magic-square-anticommutation,eq:magic-square-commutation},
we have
\[
    X_jZ_j=-Z_jX_j,\qquad j\in[2],
\]
and the operators in $(X_1,Z_1)$ commute with
those in $(X_2,Z_2)$.

For $a,b\in\{0,1\}$, let
\[
    \mathcal H_{a,b}
    :=
    \{\xi\in\mathcal H:
    Z_1\xi=(-1)^a\xi,\ 
    Z_2\xi=(-1)^b\xi\}.
\]
Since $Z_1$ and $Z_2$ commute, these four spaces
give an orthogonal decomposition of $\mathcal H$.
Moreover, $X_1$ flips the first index and $X_2$
flips the second.

Set $\mathcal H_{\mathrm{data}}:=\mathcal H_{0,0}$.
The map
\[
    \ket{a,b}\otimes\xi
    \longmapsto X_1^aX_2^b\xi
\]
is therefore a unitary identification as in
\cref{eq:calibrated-space}.
Under this identification, the actions of
$X_1,Z_1,X_2,Z_2$ are precisely those in
\cref{eq:calibrated-pauli-operators}.
\end{proof}

\subsection{Encoding unitaries and testing word relations}
\label{subsec:unitary-encoding-word-tests}

Having obtained the two auxiliary qubits in
\cref{eq:calibrated-space,eq:calibrated-pauli-operators},
we now use them to encode the unitaries $U_s$
and implement the word tests in
\cref{eq:word-test-residual}.

\subsubsection{Horizontal and vertical reflections}

\begin{definition}[Horizontal and vertical reflections]
\label[definition]{def:block-reflections}
For a unitary $U$ on $\mathcal H_{\mathrm{data}}$
in \cref{eq:calibrated-space}, define
\begin{equation}
    \label{eq:block-reflections}
    \begin{aligned}
        H(U)
        &:=
        \ket{1}\bra{0}\otimes I_2\otimes U
        +\ket{0}\bra{1}\otimes I_2\otimes U^*,\\
        V(U)
        &:=
        I_2\otimes\ket{1}\bra{0}\otimes U
        +I_2\otimes\ket{0}\bra{1}\otimes U^*.
    \end{aligned}
\end{equation}
Both $H(U)$ and $V(U)$ are Hermitian unitaries.
\end{definition}

In particular, by \cref{eq:calibrated-pauli-operators},
\begin{equation}
    \label{eq:identity-block-reflections}
    H(I_{\mathrm{data}})=X_1,\qquad
    V(I_{\mathrm{data}})=X_2.
\end{equation}

We use the magic square to enforce the forms
in \cref{eq:block-reflections}.

\begin{lemma}[Enforcing block reflections]
\label[lemma]{lem:block-reflection-test}
Consider an exactly calibrated tracial strategy
as in \cref{cor:two-qubit-calibration}.
The magic square in \cref{eq:magic-square}
with
\begin{equation}
    \label{eq:block-reflection-squares}
    \begin{aligned}
        (a,b,c,d)&=(A,X_2,Z_2,Z_1),\\
        (a,b,c,d)&=(B,X_1,Z_1,Z_2),
    \end{aligned}
\end{equation}
respectively, can be satisfied with zero loss if
and only if
\[
    A=H(U),\qquad B=V(U')
\]
for some unitaries $U,U'$ on
$\mathcal H_{\mathrm{data}}$.
\end{lemma}

\begin{proof}
By \cref{lem:magic-square-relations}, the first
square imposes
\[
    AZ_1=-Z_1A,\qquad
    AX_2=X_2A,\qquad AZ_2=Z_2A.
\]
Using \cref{eq:calibrated-pauli-operators},
the last two relations imply that $A$ acts
trivially on the second qubit.
The first relation makes $A$ off-diagonal on
the first qubit.
Since $A=A^*$ and $A^2=I$, its off-diagonal
blocks are mutually adjoint unitaries.
Thus $A=H(U)$ as in \cref{eq:block-reflections}.

Conversely, $H(U)$ satisfies all the required
relations, so the magic square can be completed
by \cref{lem:magic-square-relations}.
The argument for $B=V(U')$ is analogous.
\end{proof}

\subsubsection{Commuting squares and edge consistency}

To test multiplication of the encoded unitaries,
we first allow different unitaries on the two
horizontal edges and on the two vertical edges.

\begin{lemma}[Commuting square]
\label[lemma]{lem:commuting-square}
Consider an exactly calibrated tracial strategy.
Apply the magic square in \cref{eq:magic-square}
with
\begin{equation}
    \label{eq:multiplication-magic-square}
    (a,b,c,d)=(A,Z_2,B,Z_1).
\end{equation}
At zero loss, there exist unitaries
$H_0,H_1,V_0,V_1$ on $\mathcal H_{\mathrm{data}}$
such that
\begin{equation}
    \label{eq:square-edge-actions}
    \begin{aligned}
        A(\ket{0,b}\otimes\xi)
        &=\ket{1,b}\otimes H_b\xi,\\
        B(\ket{a,0}\otimes\xi)
        &=\ket{a,1}\otimes V_a\xi,
    \end{aligned}
\end{equation}
with the reverse actions given by $H_b^*$ and
$V_a^*$, respectively.

The four edge unitaries satisfy
\begin{equation}
    \label{eq:commuting-square-diagram}
    \begin{array}{ccc}
        \ket{0,1} & \xrightarrow{H_1} & \ket{1,1}\\
        {\scriptstyle V_0}\big\uparrow
        && \big\uparrow{\scriptstyle V_1}\\
        \ket{0,0} & \xrightarrow{H_0} & \ket{1,0}
    \end{array}
    \qquad
    V_1H_0=H_1V_0.
\end{equation}
Conversely, any four unitaries satisfying
\cref{eq:commuting-square-diagram} yield reflections
$A,B$ satisfying these magic square checks.
\end{lemma}

\begin{proof}
By \cref{lem:magic-square-relations},
\cref{eq:multiplication-magic-square} imposes
\[
    AZ_1=-Z_1A,\qquad AZ_2=Z_2A,
    \qquad
    BZ_2=-Z_2B,\qquad BZ_1=Z_1B,
\]
together with $AB=BA$.
The first four relations give the block actions
in \cref{eq:square-edge-actions}.
Since $A$ and $B$ are reflections, the edge
matrices are unitaries.

Applying $BA=AB$ to $\ket{0,0}\otimes\xi$ gives
$V_1H_0=H_1V_0$.
Conversely, this identity implies the corresponding
identities on the other three blocks by multiplying
by inverses and taking adjoints.
Hence $AB=BA$, and the magic square can be
completed by \cref{lem:magic-square-relations}.
\end{proof}

We next specify how to identify an edge in
\cref{eq:commuting-square-diagram} with a unitary
encoded as in \cref{eq:block-reflections}.

\begin{lemma}[Edge consistency]
\label[lemma]{lem:edge-consistency}
Let $A,B$ be reflections satisfying
\cref{eq:square-edge-actions}, and let $H(U)$
be a horizontal reflection as in
\cref{eq:block-reflections}.
For $b\in\{0,1\}$, consider the following check:
\begin{itemize}[nosep]
    \item Alice receives the context containing
    $A,Z_2$ in the first row of
    \cref{eq:multiplication-magic-square},
    and Bob receives the individual question
    corresponding to $H(U)$.
    \item If Alice's answer for $Z_2$ is
    $(-1)^b$, compare her answer for $A$
    with Bob's answer. Otherwise, accept.
\end{itemize}
In an exact tracial model of these reflections,
the loss of this check is
\begin{equation}
    \label{eq:edge-consistency-loss}
    \frac14\|(A-H(U))Q_b\|_2^2,
    \qquad Q_b:=P_b(Z_2).
\end{equation}
In particular, the check has zero loss if and
only if $H_b=U$.

Analogously, using the context containing $B,Z_1$
and the individual question corresponding to
$V(U)$, one can test $V_a=U$.
\end{lemma}

\begin{proof}
By
\cref{eq:tracial-joint-probability,eq:context-joint-projection},
the disagreement probability on the specified
$Z_2$ outcome is
\[
    \tau\bigl(
        Q_bP_0(A)P_1(H(U))
        +Q_bP_1(A)P_0(H(U))
    \bigr).
\]
Substituting \cref{eq:bit-projection} and using
that $A$ and $H(U)$ commute with $Q_b$ gives
\cref{eq:edge-consistency-loss}.
By \cref{eq:square-edge-actions}, the restriction
of $A$ to the range of $Q_b$ agrees with that
of $H(U)$ precisely when $H_b=U$.
The vertical case is analogous.
\end{proof}

\subsubsection{Testing products and word relations}

For each unitary symbol $s\in\mathcal I$, introduce
two individual reflection symbols and impose
the checks in \cref{eq:block-reflection-squares}.
By \cref{lem:block-reflection-test}, their matrices
in a zero-loss tracial strategy have the forms
$H(U_s)$ and $V(U'_s)$.
We now identify $U_s$ with $U'_s$ and test
products of such encoded unitaries.

\begin{proposition}[Unitary multiplication tests]
\label[proposition]{prop:unitary-multiplication-test}
Using a constant number of magic square and edge
consistency checks, we can test the following
relations in an exact tracial model:
\begin{enumerate}[label=(\roman*),nosep]
    \item $U=U'$ given the reflections
    $H(U)$ and $V(U')$;
    \item $UV=W$ given the horizontal and vertical
    encodings of $U,V,W$.
\end{enumerate}
In each case, the checks can be satisfied with
zero loss if and only if the tested relation holds.
\end{proposition}

\begin{proof}
Use \cref{lem:edge-consistency} to prescribe the
four edges of \cref{eq:commuting-square-diagram}
as follows:
\begin{equation}
    \label{eq:unitary-product-edge-assignment}
    \begin{array}{c|cccc}
        \text{Relation}
        &H_0&H_1&V_0&V_1\\
        \hline
        U=U' & U&I_{\mathrm{data}}&U'&I_{\mathrm{data}}\\
        UV=W & V&W&I_{\mathrm{data}}&U
    \end{array}
\end{equation}
The identity edges are specified using
\cref{eq:identity-block-reflections}.
By \cref{lem:commuting-square}, the checks enforce
$V_1H_0=H_1V_0$, which gives the desired relation
in each case.
The converse follows from the converse direction
of \cref{lem:commuting-square}.
\end{proof}

\noindent\textbf{Word tests.}
Using \cref{prop:unitary-multiplication-test},
we first identify the horizontal and vertical
encodings of every unitary symbol.
For inverse symbols, we impose
$U_sU_{s^{-1}}=I_{\mathrm{data}}$.

For a word $w=s_1\cdots s_\ell$, introduce
auxiliary symbols for the intermediate products
and test
\begin{equation}
    \label{eq:word-product-checks}
    W_0=I_{\mathrm{data}},\qquad
    W_j=W_{j-1}U_{s_j},\quad j\in[\ell].
\end{equation}
At zero loss, $W_\ell=U_w$ as in
\cref{eq:unitary-word-evaluation}.

To test $U_u=U_v$ in
\cref{eq:word-test-residual}, compute the two words
using \cref{eq:word-product-checks}, send their
horizontal reflection symbols to the two players,
and compare their signs.
In an exact tracial model, the disagreement
probability is
\begin{equation}
    \label{eq:word-comparison-loss}
    \frac14\|H(U_u)-H(U_v)\|_2^2
    =
    \frac14\|U_u-U_v\|_2^2,
\end{equation}
by \cref{eq:tracial-joint-probability,eq:block-reflections}.

The individual questions for each original unitary
symbol $s\in\mathcal I$ are shared across all
tests. Auxiliary symbols are indexed by the test
and their position in the construction.
By the word length bound in \cref{thm:game-compiler},
each sampled word test uses only a bounded number
of checks.

\subsection{Testing bit predicates and game construction}
\label{subsec:bit-predicate-tests}

Having constructed the word tests in
\cref{subsec:unitary-encoding-word-tests},
we now implement the bit tests in
\cref{def:word-bit-tests} and specify the sampling
procedure for the game in \cref{thm:game-compiler}.

\subsubsection{Bit-predicate checks}

\begin{definition}[Bit-predicate check]
\label[definition]{def:bit-predicate-check}
For a bit test $T$ with words $w_1,\ldots,w_k$
and predicate $F$, compute the words using
\cref{eq:word-product-checks}.
Let $r_j$ be the horizontal reflection symbol
corresponding to $w_j$, whose matrix in an
exact realization is $H(A_j)$, where
$A_j=U_{w_j}$ as in \cref{eq:compiler-bit-matrices}.

We use the context
\begin{equation}
    \label{eq:bit-predicate-context}
    C_T=(X_1,r_1,\ldots,r_k),
\end{equation}
together with its consistency checks in
\cref{def:compiler-questions}.
Given a context answer $(x,h_1,\ldots,h_k)$,
define the bits $\beta_j$ by
\begin{equation}
    \label{eq:bit-predicate-decoding}
    (-1)^{\beta_j}=xh_j,\qquad j\in[k].
\end{equation}
The predicate check accepts if
$F(\beta_1,\ldots,\beta_k)=1$.
\end{definition}

\begin{lemma}[Bit-predicate test]
\label[lemma]{lem:bit-predicate-test}
Suppose that the calibration, word computation,
and context consistency checks associated with
$T$ have zero loss in a tracial strategy.
Then $A_1,\ldots,A_k$ are pairwise commuting
Hermitian unitaries, and the loss of the
predicate check is
\begin{equation}
    \label{eq:bit-predicate-loss}
    \Pr[F(\beta_1,\ldots,\beta_k)=0]
    =\operatorname{err}_T(\mathsf U).
\end{equation}
Conversely, if $A_1,\ldots,A_k$ are commuting
Hermitian unitaries, the context in
\cref{eq:bit-predicate-context} admits a joint
measurement with zero consistency loss.
\end{lemma}

\begin{proof}
By \cref{lem:context-consistency},
$H(A_1),\ldots,H(A_k),X_1$ commute pairwise.
Substituting \cref{eq:block-reflections} into
$X_1H(A_j)=H(A_j)X_1$ gives $A_j=A_j^*$.
Consequently,
\begin{equation}
    \label{eq:bit-predicate-observable}
    X_1H(A_j)=I_4\otimes A_j.
\end{equation}
The commutation of $H(A_i)$ and $H(A_j)$
then gives $A_iA_j=A_jA_i$.

By \cref{eq:bit-predicate-decoding},
the decoded bits are the joint measurement
outcomes of the operators in
\cref{eq:bit-predicate-observable}.
Thus the projection corresponding to a decoded
answer $\beta=(\beta_1,\ldots,\beta_k)$ is
\[
    I_4\otimes
    \prod_{j=1}^k P_{\beta_j}(A_j).
\]
By \cref{eq:matrix-test-rejection-probability},
the predicate loss equals
$\operatorname{err}_T(\mathsf U)$.

Conversely, if the $A_j$ are commuting Hermitian
unitaries, then the operators in
\cref{eq:bit-predicate-context} commute pairwise,
so their joint projective measurement satisfies
all context consistency checks.
\end{proof}

\subsubsection{Sampling the compiled game}

We now combine the preceding checks into a
single game, using the test distribution $\nu$
in \cref{thm:game-compiler}.

\begin{definition}[Compiled game]
\label[definition]{def:compiled-game}
The referee chooses between the following two
rounds with equal probability.
\begin{enumerate}[label=(\roman*),nosep]
    \item \emph{Active round.}
    Sample $T\sim\nu$ and form the list of checks
    consisting of:
    \begin{itemize}[nosep]
        \item the calibration checks in
        \cref{cor:two-qubit-calibration};
        \item the block reflection and multiplication
        checks in
        \cref{lem:block-reflection-test,prop:unitary-multiplication-test}
        for the words appearing in $T$;
        \item the final word comparison or the
        consistency and predicate checks in
        \cref{def:bit-predicate-check},
        according to the type of $T$.
    \end{itemize}
    Pad the list to a fixed power of two $M(L)$
    with always-accepting checks, and sample one
    check uniformly.
    For a predicate evaluation, send the context
    to one player and a fixed question to the
    other, ignoring the latter's answer.
    Randomly exchange the roles of the players.

    \item \emph{Synchrony round.}
    Sample a question from the common question
    marginal $\mu_{\mathrm{act}}$ of the active
    round, send it to both players, and accept
    if their full answers agree.
\end{enumerate}
\end{definition}

Writing $\ell_{\mathrm{act}}$ and
$\ell_{\mathrm{sync}}$ for the losses conditioned
on the two rounds, the total loss is
\begin{equation}
    \label{eq:compiler-total-loss}
    \ell=\frac12\ell_{\mathrm{act}}
    +\frac12\ell_{\mathrm{sync}}.
\end{equation}

The bound $L$ in \cref{thm:game-compiler}
ensures that $M(L)$ is independent of
$|\mathcal I|$ and $\nu$.
Each required check has conditional probability
at least $1/M(L)$ in the active round.
The marginal $\mu_{\mathrm{act}}$ can be sampled
by choosing one endpoint of an active question
pair uniformly.
After padding, the answer length is at most
$\max\{2,L+1\}$ bits.
Thus the game has the sampling and grading
complexity asserted in \cref{thm:game-compiler}.

\subsection{Completeness of \cref{thm:game-compiler}}
\label{subsec:compiler-completeness}

\begin{proof}
Let $\mathsf U=(N,(U_s)_{s\in\mathcal I})$
satisfy the assumptions in part (i) of
\cref{thm:game-compiler}.
Take $\mathcal H_{\mathrm{data}}=\mathbb C^N$
in \cref{eq:calibrated-space}, with the auxiliary
Pauli operators given by
\cref{eq:calibrated-pauli-operators}.

For each $s\in\mathcal I$, assign the reflections
$H(U_s)$ and $V(U_s)$ as in
\cref{eq:block-reflections}.
Assign inverse and intermediate product symbols
the corresponding unitaries in
\cref{eq:unitary-word-evaluation,eq:word-product-checks}.
By the converse directions of
\cref{lem:magic-square-relations,lem:block-reflection-test,prop:unitary-multiplication-test},
all auxiliary reflections can be chosen to
satisfy the corresponding checks.
These choices are compatible across tests since
the original unitary symbols are shared and the
auxiliary symbols are indexed by their tests
and positions.

The players share $\ket{\Phi_{4N}}$ and use
the tracial strategy described in
\cref{eq:tracial-joint-probability}, with joint
projective measurements for the context questions.
Since all sampled word relations hold exactly,
all word comparisons have zero loss.
Moreover, by \cref{lem:bit-predicate-test},
the context consistency checks have zero loss,
and each predicate check has loss
$\operatorname{err}_T(\mathsf U)$ as in
\cref{eq:bit-predicate-loss}.

By the sampling procedure in
\cref{def:compiled-game}, we therefore have
\[
    \ell_{\mathrm{act}}
    \leq
    \mathbb E_{T\sim\nu}
    \operatorname{err}_T(\mathsf U).
\]
Since the strategy is tracial, all synchrony
checks have zero loss.
Hence, by \cref{eq:compiler-total-loss},
\[
    \ell
    =\frac12\ell_{\mathrm{act}}
    \leq
    \mathbb E_{T\sim\nu}
    \operatorname{err}_T(\mathsf U),
\]
establishing part (i) of \cref{thm:game-compiler}.
\end{proof}

\subsection{Soundness of \cref{thm:game-compiler}}
\label{subsec:compiler-soundness}

Let $(\mathcal G_n)_{n\geq1}$ be a sequence of games
as in part (ii) of \cref{thm:game-compiler}, and
choose finite-dimensional strategies with loss $o(1)$.
While the preceding constructions were analyzed
for exact tracial strategies, these strategies
may use arbitrary states and measurements.
We first recover tracial strategies with vanishing
active loss, and then recover a common UMM
satisfying \cref{eq:compiler-soundness}.

\subsubsection{Almost-synchronous rounding}

\begin{lemma}[Almost-synchronous rounding]
\label[lemma]{lem:compiler-tracial-rounding}
Given a finite-dimensional strategy for the game
in \cref{def:compiled-game} with total loss $\ell$,
there exists a tracial strategy with active loss
at most
\[
    2\ell+C(2\ell)^c,
\]
where $C,c>0$ are universal constants.
\end{lemma}

\begin{proof}
Let $p$ be the correlation of the given strategy
as in \cref{eq:entangled-correlation}, and let
$q_{\mathrm{act}}$ be the question-pair distribution
of the active round.
By the random exchange of player roles in
\cref{def:compiled-game}, both marginals of
$q_{\mathrm{act}}$ equal $\mu_{\mathrm{act}}$.

Define the synchrony defect
\[
    \delta
    :=
    \mathbb E_{x\sim\mu_{\mathrm{act}}}
    \sum_{a\neq b}p(a,b\mid x,x).
\]
By \cref{def:compiled-game,eq:compiler-total-loss},
\[
    \delta\leq\ell_{\mathrm{sync}}\leq2\ell,
    \qquad
    \ell_{\mathrm{act}}\leq2\ell.
\]
Since synchrony is measured with respect to the
common marginal of $q_{\mathrm{act}}$,
Vidick's rounding theorem
\cite[Lemma~2.5 and Corollary~3.3]{vidick}
gives a tracial strategy with active loss at most
\[
    \ell_{\mathrm{act}}+C\delta^c
    \leq 2\ell+C(2\ell)^c.
\]
\end{proof}

By \cref{lem:compiler-tracial-rounding}, we may
henceforth work with a sequence of tracial
strategies satisfying
\begin{equation}
    \label{eq:rounded-active-loss}
    \ell_{\mathrm{act},n}=o(1).
\end{equation}

\subsubsection{Recovery of calibrated qubits}

We now recover the auxiliary qubit structure in
\cref{eq:calibrated-space,eq:calibrated-pauli-operators}.
Write $A_n\simeq B_n$ if $\|A_n-B_n\|_2=o(1)$;
this relation is preserved by addition, multiplication
and adjoints for uniformly bounded matrices.

\begin{lemma}[Approximate two-qubit calibration]
\label[lemma]{lem:approximate-two-qubit-calibration}
For the tracial strategies in \cref{eq:rounded-active-loss},
after tensoring the measurements with $I_4$ and applying
a common unitary identification, the local space has the
form in \cref{eq:calibrated-space}, and
\begin{equation}
    \label{eq:approximate-calibrated-operators}
    X_{j,n}\simeq\overline X_{j,n},\qquad
    Z_{j,n}\simeq\overline Z_{j,n},\qquad j\in[2],
\end{equation}
where $\overline X_{j,n},\overline Z_{j,n}$ are the exact
operators in \cref{eq:calibrated-pauli-operators}.
\end{lemma}
The proof is deferred to
\cref{app:approximate-two-qubit-calibration}.

\subsubsection{Recovery of a common unitary tuple}
\label{subsubsec:common-unitary-tuple}

Use the common space identification in
\cref{lem:approximate-two-qubit-calibration}.
Let $N_n:=\dim\mathcal H_{\mathrm{data},n}$, and for each
$s\in\mathcal I_n$, let $A_{s,n}$ be the reflection
corresponding to its horizontal reflection symbol.
Using \cref{eq:block-reflections}, choose
\begin{equation}
    \label{eq:common-unitary-choice}
    U_{s,n}\in
    \arg\min_{U\in\mathrm U(N_n)}\|A_{s,n}-H(U)\|_2.
\end{equation}
Such a minimizer exists by compactness, and the resulting
UMM $\mathsf U_n=(N_n,(U_{s,n})_{s\in\mathcal I_n})$
is fixed independently of the sampled test.

For each test $T$, let $\eta_n(T)$ be the sum of the losses
of all checks associated with $T$ in \cref{def:compiled-game}.
By the uniform conditional sampling probability and
\cref{eq:rounded-active-loss},
\begin{equation}
    \label{eq:mean-local-check-loss}
    \mathbb E_{T\sim\nu_n}\eta_n(T)
    \leq M(L)\ell_{\mathrm{act},n}=o(1).
\end{equation}

\begin{lemma}[Recovery of local test relations]
\label[lemma]{lem:local-test-recovery}
Let $\mathsf U_n$ be chosen as in \cref{eq:common-unitary-choice}.
For any sequence of tests $T_n$ with $\eta_n(T_n)=o(1)$,
\begin{equation}
    \label{eq:local-residual-recovery}
    \operatorname{err}_{T_n}(\mathsf U_n)=o(1).
\end{equation}
\end{lemma}

\begin{proof}
Suppress $n$. All checks associated with $T_n$ have
loss $o(1)$, and their number is bounded by $M(L)$.
By \cref{eq:context-consistency-loss},
individual reflections agree up to $\simeq$ with their
context reflections. Hence the relations of
\cref{lem:magic-square-relations} hold up to $\simeq$
in each of the magic squares used by $T_n$.

\emph{Recovery of block reflections.}
For a horizontal reflection $A$, the proof of
\cref{lem:block-reflection-test} gives
\[
    A\overline Z_1\simeq-\overline Z_1 A,\qquad
    A\overline X_2\simeq\overline X_2 A,\qquad
    A\overline Z_2\simeq\overline Z_2 A,
\]
where the exact operators are given by
\cref{eq:approximate-calibrated-operators}.
Comparing the blocks as in that proof, we obtain
\[
    A\simeq
    \ket{1}\bra{0}\otimes I_2\otimes C
    +\ket{0}\bra{1}\otimes I_2\otimes C^*,
\]
where $C$ is a block of $A$ on $\mathcal H_{\mathrm{data}}$.
From $A^2=I$, we have $C^*C\simeq I_N$.
Replacing the singular values of $C$ by one gives a
unitary $U$ with
$\|C-U\|_2\leq\|C^*C-I_N\|_2=o(1)$,
and hence $A\simeq H(U)$.
The vertical case is analogous.
In particular, for an original symbol $s$, minimality in
\cref{eq:common-unitary-choice} gives
$A_s\simeq H(U_s)$.

\emph{Recovery of word evaluations.}
The same block argument applied to the reflections
$A,B$ in \cref{eq:multiplication-magic-square}
gives the actions in \cref{eq:square-edge-actions}
up to $\simeq$, with unitary edge matrices.
Since $AB\simeq BA$, the calculation in
\cref{eq:commuting-square-diagram} gives
$V_1H_0\simeq H_1V_0$.
The context marginals in each edge consistency check
agree with the individual reflections up to $\simeq$.
By the marginal-product argument in the proof of
\cref{lem:context-consistency}, the joint projection
for signs $((-1)^\gamma,(-1)^b)$ of $A,Z_2$ is thus
approximately $P_\gamma(A)P_b(\overline Z_2)$.
Replacing the reflections by their corresponding block
forms in the calculation of \cref{eq:edge-consistency-loss}
gives
\[
    \|(A-H(U))P_b(\overline Z_2)\|_2^2=o(1),
\]
so $H_b\simeq U$. The vertical edge argument is analogous.
Thus the assignments in \cref{eq:unitary-product-edge-assignment}
impose orientation consistency and multiplication
up to $\simeq$.
Since the word lengths are bounded, iterating
\cref{eq:word-product-checks} shows that the final
horizontal reflection for every tested word $w$ satisfies
\begin{equation}
    \label{eq:rounded-word-reflections}
    G_w\simeq H(U_w),
\end{equation}
where $U_w$ is evaluated on the common tuple $\mathsf U_n$
as in \cref{eq:unitary-word-evaluation}.

\emph{Preservation of test residuals.}
If $T_n$ is a word test comparing $u,v$, its final
comparison has loss $\frac14\|G_u-G_v\|_2^2=o(1)$
by \cref{eq:tracial-joint-probability}.
Together with \cref{eq:rounded-word-reflections,eq:block-reflections},
we obtain
$\|U_u-U_v\|_2^2=\|H(U_u)-H(U_v)\|_2^2=o(1)$.

If $T_n$ is a bit test, write $A_j=U_{w_j}$ as in
\cref{eq:compiler-bit-matrices}.
Let $M_0,M_1,\ldots,M_k$ be the commuting marginal
reflections of the context in \cref{eq:bit-predicate-context}.
By \cref{eq:context-consistency-loss,eq:rounded-word-reflections},
$M_0\simeq\overline X_1$ and $M_j\simeq H(A_j)$.
Since $M_0$ and $M_j$ commute, the block calculation in
\cref{lem:bit-predicate-test} gives $A_j\simeq A_j^*$
and, as in \cref{eq:bit-predicate-observable},
\[
    M_0M_j\simeq I_4\otimes A_j.
\]
By the decoding rule in \cref{eq:bit-predicate-decoding},
the projection for each decoded answer $\beta$ is
\[
    Q_\beta:=\prod_{j=1}^k P_{\beta_j}(M_0M_j)
    \simeq I_4\otimes\prod_{j=1}^k P_{\beta_j}(A_j).
\]
For every forbidden answer $\beta$, the predicate loss
bounds $\tau(Q_\beta)=\|Q_\beta\|_2^2$ by $o(1)$.
Since $k\leq L$, summing over forbidden answers gives
$\operatorname{err}_{T_n}(\mathsf U_n)=o(1)$ by
\cref{eq:matrix-test-residual}.
\end{proof}
\subsubsection{Completion of the soundness proof}

By \cref{eq:word-test-residual,eq:bit-projection,eq:matrix-test-residual},
all test residuals satisfy
\[
    0\leq\operatorname{err}_T(\mathsf U_n)\leq B_L,
    \qquad B_L:=\max\{4,2^L\},
\]
since all word matrices are unitary and each factor
$P_\beta(A)$ has operator norm at most one.

Suppose, along a subsequence, that
$\mathbb E_{T\sim\nu_n}\operatorname{err}_T(\mathsf U_n)
\geq\varepsilon$ for some $\varepsilon>0$.
Let
\[
    E_n:=\{T:\operatorname{err}_T(\mathsf U_n)
    \geq\varepsilon/2\}.
\]
By boundedness of the residuals,
$\nu_n(E_n)\geq\varepsilon/(2B_L)$.
Thus, by \cref{eq:mean-local-check-loss},
\[
    \mathbb E_{T\sim\nu_n}[\eta_n(T)\mid T\in E_n]
    \leq\frac{2B_L}{\varepsilon}
    \mathbb E_{T\sim\nu_n}\eta_n(T)=o(1).
\]
We may therefore choose $T_n\in E_n$ with
$\eta_n(T_n)=o(1)$, contradicting
\cref{lem:local-test-recovery}.
Consequently,
\[
    \mathbb E_{T\sim\nu_n}\operatorname{err}_T(\mathsf U_n)=o(1),
\]
which establishes \cref{eq:compiler-soundness} and
completes the proof of \cref{thm:game-compiler}.

\section{Extension to Indexed Arithmetic Tables}
\label{sec:indexed-arithmetic-tables}

In the preceding sections, we developed a framework for
testing arithmetic tables using nonlocal games.
\Cref{thm:table-realization-recovery} establishes the
correspondence between arithmetic tables and colored
permutation models, while
\cref{thm:permutation-realization-recovery} establishes
the correspondence between colored permutation models
and unitary matrix models.
Finally, \cref{thm:game-compiler} allows the corresponding
matrix relations to be tested using nonlocal games.

So far, the overall construction has assumed a fixed number
of arithmetic tables.
We now extend this framework to indexed families of
arithmetic tables, where the number of tables may grow
with the input, while the alphabets, coordinate maps, and local
test types remain fixed.

Two parts of the preceding framework already accommodate
this extension:
\begin{itemize}
    \item \cref{cor:indexed-table-recovery} establishes the
    recovery of indexed arithmetic tables from indexed
    families of colors in a colored permutation model.

    \item \cref{thm:game-compiler} allows the number of
    named unitaries to grow, provided that the word lengths
    and the number of queried bits in each test remain
    uniformly bounded.
\end{itemize}

The main task of this section is therefore to extend
\cref{thm:permutation-realization-recovery} to indexed
families of bit functions.
Combining this extension with the preceding results
will allow us to test indexed arithmetic tables with
a common internal period using nonlocal games.

\subsection{Indexed Tables and Public Addresses}
\label{subsec:indexed-tables}

In this subsection, we specify how to query indexed arithmetic
tables. We then introduce addressing unitaries, which will allow
the number of tables to grow while keeping the auxiliary group
fixed and each queried word of bounded length.
As in \cref{sec:matrix-realization}, we apply the
fixed-length bit encoding to the indexed families in
\cref{subsec:indexed-color-extension} and reindex
the resulting binary table families by $i\in[b]$.
\begin{definition}[Table families and indexed queries]
\label[definition]{def:indexed-table-query}
Let $M$ be a positive integer, and for each $i\in[b]$,
let $v_i:\mathbb Z^r\to\mathbb Z^{s_i}$ be a coordinate map
and $L_i$ be a finite index set.
A collection of indexed binary arithmetic tables consists
of functions
\[
    f_{i,\ell}:(\mathbb Z/M\mathbb Z)^{s_i}\to\{0,1\},
    \qquad i\in[b],\ \ell\in L_i.
\]
We call $(f_{i,\ell})_{\ell\in L_i}$ the $i$-th
\emph{table family}.

An \emph{indexed query} is a triple $(i,\ell,b')$, where
\begin{itemize}
    \item $i\in[b]$ specifies the table family and its
    coordinate map $v_i$;
    \item $\ell\in L_i$ specifies a table within that family;
    \item $b'\in\mathbb Z^r$ specifies a coordinate offset.
\end{itemize}
At a uniform sampling point $a\in(\mathbb Z/M\mathbb Z)^r$,
the query reads $f_{i,\ell}(v_i(a+b'))$.
We call the pair $(i,\ell)$ the \emph{public address}
of the query.
\end{definition}

Throughout this section, $b$ and the coordinate maps $(v_i)_{i\in[b]}$
are fixed. For a sequence of indexed table collections,
the index sets $L_{i,n}$ may vary with $n$, with no uniform
upper bound on their cardinalities assumed.
The verifier specifies $(i,\ell,b')$ without knowing
the sampling point $a$ or the period $M$.
The test distributions and query marginals are as in
\cref{subsec:indexed-color-extension}.

In \cref{subsec:auxiliary-group-relations}, each bit function was
assigned a copy of the auxiliary group. Assigning a separate copy to every public address would
make the number of auxiliary generators and relations grow
with the input, so the soundness argument of
\cref{subsec:matrix-soundness}, which relies on a fixed
auxiliary group, would no longer provide uniform error
bounds.
Instead, we use elements of a finite group to label
the public addresses, and later construct the corresponding
bit matrices using a single fixed auxiliary group.

\begin{definition}[Encoding of public addresses]
\label[definition]{def:public-address-encoding}
Relabel each $L_i$ as $\{0,\ldots,|L_i|-1\}$.
Let $L$ be the smallest power of two with
$L\geq\max\{2,b+1,|L_1|,\ldots,|L_b|\}$, and set
\begin{equation}
    \label{eq:public-address-group}
    P=\mathrm{SL}_3(\mathbb Z),
    \qquad F=\mathrm{SL}_3(\mathbb Z/L\mathbb Z).
\end{equation}
We encode each public address by the group element
\begin{equation}
    \label{eq:public-address-label}
    p_{i,\ell}:=I_3+\ell E_{12}+iE_{13}\in F.
\end{equation}
\end{definition}
The encoding is injective since $i,\ell<L$.
Moreover, $F$ depends only on the public addresses,
not on the period $M$.

Define the symmetric generating set of $P$ by
\begin{equation}
    \label{eq:public-address-generators}
    \mathcal S_P
    :=\{I_3\pm E_{jk}:j,k\in[3],\ j\neq k\},
\end{equation}
and let $\bar s\in F$ denote the reduction of $s\in P$
modulo $L$.

\begin{fact}[Properties of the addressing group]
\label[fact]{fact:addressing-group-properties}
\begin{enumerate}[label=(\roman*)]
    \item $P$ has property~(T)
    \cite[Theorem~1.1]{ershov2010property}.
    \item The reduction map $P\to F$ is surjective.
    In particular, $\{\bar s:s\in\mathcal S_P\}$ generates $F$.
\end{enumerate}
\end{fact}
\medskip
\noindent\textbf{Addressing operations.}
In the honest construction, the indexed bits will be stored
at positions labeled by elements of $F$.
To access a bit at address $p$, we need a unitary that
transfers an operation at the reference position $1_F$
to the position $p$.
Ideally, this unitary is $\rho(p)$, where $\rho$ is a
unitary representation of $F$.

We implement this operation using the following
length-two matrix word.
\begin{definition}[Addressing unitaries]
\label[definition]{def:addressing-unitaries}
Let $(R_h)_{h\in F}$ be a family of unitaries in
$\mathrm U(N)$.
For $p,h\in F$, the \emph{addressing unitary}
at address $p$ with reference label $h$ is defined by
\begin{equation}
    \label{eq:addressing-unitary}
    D_p(h):=R_{ph}R_h^*.
\end{equation}
\end{definition}

In an honest model, taking $R_h=\rho(h)$ gives
\[
    D_p(h)=\rho(ph)\rho(h)^*=\rho(p).
\]
Thus $D_p(h)$ implements the required addressing operation,
independently of the reference label $h$.

In the soundness analysis, however, the family $(R_h)_{h\in F}$
need not form a representation of $F$.
The advantage of using $D_p(h)$ is that we can control
the addressing operations through relations associated
with the fixed generators in \cref{eq:public-address-generators},
rather than through the full multiplication relations of $F$.
As we will see in \cref{subsec:indexed-matrix-soundness},
together with property~(T) of $P$ (\cref{fact:addressing-group-properties}), these relations yield averaged
commutation estimates uniformly over all addresses $p\in F$.

\subsection{Auxiliary group for indexed tables}
\label{subsec:indexed-auxiliary-group}

The matrix realization in
\cref{thm:permutation-realization-recovery}
uses a separate copy of the auxiliary group $J$
for each bit function.
To extend this construction to indexed tables as in
\cref{cor:indexed-table-recovery}, we construct a single
fixed auxiliary group, independent of the sizes of
the index sets $L_i$.
In this group, we construct two fixed words
$\widehat{\mathsf X}$ and $\widehat{\mathsf Z}$ so
that the bit at public address $p=p_{i,\ell}$
(\cref{eq:public-address-label}) can be encoded by
\[
    [\widehat{\mathsf Z},
    D_p(h)\widehat{\mathsf X}D_p(h)^*],
\]
where $D_p(h)$ is given by \cref{eq:addressing-unitary}.
We also construct fixed words $\rho_s$ for realizing
the translations $D_{\bar s}(h)$, $s\in\mathcal S_P$.

\begin{definition}[Auxiliary group]
\label[definition]{def:indexed-auxiliary-group}
Let $\mathcal S$ and $\mathcal S_P$ be the
generating sets of $K$ and $P$ given in
\cref{fact:sampling-generators,eq:public-address-generators},
respectively.
Let $\mathcal L$ be the following set of
distinct formal symbols:
\[
    \mathcal L
    :=
    \{\mathsf X,\mathsf Z\}
    \cup
    \{T_k:k\in\mathcal S\cup\mathcal S^{-1}\}
    \cup
    \{L_s:s\in\mathcal S_P\}.
\]
Let $R_\Gamma:=\mathbb Z\langle\mathcal L\rangle$
be the free associative ring on $\mathcal L$
(\cref{def:free-associative-ring}).
Define the auxiliary group
\[
    \Gamma:=\mathrm{St}_8(R_\Gamma)
\]
as in \cref{def:steinberg-group}, with generating set
\[
    \mathcal S_\Gamma
    :=
    \{u_{ij}(a):i,j\in[8],\ i\neq j,\
    a\in\{1\}\cup\mathcal L\},
\]
as given by \cref{fact:steinberg-property-T}.
\end{definition}

\begin{fact}
\label[fact]{fact:indexed-auxiliary-group}
The group $\Gamma$ has property (T) and admits
a finite presentation
\[
    \Gamma
    =
    \langle\mathcal S_\Gamma
    \mid\mathcal R_\Gamma\rangle.
\]
Both $\mathcal S_\Gamma$ and $\mathcal R_\Gamma$
are independent of $F$.
\end{fact}

\begin{proof}
Property (T) follows from
\cref{fact:steinberg-property-T}.
Since $R_\Gamma$ is a finitely presented ring,
the finite presentation of $\Gamma$ follows from
Krsti\'c and McCool~\cite[~Theorem 3]{km}.
A finitely presented group admits a finite
presentation on any finite generating set,
in particular on $\mathcal S_\Gamma$.
Since $\mathcal S$ and $\mathcal S_P$ are independent
of $F$, so are $\mathcal L$ and $\Gamma$.
Consequently, both $\mathcal S_\Gamma$ and
$\mathcal R_\Gamma$ can be chosen independently of $F$.
\end{proof}

By \cref{def:indexed-auxiliary-group,fact:indexed-auxiliary-group},
we have a fixed auxiliary group $\Gamma$ generated
by the elementary symbols
$u_{ij}(a)\in\mathcal S_\Gamma$.
Using these generators, we now construct the words
$\widehat{\mathsf X}$, $\widehat{\mathsf Z}$,
and $\rho_s$ that realize the matrix operations
associated with $\mathsf X$, $\mathsf Z$,
and $L_s$, respectively.
To this end, we first describe how the generators
$u_{ij}(a)\in\mathcal S_\Gamma$
are realized as matrices.

\begin{definition}[Matrix realization of $\Gamma$]
\label[definition]{def:auxiliary-matrix-realization}
For any matrix dimension $D\geq 1$, let
\[
    \varphi:\mathcal L
    \longrightarrow\mathbb F_3^{D\times D}.
\]
be an arbitrary function mapping each formal
symbol $x\in\mathcal L$ to a matrix $\varphi(x)$.
For each $a\in R_\Gamma$, define $\varphi(a)$
by replacing each formal symbol $x\in\mathcal L$
in $a$ with the matrix $\varphi(x)$, and $1$ with
$I_D$.
Moreover, for all $a,b\in R_\Gamma$,
\[
    \varphi(1)=I_D,\qquad
    \varphi(a+b)=\varphi(a)+\varphi(b),\qquad
    \varphi(ab)=\varphi(a)\varphi(b).
\]
Define the matrix realization $\pi_\varphi$ on
each Steinberg symbol $u_{ij}(a)$, $a\in R_\Gamma$, by
\begin{equation}
    \label{eq:steinberg-matrix-realization}
    \pi_\varphi(u_{ij}(a))
    :=
    I_{8D}+E_{ij}\otimes\varphi(a).
\end{equation}
\end{definition}

The matrices in \cref{eq:steinberg-matrix-realization}
satisfy the Steinberg relations in
\cref{def:steinberg-group}.
Hence $\pi_\varphi$ defines a representation
$\pi_\varphi:\Gamma\to\mathrm{GL}_{8D}(\mathbb F_3)$.

To construct $\widehat{\mathsf X}$,
$\widehat{\mathsf Z}$, and $\rho_s$ using the
matrix realization in
\cref{def:auxiliary-matrix-realization},
we first construct an intermediate word
$W_{ij}(a,b)$.
\begin{lemma}[Diagonal block words]
\label{lem:auxiliary-diagonal-word}
For distinct $i,j\in[8]$ and $a,b\in R_\Gamma$,
define the word in $\Gamma$
\begin{equation}
    \label{eq:auxiliary-diagonal-word}
    W_{ij}(a,b)
    :=
    u_{ij}(a)u_{ji}(-b)u_{ij}(a)
    u_{ij}(-1)u_{ji}(1)u_{ij}(-1).
\end{equation}
Let $\pi_\varphi$ be a matrix realization as in
\cref{def:auxiliary-matrix-realization} and write
$A:=\varphi(a)$, $B:=\varphi(b)$.
If $AB=BA=I_D$, then
\begin{equation}
    \label{eq:auxiliary-diagonal-realization}
    \pi_\varphi(W_{ij}(a,b))
    =
    I_{8D}+E_{ii}\otimes(A-I_D)
    +E_{jj}\otimes(B-I_D).
\end{equation}
\end{lemma}

\begin{proof}
By \cref{eq:steinberg-matrix-realization},
$\pi_\varphi(W_{ij}(a,b))$ acts as the identity
outside blocks $i$ and $j$.
On blocks $i$ and $j$, a direct calculation using
$AB=BA=I_D$ gives
\[
    \begin{pmatrix}
        0&A\\
        -B&0
    \end{pmatrix}
    \begin{pmatrix}
        0&-I_D\\
        I_D&0
    \end{pmatrix}
    =
    \begin{pmatrix}
        A&0\\
        0&B
    \end{pmatrix},
\]
where the two matrices on the left correspond
to the first and last three factors of
$W_{ij}(a,b)$, respectively.
\end{proof}

\begin{definition}[Auxiliary words]
\label[definition]{def:auxiliary-words}
Using the words $W_{ij}(a,b)$ from
\cref{eq:auxiliary-diagonal-word}, define
\begin{equation}
    \label{eq:bit-storage-word}
    \widehat a
    :=
    \prod_{j=1}^4 W_{2j-1,2j}(a,a),
    \qquad a\in\{\mathsf X,\mathsf Z\}.
\end{equation}

By \cref{eq:public-address-generators}, every
$s\in\mathcal S_P$ can be written as
$s=[s_1,s_2]$ with $s_1,s_2\in\mathcal S_P$,
since for distinct $i,j,k\in[3]$ and
$\epsilon\in\{-1,1\}$,
\[
    [I_3+\epsilon E_{ij},I_3+E_{jk}]
    =I_3+\epsilon E_{ik}.
\]
Fix such $s_1,s_2$ for each $s\in\mathcal S_P$,
and distinct indices $j_i,k_i\in[8]\setminus\{i\}$
for each $i\in[8]$. Define
\begin{equation}
    \label{eq:address-translation-word}
    \rho_s
    :=
    \prod_{i=1}^8
    \big[
        W_{i j_i}(L_{s_1},L_{s_1^{-1}}),
        W_{i k_i}(L_{s_2},L_{s_2^{-1}})
    \big].
\end{equation}
\end{definition}

\begin{lemma}[Matrix realizations of auxiliary words]
\label{lem:auxiliary-word-realization}
Let $\pi_\varphi$ be the matrix realization given by
\cref{eq:steinberg-matrix-realization}.
For the words $\widehat a$ and $\rho_s$ in
\cref{eq:bit-storage-word,eq:address-translation-word},
the following hold.
\begin{enumerate}[label=(\roman*)]
    \item For $a\in\{\mathsf X,\mathsf Z\}$,
    if $\varphi(a)^2=I_D$, then
    \begin{equation}
        \label{eq:bit-storage-word-realization}
        \pi_\varphi(\widehat a)
        =I_8\otimes\varphi(a).
    \end{equation}
    \item Let $P$ and $\mathcal S_P$ be as in
\cref{eq:public-address-group,eq:public-address-generators}.
If $\lambda:P\to\mathrm{GL}_D(\mathbb F_3)$
is a representation with
$\varphi(L_t)=\lambda(t)$ for all
$t\in\mathcal S_P$, then
    \begin{equation}
        \label{eq:address-translation-word-realization}
        \pi_\varphi(\rho_s)
        =I_8\otimes\varphi(L_s),
        \qquad s\in\mathcal S_P.
    \end{equation}
\end{enumerate}
\end{lemma}

\begin{proof}
(i) By \cref{eq:auxiliary-diagonal-realization},
$\pi_\varphi(W_{2j-1,2j}(a,a))$ equals
$\varphi(a)$ on blocks $2j-1,2j$ and the identity
on the remaining blocks. Since the four pairs
partition $[8]$, their product in
\cref{eq:bit-storage-word}
gives \cref{eq:bit-storage-word-realization}.

(ii) Since $\varphi(L_{t^{-1}})=\varphi(L_t)^{-1}$,
\cref{eq:auxiliary-diagonal-realization} implies that
the two words in the $i$-th commutator of
\cref{eq:address-translation-word} are realized by
block-diagonal matrices equal to the identity
outside blocks $i,j_i$ and $i,k_i$, respectively.
On block $i$, they equal $\lambda(s_1)$ and
$\lambda(s_2)$, respectively.
Since $i,j_i,k_i$ are distinct, their commutator
is the identity except at block $i$, where it equals
\[
    [\lambda(s_1),\lambda(s_2)]
    =\lambda(s)=\varphi(L_s).
\]
Taking the product over $i\in[8]$ gives
\cref{eq:address-translation-word-realization}.
\end{proof}

\subsection{Indexed matrix models and test relations}
\label{subsec:indexed-matrix-model}

Having constructed the auxiliary words in
\cref{eq:bit-storage-word,eq:address-translation-word},
we now extend the UMM in
\cref{eq:unitary-matrix-model} to the indexed tables
in \cref{def:indexed-table-query} and specify the
corresponding test relations.

\begin{definition}[Indexed unitary matrix model]
\label[definition]{def:indexed-unitary-matrix-model}
Let $F$ be as in \cref{eq:public-address-group}.
An indexed UMM is a tuple
\begin{equation}
    \label{eq:indexed-unitary-matrix-model}
    \mathsf U=
    \bigl(
        N,(U_k)_{k\in\mathcal S},
        (U_t)_{t\in\mathcal S_\Gamma},
        (R_h)_{h\in F}
    \bigr),
\end{equation}
where $N$ is a positive integer and all matrices
belong to $\mathrm U(N)$.
We evaluate words over $\mathcal S\cup\mathcal S_\Gamma$
and their inverses as in \cref{eq:unitary-word-evaluation}.

Let $U_{\widehat{\mathsf X}}$ and
$U_{\widehat{\mathsf Z}}$ be the evaluations of the
words in \cref{eq:bit-storage-word}.
For each public address $p_{i,\ell}$ in
\cref{eq:public-address-label} and $h\in F$,
define the indexed bit matrix
\begin{equation}
    \label{eq:indexed-bit-matrix}
    Z_{i,\ell}(h)
    :=
    \big[
        U_{\widehat{\mathsf Z}},
        D_{p_{i,\ell}}(h)
        U_{\widehat{\mathsf X}}
        D_{p_{i,\ell}}(h)^*
    \big].
\end{equation}
As in \cref{eq:queried-bit-matrices},
define
\begin{equation}
    \label{eq:indexed-queried-bit-matrix}
    A_{i,\ell,b'}(h)
    :=
    U_{w(b')}Z_{i,\ell}(h)U_{w(b')}^*,
\end{equation}
where $w(b')$ is defined in \cref{eq:coordinate-word}.
\end{definition}

We will show in \cref{subsec:indexed-matrix-completeness}
how \cref{eq:indexed-bit-matrix} realizes the indexed
bits in the honest construction.

To extend the normalization relations in
\cref{eq:structural-normalization}, we define the
following conjugation words.

\begin{definition}[Conjugation words]
\label[definition]{def:indexed-conjugation-words}
For each pair of distinct indices $i,j\in[8]$, fix
distinct $q,r\in[8]\setminus\{i,j\}$.
For $k\in\mathcal S\cup\mathcal S^{-1}$ and
$t=u_{ij}(a)\in\mathcal S_\Gamma$, define
\begin{equation}
    \label{eq:indexed-normalization-word}
    w_{k,t}:=
    \begin{cases}
        \big[
            [u_{iq}(T_{k^{-1}}),u_{qr}(\mathsf Z)],
            u_{rj}(T_k)
        \big], & a=\mathsf Z,\\
        t, & a\neq\mathsf Z.
    \end{cases}
\end{equation}
\end{definition}

By the Steinberg relations in
\cref{def:steinberg-group}, in $\Gamma$, we have
\begin{equation}
    \label{eq:indexed-normalization-word-identity}
    \begin{aligned}
        w_{k,u_{ij}(\mathsf Z)}=[u_{ir}(T_{k^{-1}}\mathsf Z),u_{rj}(T_k)]=u_{ij}(T_{k^{-1}}\mathsf ZT_k)
    \end{aligned}
\end{equation}

Having defined the indexed bit matrices and conjugation
words in \cref{eq:indexed-bit-matrix,eq:indexed-normalization-word},
we now extend the structural relations in
\cref{def:structural-relations} and the local matrix tests
in \cref{eq:matrix-test-residual} to indexed UMMs.
\begin{definition}[Test relations for indexed UMMs]
\label[definition]{def:indexed-test-relations}
Let $\mathsf U$ be as in
\cref{eq:indexed-unitary-matrix-model}.
We test the following relations, where in (iv)--(v)
$i\in[b]$, $\ell\in L_i$, and $h\in F$.

\begin{enumerate}[label=(\roman*),nosep]
    \item \emph{Group relations.}
    Using the presentations in
    \cref{eq:sampling-group-presentation,fact:indexed-auxiliary-group},
    write each defining relation as $u=v$ and test
    \begin{equation}
        \label{eq:indexed-group-relations}
        U_u=U_v,
        \qquad (u=v)\in\mathcal R_G\cup\mathcal R_\Gamma.
    \end{equation}

    \item \emph{Normalization relations.}
    With $w_{k,t}$ as in
    \cref{eq:indexed-normalization-word}, test
    \begin{equation}
        \label{eq:indexed-normalization-relations}
        U_kU_tU_k^*=U_{w_{k,t}},
        \quad k\in\mathcal S\cup\mathcal S^{-1},\
        t\in\mathcal S_\Gamma.
    \end{equation}

    \item \emph{Public address relations.}
    With $\rho_s$ as in
    \cref{eq:address-translation-word}, test
    \begin{equation}
        \label{eq:indexed-address-relations}
        R_{\bar s h}=U_{\rho_s}R_h,
        \qquad s\in\mathcal S_P,\ h\in F.
    \end{equation}

    \item \emph{Bit involution and centrality.}
    As in
    \cref{eq:structural-bit-involution,eq:structural-bit-centrality},
    test
    \begin{align}
        Z_{i,\ell}(h)^2&=I_N,
        \label{eq:indexed-bit-involution}\\
        Z_{i,\ell}(h)U_t&=U_tZ_{i,\ell}(h),
        \qquad t\in\mathcal S_\Gamma.
        \label{eq:indexed-bit-centrality}
    \end{align}

    \item \emph{Coordinate invariance.}
    As in \cref{eq:matrix-coordinate-invariance}, test
    \begin{equation}
        \label{eq:indexed-matrix-coordinate-invariance}
        U_wZ_{i,\ell}(h)U_w^*=Z_{i,\ell}(h),
        \qquad w\in\mathcal W_i.
    \end{equation}

    \item \emph{Local predicates.}
    For an instance $\xi$ of $T\in\mathcal T$ with
    queries $(i_j,\ell_j,b^{(j)})_{j\in[m]}$ and
    predicate $F_T$, set
    $A_j(h):=A_{i_j,\ell_j,b^{(j)}}(h)$ as in
    \cref{eq:indexed-queried-bit-matrix}.
    Using
    \cref{eq:bit-projection,eq:forbidden-product-relations},
    test
    \begin{equation}
        \label{eq:indexed-local-matrix-relations}
        \prod_{j=1}^{m}P_{\beta_j}(A_j(h))=0,
        \quad \beta\in\{0,1\}^m,\ F_T(\beta)=0,
        \quad h\in F.
    \end{equation}
    As in \cref{eq:matrix-test-residual}, define
\begin{equation}
    \label{eq:indexed-matrix-test-residual}
    \operatorname{err}_{T_\xi}(\mathsf U;h)
    :=
    \sum_{\substack{\beta\in\{0,1\}^m\\ F_T(\beta)=0}}
    \left\|
        \prod_{j=1}^{m}P_{\beta_j}(A_j(h))
    \right\|_2^2.
\end{equation}
\end{enumerate}
\end{definition}

\noindent\textbf{Sampling.}
Let $\nu_T$ and $\mu_{T,j}$ be the distributions in
\cref{subsec:indexed-color-extension}, with $n$ omitted.
In all tests involving $h$, sample $h\in F$ uniformly
and independently of the other indices.
In \cref{eq:indexed-address-relations}, sample
$s\in\mathcal S_P$ uniformly.
For each $T\in\mathcal T$ and query position $j$ of
coordinate-map type $i$, sample $\ell\sim\mu_{T,j}$ in
\cref{eq:indexed-bit-involution,eq:indexed-bit-centrality,eq:indexed-matrix-coordinate-invariance}.
In \cref{eq:indexed-local-matrix-relations}, sample
$\xi\sim\nu_T$, using the \emph{same $h$}
for all queries in $\xi$.

Having specified the test relations in
\cref{def:indexed-test-relations}, we now extend the
correspondence between CPMs and UMMs in
\cref{thm:permutation-realization-recovery} to the
indexed colors in \cref{subsec:indexed-color-extension}.

\begin{theorem}[Realization and recovery of indexed colored permutation models]
\label[theorem]{thm:indexed-permutation-realization-recovery}
Fix the coordinate maps $(v_i)_{i=1}^b$ and the finite
collection of local test types $\mathcal T$.
No uniform bound on $|L_i|$ is assumed.

\begin{enumerate}[label=(\roman*),nosep]
    \item \textbf{Completeness.}
    Let
    $\mathsf P=(X,(\sigma_k)_{k\in\mathcal S},
    (c_{i,\ell})_{i\in[b],\ell\in L_i})$
    be a CPM with binary colors indexed as in
    \cref{subsec:indexed-color-extension}, satisfying
    \cref{eq:matrix-completeness-group-relations}.
    Then there exists an indexed UMM $\mathsf U$ satisfying
    (i)--(iv) of \cref{def:indexed-test-relations} exactly.
    Moreover, for every $h\in F$, $i\in[b]$,
    $\ell\in L_i$, $w\in\mathcal W_i$, and instance
    $\xi$ of $T\in\mathcal T$,
    \begin{align}
        \label{eq:indexed-matrix-completeness-coordinate-invariance}
        \|U_w Z_{i,\ell}(h)U_w^*-Z_{i,\ell}(h)\|_2^2
        &=4\Pr_{x\sim X}
        [c_{i,\ell}(\sigma_w(x))\neq c_{i,\ell}(x)],\\
        \label{eq:indexed-matrix-completeness-local-tests}
        \operatorname{err}_{T_\xi}(\mathsf U;h)
        &=\Pr[T_\xi^{\mathrm{col}}(\mathsf P)=0],
    \end{align}
   where $\operatorname{err}_{T_\xi}(\mathsf U;h)$
is defined in \cref{eq:indexed-matrix-test-residual}.

    \item \textbf{Soundness.}
    Let $(\mathsf U_n)_{n\geq1}$ be a sequence of
    indexed UMMs with index sets $L_{i,n}$ and
    corresponding groups $F_n$ as in
    \cref{eq:public-address-group}.
    Suppose that each mean squared error in (i)--(v) of
    \cref{def:indexed-test-relations} tends to zero and,
    for every $T\in\mathcal T$,
    \begin{equation}
        \label{eq:indexed-matrix-soundness-local-tests}
        \mathbb E_{\xi\sim\nu_{T,n},\,h\sim\operatorname{Unif}(F_n)}
        \operatorname{err}_{T_\xi}(\mathsf U_n;h)
        =o(1).
    \end{equation}
    The expectations use the sampling rules following
    \cref{def:indexed-test-relations}.
    Then, along a subsequence (reindexed by $n$),
    there exist indexed CPMs
    $\mathsf P_n=(X_n,(\sigma_{k,n})_{k\in\mathcal S},
    (c_{i,n,\ell})_{i\in[b],\ell\in L_{i,n}})$
satisfying the group relations in
\cref{eq:soundness-group-relations} and the averaged
conditions in
\cref{eq:indexed-color-invariance,eq:indexed-local-tests}.
\end{enumerate}
\end{theorem}

The two parts are proved in
\cref{subsec:indexed-matrix-completeness,subsec:indexed-matrix-soundness},
respectively.

\subsection{Completeness of
\cref{thm:indexed-permutation-realization-recovery}}
\label{subsec:indexed-matrix-completeness}

As in \cref{lem:finite-bit-realization}, we represent
each point $x$ of a CPM by a subspace $B_x$ of the
same nonzero dimension. The difference is that the
indexed bits are now realized by
\cref{eq:indexed-bit-matrix} using the single
auxiliary group $\Gamma$.

\begin{lemma}[Finite-dimensional realization of indexed bit functions]
\label[lemma]{lem:indexed-finite-bit-realization}
Let $\mathsf P$ be a CPM as in part (i) of
\cref{thm:indexed-permutation-realization-recovery}.
By \cref{eq:matrix-completeness-group-relations},
$xk:=\sigma_w(x)$ is well defined for every $k\in K$,
where $w$ is any word representing $k$.

There exists an indexed UMM $\mathsf U$ on a space
$\mathcal H=\bigoplus_{x\in X}B_x$, where all $B_x$
have the same nonzero dimension, satisfying
(i)--(iv) of \cref{def:indexed-test-relations}
exactly and
\begin{align}
    \label{eq:indexed-honest-bit-matrix}
    Z_{i,\ell}(h)|_{B_x}
    &=(-1)^{c_{i,\ell}(x)}I_{B_x},\\
    \label{eq:indexed-honest-sampling-action}
    U_kB_x&=B_{xk^{-1}},
\end{align}
for $x\in X$, $i\in[b]$, $\ell\in L_i$, $h\in F$,
and $k\in K$.
\end{lemma}

The proof is deferred to
\cref{app:indexed-finite-bit-realization}.

\begin{proof}[Proof of completeness in
\cref{thm:indexed-permutation-realization-recovery}]
Apply \cref{lem:indexed-finite-bit-realization}
to the given CPM $\mathsf P$.
By \cref{eq:indexed-honest-bit-matrix,eq:indexed-honest-sampling-action},
the analogue of \cref{eq:honest-translated-bit} is
\begin{equation}
    \label{eq:indexed-honest-translated-bit}
    (U_wZ_{i,\ell}(h)U_w^*)|_{B_x}
    =(-1)^{c_{i,\ell}(\sigma_w(x))}I_{B_x}.
\end{equation}
Since all $B_x$ have equal dimensions, each block
has normalized trace weight $1/|X|$. As in
\cref{eq:matrix-completeness-coordinate-invariance},
\[
    \|U_wZ_{i,\ell}(h)U_w^*-Z_{i,\ell}(h)\|_2^2
    =4\Pr_{x\sim X}
    [c_{i,\ell}(\sigma_w(x))\neq c_{i,\ell}(x)].
\]

For each test instance $\xi$ with queries
$(i_j,\ell_j,b^{(j)})_{j\in[m]}$, by
\cref{eq:indexed-queried-bit-matrix,eq:indexed-honest-translated-bit},
\[
    A_j(h)|_{B_x}
    =(-1)^{c_{i_j,\ell_j}(\sigma_{w(b^{(j)})}(x))}
    I_{B_x}.
\]
Thus the queried bit matrices commute and give the
answers to $T_\xi^{\mathrm{col}}$ at $x$.
By \cref{eq:matrix-test-rejection-probability,eq:indexed-matrix-test-residual},
\[
    \operatorname{err}_{T_\xi}(\mathsf U;h)
    =\Pr[T_\xi^{\mathrm{col}}(\mathsf P)=0].
\]
This proves
\cref{eq:indexed-matrix-completeness-coordinate-invariance,eq:indexed-matrix-completeness-local-tests}.
\end{proof}

\subsection{Soundness of
\cref{thm:indexed-permutation-realization-recovery}}
\label{subsec:indexed-matrix-soundness}

Let $(\mathsf U_n)_{n\geq1}$ be a sequence of
indexed UMMs satisfying the assumptions in part (ii) of
\cref{thm:indexed-permutation-realization-recovery}.
As in \cref{subsec:matrix-soundness}, we recover
a commutative algebra and a CPM, and then transfer
the matrix tests to the CPM.
The additional task is to recover the indexed bit
matrices $Z_{i,\ell}(h)$ in \cref{eq:indexed-bit-matrix}
in a common commutative algebra, with vanishing
error averaged over $\ell\sim\mu_{T,j,n}$ and
uniform $h\in F_n$. We then select a single
$h_n\in F_n$ for all tests.

\subsubsection{Step 1. Recovery of a commutative algebra}
\label{subsubsec:indexed-algebra-recovery}

\noindent\textbf{Recovery of the approximate commutant.}
Let $\mathcal L_n$ and $\mathcal E_n$ be as in
\cref{eq:commutator-laplacian}, using the auxiliary
unitaries $(U_{t,n})_{t\in\mathcal S_\Gamma}$.
By \cref{fact:indexed-auxiliary-group,eq:indexed-group-relations},
part (i) of the proof of
\cref{prop:commutative-algebra-recovery} applies
with $\Gamma$ in place of $\widehat J^b$ and gives
\cref{eq:approximate-spectral-gap}.
Hence \cref{lem:approximate-commutant-recovery}
gives a matrix algebra $\mathcal C_n$ satisfying
\cref{eq:approximate-commutant-distance,eq:approximate-commutant-uniformity}.

Let $\mathcal Z_n$ be the center of $\mathcal C_n$,
as in \cref{eq:recovered-commutative-center}.
Using \cref{eq:indexed-normalization-relations},
part (iii) of the same proof gives the approximate
normalization estimates in
\cref{eq:commutant-approximate-normalization,eq:approximate-algebra-normalization}
for all $k\in\mathcal S\cup\mathcal S^{-1}$.
The algebras $\mathcal C_n$ and $\mathcal Z_n$
are common to all $i,\ell,h$, and the bounds above
are independent of the size of $F_n$.
To recover the indexed bit matrices in
\cref{eq:indexed-bit-matrix}, we first control
the commutation of $D_p(h)$ with $\mathcal C_n$
using the public address relations in
\cref{eq:indexed-address-relations}.

\begin{lemma}[Approximate commutation of addressing unitaries]
\label[lemma]{lem:indexed-address-commutation}
Let $\mathcal C_n$ be the matrix algebra satisfying
\cref{eq:approximate-commutant-distance,eq:approximate-commutant-uniformity}
for $(U_{t,n})_{t\in\mathcal S_\Gamma}$.
The addressing unitaries in \cref{eq:addressing-unitary}
satisfy
\begin{equation}
    \label{eq:indexed-address-commutation}
    \max_{p\in F_n}
    \sup_{\substack{A\in\mathcal C_n\\
                    \|A\|_{\mathrm{op}}\leq1}}
    \mathbb E_{h\sim F_n}
    \|D_p(h)A-AD_p(h)\|_2^2=o(1).
\end{equation}
\end{lemma}

\begin{proof}
Suppress the subscript $n$ and fix
$A\in\mathcal C$ with $\|A\|_{\mathrm{op}}\leq1$.
For $h\in F$, define
\[
    f_A(h):=R_h^*AR_h.
\]
Since each $\rho_s$ in \cref{eq:address-translation-word}
is a fixed word over $\mathcal S_\Gamma$, by
\cref{eq:approximate-commutant-uniformity},
\[
    \|U_{\rho_s}^*AU_{\rho_s}-A\|_2=o(1)
\]
uniformly in $A$ and $s\in\mathcal S_P$.
Consequently,
\[
    \begin{aligned}
        \|f_A(\bar s h)-f_A(h)\|_2
        &\leq 2\|R_{\bar s h}-U_{\rho_s}R_h\|_2\\
        &\quad+\|U_{\rho_s}^*AU_{\rho_s}-A\|_2.
    \end{aligned}
\]
By the mean squared error assumption for
\cref{eq:indexed-address-relations},
\[
    \max_{s\in\mathcal S_P}
    \mathbb E_{h\sim F}
    \|f_A(\bar s h)-f_A(h)\|_2^2=o(1),
\]
uniformly in $A$.

The group $P$ acts on matrix-valued functions on $F$ by
\[
    (\pi(s)f)(h)=f(\bar s^{-1}h),\qquad s\in P.
\]
This is a unitary representation for the norm
$\|f\|_{L^2}^2=\mathbb E_{h\sim F}\|f(h)\|_2^2$.
Its invariant functions are precisely the constant
functions, since $P\to F$ is surjective by
\cref{fact:addressing-group-properties}.
Let $\bar f_A:=\mathbb E_{h\sim F}f_A(h)$.
By \cref{fact:quantitative-property-T,fact:addressing-group-properties},
for a constant $\kappa_P>0$ independent of $F$,
\[
    \mathbb E_{h\sim F}\|f_A(h)-\bar f_A\|_2^2
    \leq \kappa_P^{-2}
    \max_{s\in\mathcal S_P}
    \mathbb E_{h\sim F}
    \|f_A(\bar s h)-f_A(h)\|_2^2=o(1).
\]

Finally, by \cref{eq:addressing-unitary},
multiplying $D_p(h)A-AD_p(h)$ by $R_{ph}^*$ on
the left and $R_h$ on the right gives
$f_A(h)-f_A(ph)$. Hence
\[
    \begin{aligned}
        &\mathbb E_{h\sim F}\|D_p(h)A-AD_p(h)\|_2^2\\
        &=\mathbb E_{h\sim F}\|f_A(ph)-f_A(h)\|_2^2\\
        &\leq 4\mathbb E_{h\sim F}\|f_A(h)-\bar f_A\|_2^2
        =o(1),
    \end{aligned}
\]
where the inequality uses that $ph$ is uniform in
$F$ for every fixed $p\in F$.
All bounds are uniform in $p$ and $A$, establishing
\cref{eq:indexed-address-commutation}.
\end{proof}
Having controlled $D_p(h)$ in
\cref{eq:indexed-address-commutation}, we now extend
the bit recovery estimate in \cref{eq:recovered-bit-matrices}
to the indexed bit matrices $Z_{i,\ell}(h)$.

\begin{proposition}[Recovery of indexed bit matrices]
\label[proposition]{prop:indexed-bit-matrix-recovery}
There exist Hermitian unitaries
$\widetilde Z_{i,\ell}(h)\in\mathcal Z_n$
for all $i\in[b]$, $\ell\in L_{i,n}$ and $h\in F_n$,
such that for every $T\in\mathcal T$ and query
position $j$ of coordinate-map type $i$,
\begin{equation}
    \label{eq:recovered-indexed-bit-matrices}
    \mathbb E_{\substack{\ell\sim\mu_{T,j,n}\\h\sim F_n}}
    \|Z_{i,\ell}(h)-\widetilde Z_{i,\ell}(h)\|_2^2=o(1).
\end{equation}
\end{proposition}

\begin{proof}
Suppress the subscript $n$ and fix $T,j$.
Write $\mathbb E_{\ell,h}$ for the expectation over
independent $\ell\sim\mu_{T,j}$ and $h\sim F$, and set
$Z:=Z_{i,\ell}(h)$. By
\cref{eq:indexed-bit-centrality,eq:commutator-laplacian},
$\mathbb E_{\ell,h}\mathcal E(Z)=o(1)$.
Hence \cref{eq:approximate-commutant-distance} gives
\[
    \mathbb E_{\ell,h}
    \|Z-E_{\mathcal C}(Z)\|_2^2=o(1).
\]
For any $V\in\mathrm U(\mathcal C)$, expanding the
word in \cref{eq:indexed-bit-matrix} gives, with
$p=p_{i,\ell}$,
\[
    \begin{aligned}
        \|ZV-VZ\|_2
        &\leq 2\sum_{a\in\{\mathsf X,\mathsf Z\}}
        \|U_{\widehat a}V-VU_{\widehat a}\|_2\\
        &\quad+4\|D_p(h)V-VD_p(h)\|_2.
    \end{aligned}
\]
Since $\widehat{\mathsf X}$ and $\widehat{\mathsf Z}$
are fixed words in \cref{eq:bit-storage-word}, by
\cref{eq:approximate-commutant-uniformity,eq:indexed-address-commutation},
\[
    \sup_{V\in\mathrm U(\mathcal C)}
    \mathbb E_{\ell,h}\|ZV-VZ\|_2^2=o(1).
\]
Using the Haar integral formula in the proof of
\cref{eq:distance-to-algebra-center}, we obtain
\[
    \begin{aligned}
        &\mathbb E_{\ell,h}\|Z-E_{\mathcal Z}(Z)\|_2^2\\
        &\leq 2\mathbb E_{\ell,h}\|Z-E_{\mathcal C}(Z)\|_2^2
        +2\int_{\mathrm U(\mathcal C)}
        \mathbb E_{\ell,h}\|ZV-VZ\|_2^2\,dV
        =o(1).
    \end{aligned}
\]

As in part (ii) of the proof of
\cref{prop:commutative-algebra-recovery}, define
\[
    B:=\frac{E_{\mathcal Z}(Z)+E_{\mathcal Z}(Z)^*}{2},
    \qquad
    \widetilde Z_{i,\ell}(h):=\operatorname{sgn}(B),
\]
where $\operatorname{sgn}(0)=1$. Then
$\widetilde Z_{i,\ell}(h)\in\mathcal Z$ is a
Hermitian unitary, and the same rounding estimates give
\[
    \begin{aligned}
        \|\widetilde Z_{i,\ell}(h)-Z\|_2
        &\leq \|I_N-Z^2\|_2+3\|B-Z\|_2\\
        &\leq 3\bigl(\|Z-E_{\mathcal Z}(Z)\|_2
        +\|I_N-Z^2\|_2\bigr).
    \end{aligned}
\]
Taking mean squares and using
\cref{eq:indexed-bit-involution} gives
\cref{eq:recovered-indexed-bit-matrices}.
The construction of $\widetilde Z_{i,\ell}(h)$
is independent of $T,j$, so the same matrices
satisfy the estimate for every query marginal.
\end{proof}

\subsubsection{Step 2. Recovery of an indexed colored permutation model}
\label{subsubsec:indexed-permutation-recovery}

We first select a single $h_n\in F_n$ for the
entire indexed CPM.
By \cref{eq:recovered-indexed-bit-matrices,eq:indexed-matrix-soundness-local-tests}
and the mean squared error assumption for
\cref{eq:indexed-matrix-coordinate-invariance}, each of
the quantities below, with $h$ in place of $h_n$,
has expectation $o(1)$ over uniform $h\in F_n$.
Since the number of test types $T$, query positions
$j$ and coordinate stabilizer words $w\in\mathcal W_i$ is fixed,
averaging their sum gives a single $h_n$ such that
\begin{align}
    \label{eq:indexed-fixed-reference-rounding}
    \mathbb E_{\ell\sim\mu_{T,j,n}}
    \|Z_{i,\ell}(h_n)-\widetilde Z_{i,\ell}(h_n)\|_2^2
    &=o(1),\\
    \label{eq:indexed-fixed-reference-coordinate-invariance}
    \mathbb E_{\ell\sim\mu_{T,j,n}}
    \|U_{w,n}Z_{i,\ell}(h_n)U_{w,n}^*-Z_{i,\ell}(h_n)\|_2^2
    &=o(1),\\
    \label{eq:indexed-fixed-reference-local-tests}
    \mathbb E_{\xi\sim\nu_{T,n}}
    \operatorname{err}_{T_\xi}(\mathsf U_n;h_n)
    &=o(1),
\end{align}
for every $T\in\mathcal T$, query position $j$ of
coordinate-map type $i$, and $w\in\mathcal W_i$.

The construction in the proof of
\cref{prop:matrix-permutation-recovery} uses only
$\mathcal Z_n$, the sampling unitaries
$(U_{k,n})_{k\in\mathcal S}$, and the estimate in
\cref{eq:approximate-algebra-normalization}.
Applying the same construction, we obtain a
sampling space $X_n$ with $|X_n|=N_n$, a common
eigenbasis $(\ket{x})_{x\in X_n}$ of $\mathcal Z_n$,
and permutations $(\sigma_{k,n})_{k\in\mathcal S}$
satisfying
\cref{eq:matrix-permutation-transport,eq:within-block-number-preservation}.

As in \cref{eq:recovered-bit-functions}, for $i\in[b]$
and $\ell\in L_{i,n}$, define $c_{i,n,\ell}:X_n\to\{0,1\}$
by
\begin{equation}
    \label{eq:indexed-recovered-bit-functions}
    \widetilde Z_{i,\ell}(h_n)\ket{x}
    =(-1)^{c_{i,n,\ell}(x)}\ket{x},
    \qquad x\in X_n.
\end{equation}
This defines the indexed CPM
\[
    \mathsf P_n=
    \bigl(X_n,(\sigma_{k,n})_{k\in\mathcal S},
    (c_{i,n,\ell})_{i\in[b],\,\ell\in L_{i,n}}\bigr).
\]
\subsubsection{Step 3. Preservation of relations and tests}
\label{subsubsec:indexed-matrix-test-transfer}

It remains to verify
\cref{eq:soundness-group-relations,eq:indexed-color-invariance,eq:indexed-local-tests}
for the recovered CPMs $\mathsf P_n$.

\begin{proof}[Completion of the soundness proof of
\cref{thm:indexed-permutation-realization-recovery}]
\leavevmode

\noindent\textbf{(i) Group relations.}
For every fixed word $w$ representing $1_K$,
\cref{eq:indexed-group-relations} gives
$\|U_{w,n}-I_{N_n}\|_2=o(1)$.
The proof of \cref{eq:matrix-soundness-group-relations}
uses only this estimate and
\cref{eq:matrix-permutation-transport,eq:within-block-number-preservation}.
It therefore establishes \cref{eq:soundness-group-relations}
without modification.

\medskip
\noindent\textbf{(ii) Average color invariance.}
Define $f_{i,n,\ell}(x):=(-1)^{c_{i,n,\ell}(x)}$,
so that by \cref{eq:indexed-recovered-bit-functions},
$D_{f_{i,n,\ell}}=\widetilde Z_{i,\ell}(h_n)$.
Combining
\cref{eq:indexed-fixed-reference-rounding,eq:matrix-permutation-transport},
the analogue of \cref{eq:recovered-translated-bits} is
\begin{equation}
    \label{eq:indexed-recovered-translated-bits}
    \mathbb E_{\ell\sim\mu_{T,j,n}}
    \|U_{w,n}Z_{i,\ell}(h_n)U_{w,n}^*
    -D_{f_{i,n,\ell}\circ\sigma_{w,n}}\|_2^2=o(1)
\end{equation}
for every fixed word $w$ and query position $j$ of
coordinate-map type $i$ in $T\in\mathcal T$.
For $w\in\mathcal W_i$, combining this with
\cref{eq:indexed-fixed-reference-rounding,eq:indexed-fixed-reference-coordinate-invariance}
gives
\[
    \begin{aligned}
        &4\mathbb E_{\ell\sim\mu_{T,j,n}}
        \Pr_{x\sim X_n}
        [c_{i,n,\ell}(\sigma_{w,n}(x))
        \neq c_{i,n,\ell}(x)]\\
        &=\mathbb E_{\ell\sim\mu_{T,j,n}}
        \|D_{f_{i,n,\ell}\circ\sigma_{w,n}}
        -D_{f_{i,n,\ell}}\|_2^2=o(1),
    \end{aligned}
\]
establishing \cref{eq:indexed-color-invariance}.

\medskip
\noindent\textbf{(iii) Average local test failure.}
For an instance $\xi$ of $T\in\mathcal T$ with
queries $(i_j,\ell_j,b^{(j)})_{j\in[m]}$, set
\[
    A_{j,n}:=A_{i_j,\ell_j,b^{(j)}}(h_n),
    \qquad
    B_{j,n}:=D_{f_{i_j,n,\ell_j}
    \circ\sigma_{w(b^{(j)}),n}}.
\]
By
\cref{eq:indexed-queried-bit-matrix,eq:indexed-recovered-translated-bits},
we have
$\mathbb E_{\xi\sim\nu_{T,n}}\|A_{j,n}-B_{j,n}\|_2^2=o(1)$
by the definition of $\mu_{T,j,n}$.
The matrices $B_{j,n}$ realize the queried bits
of $\mathsf P_n$ in the common basis $(\ket{x})_{x\in X_n}$.
Using
\cref{eq:indexed-matrix-test-residual,eq:matrix-color-test-equivalence}
and the same product estimate as in the proof of
\cref{eq:matrix-soundness-local-tests}, we obtain
\[
    \left|
        \operatorname{err}_{T_\xi}(\mathsf U_n;h_n)
        -\Pr[T_\xi^{\mathrm{col}}(\mathsf P_n)=0]
    \right|
    \leq 2^m\sum_{j=1}^m\|A_{j,n}-B_{j,n}\|_2.
\]
Since $m$ is fixed, taking expectations and applying
Cauchy--Schwarz and \cref{eq:indexed-fixed-reference-local-tests}
gives
$\mathbb E_{\xi\sim\nu_{T,n}}\Pr[T_\xi^{\mathrm{col}}(\mathsf P_n)=0]=o(1)$,
establishing \cref{eq:indexed-local-tests}.
\end{proof}

Combining the completeness and soundness proofs in
\cref{subsec:indexed-matrix-completeness,subsec:indexed-matrix-soundness}
completes the proof of
\cref{thm:indexed-permutation-realization-recovery}.

\subsection{Nonlocal games for indexed arithmetic tables}
\label{subsec:indexed-arithmetic-table-testing}

Combining
\cref{cor:indexed-table-recovery,thm:indexed-permutation-realization-recovery}
with the game compiler in \cref{thm:game-compiler},
we obtain the following testing theorem.

\begin{theorem}[Testing indexed arithmetic tables]
\label[theorem]{thm:indexed-arithmetic-table-testing}
Fix the alphabets, coordinate maps and test types
$\mathcal T$ as in \cref{subsec:indexed-color-extension}.
For every choice of finite index sets $(L_i)_i$
and test instance distributions $(\nu_T)_{T\in\mathcal T}$,
there is a two-player one-round game $\mathcal G$
with answer length bounded independently of
$(L_i)_i$ and $(\nu_T)_{T\in\mathcal T}$.
The game is constructed from these data alone,
without knowing the period $M$ or the tables.
The construction is effective for finite rational
test distributions. Write $\omega^*(\mathcal G)$
for its entangled value.

\begin{enumerate}[label=(\roman*),nosep]
    \item \textbf{Completeness.}
    For every collection $\mathsf A$ of indexed
    arithmetic tables,
    \begin{equation}
        \label{eq:indexed-game-completeness}
        \omega^*(\mathcal G)
        \geq 1-C\max_{T\in\mathcal T}
        \mathbb E_{\xi\sim\nu_T}\Pr[T_\xi(\mathsf A)=0],
    \end{equation}
    where $C>0$ is independent of $(L_i)_i$
    and $(\nu_T)_{T\in\mathcal T}$, and the lower bound
    is witnessed by a finite-dimensional strategy.

    \item \textbf{Soundness.}
    For a sequence of such games $\mathcal G_n$,
    if $\omega^*(\mathcal G_n)=1-o(1)$, then along
    a subsequence there exist indexed arithmetic
    tables $\mathsf A_n$ satisfying
    \cref{eq:indexed-table-recovery}.
    Consequently, for every $\varepsilon>0$ there
    exists $\delta>0$, independent of the index
    sets and test distributions, such that if
    \begin{equation}
        \label{eq:indexed-arithmetic-gap}
        \max_{T\in\mathcal T}
        \mathbb E_{\xi\sim\nu_T}\Pr[T_\xi(\mathsf A)=0]
        \geq\varepsilon
        \quad\text{for every }\mathsf A,
    \end{equation}
    then $\omega^*(\mathcal G)\leq1-\delta$.
\end{enumerate}
\end{theorem}

\begin{proof}
Use the fixed-length bit encoding in
\cref{sec:matrix-realization,subsec:indexed-tables}.
Choose among the test relations in
\cref{def:indexed-test-relations}, giving each
fixed relation or test type and query position
positive constant weight, with the remaining
indices sampled as specified there.
The defining relations and the words in
\cref{eq:bit-storage-word,eq:address-translation-word,eq:indexed-normalization-word}
are fixed, as are the offsets in
\cref{eq:coordinate-word}. The addressing word in
\cref{eq:addressing-unitary} has length two.
Thus all word lengths and query counts are uniformly
bounded, and \cref{thm:game-compiler} gives $\mathcal G$
with constant answer length.

\emph{Completeness.}
By \cref{cor:indexed-table-recovery}, the tables
$\mathsf A$ give a CPM satisfying
\cref{eq:completeness-group-relations,eq:completeness-color-invariance,eq:completeness-local-tests}.
Applying \cref{thm:indexed-permutation-realization-recovery},
part (i), gives an indexed UMM satisfying
(i)--(v) of \cref{def:indexed-test-relations} exactly,
by \cref{eq:indexed-matrix-completeness-coordinate-invariance}.
The queried bit matrices are commuting Hermitian
unitaries by
\cref{eq:indexed-honest-translated-bit,eq:indexed-queried-bit-matrix}.
By
\cref{eq:completeness-local-tests,eq:indexed-matrix-completeness-local-tests},
the local matrix residuals equal the arithmetic
test failure probabilities.
Hence \cref{thm:game-compiler} gives
\cref{eq:indexed-game-completeness}.

\emph{Soundness.}
Choose finite strategies with loss $o(1)$.
By \cref{thm:game-compiler}, we obtain UMMs with
vanishing mean residual. Since the weights of the
fixed test choices (before sampling the indices)
are bounded below, these satisfy the assumptions of
\cref{thm:indexed-permutation-realization-recovery},
part (ii). The resulting CPMs satisfy
\cref{eq:soundness-group-relations,eq:indexed-color-invariance,eq:indexed-local-tests}.
Applying \cref{cor:indexed-table-recovery} and decoding
the recovered bits gives \cref{eq:indexed-table-recovery}.
If the claimed uniform $\delta$ did not exist,
there would be a sequence with
$\omega^*(\mathcal G_n)\to1$ satisfying
\cref{eq:indexed-arithmetic-gap} for the same
$\varepsilon$, contradicting \cref{eq:indexed-table-recovery}.
\end{proof}

\section{The halting game and the complexity consequence}
\label{mipadd:sec:finish}

We now combine the arithmetic reduction of
Theorem~\ref{mipadd:thm:reduction} with the game for indexed tables
of Theorem~\ref{thm:indexed-arithmetic-table-testing}.
The first theorem gives a fixed list of test types for a machine $e$.
The second lets us run these tests without knowing the common
period of the tables. It remains to show that the verifier can
sample the questions and grade the answers in polynomial time, even though
the number of tables can be exponential in $|e|$.

\subsection{Construction of the halting game}
\label{subsec:halting-construction}

\paragraph{From a machine to indexed tests.}
Let $E=(1e)_2$. In Section~\ref{mipadd:sec:numbers}, the only
tables whose number grows with $e$ are the tables $T_a$ encoding
the progression $0,d,\ldots,2Ed$ and their copies.
Group the tables by copy, giving each family the index set $\{0,\ldots,2E\}$.
Every other table forms a family with a single index. Encode each
letter by a fixed number of bits, assigning any unused bit string
to a fixed letter when evaluating the predicate.

For example, the test
\[
    T_{a+b}(t)\simeq T_a(t)+T_b(t)\pmod 1
\]
has three public indices $(a+b,a,b)$, obtained by sampling $a,b$
independently and uniformly from $\{0,\ldots,E\}$. The three
entries share the same internal position $t$. The verifier specifies
the indices, while the game enforces the use of a common position.
In particular, $t$ never appears in a question.

For each test type $T$, let $\nu_T$ denote the law of its public
indices under the uniform choices in Section~\ref{mipadd:sec:numbers}.
Define
\[
    \bar\lambda_e(\mathsf A)
    =\max_T\mathbb E_{\xi\sim\nu_T}\Pr[T_\xi(\mathsf A)=0].
\]
Here the inner probability is over the common sampling point.
We distinguish this quantity from $\lambda_e(\mathsf A)$, which
includes the bounded-time implementation of the index draws.
For a range of size $N$, put $k=\lceil\log_2 N\rceil$.
Each valid index has at least one and at most two preimages among
the $2^k$ bit strings, so its probability lies between $1/(2N)$
and $2/N$. Outcomes that cause immediate acceptance contribute
no loss. Since each test uses at
most two independent draws,
\begin{equation}\label{eq:halting-index-loss}
    \tfrac14\bar\lambda_e(\mathsf A)
    \leq \lambda_e(\mathsf A)
    \leq 4\bar\lambda_e(\mathsf A).
\end{equation}

\paragraph{The game with uniform samples.}
Let $\mathcal G_e$ be the game of
Theorem~\ref{thm:indexed-arithmetic-table-testing} for these families
and distributions. Recall how the verifier samples a question pair.
Give each fixed choice of relation or test type and required query
position a positive dyadic weight independent of $e$.
For a local predicate, sample the full tuple $\xi\sim\nu_T$.
For a check involving only the $j$-th query, sample the same tuple
and retain its $j$-th index. This produces the required marginal
even when the indices are correlated.

As in Definition~\ref{def:indexed-test-relations}, use a single
uniform reference label $h$ for all queries in an instance.
In an active round the verifier forms the checks for the sampled
relation and sends the questions for one of them. In a synchrony
round it samples an active question pair, chooses one endpoint
uniformly, and sends that question to both players. The two rounds
have equal probability, as in Definition~\ref{def:compiled-game}.

\paragraph{Sampling in bounded time.}
We implement $\mathcal G_e$ using a fixed number of random draws.
The main issue is sampling $h$ uniformly in
\[
    F=\mathrm{SL}_3(\mathbb Z/L\mathbb Z),
\]
where $L$ is the power of two in
Definition~\ref{def:public-address-encoding}. Draw a $3\times3$
matrix $A$ with independent uniform entries modulo $L$.
Its determinant is odd exactly when its reduction modulo two is
invertible. Counting ordered bases of $\mathbb F_2^3$ gives
\[
    \Pr[\det A\text{ is odd}]
    =\frac{(8-1)(8-2)(8-4)}{2^9}=\frac{21}{64}.
\]
On this event multiply the first row by $(\det A)^{-1}$ modulo $L$.
The resulting matrix $h$ is uniform in $F$. Indeed, for each
$h\in F$ and each odd residue $u$, multiplying the first row of $h$
by $u$ gives the unique preimage with determinant $u$.

To keep the distribution of checks unchanged conditional on success,
make all the following independent draws before choosing the round,
even when some draws will be unused.
\begin{itemize}[nosep]
    \item Draw $A$ as above and require its determinant to be odd.
    \item Draw four bits to select one of the twelve generators of
    $\mathrm{SL}_3(\mathbb Z)$ used in the public address relations.
    The draw fails on the four unused outcomes.
    \item Draw $a,b$ in $\{0,\ldots,E\}$ and $j$ in
    $\{0,\ldots,2E\}$, using $\lceil\log_2 N\rceil$ bits for
    a range of size $N$. The draw fails if any index is out of range.
\end{itemize}
If any draw fails, send a separate dummy question to each player
and accept. Otherwise use the sampled values wherever required
in $\mathcal G_e$, including when sampling the question marginal
for a synchrony round. Call the resulting game $H_e$.
The probability $p_e$ that all draws succeed satisfies
\[
    p_e\geq p_0:=\frac{21}{64}\cdot\frac{12}{16}
                        \cdot\left(\frac12\right)^3>0 .
\]
Conditional on success the game is exactly $\mathcal G_e$.
Every strategy for $H_e$ restricts to one for $\mathcal G_e$,
and every strategy for $\mathcal G_e$ extends arbitrarily to the
dummy questions. Hence
\begin{equation}\label{eq:halting-game-loss}
    1-\omega^*(H_e)=p_e\bigl(1-\omega^*(\mathcal G_e)\bigr).
\end{equation}

\paragraph{Time and communication.}
The number of binary table families is fixed, and the largest
family has $2E+1$ members. Thus $\log L=O(|e|+1)$.
All index arithmetic, matrix products modulo $L$ and inversions
of odd residues take polynomial time in $|e|+1$.
An address $p$ enters a word through $R_{ph}R_h^*$.
Each of the two labels is a matrix of nine $O(\log L)$-bit entries.
The word lengths, the number of words in a check and the number
of signs in a reply are bounded by absolute constants.
Consequently each question has $O(|e|+1)$ bits and each answer
has $O(1)$ bits.

The verifier constructs the bounded list of checks for the sampled
relation and retains the selected check to grade the answers. Individual questions
keep the same name in every context. Hardwiring $e$ into these
sampling and grading algorithms takes polynomial time and requires
no enumeration of table addresses.

\begin{theorem}[The halting game]\label{thm:halting}
There is an absolute constant $\delta>0$ such that, given a machine
$e$, one can construct in polynomial time a two-player one-round
game $H_e$ with the following properties. The verifier runs in
worst-case polynomial time, sends $O(|e|+1)$ bits to each player
and receives $O(1)$ bits from each.
\begin{enumerate}[label=(\roman*)]
    \item \textbf{Completeness.}
    If $e$ halts on the empty input, a finite-dimensional
    entangled strategy wins $H_e$ with probability one.
    \item \textbf{Soundness.}
    If $e$ does not halt on the empty input, then
    $\omega^*(H_e)\leq 1-\delta$.
\end{enumerate}
\end{theorem}

\subsection{Completeness of Theorem~\ref{thm:halting}}
\label{subsec:halting-completeness}

Suppose $e$ halts on the empty input. By
Theorem~\ref{mipadd:thm:reduction}(i), there are tables
$\mathsf A$ of some finite period $M$ with $\lambda_e(\mathsf A)=0$.
By \eqref{eq:halting-index-loss}, every indexed test also has zero
average failure under its uniform public choices.
Theorem~\ref{thm:indexed-arithmetic-table-testing}(i) therefore
gives a finite-dimensional strategy for $\mathcal G_e$ with loss
at most $C\bar\lambda_e(\mathsf A)=0$.
The same strategy wins $H_e$ with certainty, since the verifier
accepts every dummy round.\hfill$\square$

\subsection{Soundness of Theorem~\ref{thm:halting}}
\label{subsec:halting-soundness}

Suppose $e$ does not halt on the empty input. By
Theorem~\ref{mipadd:thm:reduction}(ii) and
\eqref{eq:halting-index-loss}, every collection of tables of
every period satisfies
\[
    \bar\lambda_e(\mathsf A)\geq
    \tfrac14\lambda_e(\mathsf A)\geq\varepsilon_*/4 .
\]
The key point is that the same $\varepsilon_*$ works for every
machine. The alphabets, coordinate maps and test types are fixed,
so Theorem~\ref{thm:indexed-arithmetic-table-testing}(ii) at
$\varepsilon=\varepsilon_*/4$ gives a single $\delta_0>0$ such that
$\omega^*(\mathcal G_e)\leq1-\delta_0$ for all nonhalting $e$.
In particular, increasing the number of public addresses does
not decrease this bound on the loss. By \eqref{eq:halting-game-loss},
\[
    1-\omega^*(H_e)\geq p_e\delta_0\geq p_0\delta_0 .
\]
Taking $\delta=p_0\delta_0$ proves soundness.\hfill$\square$

\subsection{The zero-gap case}
\label{subsec:totality-game}

For the totality problem we use the last construction in
Section~\ref{mipadd:sec:numbers}. The players certify that $e$ halts
on every input from $0$ through some $N\geq0$. The additional test
checks whether $W_\rho(t+1)=W_\rho(t)$, where
$\rho=1/(8(N+1))$. Apply the same game construction to this
modified list of tests and denote the resulting game by $T_e$.
The prefix length $N$ is part of the witness. It does not occur in
the public addresses, so the time and communication bounds are unchanged.

\begin{theorem}[The totality game]\label{thm:zero-gap}
The two-player one-round game $T_e$ satisfies
\[
    \omega^*(T_e)=1
    \quad\Longleftrightarrow\quad
    e\text{ halts on every input}.
\]
\end{theorem}

\begin{proof}
\emph{Completeness.}
If $e$ halts on every input, then for each $N$ there are finite
tables passing all the arithmetic tests except possibly the additional
test. Its failure probability is at most $2^{50}/(8(N+1))$.
By Theorem~\ref{thm:indexed-arithmetic-table-testing}(i), these
tables yield a finite-dimensional strategy with loss at most
$C\cdot 2^{50}/(8(N+1))$, and the dummy rounds can only decrease
this loss. Letting $N$ tend to infinity gives $\omega^*(T_e)=1$.

\smallskip
\noindent\emph{Soundness.}
Suppose $\omega^*(T_e)=1$. Since the probability of proceeding
to the uniform game is at least $p_0$, that game also has value
one. Apply Theorem~\ref{thm:indexed-arithmetic-table-testing}(ii)
to the constant sequence of these games. Along a subsequence we
obtain tables on which each test has average failure $o(1)$.
By \eqref{eq:halting-index-loss}, the bounded-time index sampler
also gives vanishing failure. For all sufficiently large indices,
the arithmetic decoding in Section~\ref{mipadd:sec:numbers}
therefore gives a certified prefix $0,\ldots,N$ and a failure
probability $\eta$ for the additional test satisfying
\[
    \eta\geq\rho=\frac{1}{8(N+1)}.
\]
Since $\eta\to0$, the certified prefix lengths tend to infinity.
Every input belongs to one such prefix, so $e$ halts on every input.
\end{proof}

\paragraph{Why value one is not attained.}
A perfect finite-dimensional strategy would give a perfect strategy
for the uniform game. By Lemma~\ref{lem:compiler-tracial-rounding}
we could fix a finite-dimensional tracial strategy with zero active
loss. Apply the recovery argument to the constant sequence of this
strategy. In Section~\ref{subsec:compiler-soundness}, tensoring the
measurements with $I_4$ and then factoring out the two calibrated
qubits leaves the data dimension equal to the original local dimension.
The permutation models
in Section~\ref{subsubsec:indexed-permutation-recovery} have exactly
this many points. For fixed $e$ there are only finitely many such
models up to relabeling. Pass to a subsequence on which the model is constant.
The group relations then hold exactly, and the invariance and
local test errors vanish for each index of positive probability.
The exact construction in
Section~\ref{subsubsec:table-soundness} therefore gives finite tables
passing every test, contradicting $\eta\geq1/(8(N+1))>0$.

\subsection{Complexity consequences}
\label{subsec:halting-consequences}

\begin{corollary}\label{cor:halting-complexity}
\[
    \mathrm{MIP}^*=\mathrm{RE}
    \qquad\text{and}\qquad
    \mathrm{MIP}^*_0=\Pi^0_2 .
\]
\end{corollary}

\begin{proof}
\emph{The lower bounds.}
For a language in $\mathrm{RE}$, fix a machine that halts exactly
on the members of the language. Given $x$, construct a machine
$e_x$ that simulates it on $x$ when run on the empty input.
Hardwiring $x$ takes polynomial time. By Theorem~\ref{thm:halting},
$H_{e_x}$ admits a perfect strategy on positive inputs and has
value at most $1-\delta$ on negative inputs.

To obtain the thresholds of Section~\ref{subsec:prelim-games},
choose a constant $k$ with $(1-\delta)^k<1/3$. Run $k$ copies
sequentially with fresh randomness and accept if all copies accept.
On a negative input, conditional on any past transcript of positive
probability, the residual state and local operations define a legal
strategy for the next copy. Its conditional success probability is
at most $1-\delta$, so the probability of winning all copies is
at most $(1-\delta)^k$. Independent perfect strategies suffice
on positive inputs. This proves $\mathrm{RE}\subseteq\mathrm{MIP}^*$.
Only this amplification uses more than one round.

For a language in $\Pi^0_2$, write membership as
$\forall n\,\exists t\ R(x,n,t)$ with $R$ decidable.
Hardwire $x$ into a machine that, on input $n$, searches for a
$t$ satisfying $R(x,n,t)$ and halts when it finds one.
This machine halts on every input exactly when $x$ is a member.
Theorem~\ref{thm:zero-gap} gives $\Pi^0_2\subseteq\mathrm{MIP}^*_0$.

\smallskip
\noindent\emph{The upper bounds.}
For a fixed verifier and input $x$, we can enumerate a dense
family of finite-dimensional strategies and compute their scores
exactly. We give the argument for arbitrary polynomial-time
classical verifiers, allowing several provers and rounds.

The verifier's time bound gives finitely many possible transcripts.
Enumerate the local memory dimensions, an initial density matrix
and, for each prover and each of its local histories, a quantum
instrument describing the next answer and memory update.
Use matrices with rational real and imaginary parts. In the Choi
representation each outcome map has a positive semidefinite matrix,
and trace preservation of the sum imposes a linear partial-trace
constraint. These conditions, along with positivity and trace one
for the state, are decidable on rational data. Composing the maps
along each transcript and summing over the verifier's random bits
gives the exact acceptance probability.

For density, mix the state slightly with the maximally mixed state
and each instrument with one that outputs a uniform answer and a
maximally mixed memory. All the resulting matrices are positive
definite. Their affine constraints have rational coefficients,
so rational points are dense in the corresponding affine spaces.
Sufficiently close approximations preserve positivity, and the score
varies continuously since only finitely many transcripts occur.
Allowing mixed states does not change the value, since a prover
can hold a purification.

For $\mathrm{MIP}^*$, halt as soon as the enumeration finds a
strategy with score above $1/2$. The completeness and soundness
bounds ensure that this procedure halts exactly on positive inputs.
For $\mathrm{MIP}^*_0$, let $s(x,j)$ be the score of the $j$-th
valid strategy in the enumeration. Then
\[
    \omega^*(x)=1
    \quad\Longleftrightarrow\quad
    \forall m\geq1\ \exists j\quad s(x,j)>1-2^{-m}.
\]
The inequality is decidable, giving the required $\Pi^0_2$
description even when no strategy attains the supremum.
\end{proof}

\appendix

\section{Auxiliary Results for the Recovery of Arithmetic Tables}
\label{app:table-recovery}

\subsection{Algebraic properties of the sampling and auxiliary groups}
\label{app:group-properties}

\subsubsection{Finite generating sets}
\label{app:finite-generating-sets}
\begin{proof}[Proof of \cref{fact:auxiliary-generators}]
Since $\mathcal S$ generates $G$,
$\{1\}\cup\mathcal S\cup\mathcal S^{-1}$
generates $R$ as a ring.
The elementary matrix identities
\(t_{jk}(c)t_{jk}(c')=t_{jk}(c+c')\), \([t_{jk}(c),t_{k\ell}(c')]=t_{j\ell}(cc')\),
where $j,k,\ell$ are distinct in the second identity,
give all elementary matrices over $R$.

Conjugating the unit row and column generators
by elementary matrices generates all row and
column elements, whose commutators generate
all central elements $z(c)$.
Together, these elements generate $J$.
Finally, \cref{eq:auxiliary-bit-word} follows from
direct matrix multiplication.
\end{proof}

\subsubsection{Finite presentation of the sampling group}
\label{app:sampling-group-presentation}

\begin{proof}[Proof of part (i) of \cref{lem:auxiliary-group-cover}]
Recall the generating set in \cref{fact:sampling-generators}.
For convenience, write
\(a_i:=I_{r+4}+E_{1,i+1}\), \(b_{kj}:=I_{r+4}+E_{k+1,j+4}\), \(g_j:=I_{r+4}+E_{1,j+4}\),
for $i,k\in[3]$ and $j\in[r]$.
These are the unit generators of the $A$, $B$,
and $Z$ blocks, respectively.

The subgroup with $S=I_3$ admits a finite presentation
given by the centrality of the $g_j$, commutation within
the $A$-block and within the $B$-block generators, and
the relations
\([a_i,b_{kj}]=g_j^{\delta_{ik}}\), \(i,k\in[3],\ j\in[r]\),
where $\delta_{ik}$ is the Kronecker delta.
These relations allow every word to be reordered into
a normal form uniquely determined by its block matrix.

We add the standard finite presentation of
$\mathrm{SL}_3(\mathbb Z)$ on elementary generators
\cite[p.~975, Eq.~(1)]{young2013dehn}
and the conjugation relations of these generators
and their inverses on the $A$-, $B$-, and $Z$-block
generators.
These relations allow every word to be rewritten as
a word in the subgroup with $S=I_3$, followed by a word
in the $\mathrm{SL}_3(\mathbb Z)$ generators.
If the original word represents the identity in $G$,
both words represent the identity in their respective
subgroups.
Hence these relations give a finite presentation of $G$.
All the required relations can be effectively constructed
by matrix multiplication and the cited presentation.
\end{proof}
\subsubsection{Decidability of the word problem}
\label{app:word-problem}

\begin{proof}[Proof of the decidability claim in
part (ii) of \cref{lem:auxiliary-group-cover}]
Since $G$ is an integer matrix group, equality of
its elements is decidable by direct matrix computation.
Consequently, arithmetic operations and equality
in the group ring $R=\mathbb Z[G]$ are computable.

Given a word over $\mathcal S_J$ and its inverses,
we can therefore evaluate its corresponding matrix
in $J$ and decide whether it is the identity.
Thus $J$ has a decidable word problem.
\end{proof}

\subsubsection{Property (T)}
\label{app:group-property-T}

\begin{proof}[Proof of \cref{lem:sampling-property-T}
and the property (T) claim in
\cref{lem:auxiliary-group-cover}]
Let $\Lambda$ be any of the groups $K$, $K_i$, or $J$.
Write $H_A$, $H_B$, $H_Z$, and $H_S$ for its
subgroups supported in the corresponding blocks.
Let $\pi$ be a unitary representation of $\Lambda$
with a sequence of almost invariant unit vectors
$\xi_n$.
By the theorem of Ershov and Jaikin-Zapirain
\cite[Theorem~1.1]{ershov2010property},
$H_S$ has property (T). Hence
\(\sup_{h\in H_S} \|\pi(h)\xi_n-\xi_n\|=o(1)\).
By Kassabov's relative property (T) theorem
\cite[Theorem~2.2]{kassabov2005universal},
the analogous estimates hold for translations
supported on any two coordinates of a row or
column module.

Each element of $H_A$ or $H_B$ is a product of
a bounded number of such translations.
For $K_i$, we use the fixed integer basis of
$\ker v_i$ to express the $B$ block.
Consequently,
\(\sup_{h\in H_A} \|\pi(h)\xi_n-\xi_n\|=o(1)\), \(\sup_{h\in H_B} \|\pi(h)\xi_n-\xi_n\|=o(1)\).

Every element of $H_Z$ is a commutator of an
element of $H_A$ and an element of $H_B$.
Thus
\(\sup_{h\in H_Z} \|\pi(h)\xi_n-\xi_n\|=o(1)\).
Finally, the block matrix structure gives
\(\Lambda=H_BH_SH_AH_Z.\)
Combining the above estimates yields
\(\sup_{h\in\Lambda} \|\pi(h)\xi_n-\xi_n\|=o(1)\).
Hence $\pi$ has a nonzero invariant vector,
which proves property (T) for $\Lambda$.
\end{proof}

\subsubsection{Construction of a finitely presented cover}
\label{app:auxiliary-group-cover}
\begin{proof}[Proof of part (iii) of \cref{lem:auxiliary-group-cover}]
Define the group Laplacian
\(\Delta :=1-\frac{1}{2|\mathcal S_J|} \sum_{t\in\mathcal S_J}(t+t^{-1}) \in\mathbb Q[J]\),
where $\mathbb Q[J]$ is the group ring with rational
coefficients, equipped with the involution
\(\left(\sum_{h\in J}a_hh\right)^* :=\sum_{h\in J}a_hh^{-1}.\)
Since $J$ has property (T), Ozawa's characterization
\cite[Main Theorem]{ozawa2016noncommutative}
guarantees the existence of positive rational numbers
$\epsilon,r_1,\ldots,r_m$ and elements
$\xi_1,\ldots,\xi_m\in\mathbb Q[J]$ such that
\begin{equation}
    \label{eq:ozawa-sos-certificate}
    \Delta^2-\epsilon\Delta
    =\sum_{\ell=1}^m r_\ell\xi_\ell^*\xi_\ell.
\end{equation}
Since $J$ has a decidable word problem, we can find
such a certificate by enumerating rational coefficients
and finite lists of words and checking
\cref{eq:ozawa-sos-certificate}.

Expand both sides of \cref{eq:ozawa-sos-certificate}
as linear combinations of words, before identifying
words representing the same element of $J$.
Let $\mathcal W$ be the finite set of words appearing
in these expansions, and define
\(\mathcal R_J :=\{u=v:\ u,v\in\mathcal W,\ u=v\text{ in }J\}\).
By construction, all relations in $\mathcal R_J$
are valid in $J$, and the same certificate
\cref{eq:ozawa-sos-certificate} holds in the group ring
of
\(\widehat J=\langle\mathcal S_J\mid\mathcal R_J\rangle.\)
Applying Ozawa's characterization again shows that
$\widehat J$ has property (T).
Thus $\widehat J$ is a finitely presented cover of $J$
with property (T), and its defining relations can be
effectively constructed.
\end{proof}

\subsection{Finite groups of approximate centralizers}
\label{app:finite-centralizer-group}

\begin{proof}[Proof of \cref{lem:finite-centralizer-group}]
We specialize the construction of Alekseev and Thom
\cite[Sections~3--4]{alekseev-thom} to a single expanding component.
Write $S=\mathcal S\cup\mathcal S^{-1}$ and
\[
    \Delta_n^S(u):=
    \sum_{s\in S}d_n(u\circ\sigma_{s,n},\sigma_{s,n}\circ u).
\]
Note that $\Delta_n(u)\leq\Delta_n^S(u)\leq 2\Delta_n(u)$.
We adopt the left-action convention of \cite{alekseev-thom},
passing to inverse generator permutations if necessary.

Since the permutation models form a sofic approximation,
for each fixed $m\geq 1$, the local hypotheses of
\cite[Proposition~3.3]{alekseev-thom} hold for all sufficiently
large $n$ with both target error parameters equal to $1/m$.
Choosing $\varepsilon_n\to 0$ sufficiently slowly, we obtain
the conclusions of \cite[Lemma~3.4]{alekseev-thom}
with ordinary convergence instead of ultrafilter convergence.

The cluster groupoid of
\cite[Definition~4.1 and Lemma~4.2]{alekseev-thom}
is a finite group $H_n$, since it has only one object $X_n$.
Choose a representative partial bijection from each class
and complete it arbitrarily to a permutation, taking the
identity permutation for the identity class.
This defines $\theta_n:H_n\to\Sym(X_n)$ with
$\theta_n(\id_{H_n})=\id_{X_n}$.

By \cite[Proposition~4.5(a)--(b)]{alekseev-thom},
and since completion modifies at most an $\varepsilon_n$
fraction of points,
\cref{eq:centralizer-multiplication,eq:centralizer-commutation}
hold.
By \cite[Lemma~3.4(ii)]{alekseev-thom},
representatives of distinct classes agree on at most an
$o(1)$ fraction of points. Completion increases this
fraction by at most $2\varepsilon_n$, establishing
\cref{eq:centralizer-separation}.

Finally, suppose $\Delta_n(u_n)=o(1)$.
Since $\Delta_n^S(u_n)=o(1)$ and the input defect threshold
in \cite[Proposition~3.3]{alekseev-thom} is fixed,
for all sufficiently large $n$, the proposition gives
an improved partial bijection satisfying the error threshold
$\varepsilon_n$ and differing from $u_n$ on an $o(1)$
fraction of points.
Let $a_n\in H_n$ be its class.
By \cite[Lemma~4.2]{alekseev-thom} and completion,
$d_n(u_n,\theta_n(a_n))=o(1)$,
establishing \cref{eq:centralizer-capture}.

For the finitely many remaining indices, take
$H_n=\{\id_{H_n}\}$ and $\theta_n(\id_{H_n})=\id_{X_n}$.
\end{proof}

\subsection{Uniform preservation of a partition}
\label{app:uniform-partition-preservation}

\begin{proof}[Proof of \cref{lem:uniform-partition-preservation}]
Let $\varepsilon_n>0$ be a common upper bound on
the errors in
\cref{eq:partition-action-multiplication,eq:partition-preservation,eq:partition-generator-invariance},
where $\varepsilon_n=o(1)$.
Set $\delta_n:=\sqrt{\varepsilon_n}$.

For readability, we suppress the index $n$ throughout
the proof. All asymptotic bounds are taken as $n\to\infty$.

\paragraph{Construction of profiles.}
For each point $x\in X$, define its \emph{profile}
\(\psi_x:B\to\mathcal C\), \(\psi_x(a):=P(U(a)(x))\).
Thus, $\psi_x$ records the part reached from $x$
under each translation.
For each part $C\in\mathcal C$, define its
\emph{predicted profile}
\(\phi_C:B\to\mathcal C\), \(\phi_C(a):=F_a(C)\).
By \cref{eq:partition-preservation}, we have
\(\mathbb E_{x\sim X} d_H(\psi_x,\phi_{P(x)})\leq\varepsilon,\)
where $d_H$ denotes the normalized Hamming distance
between functions on $B$.

We next show that $F_{-a}$ approximately inverts $F_a$
on the part labels of most points.
For each $a\in B$, consider the chain of equalities
\(F_{-a}(F_a(P(x))) =F_{-a}(P(U(a)(x))) =P(U(-a)(U(a)(x))) =P(x)\).
By \cref{eq:partition-preservation}, the first equality
fails on at most an $\varepsilon$ fraction of $X$.
The same holds for the second equality, since $U(a)$
is a permutation of $X$.
By \cref{eq:partition-action-multiplication} and
$U(0)=\id_X$, the last equality also fails on at most
an $\varepsilon$ fraction of $X$.
By the union bound,
\begin{equation}
    \label{eq:partition-inverse-consistency}
    \max_{a\in B}
    \Pr_{x\sim X}
    [F_{-a}(F_a(P(x)))\neq P(x)]
    \leq 3\varepsilon.
\end{equation}

\paragraph{Separation of regular profiles.}
We identify points whose profiles are well predicted
by their part labels and whose predicted translations
are reversible for most shifts.
We call a point $x\in X$ \emph{regular} if
\begin{align}
    \label{eq:regular-profile-prediction}
    d_H(\psi_x,\phi_{P(x)})
    &\leq\delta,\\
    \label{eq:regular-inverse-consistency}
    \Pr_{a\sim B}
    [F_{-a}(F_a(P(x)))\neq P(x)]
    &\leq\delta.
\end{align}
Let $X_{\mathrm{reg}}$ denote the set of regular points.
By averaging and applying Markov's inequality,
\cref{eq:regular-profile-prediction,eq:regular-inverse-consistency}
fail with probabilities at most $\varepsilon/\delta$
and $3\varepsilon/\delta$, respectively.
Hence, by the union bound,
\(\Pr_{x\sim X}[x\notin X_{\mathrm{reg}}] \leq \frac{4\varepsilon}{\delta} =4\delta\).
Consider two regular points $x,y\in X_{\mathrm{reg}}$.

\smallskip
\noindent\emph{Case 1: $P(x)=P(y)$.}
In this case, $\phi_{P(x)}=\phi_{P(y)}$.
By \cref{eq:regular-profile-prediction},
\(d_H(\psi_x,\psi_y) \leq d_H(\psi_x,\phi_{P(x)}) +d_H(\phi_{P(y)},\psi_y) \leq 2\delta\).

\smallskip
\noindent\emph{Case 2: $P(x)\neq P(y)$.}
If $\phi_{P(x)}(a)=\phi_{P(y)}(a)$ for some $a\in B$,
then
\(F_a(P(x))=F_a(P(y)).\)
Since $P(x)\neq P(y)$, at least one of the following
two identities must fail:
\(F_{-a}(F_a(P(x)))=P(x)\), \(F_{-a}(F_a(P(y)))=P(y)\).
By \cref{eq:regular-inverse-consistency}, we obtain
\(\Pr_{a\sim B} [\phi_{P(x)}(a)=\phi_{P(y)}(a)] \leq 2\delta\),
or equivalently,
\(d_H(\phi_{P(x)},\phi_{P(y)})\geq 1-2\delta.\)
Together with \cref{eq:regular-profile-prediction},
this gives
\[
d_H(\psi_x,\psi_y) \geq d_H(\phi_{P(x)},\phi_{P(y)}) -d_H(\psi_x,\phi_{P(x)}) -d_H(\psi_y,\phi_{P(y)}) \geq 1-4\delta.
\]
Combining the two cases, for any $x,y\in X_{\mathrm{reg}}$,
\begin{equation}
    \label{eq:regular-profile-separation}
    \begin{cases}
        d_H(\psi_x,\psi_y)\leq 2\delta,
        &\text{if }P(x)=P(y),\\
        d_H(\psi_x,\psi_y)\geq 1-4\delta,
        &\text{if }P(x)\neq P(y).
    \end{cases}
\end{equation}
Thus, regular profiles are grouped according to their
part labels, with small distances within each class
and large distances between distinct classes.
We next establish a similar distance dichotomy for
shifts of a fixed profile.

\paragraph{Construction of a subgroup of small-error shifts.}
For each $b\in B$, define the shift operator $R_b$
on profiles by
\((R_b\psi)(a):=\psi(a+b)\), \(a\in B\).
By the definitions of $R_b$ and $\psi_x$,
\((R_b\psi_x)(a)=P(U(a+b)(x))\), \(\psi_{U(b)(x)}(a)=P(U(a)(U(b)(x)))\).
By \cref{eq:partition-action-multiplication},
for every $a,b\in B$,
\(\Pr_{x\sim X} [(R_b\psi_x)(a)\neq\psi_{U(b)(x)}(a)] \leq\varepsilon\).
Averaging over $a\sim B$ gives
\begin{equation}
    \label{eq:profile-shift-equivariance}
    \max_{b\in B}
    \mathbb E_{x\sim X}
    d_H(R_b\psi_x,\psi_{U(b)(x)})
    \leq\varepsilon.
\end{equation}
For each $x\in X$, define the set of good shifts
\[
    T_x:=\bigl\{
        a\in B:
        U(a)(x)\in X_{\mathrm{reg}},\
        d_H(R_a\psi_x,\psi_{U(a)(x)})\leq\delta
    \bigr\}.
\]
Since each $U(a)$ is a permutation, by
\cref{eq:profile-shift-equivariance} and Markov's
inequality, for every $a\in B$,
\begin{equation}
    \label{eq:good-shift-probability}
    \Pr_{x\sim X}[a\notin T_x]\leq 5\delta.
\end{equation}
Averaging over $a\in B$ gives
\(\mathbb E_{x\sim X} \frac{|B\setminus T_x|}{|B|} \leq 5\delta\).
Thus, for all but a $10\delta$ fraction of $X$,
\(|T_x|>\frac{|B|}{2}.\)

Fix such a point $x$.
Since $T_x$ has density greater than $1/2$,
for every $b\in B$ there exists $a\in B$
such that $a,a+b\in T_x$.
By invariance of the normalized Hamming distance
under shifts of the argument,
\(d_H(R_b\psi_x,\psi_x) =d_H(R_{a+b}\psi_x,R_a\psi_x).\)
Since $a,a+b\in T_x$, the two profiles on the
right-hand side are within distance $\delta$ of
$\psi_{U(a+b)(x)}$ and $\psi_{U(a)(x)}$, respectively.
Both corresponding points are regular.
Applying \cref{eq:regular-profile-separation}
and the triangle inequality, we obtain the dichotomy
\begin{equation}
    \label{eq:profile-shift-dichotomy}
    d_H(R_b\psi_x,\psi_x)\leq 4\delta
    \quad\text{or}\quad
    d_H(R_b\psi_x,\psi_x)\geq 1-6\delta
\end{equation}
for every $b\in B$.

Define
\(L_x:=\left\{ b\in B: d_H(R_b\psi_x,\psi_x)<\frac14 \right\}\).
We claim that $L_x$ is a subgroup of $B$ for all
sufficiently large $n$.

Clearly, $0\in L_x$. Moreover, since shifts preserve
the normalized Hamming distance,
\[
    d_H(R_{-b}\psi_x,\psi_x)
    =d_H(R_b\psi_x,\psi_x),
\]
so $L_x$ is closed under inverses.
For any $b,c\in L_x$,
\cref{eq:profile-shift-dichotomy} implies that
\[
    d_H(R_b\psi_x,\psi_x),
    \ d_H(R_c\psi_x,\psi_x)
    \leq 4\delta.
\]
Therefore,
\[
d_H(R_{b+c}\psi_x,\psi_x) \leq d_H(R_b\psi_x,\psi_x) +d_H(R_c\psi_x,\psi_x) \leq 8\delta <\frac14
\]
for all sufficiently large $n$.
Hence $b+c\in L_x$, proving the claim.

\paragraph{Extension to the generated subgroup.}
Since $k$ is fixed, by
\cref{eq:partition-generator-invariance,eq:good-shift-probability},
all but an $o(1)$ fraction of points $x\in X$
simultaneously satisfy
\begin{itemize}
    \item $x\in X_{\mathrm{reg}}$ and
    $|T_x|>|B|/2$;
    \item $b_j\in T_x$ for every $j\in[k]$;
    \item $P(U(b_j)(x))=P(x)$ for every $j\in[k]$.
\end{itemize}

For each such $x$ and every $j\in[k]$,
\[
\begin{aligned}
    d_H(R_{b_j}\psi_x,\psi_x)\leq d_H(R_{b_j}\psi_x,\psi_{U(b_j)(x)})+d_H(\psi_{U(b_j)(x)},\psi_x)\leq \delta+2\delta
    =3\delta,
\end{aligned}
\]
where the second inequality follows from $b_j\in T_x$
and \cref{eq:regular-profile-separation}.
Thus, $b_j\in L_x$ for every $j\in[k]$.
Since $L_x$ is a subgroup,
\(\langle b_1,\ldots,b_k\rangle\leq L_x.\)
By \cref{eq:profile-shift-dichotomy}, it follows that
\(\max_{b\in\langle b_1,\ldots,b_k\rangle} d_H(R_b\psi_x,\psi_x) \leq 4\delta\).

Finally, consider any $b\in\langle b_1,\ldots,b_k\rangle$.
By \cref{eq:good-shift-probability}, we additionally
have $b\in T_x$ except on a $5\delta$ fraction of $X$.
For the remaining regular points,
\(d_H(\psi_{U(b)(x)},\psi_x) \leq d_H(\psi_{U(b)(x)},R_b\psi_x) +d_H(R_b\psi_x,\psi_x) \leq 5\delta\).
By \cref{eq:regular-profile-separation}, this forces
\(P(U(b)(x))=P(x)\)
for all sufficiently large $n$.
Thus, \(\max_{b\in\langle b_1,\ldots,b_k\rangle} \Pr_{x\sim X}[P(U(b)(x))\neq P(x)] =o(1)\), establishing \cref{eq:partition-subgroup-invariance}.
\end{proof}

\subsection{Realization of bit functions by auxiliary groups}
\label{app:finite-bit-realization}

\begin{proof}[Proof of \cref{lem:finite-bit-realization}]
\leavevmode

\noindent\textbf{(i) Reduction to a finite auxiliary group.}
Since $X$ is finite, the elements of $G$ induce
only finitely many distinct permutations of $X$.
Let $Q$ be the quotient of $G$ obtained by identifying
$g,h\in G$ whenever
\[
    xg=xh,\qquad \forall x\in X.
\]
Write $\bar g$ for the image of $g\in G$ in $Q$,
and $xh$ for the induced right action of $h\in Q$ on $x$.
To obtain central involutions for the finitely many
translates, reduce coefficients modulo $2$ via the ring map
\begin{equation}
    \label{eq:finite-auxiliary-ring}
    \begin{aligned}
        R=\mathbb Z[G]&\longrightarrow R_X:=\mathbb F_2[Q],\\
        \sum_{g\in G}a_g g
        &\longmapsto
        \sum_{g\in G}(a_g\bmod 2)\bar g.
    \end{aligned}
\end{equation}
Let $J_X$ be the finite group obtained by applying
this map entrywise to $J$. For the $b$ bit functions,
set $H:=J_X^b$, and let $\rho_i:J\to H$ denote the
reduction followed by inclusion into the $i$-th factor.

\medskip
\noindent\textbf{(ii) Realization of the bit functions.}
For each $(i,h)\in[b]\times Q$, let $d_{i,h}\in H$
be the element $z(h)$ in the $i$-th factor.
These elements are central involutions since
$z(h)^2=z(2h)=1$ in $J_X$. Moreover, no nonempty
product of distinct ones equals the identity, since
$Q$ is a basis of $R_X$.

Consider the regular representation of $H$
on $\mathbb C^H$:
\begin{equation}
    \label{eq:honest-regular-representation}
    L_a\ket{t}:=\ket{at},
    \qquad a,t\in H.
\end{equation}
To encode all translated bits at $x$, prescribe the
eigenvalue $(-1)^{c_i(xh^{-1})}$ for $L_{d_{i,h}}$
(the inverse comes from \cref{eq:auxiliary-center-action}).
The corresponding projection and eigenspace are
\begin{equation}
    \label{eq:honest-bit-eigenspace}
    P_x:=
    \prod_{(i,h)\in[b]\times Q}
    \frac{I+(-1)^{c_i(xh^{-1})}L_{d_{i,h}}}{2},
    \qquad
    \mathcal H_x:=\operatorname{im}P_x.
\end{equation}
By independence of the $d_{i,h}$ and
$\operatorname{Tr}(L_a)=0$ for $a\neq 1_H$, only the
identity term in the expansion of $P_x$ contributes
to its trace. Hence
\begin{equation}
    \label{eq:honest-eigenspace-dimension}
    \dim\mathcal H_x
    =\operatorname{Tr}(P_x)
    =\frac{|H|}{2^{b|Q|}}.
\end{equation}
Thus all prescribed signs are realized in eigenspaces
of equal nonzero dimension.

To keep the sampling points distinct even when
their eigenspaces coincide, define
\begin{equation}
    \label{eq:honest-matrix-space}
    \mathcal H:=\bigoplus_{x\in X}B_x,
    \qquad B_x:=\ket{x}\otimes\mathcal H_x.
\end{equation}
By centrality of the $d_{i,h}$, every $L_a$ preserves
$\mathcal H_x$. Define the unitary representations
\(\pi_i(j):=\left.(I\otimes L_{\rho_i(j)})\right|_{\mathcal H}\),
$j\in J$, $i\in[b]$.
By \cref{eq:honest-bit-eigenspace},
\(\pi_i(z(1))|_{B_x}=(-1)^{c_i(x)}I_{B_x}\).
The images of distinct $\pi_i$ commute since they
arise from different factors of $H$.

\medskip
\noindent\textbf{(iii) Realization of the sampling action.}
We now construct unitaries mapping $B_x$ to
$B_{xg^{-1}}$ and implementing $\alpha_g$ by conjugation.

The action $\alpha_g$ in \cref{eq:auxiliary-automorphism}
descends to $H$ through the ring map
\cref{eq:finite-auxiliary-ring}, with
\(\alpha_g(\rho_i(j))=\rho_i(\alpha_g(j))\) and
\(\alpha_g(d_{i,h})=d_{i,h\bar g^{-1}}\).
Define the permutation unitary
\(V_g\ket{t}:=\ket{\alpha_g(t)}\), $t\in H$.
By construction,
\(V_gV_{g'}=V_{gg'}\) and
\(V_gL_aV_g^*=L_{\alpha_g(a)}\).
Reindexing the product in \cref{eq:honest-bit-eigenspace}
by $k=h\bar g^{-1}$, so that
$h^{-1}=\bar g^{-1}k^{-1}$, gives
\[
    \begin{aligned}
    V_gP_xV_g^*
    =
    \prod_{i,h}
    \frac{I+(-1)^{c_i(xh^{-1})}
    L_{d_{i,h\bar g^{-1}}}}{2}
    =
    \prod_{i,k}
    \frac{I+(-1)^{c_i((xg^{-1})k^{-1})}
    L_{d_{i,k}}}{2}
    =P_{xg^{-1}}.
    \end{aligned}
\]
Thus $V_g\mathcal H_x=\mathcal H_{xg^{-1}}$,
allowing us to define
\begin{equation}
    \label{eq:honest-sampling-unitary}
    U_g(\ket{x}\otimes\psi)
    :=
    \ket{xg^{-1}}\otimes V_g\psi,
    \qquad \psi\in\mathcal H_x.
\end{equation}
By the right-action convention and $V_gV_{g'}=V_{gg'}$,
the unitaries $U_g$ form a representation of $G$,
and $U_gB_x=B_{xg^{-1}}$. Finally,
\[
    U_g\pi_i(j)U_g^*
    =\left.(I\otimes L_{\alpha_g(\rho_i(j))})
        \right|_{\mathcal H}
    =\left.(I\otimes L_{\rho_i(\alpha_g(j))})
        \right|_{\mathcal H}
    =\pi_i(\alpha_g(j)).
\]
\end{proof}

\subsection{Recovery of a commutative algebra}
\label{app:commutative-algebra-recovery}

For a unital matrix algebra $\mathcal A\subseteq M_N(\mathbb C)$,
let $E_{\mathcal A}$ denote the orthogonal projection onto
$\mathcal A$ with respect to the inner product
$\langle X,Y\rangle=\tau(X^*Y)$.
The map $E_{\mathcal A}$ is contractive in both the operator
norm and the normalized $2$-norm.
We use the following consequence of
\cite[Theorem~3.7]{wang2026explicit}.

\begin{lemma}[Recovery of approximate commutants]
\label[lemma]{lem:approximate-commutant-recovery}
For each $n$, let $V_{1,n},\ldots,V_{m,n}\in\mathrm U(N_n)$,
where $m$ is fixed. Define the linear operator
$\mathcal L_n$ and the commutator energy $\mathcal E_n$ by
\begin{equation}
    \label{eq:commutator-laplacian}
    \begin{aligned}
        \mathcal L_n(X)
        &:=\frac{1}{4m}\sum_{j=1}^m
        (2X-V_{j,n}XV_{j,n}^*-V_{j,n}^*XV_{j,n}),\\
        \mathcal E_n(X)
        &:=\frac{1}{4m}\sum_{j=1}^m
        \|V_{j,n}X-XV_{j,n}\|_2^2
        =\langle X,\mathcal L_n(X)\rangle.
    \end{aligned}
\end{equation}

Suppose that there exists a constant $0<\lambda<1$
such that
\begin{equation}
    \label{eq:approximate-spectral-gap}
    \langle X,(\mathcal L_n^2-\lambda\mathcal L_n)(X)\rangle
    \geq -o(1)
\end{equation}
for all matrices $X$ with $\|X\|_{\mathrm{op}}\leq 1$.

Then there exist unital matrix algebras
$\mathcal C_n\subseteq M_{N_n}(\mathbb C)$ satisfying
\begin{equation}
    \label{eq:approximate-commutant-distance}
    \|X-E_{\mathcal C_n}(X)\|_2
    \leq \sqrt{2/\lambda}\sqrt{\mathcal E_n(X)}+o(1)
\end{equation}
for all $\|X\|_{\mathrm{op}}\leq 1$, and
\begin{equation}
    \label{eq:approximate-commutant-uniformity}
    \max_{j\in[m]}
    \sup_{\substack{A\in\mathcal C_n\\
                    \|A\|_{\mathrm{op}}\leq 1}}
    \|V_{j,n}A-AV_{j,n}\|_2=o(1).
\end{equation}
\end{lemma}

\begin{proof}
Apply \cite[Theorem~3.7]{wang2026explicit} with an
accuracy parameter tending to zero sufficiently slowly
as $n\to\infty$.
The theorem's error threshold is independent of $N_n$.
\end{proof}
\begin{proof}[Proof of \cref{prop:commutative-algebra-recovery}]
\leavevmode

\noindent\textbf{(i) Recovery of an approximately commuting algebra.} Let $m=|\mathcal S_{\mathrm{aux}}|$ and define
$\mathcal L_n,\mathcal E_n$ as in
\cref{eq:commutator-laplacian}, using the auxiliary
unitaries $(U_{t,n})_{t\in\mathcal S_{\mathrm{aux}}}$.

Our first task is to verify
\cref{eq:approximate-spectral-gap}.

By \cref{lem:auxiliary-group-cover}, $\widehat J$ has property (T).
Since property (T) is preserved under finite direct
products, $\Lambda:=\widehat J^b$ also has property (T).
Its defining relations are precisely the auxiliary group
relations and the commutation relations between
copies of the auxiliary group.

Define the group Laplacian
\(\Delta:=\frac{1}{4m} \sum_{t\in\mathcal S_{\mathrm{aux}}}(2-t-t^{-1}) \in\mathbb R[\Lambda]\).
By Ozawa's characterization of property (T)
\cite[Main Theorem]{ozawa2016noncommutative},
there exist a rational constant $0<\lambda<1$
and finitely many elements $\xi_\ell\in\mathbb R[\Lambda]$
such that
\begin{equation}
    \label{eq:auxiliary-sos-certificate}
    \Delta^2-\lambda\Delta=\sum_\ell\xi_\ell^*\xi_\ell.
\end{equation}

For each word $w$, define
$\Phi_{w,n}(X):=U_{w,n}XU_{w,n}^*$.
Then
\[
    \Phi_{uv,n}=\Phi_{u,n}\Phi_{v,n},
    \qquad
    \Phi_{w^{-1},n}=\Phi_{w,n}^*.
\]
Write $\xi_\ell=\sum_j a_{\ell,j}w_{\ell,j}$,
where $w_{\ell,j}$ are fixed auxiliary words, and define
\[
    \Phi_n(\xi_\ell)
    :=\sum_j a_{\ell,j}\Phi_{w_{\ell,j},n},
\] then $\Phi_n(\Delta)=\mathcal L_n$.

Since the defining relations of $\Lambda$ hold with
error $o(1)$, for any fixed words $u=v$ in $\Lambda$
and every $\|X\|_{\mathrm{op}}\leq 1$,
\[
    \|\Phi_{u,n}(X)-\Phi_{v,n}(X)\|_2
    \leq 2\|U_{u,n}-U_{v,n}\|_2=o(1).
\]
By \cref{eq:auxiliary-sos-certificate}, the difference
between its two sides, expanded as word expressions,
is a finite linear combination
$\sum_j a_j(u_j-v_j)$ with $u_j=v_j$ in $\Lambda$.
Hence
\[
    \begin{aligned}
    \left\|
    (\mathcal L_n^2-\lambda\mathcal L_n)(X)
    -\sum_\ell
    \Phi_n(\xi_\ell)^*\Phi_n(\xi_\ell)(X)
    \right\|_2\leq
    \sum_j |a_j|
    \|\Phi_{u_j,n}(X)-\Phi_{v_j,n}(X)\|_2
    =o(1).
    \end{aligned}
\]
Taking the inner product with $X$ gives
\[
    \left\langle X,
    (\mathcal L_n^2-\lambda\mathcal L_n)(X)
    \right\rangle
    \geq
    \sum_\ell\|\Phi_n(\xi_\ell)(X)\|_2^2-o(1)
    \geq-o(1).
\]
Thus \cref{eq:approximate-spectral-gap} holds.
Applying \cref{lem:approximate-commutant-recovery}
gives a unital matrix algebra $\mathcal C_n$
satisfying
\cref{eq:approximate-commutant-distance,eq:approximate-commutant-uniformity}.

\medskip
\noindent\textbf{(ii) Recovery of bit matrices.} Define the center of $\mathcal C_n$ by
\begin{equation}
    \label{eq:recovered-commutative-center}
    \mathcal Z_n:=
    \{D\in\mathcal C_n:DA=AD
    \text{ for every }A\in\mathcal C_n\}.
\end{equation}
By definition, $\mathcal Z_n$ is a commutative
unital matrix algebra.
We use the following elementary estimate.
For any matrix $X$,
\begin{equation}
    \label{eq:distance-to-algebra-center}
    \|X-E_{\mathcal Z_n}(X)\|_2 \leq \|X-E_{\mathcal C_n}(X)\|_2 + \sup_{V\in\mathrm U(\mathcal C_n)} \|XV-VX\|_2,
\end{equation}
where $\mathrm U(\mathcal C_n)$ denotes the set
of unitaries in $\mathcal C_n$.

To see this, write the projection onto the center as
\[
    E_{\mathcal Z_n}(X)
    =
    \int_{\mathrm U(\mathcal C_n)}
    E_{\mathcal C_n}(VXV^*)\,dV,
\]
where $dV$ is the normalized Haar measure.
Then \cref{eq:distance-to-algebra-center} follows
from the triangle inequality and the $2$-norm
contractivity of $E_{\mathcal C_n}$.
By \cref{eq:structural-bit-centrality,eq:structural-copy-commutation},
\(\max_{t\in\mathcal S_{\mathrm{aux}}} \|Z_{i,n}U_{t,n}-U_{t,n}Z_{i,n}\|_2=o(1)\).
Thus $\mathcal E_n(Z_{i,n})=o(1)$, and
\cref{eq:approximate-commutant-distance} gives
\begin{equation}
    \label{eq:bit-distance-to-commutant}
    \|Z_{i,n}-E_{\mathcal C_n}(Z_{i,n})\|_2=o(1).
\end{equation}
Moreover, $Z_{i,n}=U_{z_i,n}$ is a fixed word
in the auxiliary unitaries. By
\cref{eq:approximate-commutant-uniformity},
\begin{equation}
    \label{eq:bit-commutation-with-algebra}
    \sup_{V\in\mathrm U(\mathcal C_n)}
    \|Z_{i,n}V-VZ_{i,n}\|_2=o(1).
\end{equation}
Combining \cref{eq:distance-to-algebra-center,eq:bit-distance-to-commutant,eq:bit-commutation-with-algebra} yields
\begin{equation}
    \label{eq:bit-distance-to-center}
    \|Z_{i,n}-E_{\mathcal Z_n}(Z_{i,n})\|_2=o(1).
\end{equation}

It remains to round these approximations to
Hermitian unitaries in $\mathcal Z_n$.
By \cref{eq:structural-bit-involution},
$\|Z_{i,n}^2-I_{N_n}\|_2=o(1)$.
Since $Z_{i,n}$ is unitary, we also have
$\|Z_{i,n}-Z_{i,n}^*\|_2=o(1)$.
Define the Hermitian contraction
\[
    B_{i,n}:=
    \frac{E_{\mathcal Z_n}(Z_{i,n})
    +E_{\mathcal Z_n}(Z_{i,n})^*}{2}
    \in\mathcal Z_n.
\]
By \cref{eq:bit-distance-to-center},
\(\|B_{i,n}-Z_{i,n}\|_2=o(1)\), \(\|B_{i,n}^2-I_{N_n}\|_2=o(1)\).
Let $\widetilde Z_{i,n}:=\operatorname{sgn}(B_{i,n})$,
obtained by rounding each eigenvalue of $B_{i,n}$
to the nearest element of $\{-1,1\}$, with ties
rounded to $1$. Then $\widetilde Z_{i,n}$ is a
Hermitian unitary in $\mathcal Z_n$, and
\(\|\widetilde Z_{i,n}-B_{i,n}\|_2 \leq\|I_{N_n}-B_{i,n}^2\|_2=o(1)\).
Therefore, \(\|\widetilde Z_{i,n}-Z_{i,n}\|_2=o(1)\), establishing \cref{eq:recovered-bit-matrices}.

\medskip
\noindent\textbf{(iii) Approximate normalization.} We first show that conjugation by each sampling
unitary approximately preserves $\mathcal C_n$.

Fix $s\in\mathcal S\cup\mathcal S^{-1}$.
By \cref{eq:structural-normalization}, for every
auxiliary generator $t$, there is a fixed auxiliary
word $w$ such that
\(\|U_{s,n}^*U_{t,n}U_{s,n}-U_{w,n}\|_2=o(1).\)
For every contraction $A\in\mathcal C_n$,
\cref{eq:approximate-commutant-uniformity} gives
\[
    \begin{aligned}
        \|[U_{s,n}AU_{s,n}^*,U_{t,n}]\|_2=\|[A,U_{s,n}^*U_{t,n}U_{s,n}]\|_2\leq \|[A,U_{w,n}]\|_2
        +2\|U_{s,n}^*U_{t,n}U_{s,n}-U_{w,n}\|_2 =o(1),
    \end{aligned}
\]
where $[A,B]:=AB-BA$ denotes the matrix commutator.
By \cref{eq:approximate-commutant-distance},
\begin{equation}
    \label{eq:commutant-approximate-normalization}
    \sup_{\substack{A\in\mathcal C_n\\
                    \|A\|_{\mathrm{op}}\leq 1}}
    \|U_{s,n}AU_{s,n}^*
    -E_{\mathcal C_n}(U_{s,n}AU_{s,n}^*)\|_2=o(1).
\end{equation}

We now transfer this estimate from $\mathcal C_n$
to its center $\mathcal Z_n$.
Let $D\in\mathcal Z_n$ be a contraction and set
$X:=U_{s,n}DU_{s,n}^*$.
By \cref{eq:commutant-approximate-normalization},
\(\|X-E_{\mathcal C_n}(X)\|_2=o(1).\)
For any $V\in\mathrm U(\mathcal C_n)$, define
\(A:=E_{\mathcal C_n}(U_{s,n}^*VU_{s,n}) \in\mathcal C_n.\)
Applying \cref{eq:commutant-approximate-normalization}
to $s^{-1}$ gives
$\|U_{s,n}^*VU_{s,n}-A\|_2=o(1)$.
Since $D$ is central in $\mathcal C_n$, we have
$[D,A]=0$. Hence
\(\|[X,V]\|_2 =\|[D,U_{s,n}^*VU_{s,n}]\|_2 \leq 2\|U_{s,n}^*VU_{s,n}-A\|_2 =o(1)\).
By \cref{eq:distance-to-algebra-center},
\(\sup_{\substack{D\in\mathcal Z_n\\ \|D\|_{\mathrm{op}}\leq 1}} \|U_{s,n}DU_{s,n}^* -E_{\mathcal Z_n}(U_{s,n}DU_{s,n}^*)\|_2=o(1)\).
In particular, this holds for all Hermitian
unitaries in $\mathcal Z_n$, establishing
\cref{eq:approximate-algebra-normalization}.
\end{proof}
\subsection{Realization of indexed bit functions}
\label{app:indexed-finite-bit-realization}

\begin{proof}[Proof of \cref{lem:indexed-finite-bit-realization}]
\leavevmode

\noindent\textbf{Finite quotient.}
By \cref{eq:matrix-completeness-group-relations},
$\sigma_w$ depends only on the element of $K$
represented by $w$. Hence $xk$ defines a right
action of $K$ on $X$.
As in \cref{app:finite-bit-realization},
let $Q$ be the finite quotient of $K$ induced by
this action. Write $\bar k\in Q$ for the image of
$k\in K$ and $xq$ for the induced action of $q\in Q$
on $x\in X$.

\medskip
\noindent\textbf{Finite-field realization.}
Extend the indexed colors to all public addresses
by defining, using \cref{eq:public-address-label},
\begin{equation}
    \label{eq:honest-indexed-colors}
    c(x,p):=
    \begin{cases}
        c_{i,\ell}(x), & p=p_{i,\ell},\\
        0, & \text{otherwise}.
    \end{cases}
\end{equation}
Let
\[
    V_0:=\bigotimes_{(q,p)\in Q\times F}\mathbb F_3^2,
    \qquad D:=\dim_{\mathbb F_3}V_0=2^{|Q||F|},
\]
and over $\mathbb F_3$ write
\[
    \sigma_X=\begin{pmatrix}0&1\\1&0\end{pmatrix},
    \qquad
    \sigma_Z=\begin{pmatrix}1&0\\0&-1\end{pmatrix}.
\]
For a $2\times2$ matrix $A$, write $A^{(q,p)}$ for
its action on the factor $(q,p)$ and the identity
on all other factors.

For $q_0\in Q$ and $p_0\in F$, let $T(q_0)$
and $L(p_0)$ be the matrices on $V_0$ permuting
tensor factors according to
\[
    T(q_0):(q,p)\mapsto(q_0q,p),
    \qquad
    L(p_0):(q,p)\mapsto(q,p_0p).
\]
In particular,
\begin{equation}
    \label{eq:indexed-honest-translations}
    T(q)^{-1}=T(q^{-1}),
    \qquad L(p)L(h)=L(ph).
\end{equation}
For each $x\in X$, specify the matrix assignment
$\varphi_x$ in \cref{def:auxiliary-matrix-realization}
by
\begin{equation}
    \label{eq:indexed-honest-assignment}
    \begin{aligned}
        \varphi_x(\mathsf X)
        &=\sigma_X^{(1_Q,1_F)},\\
        \varphi_x(\mathsf Z)
        &=\bigotimes_{(q,p)\in Q\times F}
        \sigma_Z^{c(xq,p)},\\
        \varphi_x(T_k)&=T(\bar k),\qquad
        \varphi_x(L_s)=L(\bar s).
    \end{aligned}
\end{equation}

Since $L(p)$ moves the factor $(1_Q,1_F)$ to
$(1_Q,p)$, we have
\[
    L(p)\varphi_x(\mathsf X)L(p)^{-1}
    =\sigma_X^{(1_Q,p)}.
\]
Using $[\sigma_Z^\beta,\sigma_X]=(-1)^\beta I_2$ for
$\beta\in\{0,1\}$, we obtain
\begin{equation}
    \label{eq:indexed-honest-bit-commutator}
    \begin{aligned}
        [\varphi_x(\mathsf Z),
        L(p)\varphi_x(\mathsf X)L(p)^{-1}]
        &=[\sigma_Z^{c(x,p)},\sigma_X]^{(1_Q,p)}\\
        &=(-1)^{c(x,p)}I_D.
    \end{aligned}
\end{equation}
Similarly, reindexing the tensor factors under
$T(\bar k)$ gives
\begin{equation}
    \label{eq:indexed-honest-ring-conjugation}
    \begin{aligned}
        T(\bar k)^{-1}\varphi_x(\mathsf Z)T(\bar k)
        &=\bigotimes_{(q,p)\in Q\times F}
        \sigma_Z^{c(x\bar k q,p)}\\
        &=\varphi_{xk}(\mathsf Z).
    \end{aligned}
\end{equation}
The matrices assigned to all other symbols are
independent of $x$.

By \cref{eq:bit-storage-word-realization,eq:address-translation-word-realization},
since $\varphi_x(\mathsf X)^2=\varphi_x(\mathsf Z)^2=I_D$
and $s\mapsto L(\bar s)$ is a representation of $P$,
the corresponding realization $\pi_{\varphi_x}$ satisfies
\begin{equation}
    \label{eq:indexed-honest-auxiliary-words}
    \begin{aligned}
        \pi_{\varphi_x}(\widehat a)
        &=I_8\otimes\varphi_x(a),
        \qquad a\in\{\mathsf X,\mathsf Z\},\\
        \pi_{\varphi_x}(\rho_s)
        &=I_8\otimes L(\bar s),
        \qquad s\in\mathcal S_P.
    \end{aligned}
\end{equation}

\medskip
\noindent\textbf{Complex unitary realization.}
To preserve the signs in
\cref{eq:indexed-honest-bit-commutator}, let
$V=V_0^{\oplus8}$ and consider the complex Hilbert space
\[
    B:=\{f\in\ell^2(V): f(-v)=-f(v)
    \text{ for every }v\in V\}.
\]
For $A\in\mathrm{GL}_{8D}(\mathbb F_3)$, define
\begin{equation}
    \label{eq:indexed-odd-representation}
    (\Pi(A)f)(v):=f(A^{-1}v).
\end{equation}
Since $A$ permutes $V$ and $A(-v)=-Av$, this
defines a unitary representation on $B$.
In particular, by the definition of $B$,
\begin{equation}
    \label{eq:indexed-odd-sign}
    \Pi(-I_{8D})=-I_B.
\end{equation}
Moreover, $\dim B=(|V|-1)/2>0$, since the nonzero
vectors in $V$ occur in disjoint pairs $\{v,-v\}$.

\medskip
\noindent\textbf{Construction of the indexed UMM.}
As in \cref{eq:honest-matrix-space}, let
$\mathcal H=\bigoplus_{x\in X}B_x$, where each
$B_x$ is a copy of $B$.
Set $N=\dim\mathcal H$ and define the matrices in
\cref{eq:indexed-unitary-matrix-model} by
\begin{equation}
    \label{eq:indexed-honest-umm}
    \begin{aligned}
        (U_k\psi)_x&=\psi_{xk},
        \qquad k\in K,\\
        U_t&=\bigoplus_{x\in X}
        \Pi(\pi_{\varphi_x}(t)),
        \qquad t\in\mathcal S_\Gamma,\\
        R_h&=\bigoplus_{x\in X}
        \Pi(I_8\otimes L(h)),
        \qquad h\in F,
    \end{aligned}
\end{equation}
where $\psi=(\psi_x)_{x\in X}\in\mathcal H$.
The definition of $U_k$ gives
\cref{eq:indexed-honest-sampling-action}.
Since $k\mapsto U_k$ is a representation of $K$
and each $\Pi\circ\pi_{\varphi_x}$ is a representation
of $\Gamma$, \cref{eq:indexed-group-relations} holds.

By \cref{eq:indexed-honest-translations,eq:indexed-honest-assignment,eq:indexed-honest-ring-conjugation},
\[
    \varphi_{xk}(\mathsf Z)
    =\varphi_x(T_{k^{-1}}\mathsf ZT_k).
\]
The assignments agree on all other symbols.
Hence, by \cref{eq:steinberg-matrix-realization,eq:indexed-normalization-word,eq:indexed-normalization-word-identity},
\[
    \pi_{\varphi_{xk}}(t)
    =\pi_{\varphi_x}(w_{k,t}),
    \qquad k\in\mathcal S\cup\mathcal S^{-1},\
    t\in\mathcal S_\Gamma.
\]
Using \cref{eq:indexed-honest-umm}, we obtain
\[
    (U_kU_tU_k^*)|_{B_x}
    =\Pi(\pi_{\varphi_{xk}}(t))
    =U_{w_{k,t}}|_{B_x},
\]
which proves \cref{eq:indexed-normalization-relations}.

For the public address relations, by
\cref{eq:indexed-honest-translations,eq:indexed-honest-auxiliary-words,eq:indexed-honest-umm},
\[
    R_{\bar s h}|_{B_x}
    =\Pi(I_8\otimes L(\bar s h))
    =\Pi(I_8\otimes L(\bar s))\Pi(I_8\otimes L(h))
    =(U_{\rho_s}R_h)|_{B_x}.
\]
Thus \cref{eq:indexed-address-relations} holds.
Moreover, by \cref{eq:addressing-unitary,eq:indexed-honest-translations},
\[
    D_p(h)|_{B_x}
    =\Pi(I_8\otimes L(ph)L(h)^{-1})
    =\Pi(I_8\otimes L(p)).
\]
Writing $p=p_{i,\ell}$, we obtain from
\cref{eq:indexed-bit-matrix,eq:indexed-honest-auxiliary-words}
that
\[
    \begin{aligned}
        Z_{i,\ell}(h)|_{B_x}
        &=\Pi\bigl(I_8\otimes
            [\varphi_x(\mathsf Z),
            L(p)\varphi_x(\mathsf X)L(p)^{-1}]\bigr)\\
        &=\Pi\bigl((-1)^{c(x,p)}I_{8D}\bigr)\\
        &=(-1)^{c_{i,\ell}(x)}I_{B_x},
    \end{aligned}
\]
where the last two equalities follow from
\cref{eq:indexed-honest-bit-commutator,eq:indexed-odd-sign,eq:honest-indexed-colors}.
This proves \cref{eq:indexed-honest-bit-matrix}.
Since $Z_{i,\ell}(h)$ is scalar on each $B_x$ and
the matrices $U_t$ preserve every $B_x$,
\cref{eq:indexed-bit-involution,eq:indexed-bit-centrality}
hold exactly.
\end{proof}

\section{Auxiliary Results for the Game Compiler}
\label{app:game-compiler}

\subsection{Approximate two-qubit calibration}
\label{app:approximate-two-qubit-calibration}

\begin{proof}[Proof of \cref{lem:approximate-two-qubit-calibration}]
Suppress $n$. By \cref{def:compiled-game,eq:rounded-active-loss},
each calibration check has loss $o(1)$, since it is
sampled with fixed positive conditional probability.
By \cref{eq:context-consistency-loss}, individual reflections
agree up to $\simeq$ with their context reflections,
whose row and column relations hold exactly.
Thus the proof of \cref{lem:magic-square-relations},
applied to $(a,b,c,d)=(X_1,X_2,Z_2,Z_1)$, gives
\begin{equation}
    \label{eq:approximate-pauli-relations}
    X_jZ_j\simeq-Z_jX_j\ (j\in[2]),\qquad
    AB\simeq BA,
    \quad A\in\{X_1,Z_1\},\ B\in\{X_2,Z_2\}.
\end{equation}

Tensoring all measurements with $I_4$ preserves their
tracial correlations and makes $D:=\dim\mathcal H$
divisible by four. Using \cref{eq:bit-projection}, set
$P=P_0(Z_1)$, $Q=P_0(Z_2)$ and $R=PQP$.
By \cref{eq:approximate-pauli-relations}, $PQ\simeq QP$,
so the positive contraction $R$ satisfies
$R\simeq PQ$ and $R^2\simeq R$.
Let $p$ be its spectral projection onto $[1/2,1]$.
Since $|t-\mathbf 1_{\{t\geq1/2\}}|\leq2|t^2-t|$
for $t\in[0,1]$, we obtain
\[
    \|p-R\|_2\leq2\|R^2-R\|_2=o(1),
    \qquad p\simeq PQ.
\]

Write $Y_{a,b}:=X_1^aX_2^b$ for $a,b\in\{0,1\}$.
By \cref{eq:approximate-pauli-relations}, the conjugations
by $X_1,X_2$ flip the first and second projection indices,
respectively. Hence
\[
    Y_{a,b}pY_{a,b}^*\simeq P_a(Z_1)P_b(Z_2),
    \qquad
    \sum_{a,b}Y_{a,b}pY_{a,b}^*\simeq I_D.
\]
Taking normalized traces gives $4\tau(p)=1+o(1)$,
and therefore $\operatorname{rank}(p)=D/4+o(D)$.
Enlarging or reducing its range by $o(D)$ dimensions
changes $p$ by $o(1)$ in normalized $2$-norm.
We may thus assume $\operatorname{rank}(p)=D/4$,
with the preceding estimates unchanged.

As in \cref{cor:two-qubit-calibration}, set
$\mathcal H_{\mathrm{data}}:=p\mathcal H$ and define
\[
    W:\mathbb C^2\otimes\mathbb C^2
    \otimes\mathcal H_{\mathrm{data}}\to\mathcal H,
    \qquad
    W(\ket{a,b}\otimes\xi):=Y_{a,b}\xi.
\]
Then $WW^*=\sum_{a,b}Y_{a,b}pY_{a,b}^*\simeq I_D$.
Moreover, $Z_jp\simeq p$ for $j\in[2]$.
By \cref{eq:approximate-pauli-relations},
$Z_1Y_{a,b}p\simeq(-1)^aY_{a,b}p$ and
$Z_2Y_{a,b}p\simeq(-1)^bY_{a,b}p$, while
$X_1Y_{a,b}=Y_{1-a,b}$ and
$X_2Y_{a,b}\simeq Y_{a,1-b}$.
Thus, for the exact Pauli operators in
\cref{eq:calibrated-pauli-operators},
\[
    X_jW\simeq W\overline X_j,
    \qquad Z_jW\simeq W\overline Z_j,
    \qquad j\in[2].
\]
Since the domain and codomain of $W$ have the same
dimension, replacing its singular values by one gives
a unitary $S$ with
$\|W-S\|_2\leq\|WW^*-I_D\|_2=o(1)$.
Replacing $W$ by $S$ yields
$S^*X_jS\simeq\overline X_j$ and
$S^*Z_jS\simeq\overline Z_j$.
Conjugating all measurements by $S$ preserves their
tracial correlations and proves
\cref{eq:approximate-calibrated-operators}.
\end{proof}

% Retain the uncited entry from the original overview bibliography.
\nocite{JNVWY2020}
\bibliographystyle{alpha}
\bibliography{ref}

\end{document}